\pdfoutput=1
\documentclass[10pt,letterpaper]{article}
\usepackage[utf8]{inputenc}
\usepackage[T1]{fontenc}
\usepackage{lmodern}
\usepackage{microtype}
\usepackage[margin=0.85in]{geometry}
\usepackage{amsmath,amssymb,amsthm,booktabs,tabularx,array,enumitem,graphicx,float,caption}
\usepackage{tikz}
\usetikzlibrary{arrows.meta,positioning,calc}
\usepackage[nocompress]{cite}

\usepackage[hidelinks]{hyperref}
\hypersetup{pdftitle={Admission Region of Periodic AI Training Loads: Analytical Boundary in Amplitude and Frequency (Long Version)},pdfauthor={Francis Yunhe Hou, Wei Sun}}
\usepackage{xurl}
\setlist{itemsep=2pt,topsep=3pt}
\newcolumntype{L}{>{\raggedright\arraybackslash}X}
\newcolumntype{R}[1]{>{\raggedright\arraybackslash}p{#1}}
\newcommand{\Nwzero}{0.190476}
\newcommand{\Nuzero}{0.993342}
\newcommand{\NIdzero}{0.141646}
\newcommand{\NEfdzero}{1.255387}
\newcommand{\NVtzero}{1.031230}
\newcommand{\NVref}{1.056338}
\newcommand{\NVtwozero}{1.011439}
\newcommand{\NIzero}{0.496811}
\newcommand{\Ndd}{0.936683}
\newcommand{\Ndetgy}{-2.458793}
\newcommand{\Nlfre}{-1.0625}
\newcommand{\Nlfim}{1.7667}
\newcommand{\Nlvre}{-10.0428}
\newcommand{\Nlvim}{8.6433}
\newcommand{\Nlfz}{0.515}
\newcommand{\Nlvz}{0.758}
\newcommand{\Nlftau}{0.94}
\newcommand{\Nlvtau}{0.10}
\newcommand{\Nmfhi}{0.008333}
\newcommand{\Nmphi}{0.300000}
\newcommand{\Nmplo}{0.500000}
\newcommand{\Nmehi}{1.244613}
\newcommand{\Nmelo}{1.255387}
\newcommand{\Nmthi}{0.018770}
\newcommand{\Nmtlo}{0.081230}
\newcommand{\Nmvhi}{0.038561}
\newcommand{\Nmvlo}{0.061439}
\newcommand{\Nmcur}{0.103189}
\newcommand{\Nmnn}{0.300000}
\newcommand{\Nmth}{0.055679}
\newcommand{\Nmpav}{0.300000}
\newcommand{\Nmpcc}{0.050000}
\newcommand{\Noaa}{0.031821}
\newcommand{\Nopa}{178.60}
\newcommand{\Noab}{0.488153}
\newcommand{\Nopb}{-17.90}
\newcommand{\Noac}{0.017479}
\newcommand{\Nopc}{-4.41}
\newcommand{\Noad}{0.300848}
\newcommand{\Nopd}{11.75}
\newcommand{\Nmxcd}{1.04\times10^{-2}}
\newcommand{\Nmxdd}{3.89\times10^{-3}}
\newcommand{\Noae}{0.057720}
\newcommand{\Nope}{-178.49}
\newcommand{\Nmxce}{1.44\times10^{-3}}
\newcommand{\Nmxde}{5.34\times10^{-4}}
\newcommand{\Noaf}{0.187315}
\newcommand{\Nopf}{0.07}
\newcommand{\Npmratio}{97.6}
\newcommand{\Nimbalpct}{30.8}
\newcommand{\Ncafhi}{0.031821}
\newcommand{\Ncaphi}{0.488153}
\newcommand{\Ncaplo}{0.488153}
\newcommand{\Ncaehi}{0.300848}
\newcommand{\Ncbehi}{0.164288}
\newcommand{\Nccehi}{0.010292}
\newcommand{\Ncdehi}{0.003775}
\newcommand{\Ncaelo}{0.300848}
\newcommand{\Ncbelo}{-0.164288}
\newcommand{\Nccelo}{0.010292}
\newcommand{\Ncdelo}{-0.003775}
\newcommand{\Ncathi}{0.006020}
\newcommand{\Ncbthi}{-0.003289}
\newcommand{\Nccthi}{0.000206}
\newcommand{\Ncdthi}{-7.57\times10^{-5}}
\newcommand{\Ncatlo}{0.006020}
\newcommand{\Ncbtlo}{0.003289}
\newcommand{\Ncctlo}{0.000206}
\newcommand{\Ncdtlo}{7.57\times10^{-5}}
\newcommand{\Ncavhi}{0.021441}
\newcommand{\Ncbvhi}{-0.011818}
\newcommand{\Nccvhi}{0.001140}
\newcommand{\Ncdvhi}{-0.000409}
\newcommand{\Ncavlo}{0.021441}
\newcommand{\Ncbvlo}{0.011818}
\newcommand{\Nccvlo}{0.001140}
\newcommand{\Ncdvlo}{0.000409}
\newcommand{\Ncacur}{0.502400}
\newcommand{\Ncbcur}{0.018840}
\newcommand{\Ncccur}{0.004385}
\newcommand{\Ncdcur}{0.003452}
\newcommand{\Ncann}{0.500000}
\newcommand{\Ncbth}{0.135548}
\newcommand{\Ncdth}{0.003067}
\newcommand{\Ncapcc}{0.021441}
\newcommand{\Ncbpcc}{0.005967}
\newcommand{\Nccpcc}{0.001140}
\newcommand{\Ncdpcc}{0.000258}
\newcommand{\NAafhi}{0.261879}
\newcommand{\NAbfhi}{0.261879}
\newcommand{\NAcfhi}{0.261879}
\newcommand{\NAdfhi}{0.261879}
\newcommand{\NAaphi}{0.614561}
\newcommand{\NAbphi}{0.614561}
\newcommand{\NAcphi}{0.614561}
\newcommand{\NAdphi}{0.614561}
\newcommand{\NAaplo}{1.024268}
\newcommand{\NAbplo}{1.024268}
\newcommand{\NAcplo}{1.024268}
\newcommand{\NAdplo}{1.024268}
\newcommand{\NAaehi}{>2.0}
\newcommand{\NAbehi}{1.985103}
\newcommand{\NAcehi}{1.908983}
\newcommand{\NAdehi}{1.864699}
\newcommand{\NAavlo}{>2.0}
\newcommand{\NAbvlo}{1.546742}
\newcommand{\NAcvlo}{1.481942}
\newcommand{\NAdvlo}{1.453197}
\newcommand{\NAacur}{0.205392}
\newcommand{\NAbcur}{0.203834}
\newcommand{\NAccur}{0.203762}
\newcommand{\NAdcur}{0.203750}
\newcommand{\NAann}{0.600000}
\newcommand{\NAbnn}{0.600000}
\newcommand{\NAcnn}{0.600000}
\newcommand{\NAdnn}{0.600000}
\newcommand{\NAath}{>2.0}
\newcommand{\NAbth}{0.640913}
\newcommand{\NActh}{0.640913}
\newcommand{\NAdth}{0.637983}
\newcommand{\NAapcc}{>2.0}
\newcommand{\NAbpcc}{1.610268}
\newcommand{\NAcpcc}{1.511975}
\newcommand{\NAdpcc}{1.485236}
\newcommand{\Nfpdiff}{0.04}
\newcommand{\Nexfhi}{0.261879}
\newcommand{\NexMWfhi}{261.9}
\newcommand{\Nexphi}{0.614561}
\newcommand{\NexMWphi}{614.6}
\newcommand{\Nexplo}{1.024268}
\newcommand{\NexMWplo}{1024.3}
\newcommand{\Nexehi}{1.826522}
\newcommand{\NexMWehi}{1826.5}
\newcommand{\Nexvlo}{1.438600}
\newcommand{\NexMWvlo}{1438.6}
\newcommand{\Nexcur}{0.203751}
\newcommand{\NexMWcur}{203.8}
\newcommand{\Nexnn}{0.600000}
\newcommand{\NexMWnn}{600.0}
\newcommand{\Nexth}{0.637916}
\newcommand{\NexMWth}{637.9}
\newcommand{\Nexpcc}{1.465259}
\newcommand{\NexMWpcc}{1465.3}
\newcommand{\Nmaxfloq}{1.28\times10^{-5}}
\newcommand{\NbindMW}{203.8}
\newcommand{\Nerrfourcur}{1.07\times10^{-6}}
\newcommand{\Nrelehi}{2.09}
\newcommand{\Nrelvlo}{1.01}
\newcommand{\Nrelpcc}{1.36}
\newcommand{\Nocurerra}{1.64\times10^{-3}}
\newcommand{\Nocurerrb}{8.33\times10^{-5}}
\newcommand{\Nocurerrc}{1.06\times10^{-5}}
\newcommand{\Nocurerrd}{1.07\times10^{-6}}
\newcommand{\Nocurpredd}{6.46\times10^{-7}}
\newcommand{\Nocurqd}{0.087}
\newcommand{\Nocurerre}{2.80\times10^{-7}}
\newcommand{\Nocurprede}{2.45\times10^{-7}}
\newcommand{\Nocurqe}{0.136}
\newcommand{\Nocurerrf}{5.23\times10^{-8}}
\newcommand{\Nocurpredf}{4.93\times10^{-8}}
\newcommand{\Nocurqf}{0.169}
\newcommand{\Nocurerrg}{1.07\times10^{-8}}
\newcommand{\Nocurpredg}{1.94\times10^{-8}}
\newcommand{\Nocurqg}{0.216}
\newcommand{\Nocurerrh}{2.11\times10^{-9}}
\newcommand{\Nocurpredh}{3.02\times10^{-9}}
\newcommand{\Nocurqh}{0.196}
\newcommand{\Nopccerra}{8.67\times10^{-1}}
\newcommand{\Nopccerrb}{1.45\times10^{-1}}
\newcommand{\Nopccerrc}{4.67\times10^{-2}}
\newcommand{\Nopccerrd}{2.00\times10^{-2}}
\newcommand{\Nopccpredd}{1.05\times10^{-2}}
\newcommand{\Nopccqd}{0.309}
\newcommand{\Nopccerre}{7.69\times10^{-3}}
\newcommand{\Nopccprede}{7.15\times10^{-3}}
\newcommand{\Nopccqe}{0.410}
\newcommand{\Nopccerrf}{3.82\times10^{-3}}
\newcommand{\Nopccpredf}{3.06\times10^{-3}}
\newcommand{\Nopccqf}{0.408}
\newcommand{\Nopccerrg}{1.59\times10^{-3}}
\newcommand{\Nopccpredg}{1.44\times10^{-3}}
\newcommand{\Nopccqg}{0.441}
\newcommand{\Nopccerrh}{8.35\times10^{-4}}
\newcommand{\Nopccpredh}{7.51\times10^{-4}}
\newcommand{\Nopccqh}{0.450}
\newcommand{\NAlowMW}{203.5}
\newcommand{\Npafl}{1.28\times10^{-5}}
\newcommand{\Npadisc}{0.8232}
\newcommand{\NfzMWcur}{198.8}
\newcommand{\Nincvlo}{60}
\newcommand{\Nincpcc}{66}
\newcommand{\Nlag}{10.6}
\newcommand{\Nlagn}{53}
\newcommand{\Nfosmax}{0.531}
\newcommand{\Nfosmin}{-0.470}
\newcommand{\Nfoskc}{0.030}
\newcommand{\NfobindMW}{191.9}
\newcommand{\NKit}{68}
\newcommand{\NTbar}{10.507}
\newcommand{\NTmn}{10.44}
\newcommand{\NTmx}{11.00}
\newcommand{\Nmkmax}{26}
\newcommand{\Nmfmax}{2.47}
\newcommand{\Nnseg}{67}
\newcommand{\Ndrift}{6.2}
\newcommand{\Ndlag}{0.093}
\newcommand{\Nups}{69}
\newcommand{\Nmsmax}{0.389}
\newcommand{\Nmsmin}{-0.611}
\newcommand{\Nmsq}{0.154}
\newcommand{\Nmska}{0.517}
\newcommand{\Nmskb}{0.066}
\newcommand{\Nmskc}{0.155}
\newcommand{\Nmskd}{0.067}
\newcommand{\Nmske}{0.062}
\newcommand{\Nmskf}{0.053}
\newcommand{\NmAafhi}{0.188424}
\newcommand{\NmAbfhi}{0.188424}
\newcommand{\NmAcfhi}{0.188424}
\newcommand{\NmAdfhi}{0.188424}
\newcommand{\Nmexfhi}{0.188424}
\newcommand{\NmAaflo}{0.245161}
\newcommand{\NmAbflo}{0.245161}
\newcommand{\NmAcflo}{0.245161}
\newcommand{\NmAdflo}{0.245161}
\newcommand{\Nmexflo}{0.245161}
\newcommand{\NmAaphi}{0.660307}
\newcommand{\NmAbphi}{0.660307}
\newcommand{\NmAcphi}{0.660307}
\newcommand{\NmAdphi}{0.660307}
\newcommand{\Nmexphi}{0.660307}
\newcommand{\NmAaplo}{0.882090}
\newcommand{\NmAbplo}{0.882090}
\newcommand{\NmAcplo}{0.882090}
\newcommand{\NmAdplo}{0.882090}
\newcommand{\Nmexplo}{0.882090}
\newcommand{\NmAaehi}{>2.0}
\newcommand{\NmAbehi}{1.917105}
\newcommand{\NmAcehi}{1.771217}
\newcommand{\NmAdehi}{1.844812}
\newcommand{\Nmexehi}{1.751380}
\newcommand{\NmAathi}{1.857016}
\newcommand{\NmAbthi}{>2.0}
\newcommand{\NmActhi}{>2.0}
\newcommand{\NmAdthi}{>2.0}
\newcommand{\Nmexthi}{1.958857}
\newcommand{\NmAavlo}{>2.0}
\newcommand{\NmAbvlo}{1.840844}
\newcommand{\NmAcvlo}{1.756374}
\newcommand{\NmAdvlo}{1.724527}
\newcommand{\Nmexvlo}{1.702044}
\newcommand{\NmAacur}{0.263821}
\newcommand{\NmAbcur}{0.261726}
\newcommand{\NmAccur}{0.261620}
\newcommand{\NmAdcur}{0.261604}
\newcommand{\Nmexcur}{0.261606}
\newcommand{\NmAann}{0.491241}
\newcommand{\NmAbnn}{0.491241}
\newcommand{\NmAcnn}{0.491241}
\newcommand{\NmAdnn}{0.491241}
\newcommand{\Nmexnn}{0.491241}
\newcommand{\NmAath}{>2.0}
\newcommand{\NmAbth}{0.577196}
\newcommand{\NmActh}{0.579519}
\newcommand{\NmAdth}{0.577390}
\newcommand{\Nmexth}{0.577446}
\newcommand{\NmAapcc}{1.751867}
\newcommand{\NmAbpcc}{>2.0}
\newcommand{\NmAcpcc}{>2.0}
\newcommand{\NmAdpcc}{>2.0}
\newcommand{\Nmexpcc}{1.979568}
\newcommand{\NmbindMW}{188.4}
\newcommand{\Nmerrfourcur}{1.38\times10^{-6}}
\newcommand{\Nmfpdiff}{3.87}
\newcommand{\Nmfpkey}{C3$+$}
\newcommand{\Nmfpord}{4}
\newcommand{\Nmmaxfloq}{1.42\times10^{-5}}
\newcommand{\Dresmed}{4.6}
\newcommand{\Dresmax}{55}
\newcommand{\DresTmax}{11.00}
\newcommand{\Dska}{0.517}
\newcommand{\Dskb}{0.066}
\newcommand{\Dskc}{0.155}
\newcommand{\DRTp}{0.300}
\newcommand{\DRTk}{0.537}
\newcommand{\DTRk}{9.00}
\newcommand{\Dsigk}{0.2303}
\newcommand{\Dfk}{0.0533}
\newcommand{\Dzk}{0.567}
\newcommand{\Dzpk}{56.7}
\newcommand{\Drwk}{0.13362}
\newcommand{\Dmuk}{0.34}
\newcommand{\Ddeck}{9.7}
\newcommand{\DTRp}{13.59}
\newcommand{\Dsigp}{0.1051}
\newcommand{\Dfp}{0.0819}
\newcommand{\Dzp}{0.200}
\newcommand{\Dzpp}{20.0}
\newcommand{\Drwp}{0.08895}
\newcommand{\Dmup}{0.50}
\newcommand{\Ddecp}{15.2}
\newcommand{\DRTq}{0.300}
\newcommand{\DTRq}{5.06}
\newcommand{\Dsigq}{0.0468}
\newcommand{\Dfq}{0.0741}
\newcommand{\Dzq}{0.100}
\newcommand{\Dzpq}{10.0}
\newcommand{\Drwq}{0.09434}
\newcommand{\Dmuq}{0.61}
\newcommand{\Ddecq}{21.4}
\newcommand{\DRTr}{0.300}
\newcommand{\DTRr}{4.15}
\newcommand{\Dsigr}{0.0229}
\newcommand{\Dfr}{0.0728}
\newcommand{\Dzr}{0.050}
\newcommand{\Dzpr}{5.0}
\newcommand{\Drwr}{0.09107}
\newcommand{\DTresr}{13.75}
\newcommand{\Dmur}{0.79}
\newcommand{\Ddecr}{43.7}
\newcommand{\Dsigb}{1.0625}
\newcommand{\Dfb}{0.2812}
\newcommand{\Dzb}{0.515}
\newcommand{\Drwb}{0.07075}
\newcommand{\Dmub}{1.4\times10^{-5}}
\newcommand{\Ddecb}{0.9}
\newcommand{\Dsign}{0.9361}
\newcommand{\Dfn}{0.3377}
\newcommand{\Dzn}{0.404}
\newcommand{\Drwn}{0.07163}
\newcommand{\Dmun}{5.3\times10^{-5}}
\newcommand{\Ddecn}{1.1}
\newcommand{\Dsigs}{0.5198}
\newcommand{\Dfs}{0.0726}
\newcommand{\Dzs}{0.752}
\newcommand{\Drws}{0.14179}
\newcommand{\Dmus}{4.2\times10^{-3}}
\newcommand{\Ddecs}{1.9}
\newcommand{\Dvminsine}{0.2036}
\newcommand{\Dvmaxsine}{0.2038}
\newcommand{\DAminMWks}{27}
\newcommand{\DTminks}{21.3}
\newcommand{\Dbindks}{C1}
\newcommand{\DAtenMWks}{49}
\newcommand{\DAoneMWks}{49}
\newcommand{\DAminMWkm}{23}
\newcommand{\DTminkm}{45.0}
\newcommand{\Dbindkm}{C1}
\newcommand{\DAtenMWkm}{44}
\newcommand{\DAminMWps}{18}
\newcommand{\DTminps}{12.3}
\newcommand{\Dbindps}{C1}
\newcommand{\DAtenMWps}{24}
\newcommand{\DAoneMWps}{24}
\newcommand{\DAminMWpm}{18}
\newcommand{\DTminpm}{12.2}
\newcommand{\Dbindpm}{C1}
\newcommand{\DAtenMWpm}{22}
\newcommand{\DAminMWqs}{8}
\newcommand{\DTminqs}{13.5}
\newcommand{\Dbindqs}{C1}
\newcommand{\DAtenMWqs}{24}
\newcommand{\DAminMWqm}{8}
\newcommand{\DTminqm}{13.5}
\newcommand{\Dbindqm}{C1}
\newcommand{\DAtenMWqm}{23}
\newcommand{\DAminMWrs}{4}
\newcommand{\DTminrs}{13.7}
\newcommand{\Dbindrs}{C1}
\newcommand{\DAtenMWrs}{25}
\newcommand{\DAminMWrm}{4}
\newcommand{\DTminrm}{13.7}
\newcommand{\Dbindrm}{C1}
\newcommand{\DAtenMWrm}{24}
\newcommand{\DAminMWbs}{198}
\newcommand{\DTminbs}{4.0}
\newcommand{\Dbindbs}{C6}
\newcommand{\DAtenMWbs}{204}
\newcommand{\DAoneMWbs}{262}
\newcommand{\DAminMWbm}{183}
\newcommand{\DTminbm}{14.2}
\newcommand{\Dbindbm}{C1}
\newcommand{\DAtenMWbm}{188}
\newcommand{\DAminMWns}{193}
\newcommand{\DTminns}{4.0}
\newcommand{\Dbindns}{C6}
\newcommand{\DAtenMWns}{204}
\newcommand{\DAminMWnm}{175}
\newcommand{\DTminnm}{12.5}
\newcommand{\Dbindnm}{C1}
\newcommand{\DAtenMWnm}{177}
\newcommand{\DAminMWss}{89}
\newcommand{\DTminss}{9.7}
\newcommand{\Dbindss}{C1}
\newcommand{\DAtenMWss}{90}
\newcommand{\DAoneMWss}{90}
\newcommand{\DAminMWsm}{79}
\newcommand{\DTminsm}{26.4}
\newcommand{\Dbindsm}{C1}
\newcommand{\DAtenMWsm}{86}
\newcommand{\DAoneMWsm}{86}
\newcommand{\DTcross}{4.4}
\newcommand{\DGsixp}{0.708}
\newcommand{\DGsixb}{0.064}
\newcommand{\DGsixs}{0.185}
\newcommand{\DGinertsix}{0.206}
\newcommand{\DGsixhylo}{0.342}
\newcommand{\DGsixhyhi}{0.708}
\newcommand{\DTexk}{21.34}
\newcommand{\DTexp}{12.34}
\newcommand{\DTexq}{13.50}
\newcommand{\DTexr}{13.74}
\newcommand{\Dzrkf}{19.7}
\newcommand{\Dzrpf}{10.2}
\newcommand{\Dbflqf}{12.63}
\newcommand{\Dbfhqf}{14.48}
\newcommand{\Dzrqf}{12.1}
\newcommand{\Dbflrf}{12.40}
\newcommand{\Dbfhrf}{15.42}
\newcommand{\Dzrrf}{11.9}
\newcommand{\Dzrkh}{39.5}
\newcommand{\Dbflph}{11.78}
\newcommand{\Dbfhph}{12.67}
\newcommand{\Dzrph}{20.3}
\newcommand{\Dbflqh}{11.04}
\newcommand{\Dbfhqh}{17.32}
\newcommand{\Dzrqh}{24.2}
\newcommand{\Dbflrh}{11.14}
\newcommand{\Dbfhrh}{17.94}
\newcommand{\Dzrrh}{23.9}
\newcommand{\DmTresa}{13.7}
\newcommand{\Dmtha}{0.0041}
\newcommand{\Dmexa}{0.0041}
\newcommand{\DmexTa}{13.7}
\newcommand{\Dmbnda}{0.0040}
\newcommand{\DmTresb}{27.5}
\newcommand{\Dmthb}{0.0316}
\newcommand{\Dmexb}{0.0199}
\newcommand{\DmexTb}{27.0}
\newcommand{\Dmbndb}{0.0158}
\newcommand{\DmTresc}{41.2}
\newcommand{\Dmthc}{0.0135}
\newcommand{\Dmexc}{0.0106}
\newcommand{\DmexTc}{41.1}
\newcommand{\Dmbndc}{0.0098}
\newcommand{\DTchk}{13.75}
\newcommand{\Dgtsixb}{0.96}
\newcommand{\Dgphsixb}{17}
\newcommand{\Dgtsixn}{0.98}
\newcommand{\Dgtsixs}{0.37}
\newcommand{\Dgphsixs}{42}
\newcommand{\DDK}{17}
\newcommand{\DGrs}{3.14}
\newcommand{\Dgovred}{10}
\newcommand{\Drhpart}{0.37}
\newcommand{\DTRHnull}{7}
\newcommand{\DFnull}{0.30}
\newcommand{\DTGs}{0.2}
\newcommand{\DTCH}{0.3}
\newcommand{\Drzlo}{0.50}
\newcommand{\DrAslo}{78}
\newcommand{\DrAshi}{106}
\newcommand{\DrAmlo}{74}
\newcommand{\DrAmhi}{101}
\newcommand{\DaconsMWk}{15.64}
\newcommand{\DaexgMWk}{27.16}
\newcommand{\DathMWk}{28.72}
\newcommand{\Daconsratk}{58}
\newcommand{\DaconsMWp}{17.07}
\newcommand{\DaexgMWp}{18.27}
\newcommand{\DathMWp}{19.69}
\newcommand{\Daconsratp}{93}
\newcommand{\DaconsMWq}{7.44}
\newcommand{\DaexgMWq}{8.19}
\newcommand{\DathMWq}{8.27}
\newcommand{\Daconsratq}{91}
\newcommand{\DaconsMWr}{3.92}
\newcommand{\DaexgMWr}{4.18}
\newcommand{\DathMWr}{4.19}
\newcommand{\Daconsratr}{94}
\newcommand{\Daconsgap}{1.37}
\newcommand{\DTGstep}{0.02}
\newcommand{\Vppmean}{0.2711}
\newcommand{\VazeroMW}{81.3}
\newcommand{\VAdetMW}{22.34}
\newcommand{\VagfullMW}{32.2}
\newcommand{\VPzero}{300}
\newcommand{\VPs}{30}
\newcommand{\VTRpTq}{5.06}
\newcommand{\VAdetMWTq}{23.23}
\newcommand{\VTRpTr}{4.15}
\newcommand{\VAdetMWTr}{24.33}
\newcommand{\HTR}{13.59}
\newcommand{\Hoscre}{-0.1051}
\newcommand{\Hoscim}{0.5148}
\newcommand{\Hoscz}{0.200}
\newcommand{\Hoschz}{0.0819}
\newcommand{\Hslowre}{-0.0660}
\newcommand{\Hslowtau}{15.2}
\newcommand{\Hexfhi}{0.023526}
\newcommand{\Hexflo}{0.023526}
\newcommand{\Hmaxfloq}{0.4969}
\newcommand{\HbindMW}{23.5}
\newcommand{\Hsecond}{C6}
\newcommand{\HsecondMW}{203.8}
\newcommand{\Hfrfhi}{0.023526}
\newcommand{\HAlow}{0.023526}
\newcommand{\Hpaa}{0.023}
\newcommand{\Hpabind}{+0.000186}
\newcommand{\Hpba}{0.024}
\newcommand{\Hpbbind}{-0.000168}
\newcommand{\Hmexfhi}{0.022338}
\newcommand{\Hmexflo}{0.022811}
\newcommand{\HmexMWcur}{261.6}
\newcommand{\Hmmaxfloq}{0.5000}
\newcommand{\Hmbind}{C1$+$}
\newcommand{\HmbindMW}{22.3}
\newcommand{\Hmsecond}{C2$+$}
\newcommand{\HmsecondMW}{241.6}
\newcommand{\Hmfrfhi}{0.022338}
\newcommand{\Hmfrflo}{0.022811}
\newcommand{\HmAlow}{0.022338}
\newcommand{\Hmpaa}{0.022}
\newcommand{\Hmpabind}{+0.000126}
\newcommand{\Hmpba}{0.023}
\newcommand{\Hmpbbind}{-0.000247}
\newcommand{\EXGone}{0.20}
\newcommand{\EXc}{0.40}
\newcommand{\ESc}{0.30}
\newcommand{\EXoneN}{0.40}
\newcommand{\EXoneF}{0.60}
\newcommand{\EazeroMW}{81.3}
\newcommand{\EPbarMW}{300}
\newcommand{\EDsa}{3.85}
\newcommand{\EDsb}{8.31}
\newcommand{\EfimNa}{2.07}
\newcommand{\EmSNa}{345}
\newcommand{\EfimFa}{1.82}
\newcommand{\EzimFa}{5.7}
\newcommand{\EmSFa}{48}
\newcommand{\EzimFb}{11.4}
\newcommand{\ETa}{0.2}
\newcommand{\ETb}{0.33}
\newcommand{\ETc}{0.5}
\newcommand{\ETd}{0.75}
\newcommand{\ETe}{1}
\newcommand{\ETf}{2}
\newcommand{\ETg}{5}
\newcommand{\ETh}{10.6}
\newcommand{\EbindNaa}{tie-line power}
\newcommand{\EAdNaa}{1744}
\newcommand{\EratNaa}{0.05}
\newcommand{\EbindNab}{tie-line power}
\newcommand{\EAdNab}{2223}
\newcommand{\EratNab}{0.04}
\newcommand{\EbindNac}{tie-line power}
\newcommand{\EAdNac}{504}
\newcommand{\EratNac}{0.16}
\newcommand{\EbindNad}{tie-line power}
\newcommand{\EAdNad}{1095}
\newcommand{\EratNad}{0.07}
\newcommand{\EbindNae}{tie-line power}
\newcommand{\EAdNae}{1204}
\newcommand{\EratNae}{0.07}
\newcommand{\EbindNaf}{G1 frequency}
\newcommand{\EAdNaf}{602}
\newcommand{\EratNaf}{0.14}
\newcommand{\EbindNag}{G2 frequency}
\newcommand{\EAdNag}{294}
\newcommand{\EratNag}{0.28}
\newcommand{\EbindNah}{G2 frequency}
\newcommand{\EAdNah}{316}
\newcommand{\EratNah}{0.26}
\newcommand{\EbindFaa}{tie-line power}
\newcommand{\EAdFaa}{326}
\newcommand{\EqimFaa}{0.88}
\newcommand{\EonFaa}{1.21}
\newcommand{\EratFaa}{0.25}
\newcommand{\EbindFab}{tie-line power}
\newcommand{\EAdFab}{473}
\newcommand{\EqimFab}{0.81}
\newcommand{\EonFab}{1.89}
\newcommand{\EratFab}{0.17}
\newcommand{\EbindFac}{tie-line power}
\newcommand{\EAdFac}{141}
\newcommand{\EqimFac}{0.72}
\newcommand{\EonFac}{1.36}
\newcommand{\EratFac}{0.58}
\newcommand{\EbindFad}{tie-line power}
\newcommand{\EAdFad}{122}
\newcommand{\EqimFad}{0.61}
\newcommand{\EonFad}{1.25}
\newcommand{\EratFad}{0.67}
\newcommand{\EbindFae}{tie-line power}
\newcommand{\EAdFae}{153}
\newcommand{\EqimFae}{0.52}
\newcommand{\EonFae}{1.09}
\newcommand{\EratFae}{0.53}
\newcommand{\EbindFaf}{tie-line power}
\newcommand{\EAdFaf}{186}
\newcommand{\EqimFaf}{0.27}
\newcommand{\EonFaf}{1.23}
\newcommand{\EratFaf}{0.44}
\newcommand{\EbindFag}{tie-line power}
\newcommand{\EAdFag}{136}
\newcommand{\EqimFag}{0.04}
\newcommand{\EonFag}{1.02}
\newcommand{\EratFag}{0.60}
\newcommand{\EbindFah}{tie-line power}
\newcommand{\EAdFah}{118}
\newcommand{\EonFah}{1.01}
\newcommand{\EratFah}{0.69}
\newcommand{\ETrFa}{0.555}
\newcommand{\EfrFa}{1.80}
\newcommand{\EAdrFa}{48}
\newcommand{\EratrFa}{1.71}
\newcommand{\EonzeroFa}{0.34}
\newcommand{\EnsetFa}{11}
\newcommand{\EfrFb}{1.74}
\newcommand{\EratrFb}{0.94}
\newcommand{\EfsSlim}{300}
\newcommand{\EsupkFa}{1.0001}
\newcommand{\EsupknFa}{23}
\newcommand{\EsupkFb}{1.0015}
\newcommand{\EsuresFb}{0.94}
\newcommand{\EsuallN}{0.28}
\newcommand{\EsuallTN}{5}
\newcommand{\EsuallCN}{G2 frequency}
\newcommand{\EsuallF}{0.83}
\newcommand{\EsuallTF}{0.75}
\newcommand{\EsuallCF}{tie-line power}
\newcommand{\EsuallzF}{5}
\newcommand{\Ktau}{0.5}
\newcommand{\KTa}{10.6}
\newcommand{\KOta}{0.30}
\newcommand{\Kampa}{0.96}
\newcommand{\KTb}{1}
\newcommand{\KOtb}{3.14}
\newcommand{\Kampb}{0.30}
\newcommand{\Kk}{26}
\newcommand{\KOtc}{7.8}
\newcommand{\Kampc}{0.13}
\newcommand{\Kfc}{2.47}
\newcommand{\Qppmean}{0.2711}
\newcommand{\QPfacMW}{200}
\newcommand{\QazeroMW}{54.2}
\newcommand{\QmoneHz}{0.5}
\newcommand{\QSgtMW}{270}
\newcommand{\QSenMW}{286}
\newcommand{\Qfgt}{0.40}
\newcommand{\Qzgt}{20}
\newcommand{\QHgt}{2}
\newcommand{\QTwgts}{2.47}
\newcommand{\QAmingts}{17}
\newcommand{\Qratgts}{3.18}
\newcommand{\QTlogts}{1.5}
\newcommand{\QThigts}{24.0}
\newcommand{\QAmingtm}{17}
\newcommand{\Qratgtm}{3.24}
\newcommand{\QTlogtm}{1.3}
\newcommand{\Qqgt}{0.29}
\newcommand{\Qqmaxgt}{0.59}
\newcommand{\QCtwomingt}{61}
\newcommand{\Qfga}{0.57}
\newcommand{\Qzga}{6}
\newcommand{\QHga}{1}
\newcommand{\QTwgas}{1.75}
\newcommand{\QAmingas}{4}
\newcommand{\Qratgas}{13.78}
\newcommand{\QTlogas}{0.9}
\newcommand{\QThigas}{22.1}
\newcommand{\Qqga}{0.70}
\newcommand{\Qqmaxga}{0.70}
\newcommand{\QCtwominga}{18}
\newcommand{\Qfgb}{0.32}
\newcommand{\Qzgb}{30}
\newcommand{\QHgb}{3}
\newcommand{\QTwgbs}{3.15}
\newcommand{\QAmingbs}{28}
\newcommand{\Qratgbs}{1.93}
\newcommand{\QTlogbs}{2.0}
\newcommand{\Qqgb}{0.14}
\newcommand{\Qqmaxgb}{0.51}
\newcommand{\QCtwomingb}{91}
\newcommand{\Qfen}{0.13}
\newcommand{\Qzen}{49}
\newcommand{\QHen}{1}
\newcommand{\QTwens}{6.76}
\newcommand{\QAminens}{8}
\newcommand{\Qratens}{6.86}
\newcommand{\QTloens}{0.9}
\newcommand{\QThiens}{45.0}
\newcommand{\Qqen}{0.05}
\newcommand{\Qfea}{0.12}
\newcommand{\Qzea}{41}
\newcommand{\QHea}{1}
\newcommand{\QTweas}{7.87}
\newcommand{\QAmineas}{6}
\newcommand{\Qrateas}{9.25}
\newcommand{\QTloeas}{1.0}
\newcommand{\QThieas}{45.0}
\newcommand{\Qbreqeas}{48}
\newcommand{\Qqea}{0.08}
\newcommand{\Qfeb}{0.14}
\newcommand{\Qzeb}{62}
\newcommand{\QHeb}{1}
\newcommand{\QTwebs}{5.42}
\newcommand{\QAminebs}{12}
\newcommand{\Qratebs}{4.48}
\newcommand{\QTloebs}{0.9}
\newcommand{\Qbreqebs}{42}
\newcommand{\Qqeb}{0.02}
\newcommand{\QCtwomineb}{121}
\newcommand{\Qfec}{0.10}
\newcommand{\Qzec}{33}
\newcommand{\QHec}{2}
\newcommand{\QTwecs}{9.73}
\newcommand{\QAminecs}{8}
\newcommand{\Qratecs}{7.02}
\newcommand{\QTloecs}{1.9}
\newcommand{\QThiecs}{45.0}
\newcommand{\Qqec}{0.13}
\newcommand{\QCtwominec}{89}
\newcommand{\QBL}{58}
\newcommand{\QLA}{22}
\newcommand{\QLAMW}{63}
\newcommand{\Qsteppct}{19}
\newcommand{\SlowResidue}{0.01628}
\newcommand{\LimTS}{1.13}
\newcommand{\LimSolvesMin}{14}
\newcommand{\LimSolvesMax}{15}
\newcommand{\LimAgree}{0.13}
\newcommand{\CurveN}{81}
\newcommand{\CurvePbarMW}{808}
\newcommand{\CurveAminMW}{176}
\newcommand{\CurveAminT}{34.6}
\newcommand{\CurveDipMW}{249}
\newcommand{\CurveDipT}{1.13}
\newcommand{\CurveErrMax}{0.42}
\newcommand{\ConfCurveTa}{1.13}
\newcommand{\ConfCurveTb}{3.26}
\newcommand{\ConfCurveTc}{16.6}
\newcommand{\CurveHarmBase}{52}
\newcommand{\CurveHarmMin}{2}
\newcommand{\CurveTmin}{0.5}
\newcommand{\CurveTmax}{60}
\newcommand{\CurveArefMW}{214.9}
\newcommand{\CurveBindLowHi}{0.88}
\newcommand{\CurveBindMidLo}{3.94}
\newcommand{\CurveBindMidHi}{5.05}
\newcommand{\HbN}{1024}
\newcommand{\HbKe}{160}
\newcommand{\IeOrdOneBind}{14.4}
\newcommand{\IeOrdOneBindMed}{7.64}
\newcommand{\TmFastShoot}{18}
\newcommand{\SatKneeDist}{0.031}
\newcommand{\SatKappa}{100}
\newcommand{\CurveTref}{33.5}
\newcommand{\CurveBaseMW}{208}
\newcommand{\CurveTenLo}{14.6}
\newcommand{\CurveTenHi}{53}
\newcommand{\SxN}{68}
\newcommand{\SxFixN}{20}
\newcommand{\SxNewN}{48}
\newcommand{\SxPN}{14}
\newcommand{\SxSinN}{14}
\newcommand{\SxPulseN}{14}
\newcommand{\SxCN}{6}
\newcommand{\SxErrMax}{1.36}
\newcommand{\SxErrSecond}{1.05}
\newcommand{\SxSwitchN}{9}
\newcommand{\SxSwitchPulseN}{4}
\newcommand{\SxSwitchMeasN}{5}
\newcommand{\SxChkFloqT}{1.17}
\newcommand{\SxPathFloqMax}{0.81}
\newcommand{\SxRefHBN}{25}
\newcommand{\SxRefShN}{43}
\newcommand{\SxBindVoltN}{58}
\newcommand{\SxBindGovN}{8}
\newcommand{\SxBindSwingN}{1}
\newcommand{\TqN}{20}
\newcommand{\TqMed}{2.21}
\newcommand{\TqMin}{1.57}
\newcommand{\TqMax}{3.02}
\newcommand{\TqTS}{1.47}
\newcommand{\TqTC}{6.68}
\newcommand{\TqTD}{17.08}
\newcommand{\SwT}{2.68}
\newcommand{\SwPbarMW}{300}
\newcommand{\SwPeakEarly}{0.051}
\newcommand{\SwPeakLate}{0.125}
\newcommand{\SwPeakDiff}{1.6}
\newcommand{\SwAsw}{0.33}
\newcommand{\SwAnum}{5.66}
\newcommand{\SwAone}{4.71}
\newcommand{\SwErrOne}{16.8}
\newcommand{\SwAsingle}{6.44}
\newcommand{\SwErrGlob}{0.085}
\newcommand{\SwSingleOwn}{11.1}
\newcommand{\SwBndInstant}{0.040}
\newcommand{\SwGlobDiff}{5}
\newcommand{\SwSecondRatio}{2.5}
\newcommand{\SwDirectN}{15}
\newcommand{\SwFold}{2.23}
\newcommand{\SwTermOne}{21.4}
\newcommand{\SwTermTwo}{-3.45}
\newcommand{\SwTermThree}{0.47}
\newcommand{\SwTermFour}{-0.047}
\newcommand{\SwTermFive}{0.012}
\newcommand{\SwTermSix}{-0.004}
\newcommand{\SwFoldShare}{0.39}
\newcommand{\FcFourN}{15}
\newcommand{\FcThermMin}{8.4}
\newcommand{\FcThermLine}{25--26}
\newcommand{\FcThermRate}{600}
\newcommand{\FcThermZero}{9.7}
\newcommand{\NyqN}{17}
\newcommand{\NyqMax}{0.22}
\newcommand{\KeHigh}{208}
\newcommand{\TqSeriesFactor}{11.5}
\newcommand{\SbN}{67}
\newcommand{\SbWithinN}{65}
\newcommand{\SbErrMed}{0.033}
\newcommand{\SbOrdOneMax}{18.6}
\newcommand{\SbOrdOneMed}{6.1}
\newcommand{\SbOrdOneAboveN}{27}
\newcommand{\SbOrdOneAboveMax}{15.7}
\newcommand{\SbChkBrN}{65}
\newcommand{\SbSegN}{24}
\newcommand{\SbSegErrMax}{0.42}
\newcommand{\ObErr}{0.005}
\newcommand{\CkSolves}{136}
\newcommand{\CkEvalMax}{0.4}
\newcommand{\Hxlph}{11.30}
\newcommand{\Hxhph}{13.63}
\newcommand{\Hxlqf}{12.62}
\newcommand{\Hxhqf}{14.53}
\newcommand{\Hxlqh}{11.08}
\newcommand{\Hxhqh}{17.50}
\newcommand{\Hxlrf}{12.40}
\newcommand{\Hxhrf}{15.43}
\newcommand{\Hxlrh}{11.16}
\newcommand{\Hxhrh}{17.92}
\newcommand{\GrOnseta}{2.7}
\newcommand{\GrOnsetb}{13.6}
\newcommand{\GrOnsetc}{26.3}
\newcommand{\StGrow}{15}
\newcommand{\StAll}{22}
\newcommand{\SwLoadLo}{10}
\newcommand{\SwLoadHi}{161}
\newcommand{\GrFulla}{20.0}
\newcommand{\GrFullb}{3.98}
\newcommand{\GrFullc}{2.06}
\newcommand{\GrXa}{4.2}
\newcommand{\GrSma}{52}
\newcommand{\GrLoa}{0.6}
\newcommand{\GrXb}{3.9}
\newcommand{\GrLob}{1.2}
\newcommand{\GrXc}{3.6}
\newcommand{\GrSmc}{28}
\newcommand{\GrLoc}{1.8}
\newcommand{\GrHic}{25.7}
\newcommand{\GrHie}{30.1}
\newcommand{\SwZeroPow}{6.3}
\newcommand{\GtLowShare}{40}
\newcommand{\GtNearPct}{10}
\newcommand{\GtRateMin}{13}
\newcommand{\GtRateLo}{1.1}
\newcommand{\AcNewLim}{47}
\newcommand{\AcNewWithin}{45}
\newcommand{\AcNewMed}{0.039}
\newcommand{\AcMeasLim}{39}
\newcommand{\OaUpN}{31}
\newcommand{\OaUpMed}{8.9}
\newcommand{\OaLowN}{27}
\newcommand{\OaLowAbove}{23}
\newcommand{\CnMin}{45}
\newcommand{\CnMax}{122}
\newcommand{\AlDiff}{$10^{-9}$}
\newcommand{\DgMin}{0.17}
\newcommand{\DgMax}{4.5}
\newcommand{\RqRuns}{134}
\newcommand{\RqWithin}{128}
\newcommand{\RqErrMax}{4.16}
\newcommand{\RqDownN}{56}
\newcommand{\RqDownMed}{9.4}
\newcommand{\RqDownMax}{43.6}
\newcommand{\RqUpN}{42}
\newcommand{\RqUpRest}{25}
\newcommand{\RqUpMax}{70.1}
\newcommand{\RqLossMax}{5.5}
\newcommand{\RqBindN}{25}
\newcommand{\RqErrMed}{0.028}
\newcommand{\OaLowTwo}{23}
\newcommand{\PhRatioLo}{0.15}
\newcommand{\PhRatioHi}{3.2}
\newcommand{\PhShortN}{11}
\newcommand{\PhFarN}{18}
\newcommand{\PhFarLo}{85}
\newcommand{\PhFarHi}{119}
\newcommand{\PhFarDown}{5.5}
\newcommand{\PhFarUp}{8.7}
\newcommand{\PhMidN}{29}
\newcommand{\PhMidLo}{25}
\newcommand{\PhMidHi}{77}
\newcommand{\PhMidDown}{3.4}
\newcommand{\PhMidUp}{40.4}
\newcommand{\PhWaveAngle}{57}
\newcommand{\PhWaveSin}{5}
\newcommand{\PhWaveMeas}{22}
\newcommand{\PhWavePulse}{40}
\newcommand{\PhLongMax}{24}
\newcommand{\PhFullLo}{36}
\newcommand{\PhFullHi}{107}
\newcommand{\PhStabHi}{54}
\newcommand{\PhHeldLo}{3}
\newcommand{\PhHeldHi}{26}
\newcommand{\PhStabQ}{2.1}
\newcommand{\PhStabPLo}{39}
\newcommand{\PhStabPHi}{70}
\newcommand{\SmN}{43}
\newcommand{\SmWithinA}{42}
\newcommand{\SmErrA}{$-0.6$}
\newcommand{\SmWithinD}{38}
\newcommand{\SmErrD}{$-11.2$}
\newcommand{\SmDirA}{0.044}
\newcommand{\SmDirInf}{0.007}
\newcommand{\NineErrMax}{0.26}
\newcommand{\MgTa}{-3.017\times10^{-3}}
\newcommand{\MgTtt}{-27.02}
\newcommand{\MgSlope}{8.93\times10^{-4}}
\newcommand{\MgSlopeLo}{$8.91\times10^{-4}$}
\newcommand{\MgSlopeHi}{$8.93\times10^{-4}$}
\newcommand{\CvConsN}{46}
\newcommand{\SgLo}{3}
\newcommand{\SgHi}{13}
\newcommand{\SgFlux}{0.0153}
\newcommand{\SgFull}{0.0209}
\newcommand{\VyFullMinMW}{245}
\newcommand{\KnCrossN}{33}
\newcommand{\VyShiftDeg}{58}
\newcommand{\VyShiftFive}{35}
\newcommand{\VyShiftEight}{62}
\newcommand{\VyPeakFive}{0.57}
\newcommand{\VyPeakEight}{0.78}
\newcommand{\UnFirstMW}{203}
\newcommand{\UnRefMW}{208}
\newcommand{\UnUniformMW}{233}
\newcommand{\UnSignAgree}{56}
\newcommand{\NnCap}{11.4}
\newcommand{\NnFreeMW}{507}
\newcommand{\NnCapMW}{503}
\newcommand{\NnSerMax}{11.4}
\newcommand{\NnZeroPow}{6.30}
\newcommand{\AmMeanMin}{2.50}
\newcommand{\AmUnitMin}{3.0}
\newcommand{\AmPeakMin}{243.8}
\newcommand{\AmPeakLine}{25--26}
\newcommand{\AmIMin}{6.4}
\newcommand{\CrMeasN}{39}
\newcommand{\CrMeasHarmMed}{27}
\newcommand{\CrMeasHarmMax}{64}
\newcommand{\CrMeasSumMed}{28}
\newcommand{\CrPulseHarmMed}{71}
\newcommand{\CrPulseSumMed}{37}
\newcommand{\AuxValveLo}{101}
\newcommand{\AuxValveSec}{164}
\newcommand{\AuxValveHi}{206}
\newcommand{\AuxLoadZ}{36}
\newcommand{\AuxLoadI}{18}
\newcommand{\AuxLoadZref}{1.28}
\newcommand{\AuxLoadIref}{1.11}
\newcommand{\AuxFlkCross}{9}
\newcommand{\AuxFlkTwo}{89}
\newcommand{\AuxFlkTwoB}{297}
\newcommand{\AuxFlkMeas}{258}
\newcommand{\AuxFlkMeasB}{203}
\newcommand{\AuxKneeDist}{0.012}
\newcommand{\AuxKneeA}{-0.07}
\newcommand{\AuxKneeB}{-0.41}
\newcommand{\AuxBdM}{0.53}
\newcommand{\AuxBdAbs}{2.3\times10^{-4}}
\newcommand{\AuxBdPct}{0.22}
\newcommand{\AuxBdErr}{0.0005}
\newcommand{\AuxAngEarly}{0.8}
\newcommand{\AuxAngLate}{2.2}
\newcommand{\AuxSensN}{22}
\newcommand{\AuxSensALo}{14.1}
\newcommand{\AuxSensAHi}{0.8}
\newcommand{\AuxSensBLo}{25.2}
\newcommand{\AuxSensBHi}{1.1}
\newcommand{\OrdN}{34}
\newcommand{\OrdSmN}{22}
\newcommand{\OrdPolyN}{12}
\newcommand{\OrdMaxFour}{0.47}
\newcommand{\OrdMaxLow}{0.65}
\newcommand{\OrdMaxHigh}{24.8}
\newcommand{\OrdMedFour}{0.035}
\newcommand{\OrdMedTen}{0.0009}
\newcommand{\OrdPolyFour}{0.42}
\newcommand{\OrdPolyTen}{0.0007}
\newcommand{\TfFasterN}{16}
\newcommand{\TfMed}{1.3}
\newcommand{\TfMin}{0.6}
\newcommand{\TfMax}{1.7}
\newcommand{\CwLo}{0.97}
\newcommand{\CwHi}{1.05}
\newcommand{\CwLoMW}{209}
\newcommand{\CwHiMW}{227}
\newcommand{\CwRLo}{0.93}
\newcommand{\CwRHi}{0.96}
\newcommand{\CwWinA}{0.89}
\newcommand{\CwWinB}{0.99}
\newcommand{\CwShare}{3.3}
\newcommand{\StUp}{4.6}
\newcommand{\StDown}{6.0}
\newcommand{\StTtop}{10.4}
\newcommand{\GdLo}{7}
\newcommand{\GdHi}{34}
\newcommand{\GdIsoLo}{4}
\newcommand{\GdIsoHi}{25}
\newcommand{\GdMeasLo}{37}
\newcommand{\GdMeasHi}{48}
\newcommand{\GdIsoMeasLo}{59}
\newcommand{\GdIsoMeasHi}{65}
\newcommand{\XlDrop}{1.7}
\newcommand{\RaDiff}{0.188}
\newcommand{\RaAngle}{0.145}
\newcommand{\RaShare}{77}
\newcommand{\UmMean}{863.7}
\newcommand{\AnPsix}{0.02}
\newcommand{\OnT}{0.64}
\newcommand{\OnLimit}{300}
\newcommand{\OnPeriodic}{296.3}
\newcommand{\OnPeak}{303.9}
\newcommand{\OnCycle}{2}
\newcommand{\OnMsA}{77}
\newcommand{\OnMsB}{71}
\newcommand{\RkN}{134}
\newcommand{\RkFloqMax}{0.81}
\newcommand{\RkPass}{128}
\newcommand{\VuN}{10}
\newcommand{\VuRest}{57}
\newcommand{\VuDropLo}{0.7}
\newcommand{\VuDropHi}{27.9}
\newcommand{\VuErrMax}{0.04}
\newcommand{\TvOneMeas}{0.759}
\newcommand{\TvOneFlip}{0.911}
\newcommand{\TvDirMeas}{0.820}
\newcommand{\TvDirFlip}{0.961}
\newcommand{\TvDirMeasMW}{176}
\newcommand{\TvDirFlipMW}{207}
\newcommand{\TvRise}{17.3}
\newcommand{\TvChgFive}{-12.5}
\newcommand{\TvLowT}{9.5}
\newcommand{\TvLow}{0.873}
\newcommand{\TvRatioLo}{0.83}
\newcommand{\TvRatioHi}{1.22}
\newcommand{\KhN}{68}
\newcommand{\KhMax}{3\times10^{-9}}
\newcommand{\RiMax}{2.1\times10^{-5}}
\newcommand{\TplDiffN}{17}
\newcommand{\TplDiffMin}{0.2}
\newcommand{\TplDiffMax}{2.3}

\theoremstyle{definition}
\newtheorem{thm}{Theorem}[section]
\newtheorem{defn}[thm]{Definition}
\newtheorem{prop}[thm]{Proposition}
\newtheorem{cor}[thm]{Corollary}

\newcommand{\avg}[1]{\langle #1\rangle}
\newcommand{\MW}{~\mathrm{MW}}
\newcommand{\Hz}{~\mathrm{Hz}}
\newcommand{\s}{~\mathrm{s}}
\renewcommand{\Re}{\operatorname{Re}}
\renewcommand{\Im}{\operatorname{Im}}

\title{Admission Region of Periodic AI Training Loads: Analytical Boundary in Amplitude and Frequency\\(Long Version)}
\author{Francis Yunhe Hou\thanks{Bradley Department of Electrical and Computer Engineering, Virginia Tech, Blacksburg, VA 24061, USA (fyhou@vt.edu).}
\and Wei Sun\thanks{Department of Electrical and Computer Engineering, University of Central Florida, Orlando, FL 32816, USA (sun@ucf.edu).}}
\date{December 2026}

\begin{document}
\maketitle

\begin{abstract}
Synchronous AI training jobs draw power that rises and falls with every iteration. The iteration period can be close to the periods of electromechanical modes and the response times of governors and excitation. Sustained operation is studied on the stable periodic orbit that grows from the operating equilibrium as the swing increases. The security region of an equilibrium is extended to this orbit. For a given mean power and period, a swing belongs to the admission region if, up to this swing, the orbit exists, is stable, and meets every limit. To first order, the largest swing allowed by a limit that applies at every instant is the static margin divided by the peak linear response per unit swing. The smallest such value is the first-order boundary. If the first-order response has a unique and nondegenerate peak, the margin near zero swing is a power series in the swing, with explicit coefficients to fourth order. Under the nearly two-level waveform of a training load, the least margin can switch to another response peak, and the original peak can disappear. If it merges nondegenerately with a neighboring minimum, the margin series converges no further than the swing of the merger, although the orbit remains analytic. The constrained quantity is therefore expanded and truncated at each instant of the cycle, and the least margin is taken afterward. On IEEE 39-bus restoration instances that reach an operating limit under constant reactive demand, the fourth-order prediction is within 0.5\% of direct computation on all but two, and within 0.3\% wherever the least margin switches peaks. The check by two directly computed orbits detects the two exceptions. In a single-pole model with fixed residue and static margin, admitting a swing at every period requires a decay rate proportional to the swing. The open-source tool GRIP implements the first-order results.
\end{abstract}


\clearpage
\setcounter{tocdepth}{1}
\tableofcontents
\clearpage

\section{Introduction}

In a large training job, thousands of graphics processing units (GPUs) compute and then exchange gradients in step. As a result, the power of the data center alternates between a high and a low level~\cite{nvidia2025} once per training iteration~\cite{patel2024}. The length of an iteration depends on the model, the batch, and the number of GPUs. In the simulations of Ko and Zhu~\cite{ko2026tps}, large training jobs swing at 0.5 to 1.5~Hz and fine-tuning jobs at 0.3 to 0.7~Hz. A much longer iteration follows from the throughput that Narayanan et al.~\cite{narayanan2021} measured on 1024 GPUs. For 175 billion parameters and batches of 1536 sequences, one iteration takes about 31~s. Choukse et al.~\cite{choukse2025} report a workload with most of the energy of the swing between 0.2 and 3~Hz. On a production cluster, coordinated changes reached 37.5\% of the provisioned power in 2~s~\cite{patel2024}. The public record of a fine-tuning job~\cite{vercellino2026} analyzed in this paper has iterations of about 10.5~s and a swing of about one quarter of its mean power. An independent analysis of the same dataset finds nearly periodic steps at 0.09 to 0.10~Hz~\cite{arshad2026}. If all jobs of a facility of a few hundred megawatts have these properties and run in step, its power swings by tens of megawatts while they last.

Such a swing causes larger voltage and frequency deviations on an island or at a weak connection than in a strong interconnection. Two kinds of island matter here: data centers that rely on onsite gas units alone~\cite{semianalysis2025}, and the islands that form during system restoration~\cite{hou2011,sun2019}. In the islands modeled here, the synchronous units alone follow the load. The network and the rotor accelerations respond immediately, whereas governors, prime movers, and excitation take from 0.1~s up to tens of seconds~\cite{kundur1994}. The iteration period falls in this range, together with the periods of the electromechanical modes. The response is large where the grid has a large gain at the load frequency or at one of its harmonics, for example near a lightly damped mode. Frequency, bus voltages, valve positions, and line currents all oscillate with the iteration period, and all of them have limits. A single limit on the swing that ignores the period is therefore either too high at some periods or needlessly low at others.

The North American Electric Reliability Corporation (NERC) notes that the load of AI data centers (AIDCs) can be periodic, repetitive, and sustained~\cite{nerc2025wp}. Its 2026 reliability guideline recommends that limits on the oscillatory demand of large loads depend on both amplitude and frequency~\cite{nercrg2026}. A planning study of the Pacific Northwest National Laboratory (PNNL) reports N$-$1 security violations and generator trips under a forced oscillation of 50~MW at a resonant frequency~\cite{pnnl2026eval}.

For each period of a periodic load, this paper determines the largest swing that a power system can carry. In steady operation under such a load the grid state follows a periodic orbit, and the operating constraints apply to this orbit instead of an equilibrium. For equilibria, the theory of security and stability regions has described steady-state security~\cite{wu1982}, small-disturbance stability~\cite{wu1986}, stability regions~\cite{chiang1988}, solvability of the power flow~\cite{hiskens2001}, and feasibility of optimal power flow~\cite{chiang2018}. The corresponding region for a periodic orbit is called the admission region here. For a fixed mean power and period, it is the interval of swings from zero along which the periodic orbit exists, remains stable, and satisfies all operating constraints (Definition~\ref{def:adm}).

Limits on the swing have been derived from the linearized grid~\cite{gupta2026,chaudhary2026} or, on the nonlinear grid, from the loss of the orbit~\cite{desai2026,krajacic2026}. In our cases an operating limit comes first: on \SbN\ of the \SxN\ IEEE 39-bus restoration instances of Section~\ref{sec:ieee39}, one is reached while the orbit is still stable. In that case the admission boundary is the swing at which the first margin turns negative. Its computation requires each constraint margin along the nonlinear orbit.

The orbit grows continuously from the operating equilibrium and can be expanded in the swing. This is a classical technique for periodic solutions~\cite{nayfeh1979}. The asymptotic numerical method continues solution branches order by order in the same way~\cite{cochelin1994,cochelin2009}, and Volterra series produce the same orders for weakly nonlinear systems~\cite{schetzen1980}. Pavlov et al.~\cite{pavlov2007} extend the frequency response to nonlinear convergent systems, where it depends on the amplitude as well as on the frequency. The margin of an upper limit is least when the limited quantity peaks, and that of a lower limit when the quantity is at its minimum. At this instant of least margin the quantity is stationary in time, which is the situation of the envelope theorem~\cite{milgrom2002}. The movement of the instant with the swing therefore enters the margin only from the third order on (Theorem~\ref{thm:margin}).

The waveform of a training load is nearly two-level, and the response to it can have several peaks of almost equal height. The least margin can switch from one of them to another, and the peak that it leaves can disappear at a still larger swing. If this peak disappears in a nondegenerate merger with a neighboring minimum, a power series of the margin that follows it does not converge beyond that swing (Proposition~\ref{prop:fold}). On one IEEE 39-bus instance of Section~\ref{sec:ieee39}, the swing of such a merger lies below the boundary. Neither the switch nor the disappearance of the peak affects the expansion of the constrained quantity at a fixed instant (the pointwise expansion). This paper therefore predicts the boundary from that expansion. Each order adds nonlinear terms of the grid model and requires only linear equations, with one coefficient matrix per harmonic for all orders.

\paragraph{Setting.} One AIDC facility operates in a weak grid or an island (a self-supplied gas-unit island or an island under restoration), with constant mean power, swing, and period. The operating condition (topology, units and their tuning, other loads, dispatch rule) is fixed, and each restoration stage is one operating condition (Section~\ref{sec:scene}). A phasor model is used, and the cases cover load frequencies up to 5~Hz. Starts, stops, and changes of period are operating changes, whose safety depends also on the grid state at the change.

\paragraph{Main results.}
\begin{enumerate}[label=\arabic*)]
\item \emph{Convergence limit of the margin series.} The margin series of a limit that applies at every instant is shown to converge no further than the swing at which the peak that it follows merges nondegenerately with a neighboring minimum (Proposition~\ref{prop:fold}~(2)). This series is the power series of the margin in the swing (Theorem~\ref{thm:margin}). It follows the peak that sets the least margin at small swing, and another peak sets the least margin before the merger (Proposition~\ref{prop:fold}~(4)).
\item \emph{Pointwise prediction.} The boundary is predicted by truncating the expansion of the constrained quantity at the same order at each fixed instant and taking the least margin over the cycle (Definition~\ref{def:trunc}). Once the constrained quantity is proved to be analytic and bounded on a disk of complex swings, the margin error is bounded (Proposition~\ref{prop:trunc}~(3)). The error of the boundary is then bounded as well, if the predicted margin exceeds this bound until close to its zero and decreases fast enough there (Corollary~\ref{cor:berr}). To check a prediction, two orbits are computed directly, and their Floquet multipliers show whether they are stable (Proposition~\ref{prop:point}).
\item \emph{Margin series on the periodic orbit.} An instantaneous constraint is a limit that applies at every instant. If its first-order response has a unique and nondegenerate peak, its margin is a power series in the swing for small nonnegative swings. Theorem~\ref{thm:margin} gives its first four coefficients. The motion of the instant of least margin can first contribute to the third-order term, where it can only reduce the margin. The margin of a limit on a cycle mean, such as a thermal limit, changes only from second order, with either sign. The series equals the margin inside its disk of convergence while the instant of least margin is unique and nondegenerate, every limiter stays in the mode that it has at the equilibrium, and the family of orbits continues.
\item \emph{First-order boundary and resonance criteria.} The static margin of a limit is its margin at zero swing. At first order, the swing admitted by an instantaneous constraint with a positive peak of the linear response is this margin divided by the peak per unit swing (Corollary~\ref{cor:mk}, Proposition~\ref{prop:fbound}). The smallest of these ratios over all constraints is the first-order boundary. The same ratio applies to limits on frequency, voltage, valve position, and current. With one pole and one load harmonic retained, closed forms follow for the swing threshold, the band of inadmissible periods, and the required decay rate (Propositions~\ref{prop:crit} and~\ref{prop:req}).
\end{enumerate}
Section~\ref{sec:example} applies these results to a two-bus island, Section~\ref{sec:ieee39} to IEEE 39-bus restoration instances, and Section~\ref{sec:damping} to gas-unit islands and a two-machine system. In the linear response, the power system stabilizers and the load waveform produce the lowest point of the limit curve of the IEEE 39-bus case. This point stays at 32 to 34~s when the unit inertia is varied by factors of 0.5 to 4 (Section~\ref{sec:fdim}). A reactive swing of the facility in opposite phase to its active power raises the boundary on most instances (Section~\ref{sec:i39Q}).

\subsection*{Relation to existing work}

\emph{Limits on periodic loads.} For structure-preserving models with periodically disturbed loads, Wang et al.~\cite{wang2003} gave conditions under which a periodic solution exists and is unique. Bizzarri et al.~\cite{bizzarri2016} reformulated the power system model so that a shooting method can locate its periodic steady states. For a ship grid with a pulse load, Wang, Xiao, and Wu~\cite{wang2019pulse} computed the periodic orbit instead of an equilibrium. Two recent works bound the swing on the nonlinear grid. Desai et al.~\cite{desai2026} solve the orbit of a four-bus system by Newton shooting on the period map. They check its existence, its Floquet stability, and the algebraic Jacobian along it. With exciter field-voltage limits they find a limit below full modulation only in a band around the electromechanical mode. Their margin for the start from rest tells whether the orbit is reached within a given number of cycles. Krajacic et al.~\cite{krajacic2026} detect saddle-node bifurcations of forced orbits by Floquet multipliers and track algebraic singularities, with saltation matrices for hard limits such as excitation limiting. In both works the swing is bounded by the loss of the orbit or of its stability. In the admission region of Definition~\ref{def:adm} the orbits must also meet the operating constraints. On almost all instances studied here, an operating limit is reached first.

On the linearized grid, Gupta and Kekatos~\cite{gupta2026} bound the frequency excursion and the rate of change of frequency (ROCOF) at the buses through the Fourier coefficients of one load period. Their limits apply at every instant, and a polyhedron with finitely many harmonics and sampled instants approximates them. For a fixed load waveform under the same frequency limits, the largest scaling that meets the limits at every instant is the first-order boundary of this paper. Chaudhary et al.~\cite{chaudhary2026} derive a closed-form largest cluster size against the iteration period, for a frequency-deviation limit on one inter-area mode of a linearized two-area swing model. They check each load harmonic by itself and take the smallest capacity. Their result shows a danger band of periods around the mode, notches at multiples of the modal period, and a minimum proportional to the damping ratio. For a sinusoidal load and the same frequency response, Corollary~\ref{cor:mk} with Proposition~\ref{prop:fbound} yields the same capacity. A sinusoid with peak-to-peak swing $a$ has the amplitude $a/2$. Proposition~\ref{prop:crit} keeps one pole of this response. With several harmonics the first-order boundary uses the peak of their combined response and is in general a different value (Section~\ref{sec:compare}). For other constraints the gain also contains the other modes and the direct network term. Ko and Zhu~\cite{ko2026} compute the bus frequency deviations caused by periodic swings of several large loads and derive admissible fluctuation magnitudes. They measure the deviation by the sum of the magnitudes of all components or by their RMS value. For one facility with a sinusoidal load, the limit on the sum has the form of the first-order boundary. With several harmonics the sum of the magnitudes is an upper bound of the peak, so its limit is the lower one. For ship grids, Kanellos et al. derived the acceptable power of a periodic pulsed load from the permitted modulation of the frequency~\cite{kanellos2011} and of the voltage~\cite{kanellos2012}. For islanded data centers, Yang et al.~\cite{yang2026} superimpose generator step responses to screen load profiles and to derive allowable load changes and ramp rates. Shaft limits lead to frequency-dependent limits as well. Tang et al.~\cite{tang2026dctorq} derive closed-form transfer functions from the facility power to the shaft torque, and Hossain et al.~\cite{hossain2026} limit the load fluctuation by the fatigue life of turbine-generator shafts. The two kinds of analysis complement each other, because torsional modes usually lie above the 5~Hz bound of the phasor model used here. In capacity planning, Cui et al.~\cite{cui2026} bound the frequency response to the largest credible release of power by synchronized checkpoints in a scheduling interval. This paper treats a sustained swing instead of a single release.

\emph{Perturbation series.} Proposition~\ref{prop:order} has the order-by-order structure of the asymptotic numerical method~\cite{cochelin1994}, which expands a solution branch in a path parameter and solves every order with one tangent operator. Cochelin and Vergez~\cite{cochelin2009} apply it to harmonic-balance continuation of periodic solutions, with a residual tolerance that ends each step. Their series continues the branch. Here one series at the equilibrium, with the swing as the parameter, yields the constraint margin. Proposition~\ref{prop:trunc}~(1) bounds its error once the margin series is known to be bounded on a circle inside its disk of convergence. The series of the orbit does not converge beyond a fold of the family. Donde and Hiskens~\cite{donde2005} use shooting to find the parameter value at which a transient trajectory grazes a performance limit. They extend the method to limit cycles and trace the grazing condition in a plane of two parameters~\cite{donde2006}. Each point on that curve is the solution of a nonlinear boundary value problem. Other expansions treat the forced response of one~\cite{hamdan1989} or several machines~\cite{rodriguez2019}, the free response of a stressed grid~\cite{pariz2003}, the loadability margin of an equilibrium~\cite{greene1997}, and the power flow solution~\cite{trias2012}. Here the constraint margin of a forced periodic orbit is expanded together with the motion of its instant of least margin.

\emph{Security regions.} This paper extends the steady-state security region~\cite{wu1982}, which contains the injections for which an equilibrium meets its constraints. A dynamic security region~\cite{xue2006} contains the operating points before a given fault from which the system remains stable after it. Integrated regions that do not depend on the operating state have been formulated as well~\cite{yu2020}. Restoration methods~\cite{hou2011,sun2019,lei2022} check equilibrium constraints stage by stage.

\emph{Cyclic loads and resonance.} As early as 1966, Van Ness~\cite{vanness1966} computed the response of a large system to a cyclic load with a Fourier series and one linear solution per harmonic. Rao and Jenkins~\cite{rao1988} shortened this computation by separating slow and fast modes. The utility system studied by Rostamkolai et al.~\cite{rostamkolai1994} responded strongly where the frequency of a cyclic load met a system resonance. This load swung by up to 20~MW at 0.3 to 7.5~Hz. Such resonance of a periodic input with a lightly damped mode is analyzed in~\cite{sarmadi2016} and~\cite{ghorb2017}.

\emph{Studies and limits for large loads.} PNNL assessed the effect of oscillating large loads on planning cases with contingency checks~\cite{pnnl2026eval} and examined which measurements are adequate to monitor the oscillations~\cite{pnnl2026meas}. For the torsional band, studies by the Electric Reliability Council of Texas (ERCOT) derive power-change limits from shaft endurance~\cite{electranix2025,ercot2026lelsso}. A 2026 ERCOT proposal covers components from 0.1 to 55~Hz~\cite{ercot2026lcl}. It limits the power variation of a large computational load to 10~MW peak to peak over any 5~s. Coordination of data centers and the grid on the dispatch time scale~\cite{liu2025} does not involve dynamics of seconds.

\emph{Smoothing of the load.} Choukse et al.~\cite{choukse2025} report measured training swings and ways to smooth them, and Ko and Zhu~\cite{ko2026tps} simulated the wide-area oscillations that such swings cause. Grid-forming storage inside the facility reduces the frequency excursions~\cite{abudyak2026}. Chen~\cite{chen2026hess} reports that predictive control of hybrid storage suppresses power components near a poorly damped mode. Feedback that isolates the swing in one frequency band can amplify it in another, under conditions that Feng~\cite{feng2026} states. When a facility smooths its swing, the band to be suppressed and the required attenuation therefore have to be known. Both follow from the admission boundary and thus from the operating limits on frequency, voltage, valve position, and line flow.

\paragraph{Software, code, and data.} The open-source tool GRIP (Grid Region Inspector for Periodic Loads), part of the GriRes software suite, implements the first-order results for linear and linearized grid models~\cite{grip2026}. It also computes the margin series and the exact boundary of the nonlinear two-bus island. Included are the test systems of this paper, among them 17 linearized operating conditions of the IEEE 39-bus system. Its test suite reproduces selected numbers of Sections~\ref{sec:example} and~\ref{sec:damping}. The scripts, outputs, and logs behind the numbers of this paper are in the folder \nolinkurl{paper-archive} of its repository. A short version of this paper is in preparation~\cite{shortpaper}.

\section{Physical process, scenario, and model}

A change of the load power sets off processes with time scales from milliseconds to minutes. The iteration period of a training load overlaps the middle of this range. Processes whose response times overlap the iteration period are modeled as dynamic. Table~\ref{tab:phys} lists all processes and the constraints that they set.

\subsection{Scenario and questions}\label{sec:scene}

Three kinds of grid are considered: a weak grid, an island supplied by onsite gas units, and an island in the middle or late stage of restoration. A weak grid has low short-circuit capacity and limited voltage support at remote buses, or a tie line whose transfer margin shrinks after one line opens. In the gas-unit island, gas turbines or gas engines feed the facility, which is not, or not yet, connected to the grid~\cite{cleanview2026,semianalysis2025}. In the restoration island a few synchronous units supply the load, separated from the main grid~\cite{hou2011,sun2019}. Neither island has external frequency support, and both have small total inertia.

Two modes may be lightly damped in these grids. In the electromechanical mode the rotors swing between units or against the system. In the governor mode all units change speed together under governor action. The two-bus example (Section~\ref{sec:twobus}) is a restoration island, Section~\ref{sec:gas} treats the gas-unit island, and the two-machine system (Section~\ref{sec:band}) is a weak grid.

Each of these grids is in one operating condition and supplies a facility whose power swings periodically. An operating condition comprises the topology (lines, transformers, and switch states in service), the online units, the other loads, and the dispatch rule. The tuning of the governors, excitation systems, and power system stabilizers (PSSs) belongs to the units. The dispatch rule fixes the output and setpoints of each unit. It also fixes which units share a change of the facility mean power, in what proportion, and whether the setpoints follow this change. Admission is decided for the mean power, swing, and period of the facility, called the input parameters. Each mean power has its own equilibrium within the same operating condition. Any change of the input parameters, including the end of the swing, is an operating change, whereas a new restoration stage is a switch between operating conditions.

The load considered is the iteration-level swing of training loads, not the fast variations inside an iteration. The iteration-level swing comes from the compute phase followed by the synchronization phase of each iteration. Depending on the job size, its period ranges from about one second to tens of seconds. Choukse et al.~\cite{choukse2025} report that the spectral energy of production jobs lies mostly between 0.2 and 3~Hz, and measurements put the iteration-level swing at roughly 0.1 to 1~Hz~\cite{pnnl2026meas}. Fast variations inside an iteration reach 5 to 59~Hz~\cite{pnnl2026meas}. The data center oscillations documented in~\cite{nerc2025wp,mishra2025,yazdanpanah2025} come from power-electronic control, not from training iterations. Among them are perturbations at 1~s intervals that excited natural modes~\cite{nerc2025wp}, an oscillation at 14.7~Hz from the input stages of uninterruptible power supplies~\cite{mishra2025}, and one near 23~Hz~\cite{yazdanpanah2025}. Assumption~\ref{asm:phasor} limits the phasor model to load harmonics up to 5~Hz. Definition~\ref{def:adm} and Proposition~\ref{prop:branch} hold for any period $T$ and any continuous load waveform of this period.

A load of given mean power, swing, period, and waveform is admitted if its sustained response is a stable periodic orbit, reached continuously from the equilibrium. Along this orbit the network equations must be solvable ($g_y$ nonsingular in the notation of Section~\ref{sec:model}) and all constraints must hold. The same must hold at every smaller swing. The supremum of the admissible swings is the admission boundary. Sections~\ref{sec:example} to~\ref{sec:damping} determine this boundary and identify the grid and load properties that set it. The load swing ratio of Definition~\ref{def:ratio} tells, to first order, whether the full-rate swing violates a constraint already in sustained operation. A facility outside the admission region can become admissible by lowering its compute rate or by smoothing the swing with storage.

\subsection{Features of the training load}\label{sec:aidc}

\paragraph{Data.}This paper uses one training job from the generative AI load power dataset of the National Laboratory of the Rockies (formerly NREL, the National Renewable Energy Laboratory)~\cite{vercellino2026}. The job is LoRA (low-rank adaptation) fine-tuning of Llama~2 70B on 16 nodes of the Kestrel supercomputer, each with 4 H100 GPUs. The 12-minute record, sampled every 0.2~s, contains the summed power of the GPUs and central processing units (CPUs) of these nodes, not that of the whole facility~\cite{vercellino2026paper}. The recorded power changes gradually between its two levels. At 0.95~Hz, a two-level wave fitted to the first four harmonics of the average cycle has more than ten times the recorded amplitude (Table~\ref{tab:tplcoef}). A running average over about one second causes such a reduction. It attenuates a component at 0.44~Hz by 3~dB and suppresses components near 1 and 2~Hz. Arshad et al.~\cite{arshad2026} report such an average in the GPU power sensors. If it is the cause, the record understates the load components above about 0.4~Hz. The recorded amplitudes are then 98.5\% of the true ones at the fundamental (0.095~Hz) and 87\% at the third harmonic. Appendix~\ref{app:i39sup} estimates the effect on the boundary.

\paragraph{Periodic waveform.} Each iteration computes first and then synchronizes, and the recorded power switches between two levels accordingly. Each identified iteration (Appendix~\ref{app:template}) is resampled onto one unit period according to its own length. The resampled iterations are averaged pointwise, and the average is demeaned and divided by its peak-to-peak value. The result is the waveform template $\varsigma(\theta)$, $\theta\in[0,1)$, with zero mean, peak-to-peak value 1, maximum $s_+$, and minimum $-s_-$. It is a sum of harmonics, $\varsigma(\theta)=\sum_{k\ge1}2\Re(\hat s_ke^{j2\pi k\theta})$, with amplitude $s_k=2|\hat s_k|$ and frequency $k/T$ for harmonic $k$, truncated at the highest harmonic below half the sampling rate. Cutting the record into equal segments at the autocorrelation lag instead flattens the waveform, because the iteration length is neither constant nor a multiple of the sampling interval (Appendix~\ref{app:template}). The two-bus and gas-unit cases therefore use the iteration-aligned template for their measured-template results. The two-machine case uses a sinusoid. For the IEEE 39-bus case the same record is folded at a fixed period (Section~\ref{sec:i39model}). The two templates differ little: the ratio of the swing to the mean power is 0.271 for the iteration-aligned template and 0.266 for the folded one. At equal peak-to-peak swing, exchanging the templates changes the first-order boundary by \TplDiffMin\% to \TplDiffMax\% on the \TplDiffN\ IEEE 39-bus instances examined at the measured period (Section~\ref{sec:i39model}). By default the template keeps one shape at all periods and is scaled in time to other periods (Assumption~\ref{asm:template}).

The record holds $\NKit$ complete iterations with mean length $\bar T=\NTbar\s$, shortest $\NTmn\s$, and longest $\NTmx\s$. With $s_+=\Nmsmax$ and $-s_-=\Nmsmin$, the downward excursion of the template exceeds the upward one. The first $\Nmkmax$ harmonics are kept, up to $\Nmfmax\Hz$, with amplitudes $\Nmska$, $\Nmskb$, and $\Nmskc$ for the first three.

\paragraph{Compute rate.} The facility regulates its power through the compute rate $r\in[0,1]$, which sets the compute load power as
\begin{equation}\label{eq:A1}
p_{\rm load}(t)=P_0\,r+a_0\,r\,\varsigma(\theta),
\end{equation}
and the mean power and the peak-to-peak swing are both proportional to the rate. Here $\theta=t/T$ is the position in the cycle, and $P_0$ and $a_0$ are the mean power and the peak-to-peak swing at full rate. The swing $a_0$ is $P_0$ times the ratio of the peak-to-peak value of the iteration-averaged waveform (before the normalization above) to the record mean. The proportionality is a facility model, and the 16-node record, taken at one fixed rate, calibrates the ratio. Applying this ratio to the facility presumes that all its jobs swing synchronously and that nothing else in it smooths the swing. The swing $a_0$ is therefore a model parameter, and the results of this paper hold for any value of the ratio.

The ratio of the 16-node record is $\Vppmean$. At $P_0=\VPzero\MW$ it gives $a_0=\VazeroMW\MW$.

\paragraph{Steps of the mean power.} Job interruptions, checkpoints, and rate adjustments make the mean power jump between adjacent cycles. Such a jump is an operating change.

\paragraph{Storage.} Part of the swing can be taken over by storage inside the facility. In this paper the storage supplies the power $b\,\varsigma(\theta)$ with peak-to-peak swing $b$. It thus discharges in the high part of the cycle and charges in the low part, with zero net energy per cycle. The mean power is unchanged, and the grid sees the swing $a^{\rm g}=a_0r-b$. The power limit $P_s$ gives $b\le b_{\max}=P_s/\max_\theta|\varsigma(\theta)|$, and feasibility requires $0\le b\le a_0r$, i.e. $a^{\rm g}\ge0$. With $\Sigma(\theta)=\int_0^\theta\varsigma(\phi)\,d\phi$ and no losses, the energy swing per cycle is $bT\big(\max_\theta\Sigma-\min_\theta\Sigma\big)$, bounded by the capacity. The initial state of charge must keep a headroom of $-bT\min_\theta\Sigma$ below the upper limit and of $bT\max_\theta\Sigma$ above the lower limit. Definition~\ref{def:ratio} uses the power limit alone and presumes that the capacity covers this energy swing.

\paragraph{Reactive power and the converter.}The converter that connects the facility is set to constant reactive power, for example unity power factor ($Q=0$), and Assumption~\ref{asm:reactive} takes the reactive power as constant. If it swings with the active power instead,
\begin{equation}\label{eq:Qnu}
Q(t)=\bar Q+\nu\big(\ell(t)-\bar P\big),
\end{equation}
the load still enters the model through one input with the same template, and every theorem and proposition of this paper holds for each ratio $\nu$. Let $G_{c,P}$ and $G_{c,Q}$ be the transfer functions from the active and the reactive power of the facility to the constrained quantity of constraint $c$. The effective gain at each harmonic is then $G_{c,P}+\nu G_{c,Q}$. With first-order responses $\varphi_{c,P}$ and $\varphi_{c,Q}$ to unit swings of the two powers, the first-order gain (Definition~\ref{def:margin}) is
\[
k_c(\nu)=\max_t\big[\varphi_{c,P}(t)+\nu\varphi_{c,Q}(t)\big],
\]
a maximum of functions affine in $\nu$, and hence convex. At the same mean reactive power the static margins $m_c$ do not depend on $\nu$. If all of them are positive, the reciprocal of the first-order boundary, $\max_ck_c(\nu)/m_c$, is convex as well. Over any closed interval of $\nu$ the first-order boundary is thus lowest at one of the two ends. The values of $\nu$ at which it exceeds a given swing form an interval. The ratio $\nu$ relates the two swings and not the two mean values. The facility derives its reactive swing from its own active power, not from a measured voltage. Section~\ref{sec:i39Q} computes the nonlinear boundary for $\nu=\pm0.2$. A constant power factor corresponds to $\nu=\bar Q/\bar P$. The template prescribes the active power of the facility at its point of connection. The current, dc voltage, and phase-locked loops of the facility are assumed to follow the load harmonics considered, which reach up to 5~Hz.

\subsection{Processes and time scales after a load change}\label{sec:timescale}

After the load power changes, the processes of Table~\ref{tab:phys} respond on time scales from milliseconds to minutes, and their responses overlap. A hydro turbine first responds in the opposite direction (water hammer), and a reheater delays the intermediate- and low-pressure cylinders by 5 to 10~s.

\paragraph{Condition for a process to follow the load.}With $\Omega=2\pi/T$, a process with time constant $\tau$ follows the load when $\Omega\tau\ll1$ and hardly changes within a cycle when $\Omega\tau\gg1$. For a first-order element $1/(1+\tau s)$ the amplitude ratio at harmonic $k$ is $1/\sqrt{1+(k\Omega\tau)^2}$. The product $k\Omega\tau$ must therefore be checked over the whole band of the load.

With the measured template at $\bar T$, the first-order governor of the two-bus island (Section~\ref{sec:twobus}, $\tau=T_g=\Ktau\s$) follows the fundamental but not the higher harmonics. The amplitude ratio is $\Kampa$ at $T=\KTa\s$ ($\Omega\tau=\KOta$) and $\Kampb$ at $T=\KTb\s$ ($\Omega\tau=\KOtb$). At the highest harmonic of the measured template at $\bar T=\NTbar\s$, $k=\Kk$ ($\Kfc\Hz$), it is $\Kampc$ ($k\Omega\tau=\KOtc$).

\paragraph{Processes that do not decay within one cycle.}A mode is an eigenvalue of the system linearized at the equilibrium, together with the motion pattern given by its eigenvector. The fraction of a deviation on mode $\lambda_i=-\sigma_i\pm j\omega_i$ that survives one period is its per-cycle decay factor
\begin{equation}\label{eq:q}
q_i=|e^{\lambda_iT}|=e^{-\sigma_iT}.
\end{equation}
With damping ratio $\zeta_i=\sigma_i/|\lambda_i|$ and undamped natural frequency $f_{{\rm n},i}=|\lambda_i|/(2\pi)$, an oscillatory mode has $q_i=e^{-2\pi\zeta_if_{{\rm n},i}T}$ and oscillation frequency $f_{{\rm n},i}\sqrt{1-\zeta_i^2}$. A mode is called fast if its deviation essentially decays within one cycle (small $q_i$) and slow if it persists across cycles. The same mode can be slow at a short load period and fast at a long one.

The approach of the grid state to the orbit after the swing starts is treated in Section~\ref{sec:qbridge}.

\begin{table}[!tp]
\centering\small
\caption{Physical processes, time scales, treatment in the model, and the constraints they set}\label{tab:phys}
\begin{tabularx}{\textwidth}{@{}R{30mm}R{30mm}R{30mm}L@{}}
\toprule
Process & Time scale & Treatment in the model & Constraints set \\
\midrule
Network power flow & milliseconds & algebraic equations & bus voltage, peak line current, connection-point voltage fluctuation \\
Rotor inertia & twice the inertia constant, a few seconds & differential equations & frequency \\
Governor and prime mover & 0.3~s to tens of seconds. Hydro transient droop resets in a few to tens of seconds & differential equations & frequency, valve or mechanical power, mean unit output \\
Excitation by the automatic voltage regulator (AVR), and flux linkage & field winding time constant a few seconds. Closed loop down to 0.1~s & differential equations & bus voltage, excitation output \\
Conductor temperature & minutes & cycle mean of the squared current only & line thermal limit \\
Facility load & iteration period about 1~s to tens of seconds & given input & nonnegative load power \\
Electromechanical oscillation mode (rotor swing between units or against the system) & local and inter-area modes about 0.1 to 2~Hz (North American Electric Reliability Corporation, NERC, guideline~\cite{nercrg2026}) & differential equations (rotor motion) & line power, unit power, voltage \\
Governor (frequency) mode (all units change speed together) & set by governor tuning and total inertia (values in the text) & differential equations (rotor and governor) & frequency, valve or mechanical power \\
Electromagnetic transients of network and stator (not modeled) & milliseconds & instantaneous algebraic relations & needed above about 5~Hz \\
Shaft torsion, fast converter controls (not modeled) & usually above 5~Hz & single-mass rotor. Facility as ideal power injection & needed above about 5~Hz \\
\bottomrule
\end{tabularx}
\end{table}

The governor mode oscillates at $\Dfk$ to $\Dfp$~Hz under the four hydro tunings of the two-bus island (Table~\ref{tab:xset}). It oscillates at $\Qfec$ to $\Qfga$~Hz under the parameter sets of the gas-unit island (Table~\ref{tab:gas}). 

\subsection{Constraints and the processes that set them}\label{sec:constraints}

Constraints fall into three classes by the quantity they limit.
\begin{itemize}
\item \textbf{Instantaneous.} The constraint holds at every instant of a cycle: bus voltage, frequency, valve or mechanical power, excitation output, peak line current, and nonnegative load power. The load waveform sets the last one. The network, rotors, governors, and excitation set the others, and their responses vary with the load within a cycle (Section~\ref{sec:timescale}). Protection limits the peak line current, and conductor heating limits the cycle mean of the squared current. Since a relay with a time delay acts only when a violation outlasts its delay, checking the peak at every instant is conservative for it. The limit on a current can be written on the magnitude, $I\le I_{\max}$, or on its square. Both forms have the same boundary, but their first-order boundaries differ by the factor $(I_{\max}+I_0)/(2I_0)\ge1$, where $I_0$ is the static current. The first-order boundary is taken from the magnitude, whose value is the smaller one. The magnitude is analytic as long as the current does not vanish. Otherwise the square can be expanded instead. In sustained operation a violation recurs in every cycle. A transient excursion, in contrast, may end before a device with a delay acts, such as under-frequency load shedding (UFLS) or a time-delayed relay. A limit on the ROCOF would be instantaneous as well, because the electrical power of every unit picks up part of a load change immediately. The cases of this paper do not include such a limit.
\item \textbf{Mean-value.} The constraint acts on the cycle mean: the line thermal limit (cycle mean of the squared current) and the mean unit output. Conductor temperature sets the thermal limit. Because its time constant far exceeds the period, the temperature approximately follows the cycle mean of the squared current (Assumption~\ref{asm:thermal}).
\item \textbf{Trajectory-functional.} A number computed from the whole periodic trajectory is checked, for example the maximum deviation of the connection-point voltage from its cycle mean (voltage fluctuation). A flicker standard~\cite{ieee1453} also limits a number of this kind, a severity index computed from the voltage waveform. The cases below limit the deviation itself (for flicker severity see Section~\ref{sec:i39curve}).
\end{itemize}
The lowest order at which the margin varies with the swing depends on the class (Theorem~\ref{thm:margin}). The margin of an instantaneous constraint generally decreases from the first-order term. The margin of a mean-value constraint starts to vary at second order, because the first-order response to a template of zero mean has zero cycle mean (proof of Theorem~\ref{thm:margin}). A trajectory-functional constraint of the form $\max_t|\psi(t,a)|$ splits into two peak quantities, each expanded as an instantaneous constraint (Theorem~\ref{thm:margin}~(3)).

In the two-machine system (Section~\ref{sec:band}), the tie-line apparent power limit of \EfsSlim~MVA is checked at every instant (Appendix~\ref{app:twom}). This limit is the protection setting of the test system, an instantaneous constraint unlike the mean-value line thermal limits above.

\subsection{General model and assumptions}\label{sec:model}

\paragraph{Assumptions.}Table~\ref{tab:asm} lists the assumptions M1 to M8 of the model below. The table uses $f$, $g$, $p_\pi$, and $\ell$ of \eqref{eq:dae} and $g_y=\partial g/\partial y$. Assumptions~\ref{asm:phasor} to~\ref{asm:limiter} come from the time scales of Section~\ref{sec:timescale} or are mathematical conditions the theory needs. Assumption~\ref{asm:reactive} comes from the converter setting of Section~\ref{sec:aidc}.

\begin{table}[!tp]
\centering\small
\caption{Model assumptions and their basis}\label{tab:asm}
\begin{tabularx}{\textwidth}{@{}R{9mm}LR{62mm}@{}}
\toprule
No. & Assumption & Basis \\
\midrule
M1\phantomsection\refstepcounter{asm}\label{asm:phasor} & Phasor (algebraic) network model, used only for load harmonics up to 5~Hz & Network and stator electromagnetic transients last milliseconds. The phasor model covers the electromechanical transients of rotors, governors, prime movers, excitation, and flux linkage~\cite{kundur1994,hatziargyriou2021}. Shaft torsion, electromagnetic transients, and fast converter controls above 5~Hz need an electromagnetic transient model \\
M2\refstepcounter{asm} & Periodic operation takes place in one fixed operating condition, which comprises the topology, the online units with their tuning, the other loads, and the parameters $p_\pi$ of the dispatch rule $\pi$. Neither redispatch nor automatic generation control (AGC) is modeled & Dispatch acts on the minute scale, and AGC is out of service in the islands studied \\
M3\refstepcounter{asm}\label{asm:thermal} & Line heating is represented by the cycle mean of the squared current (the IEEE 39-bus case uses the squared apparent power), which requires the conductor temperature time constant to far exceed the period & The conductor time constant is minutes \\
M4\refstepcounter{asm}\label{asm:smooth} & $f,g$ analytic in the region considered, $g_y$ nonsingular (index one) & The algebraic variables can be eliminated by the implicit function theorem, and the periodic solution can be expanded in the swing \\
M5\refstepcounter{asm}\label{asm:stable} & The chosen equilibrium is exponentially stable and satisfies all static constraints & Without the swing the system must be stable and feasible \\
M6\refstepcounter{asm}\label{asm:template} & The template $\varsigma$ is band-limited, with zero mean and period 1. Its shape may depend on the period, as it does under a band limit. Fast variations inside an iteration are locked to the iteration period and form its higher harmonics. The load enters only through $\ell$ & The measured template is a finite sum of harmonics. Fast variations that are not synchronized with the iteration make the load quasi-periodic in general, and the paper does not treat this case. The default is one shape for all periods, because the template comes from one job with mean iteration length $\NTbar\s$ (Section~\ref{sec:aidc}). Where the harmonics above 5~Hz are removed at each period (Appendix~\ref{app:template}, Section~\ref{sec:i39curve}), a short period loses upper harmonics, and each period then has its own template \\
M7\refstepcounter{asm}\label{asm:limiter} & Limiters and valves do not switch their mode of operation in the region considered, and governors have no dead band & Limiter action points, including rate limits, are listed as constraints, because the smooth theory cannot cross a switching surface. A dead band removes the governor response to small frequency deviations. The model then underestimates the frequency swing at periods at which the governor reduces it, and overestimates it at periods at which the governor amplifies it \\
M8\refstepcounter{asm}\label{asm:reactive} & The facility reactive power does not vary with the swing & Converter set to constant reactive power or unity power factor. For reactive power that swings with the active power, see \eqref{eq:Qnu} and Section~\ref{sec:i39Q} \\
\bottomrule
\end{tabularx}
\end{table}

\paragraph{System.} The grid is in one operating condition and has $n_g$ synchronous units, each with excitation, a governor, a prime mover, and optionally a PSS. It also has an ac network of fixed topology, loads other than the facility, and one facility. The dispatch rule $\pi$ of Section~\ref{sec:scene} also names the units that regulate frequency and the units held by limiters. It does not change during periodic operation.

\paragraph{Equations.}The dynamic variables form the grid state $x\in\mathbb R^{n_x}$, and the algebraic variables (bus voltages, network currents, unit currents) form $y\in\mathbb R^{n_y}$. They obey the differential-algebraic equations (DAEs)
\begin{equation}\label{eq:dae}
\dot x=f(x,y,\ell;p_\pi),\qquad 0=g(x,y,\ell;p_\pi),
\end{equation}
where $\ell$ is the facility active power and $p_\pi$ are the parameters of the dispatch rule. With $z=(x,y)$ they read $M\dot z=F(z,\ell)$, $M=\mathrm{diag}(I_{n_x},0_{n_y})$.

\paragraph{Load.}The periodic load is
\begin{equation}\label{eq:load}
\ell(t)=\bar P+a\,s(t),\qquad s(t)=\varsigma(t/T),
\end{equation}
with mean power $\bar P$, peak-to-peak swing $a$, and period $T$. The load $\ell$ is the facility active power seen by the grid. It equals $p_{\rm load}$ of \eqref{eq:A1} without storage, and $p_{\rm load}$ minus the storage power with smoothing (Section~\ref{sec:aidc}). When the smoothing within the facility is linear, harmonic $k$ at the point of connection is $a\,\hat s_k=H_{\rm fac}(\mathrm{j}k\Omega)\,a_{\rm IT}\hat s_{k,\rm IT}$, where $\Omega=2\pi/T$ and $a_{\rm IT}\hat s_{k,\rm IT}$ is harmonic $k$ of the computing power with swing $a_{\rm IT}$. This complex factor changes the amplitude and the phase of each harmonic, and with them the size and the timing of the largest grid response. Its effect on the boundary follows from the first-order boundary of Section~\ref{sec:fr}. Nonnegative load power requires $a\,s_-\le\bar P$ with $-s_-=\min_\theta\varsigma(\theta)$. For the sinusoidal template $\varsigma(\theta)=\tfrac12\sin2\pi\theta$, $s_-=1/2$ and the requirement is $a\le2\bar P$. An admission boundary above this value describes the grid alone, since the load cannot reach such a swing.

\paragraph{Period, cycle, and the index $k$.}The length of one training iteration is the period $T$, and its reciprocal is the load frequency. One period of the load is called a cycle, and the index $k$ counts harmonics of the template throughout the paper.

\paragraph{Constraints.}There are $n_c$ constraints in the three classes of Section~\ref{sec:constraints}. They are written $h_c(z,\ell)\le0$ for the first two classes and $H_c[z,\ell]\le0$ for a value computed from the whole periodic trajectory. A mean-value constraint has to hold only for its cycle mean. A constraint may contain $\ell$ explicitly, for example nonnegative load power.

\subsection{Running example: the two-bus restoration island}\label{sec:twobus}

\begin{figure}[H]
\centering
\begin{tikzpicture}[thick,font=\small,>=Stealth]
\draw (0,0) circle (0.45); \node at (0,0) {$\sim$};
\node[below] at (0,-0.5) {G1, $E'_q$};
\draw (0.45,0) -- (1.2,0);
\draw (1.2,-0.2) rectangle (2.4,0.2); \node[below] at (1.8,-0.25) {$jX'_d$};
\draw (2.4,0) -- (3.2,0);
\draw[line width=2pt] (3.2,-0.8) -- (3.2,0.8); \node[below] at (3.2,-0.85) {Bus 1: $V_t$};
\draw (3.2,0) -- (4.0,0);
\draw (4.0,-0.2) rectangle (5.4,0.2); \node[below] at (4.7,-0.25) {$jX_L$};
\draw[->,thin] (4.1,0.35) -- (5.2,0.35); \node[above] at (4.65,0.35) {$I$};
\draw (5.4,0) -- (6.2,0);
\draw[line width=2.2pt] (6.2,-1.2) -- (6.2,1.2);
\node[below] at (6.2,-1.25) {Bus 2: $V_2=u-jw$};
\draw[->] (6.2,0.6) -- (7.4,0.6) node[right] {facility $\ell(t)$};
\draw[->] (6.2,-0.6) -- (7.4,-0.6) node[right] {$P_L+jQ_L$};
\node[draw,fill=white] (exc) at (1.3,1.6) {excitation $K_A,T_A$};
\draw[dashed,->] (3.2,0.8) |- node[pos=0.75,above] {$V_t$} (exc.east);
\draw[dashed,->] (exc.south -| 0.1,0) -- (0.1,0.47);
\node[draw,fill=white,align=center] (gov) at (-1.9,0.9) {governor and\\prime mover};
\draw[dashed,->] (gov.south) |- (-0.47,0);
\draw[dashed,->] (-0.2,0.42) |- node[pos=0.75,below] {$\Delta\omega$} (gov.east);
\end{tikzpicture}
\caption{Two-bus restoration island. The dashed lines are the two control loops. The AVR adjusts the excitation output $E_{fd}$ in response to the terminal voltage $V_t$, and the governor and prime mover adjust the mechanical power $P_m$ in response to the speed.}\label{fig:sys}
\end{figure}
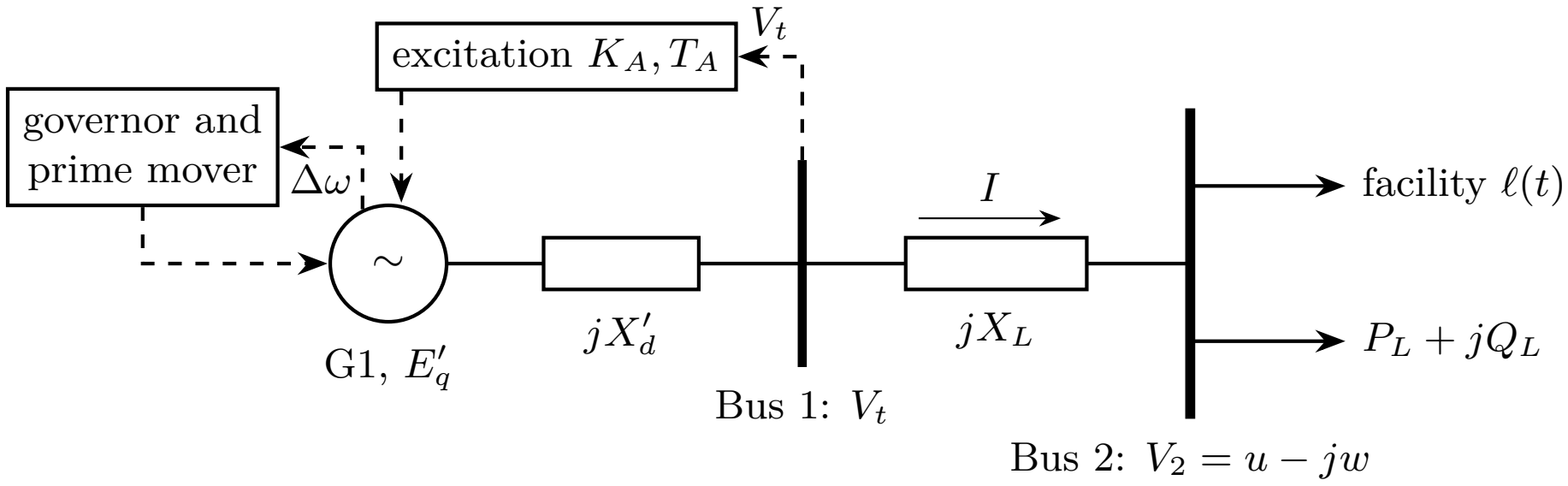

\paragraph{System.}Figure~\ref{fig:sys} shows the island and its two control loops. One unit G1 connects through the tie reactance $X_L$ to the facility bus (bus 2), which carries the facility $\ell(t)$ and a constant-power load $P_L+jQ_L$. The network is lossless. All quantities are in per unit (pu) on a 1000~MVA base at 60~Hz. G1 uses the one-axis model: the transient emf $E'_q$ behind the transient reactance $X'_d$ is a state, and with $X_q=X'_d$ the network equations use one reactance $X=X'_d+X_L$. The dynamic variables are the speed deviation $\Delta\omega$, the governor and prime mover states, $E'_q$, and the excitation output $E_{fd}$. The algebraic variables are the components $u,w$ of the bus 2 voltage $V_2=u-jw$.

\paragraph{Equations.}With $E'_q$ on the real axis, the current from G1 to bus 2 is $I=(E'_q-V_2)/(jX)$, with $q$- and $d$-axis components $I_q=w/X$ and $I_d=(E'_q-u)/X$. The power balance at bus 2 is
\begin{equation}\label{eq:net}
\frac{E'_q}{X}\,w=P_L+\ell(t),\qquad u^2-E'_qu+w^2+Q_LX=0 .
\end{equation}
The rotor, flux linkage, and excitation equations are
\begin{align}
2H\,\Delta\dot\omega&=P_m-\frac{E'_q}{X}\,w-D\,\Delta\omega, \label{eq:swing}\\
T'_{d0}\,\dot E'_q&=E_{fd}-E'_q-(X_d-X'_d)\,I_d, \\
T_A\,\dot E_{fd}&=K_A\big(V_{\rm ref}-|V_t|\big)-E_{fd}, \label{eq:exc}
\end{align}
with $|V_t|^2=(E'_q-X'_dI_d)^2+(X'_dI_q)^2$. The mechanical power comes from one of two models.
\begin{itemize}
\item \textbf{First-order governor:} $T_g\dot P_m=P_{\rm ref}-K\Delta\omega-P_m$ with setpoint $P_{\rm ref}=\bar P+P_L$. It merges all governor and prime mover dynamics into one time constant.
\item \textbf{Hydro unit:} the transfer function from $-\Delta\omega$ to the mechanical power deviation $\Delta P_m$ is
\begin{equation}\label{eq:hydro}
\frac{\Delta P_m}{-\Delta\omega}=K\,\frac{1+T_Rs}{1+(R_T/R_p)T_Rs}\cdot\frac{1}{1+T_Gs}\cdot\frac{1-T_ws}{1+0.5\,T_ws},
\end{equation}
where the three factors are, in order, the transient-droop governor, the gate servo, and the turbine with penstock. The zero $1/T_w$ of the third factor lies in the right half-plane. When the gate opens, the inertia of the water in the penstock prevents an immediate acceleration of the flow, and the mechanical power first decreases and then increases. The implementation uses three states: $(R_T/R_p)T_R\dot x_1=-\Delta\omega-x_1$, $y_1=K\big(-\Delta\omega\,R_p/R_T+(1-R_p/R_T)x_1\big)$, $T_G\dot x_2=y_1-x_2$, $0.5\,T_w\dot x_3=x_2-x_3$, $P_m=P_{\rm ref}-2x_2+3x_3$. Here $P_{\rm ref}$ is constant.
\end{itemize}

\begin{table}[H]
\centering\small
\caption{Parameters of the two-bus example (1000~MVA base)}\label{tab:par}
\begin{tabularx}{\textwidth}{@{}R{34mm}LR{40mm}@{}}
\toprule
Symbol & Meaning & Value \\
\midrule
$X'_d$, $X_L$, $X$ & transient reactance, tie reactance, total reactance & $0.15$, $0.25$, $0.40$ \\
$X_d$, $T'_{d0}$ & synchronous reactance, open-circuit field time constant & $1.60$, $6$~s \\
$K_A$, $T_A$, $E_{fd}$ range & excitation gain, time constant, output limits & $50$, $0.05$~s, $0$--$2.5$ \\
$H$, $D$ & inertia constant, damping & $4$~s, $1$ \\
$K$ & governor static gain (5\% droop of an 800~MW unit on the system base) & $16$ \\
$T_g$ & first-order governor time constant & $0.5$~s \\
$R_p$, $R_T$, $T_G$, $T_w$ & permanent droop, transient droop, gate servo time constant, water starting time & $0.05$, $0.3$, $0.5$~s, $2.0$~s \\
$T_R$ & transient droop reset time, chosen so that the weakest oscillatory mode of the frequency loop has damping ratio $\zeta$ & $\HTR\s$ ($\zeta=0.20$), $\VTRpTq\s$ ($\zeta=0.10$), $\VTRpTr\s$ ($\zeta=0.05$) \\
$P_m$ range & mechanical power limits & $0$--$0.80$ \\
$P_L$, $Q_L$ & constant-power load at bus 2 & $0.20$, $0.05$ \\
$\bar P$ & facility mean power & $0.30$ (300~MW) \\
$T$ & period: 10.6~s for the sinusoidal template, mean iteration length for the measured template & $10.6$~s, $\NTbar\s$ \\
$a$ & peak-to-peak swing of the load power (1~pu = 1000~MW) & variable \\
\bottomrule
\end{tabularx}
\end{table}

The damping coefficient is $D=1$ on the system base for the two-bus island. For the gas-unit island of Section~\ref{sec:gas} it is $D=0$, because its only load is power electronic. The three hydro tunings in Table~\ref{tab:par} differ in damping. A fourth, recommended tuning is listed in Table~\ref{tab:xset}.

\paragraph{Constraints.}The example has 10 constraints, numbered C1 to C10 in Table~\ref{tab:cons}. Counting upper and lower limits separately gives 15 margins. The limits of C2 (mechanical power) and C3 (excitation output) are the points at which the limiters act. They are listed as constraints because the model is not smooth beyond them (Assumption~\ref{asm:limiter}).

\begin{table}[H]
\centering\small
\caption{All constraints of the two-bus example}\label{tab:cons}
\begin{tabularx}{\textwidth}{@{}R{10mm}R{26mm}R{50mm}R{12mm}L@{}}
\toprule
No. & Constraint & Content & Class & Set by \\
\midrule
C1$\pm$ & frequency & $|\Delta\omega(t)|\le0.5/60$ & inst. & rotor, governor, and prime mover \\
C2$\pm$ & mechanical power & $0\le P_m(t)\le0.80$ & inst. & governor and prime mover \\
C3$\pm$ & excitation output & $0\le E_{fd}(t)\le2.5$ & inst. & excitation \\
C4$\pm$ & terminal voltage & $0.95\le|V_t(t)|\le1.05$ & inst. & network, excitation, and flux linkage \\
C5$\pm$ & connection-point voltage & $0.95\le|V_2(t)|\le1.05$ & inst. & network, excitation, and flux linkage \\
C6 & peak tie current & $|I(t)|\le0.60$ & inst. & network, overcurrent setting of the tie protection \\
C7 & nonnegative load power & $\ell(t)\ge0$ & inst. & load waveform \\
C8 & tie thermal limit & $\avg{|I|^2}\le0.55^2$ & mean & conductor temperature \\
C9 & mean unit output & $\avg{P_m}\le0.80$ & mean & governor and prime mover \\
C10 & connection-point voltage fluctuation & $\max_t\big||V_2(t)|-\avg{|V_2|}\big|\le0.05$ & funct. & network, excitation, and flux linkage \\
\bottomrule
\end{tabularx}
\end{table}

\paragraph{Limit values.} The frequency band of $\pm0.5$~Hz and the voltage band of 0.95 to 1.05~pu are the operating criteria adopted in this paper. Since a periodic orbit is a sustained operating state, these steady-state criteria are checked at every instant of the cycle. The lower frequency limit has the size of a first-stage UFLS threshold, and the upper limit is taken symmetric to it. The peak tie current limit of 0.60~pu in C6 is chosen for this example.

\paragraph{Special structure of this example.}The frequency loop (rotor, governor, and prime mover) and the voltage loop (flux linkage, excitation, network voltage) do not affect each other. In this lossless network with one unit, \eqref{eq:net} makes the electrical power $E'_qw/X$ of G1 exactly equal to the total load at bus 2, whatever the voltage. Step 1 of Section~\ref{sec:example} proves that the frequency loop is exactly linear in the swing. This property comes from the single-unit lossless structure. With several units, angle differences enter the network equations, the two loops interact, and the frequency has higher-order terms (Section~\ref{sec:ieee39}).

\paragraph{Time scales of the two loops.}The voltage loop decays well within a cycle, and the excitation keeps the terminal voltage essentially constant. With the first-order governor, the frequency loop has eigenvalues $\Nlfre\pm j\Nlfim$ and decay time $\Nlftau\s$, and the voltage loop has eigenvalues $\Nlvre\pm j\Nlvim$ and decay time $\Nlvtau\s$, far shorter than the period. With the hydro unit ($\zeta=0.20$) the voltage loop is unchanged. The frequency loop has an oscillatory pair $\Hoscre\pm j\Hoscim$ (frequency $\Hoschz\Hz$, damping ratio $\Hoscz$) and a slow non-oscillatory mode $\Hslowre$ whose decay time $\Hslowtau\s$ exceeds the period.

\section{Definitions}\label{sec:def}

The definitions below refer to the model of Section~\ref{sec:model} and the load \eqref{eq:load}, $\ell_a(t)=\bar P+a\,s(t)$.

The expansions in the swing need functions that are analytic, not only smooth (Proposition~\ref{prop:branch}(a), Assumption~\ref{asm:smooth}). Power system models lose analyticity at limiter action points, at voltage collapse points (zero square-root argument), and at zeros of absolute values.

\begin{defn}[Periodic orbit, period map, and Floquet multipliers]\label{def:per}
Fix the swing $a$. A solution of $M\dot z=F(z,\ell_a(t))$ with $z(t+T)=z(t)$ is a periodic orbit, written $z_a(t)$. With $g_y$ nonsingular, eliminating the algebraic variables gives $\dot x=\tilde F(x,t)$. Let $x(t;\xi)$ be the solution with $x(0)=\xi$. The period map is $P(\xi;a)=x(T;\xi)$, and the initial value of a periodic orbit satisfies $P(\xi^\ast;a)=\xi^\ast$. The monodromy matrix is $\Phi=\partial P/\partial\xi$ at $\xi^\ast$, and its eigenvalues are the Floquet multipliers.
\end{defn}
The monodromy matrix maps a small deviation at the start of a cycle to the deviation one period later. The orbit is stable when every Floquet multiplier lies inside the unit circle (the multiplier criterion of Section~\ref{sec:family}), and Definition~\ref{def:adm}(iii) uses this criterion. At the equilibrium ($a=0$), $\Phi=e^{JT}$ with the reduced Jacobian $J=f_x-f_yg_y^{-1}g_x$, and the multipliers are $e^{\lambda_iT}$ with moduli $q_i$ of \eqref{eq:q}. In an island the angles are taken relative to one unit, which removes the zero eigenvalue of a common angle shift. The orbit is periodic in these relative angles. The absolute angles can drift, because the cycle mean of the frequency can differ from its value at the equilibrium.

\begin{defn}[Family of periodic orbits]
A family of periodic orbits from the equilibrium consists of periodic orbits $z_a$, $0\le a\le A$, that depend continuously on $a$, uniformly in $t$. Its member $z_0$ is the chosen equilibrium.
\end{defn}
Such a family cannot jump to another periodic solution. A swing is therefore admissible only if it is reached by continuous growth from zero swing.
\begin{defn}[Admission region and admission boundary]\label{def:adm}
Fix the period $T$. A pair $(\bar P,A)$ lies in the admission region $\mathcal R^T$ when two requirements are met. First, at the equilibrium $g_y$ is nonsingular, the equilibrium is exponentially stable, and every constraint is met. Second, there is a family $\{z_a\}_{a\in[0,A]}$ of periodic orbits with the following four properties.
\begin{enumerate}[label=(\roman*)]
\item It starts at the equilibrium and depends continuously on $a$.
\item Along each $z_a(t)$ the matrix $g_y$ is nonsingular.
\item Each $z_a$ is locally exponentially stable, that is, its Floquet multipliers have modulus less than 1.
\item On each $z_a$, every instantaneous constraint is met at all times of the cycle, and every mean-value constraint is met by its cycle average. Every trajectory-functional constraint is met by its value on the entire periodic trajectory.
\end{enumerate}
The admission boundary $A_{\max}(\bar P,T)$ is the supremum of the admissible swings at the given $\bar P$. It need not be admissible itself, for example when stability is lost there. For a period interval $[T_1,T_2]$, the admission region over this interval is $\mathcal R^{[T_1,T_2]}=\bigcap_{T\in[T_1,T_2]}\mathcal R^T$.
\end{defn}
The admission region is downward closed in the swing: if $A$ is admissible, so is every swing in $[0,A]$, because the family restricted to the smaller interval satisfies (i) to (iv). Stable orbits that meet every limit may also exist on further swing intervals. By definition the region is the interval that contains zero swing. The region has no such ordering in the period: a swing admissible at one period can be inadmissible at a nearby one. The job period is often known only as a range. The grid operator can then approve only the pairs admissible at every period of the range, that is, the region over that period interval.

Reading $(\bar P,A)\in\mathcal R^T$ as ``these inputs can run indefinitely'' needs one more premise. After connection and the swing increase, the trajectory must converge to $z_A$ of the family and not to a coexisting periodic solution. Under the linearized equations this convergence holds, since each modal component of the deviation is multiplied by a factor of modulus $q_i<1$ each cycle, for any initial value (Section~\ref{sec:qbridge}). For the nonlinear model, Proposition~\ref{prop:branch} proves uniqueness only near the equilibrium, and the convergence is assumed.

The margin is the signed distance from a constrained quantity to its limit along a periodic orbit. The first-order gain is the rate at which it decreases as the swing grows from zero. Let $\varphi(t,a)=h_c(z_a(t),\ell_a(t))-h_c(z_0,\bar P)$ be the change of the constrained quantity from its equilibrium value. At a fixed instant $t$ it is expanded in the swing as $\varphi(t,a)=\sum_{n\ge1}a^n\varphi_n(t)$, the pointwise expansion, and $\varphi_1$ is the linear response per unit swing. The coefficients of the margin itself are written $c_{c,n}$, and Theorem~\ref{thm:margin} derives them from the $\varphi_n$.
\begin{defn}[Margin and gain]\label{def:margin}
An instantaneous or a mean-value constraint $c$ limits a function $h_c(z,\ell)$, and a trajectory-functional constraint limits a functional $H_c$ of the orbit over one cycle. For the three kinds of constraint, the margin is, in this order,
\[
g_c(a)=-\max_th_c\big(z_a(t),\ell_a(t)\big),\qquad g_c(a)=-\avg{h_c(z_a,\ell_a)},\qquad g_c(a)=-H_c[z_a,\ell_a],
\]
with $\avg{\cdot}$ the average over one cycle and $z_a$ a member of the family that continues the equilibrium. Only one such family exists as long as $g_y$ stays nonsingular and no Floquet multiplier equals 1. The margin at zero swing, $m_c=g_c(0)$, is the static margin. It equals $-h_c(z_0,\bar P)$ for the first two kinds and $-H_c[z_0,\bar P]$ for the third. Assume the conditions of Proposition~\ref{prop:branch}, an analytic $h_c$, and a template with finitely many harmonics and zero mean. For an instantaneous constraint assume that the first-order coefficient $\varphi_1(t)$ of Theorem~\ref{thm:margin} attains its maximum at a unique nondegenerate time. At $a=0$ the constrained quantity is constant in time. As the swing tends to zero, the instant of least margin tends to that of the maximum of $\varphi_1$. For a trajectory-functional constraint assume the form $\max_t|\psi(t,a)|$ of Theorem~\ref{thm:margin}(3), with each of $\max_t\partial_a\psi(t,0)$ and $\max_t(-\partial_a\psi(t,0))$ attained at a unique nondegenerate time. Then on $0\le a<\varepsilon$ for some $\varepsilon>0$
\[
g_c(a)=m_c-c_{c,1}a-c_{c,2}a^2-c_{c,3}a^3-\cdots,
\]
and $k_c=c_{c,1}$ is the first-order gain. The first-order gain also equals the negative of the right derivative of the margin at $a=0$, $k_c=-\lim_{a\to0^+}\big(g_c(a)-m_c\big)/a$. For an instantaneous constraint this form does not require a unique instant of least margin (Theorem~\ref{thm:margin}(1)). The boundary of constraint $c$ is $A_c=\sup\{a:\ g_c\ge0\ \text{on}\ [0,a]\}$, and where (i) to (iii) of Definition~\ref{def:adm} hold, $A_{\max}=\min_cA_c$.
\end{defn}
Constraint $c$ holds at swing $a$ exactly when $g_c(a)\ge0$, which is what Definition~\ref{def:adm}(iv) requires of every constraint. A negative $a$ reverses the template and moves the instant of least margin near the minimum of $\varphi_1$ (Step~2 of the proof of Theorem~\ref{thm:margin}). For this reason $g_c$ need not be analytic at $a=0$. The first-order gain is therefore defined by the right derivative, and the series covers only $a\ge0$. The series on $0\le a<\varepsilon$ also relies on a fact shown in Step~4 of the proof of Theorem~\ref{thm:margin}. For small swings the maximum over the cycle stays near the instant of least margin $t^\ast$.

Of the two predictions defined next, the first truncates the margin series. The second truncates the expansion at fixed instants before the maximum over the cycle is taken. After a switch to another peak, only the second describes the least margin (Section~\ref{sec:switching}).
\begin{defn}[Margin-series prediction and pointwise prediction]\label{def:trunc}
Let $m_c>0$ and truncate the margin series at order $N$. The margin-series prediction $A_c^{(N)}$ of order $N$ is the smallest $a>0$ where $m_c-\sum_{n\le N}c_{c,n}a^n$ turns from positive to negative. Without such a turn, $A_c^{(N)}=\infty$. Over all constraints it is $A^{(N)}=\min_cA_c^{(N)}$. The radius of convergence of $\sum_nc_{c,n}a^n$ is $\rho_c$. For the pointwise prediction, the expansion of the constrained quantity is truncated at each instant, and the maximum over the cycle is taken afterward. For an instantaneous constraint it is
\begin{equation}\label{eq:glob}
A^{(N)}_{c,\rm glob}=\inf\Big\{a>0:\ m_c-\max_t\sum_{n\le N}a^n\varphi_n(t)<0\Big\},
\end{equation}
with $\varphi_n$ of Theorem~\ref{thm:margin}, and $A^{(N)}_{\rm glob}=\min_cA^{(N)}_{c,\rm glob}$. The subscript glob marks the maximum over the whole cycle. For a mean-value constraint the maximum is replaced by the cycle average. A trajectory-functional constraint on $\max_t|\psi|$ enters as the two instantaneous constraints on $\psi$ and $-\psi$ (Theorem~\ref{thm:margin}(3)).
\end{defn}
Step 3 of Section~\ref{sec:example} computes $A_c^{(N)}$. Only the first sign change counts, since the region needs a nonnegative margin from zero swing on. The ratio $\kappa_c=A_c/\rho_c$ measures how close the boundary lies to the radius of convergence (Proposition~\ref{prop:trunc}).

\paragraph{Region, prediction, and inner region.} Table~\ref{tab:outputs} compares the admission region with its predicted boundary and the conservative inner region. Of these two approximations, only the inner region guarantees that every swing in it is admissible.

\begin{table}[H]
\centering\small
\caption{Admission region, predicted boundary, and conservative inner region}\label{tab:outputs}
\begin{tabularx}{\textwidth}{@{}R{38mm}LR{52mm}@{}}
\toprule
 & How it is obtained & What it guarantees \\
\midrule
Admission region $\mathcal R^T$ & all conditions of Definition~\ref{def:adm}, on the whole family of orbits up to the swing & exact by definition \\
Predicted admission boundary & expansion of the family of orbits, as in the margin-series prediction $A^{(N)}$ and the pointwise prediction $A^{(N)}_{\rm glob}$ & nothing by itself. It is close to the boundary when the truncation error is small \\
Conservative inner region & approximate margin minus an error bound (Propositions~\ref{prop:lower} and~\ref{prop:cons}) & admissibility of every swing in it, within the model, when the bound is exact or proved (Section~\ref{sec:guarantee}) \\
\bottomrule
\end{tabularx}
\end{table}

The load swing ratio compares the swing that the facility can produce with the swing that the grid admits at period $T$ to first order.
\begin{defn}[Load swing ratio]\label{def:ratio}
Let $a_0$ be the peak-to-peak swing of the facility at full rate without storage smoothing. Let $a_{\rm full}=\max\{a_0-b_{\max},0\}$ be the peak-to-peak swing seen by the grid at full rate when the storage works at its power limit (Section~\ref{sec:aidc}). For period $T$, let
\[
A^{(1)}(T)=\min_c\frac{m_c}{k_c(T)},
\]
the first-order boundary at period $T$, with $k_c(T)$ the first-order gain of Definition~\ref{def:margin}. The minimum runs over the considered constraints with $k_c(T)>0$, upper and lower limits counting as separate constraints. A constraint with $k_c(T)=0$ (such as a mean-value constraint) does not limit the first-order boundary (Corollary~\ref{cor:mk}). The load swing ratios at period $T$ are
\[
\varrho_0(T)=\frac{a_0}{A^{(1)}(T)},\qquad\varrho_{\rm full}(T)=\frac{a_{\rm full}}{A^{(1)}(T)}.
\]
\end{defn}
To first order, $A^{(1)}(T)$ approximates the admission boundary $A_{\max}(\bar P,T)$, and $m_c/k_c(T)$ the boundary $A_c$ of one constraint $c$. Let the part of the model that determines the constrained quantity be linear in the state and the load, and let the constrained quantity be an affine function of them. The margin of an instantaneous constraint is then linear in the swing, and its first-order approximation is exact: $m_c/k_c(T)=A_c$. If every constraint is of this kind and (i) to (iii) of Definition~\ref{def:adm} hold up to $A^{(1)}(T)$, then $A^{(1)}(T)=A_{\max}(\bar P,T)$. The frequency loops of the hydro and gas-unit islands of this paper are of this kind. If $\varrho_0\le1$, constant full-rate operation violates no limit, to first order. If $\varrho_0>1$, the storage at its power limit is enough when $\varrho_{\rm full}\le1$, and otherwise the rate must be reduced as well. Sections~\ref{sec:dinst} to~\ref{sec:band} give the ratios of the cases.

If the loop that contains the constraint is nonlinear, $A^{(1)}$ can lie on either side of $A_{\max}$. For a full-rate swing between the two, $\varrho_0$ leads to the wrong answer. It errs on the safe side if $A^{(1)}<A_{\max}$ and on the unsafe side if $A_{\max}<A^{(1)}$. For a range of periods, the smallest first-order boundary over the range applies (Definition~\ref{def:fdim}).

\section{Two-bus example: five computation steps and three cases}\label{sec:example}

The admission boundary (Definition~\ref{def:adm}) of the two-bus island of Section~\ref{sec:twobus} is now computed in five steps (Steps 0 to 4 below) and compared with directly computed periodic solutions. Section~\ref{sec:theory} proves the results on which the steps rely. All five steps are carried out in full for Case 1 (sinusoidal template $s(t)=\tfrac12\sin\Omega t$, $T=10.6\s$, first-order governor), because its binding constraint is nonlinear and needs orders above one. In Case 2 the template is the measured one of Section~\ref{sec:aidc} ($T=\bar T=\NTbar\s$). In Case 3 the prime mover is a hydro unit ($\zeta=0.20$), and both templates are used. All cases have $\bar P=300\MW$. The numerical reference boundary is computed directly from periodic solutions. 

\subsection{Case 1: sinusoidal template, first-order governor}

\paragraph{Step 0: equilibrium and existence.}
At $a=0$ the equilibrium $z_0$ follows from the power flow and the dispatch. Proposition~\ref{prop:branch} needs (a) no limiter at a switching threshold, (b) $g_y$ nonsingular, (c) a stable equilibrium, and (d) a continuous $T$-periodic template. If these conditions hold, it gives for small swings a unique periodic orbit near $z_0$, which is stable and analytic in $a$.

At the equilibrium, $\Delta\omega_0=0$, $P_{m,0}=P_{\rm ref}=0.5$, and $E'_{q0}=1.05$. By \eqref{eq:net}, $w_0=P_{\rm ref}X/E'_{q0}=\Nwzero$, and the high-voltage root is $u_0=\Nuzero$. Then $I_{d0}=\NIdzero$, $E_{fd0}=E'_{q0}+(X_d-X'_d)I_{d0}=\NEfdzero$, $|V_{t0}|=\NVtzero$, and $V_{\rm ref}=|V_{t0}|+E_{fd0}/K_A=\NVref$. The connection-point voltage is $|V_{20}|=\NVtwozero$ and the tie current is $|I_0|=\NIzero$. All 15 static margins are positive (Table~\ref{tab:m0}). The conditions of Proposition~\ref{prop:branch} hold. (a) No limiter is at its limit, since $P_{m,0}$ lies in 0 to 0.8 and $E_{fd0}$ in 0 to 2.5, and the equations are analytic near the equilibrium. (b) $\det g_y=-\frac{E'_{q0}}{X}(2u_0-E'_{q0})=\Ndetgy\neq0$ with $2u_0-E'_{q0}=\Ndd\neq0$, so $z_0$ is not at the voltage collapse point. (c) The reduced Jacobian has the eigenvalues $\Nlfre\pm j\Nlfim$ (damping ratio $\Nlfz$, frequency loop) and $\Nlvre\pm j\Nlvim$ (damping ratio $\Nlvz$, voltage loop), all with negative real part. (d) The sinusoidal template is continuous with period $T$.

\begin{table}[H]
\centering\small
\caption{Static margins $m_c$ (identical in the three cases)}\label{tab:m0}
\begin{tabular}{@{}lr|lr|lr@{}}
\toprule
Constraint & $m_c$ & Constraint & $m_c$ & Constraint & $m_c$ \\
\midrule
C1$\pm$ & $\Nmfhi$ & C4$+$ & $\Nmthi$ & C6 & $\Nmcur$ \\
C2$+$ & $\Nmphi$ & C4$-$ & $\Nmtlo$ & C7 & $\Nmnn$ \\
C2$-$ & $\Nmplo$ & C5$+$ & $\Nmvhi$ & C8 & $\Nmth$ \\
C3$+$ & $\Nmehi$ & C5$-$ & $\Nmvlo$ & C9 & $\Nmpav$ \\
C3$-$ & $\Nmelo$ & & & C10 & $\Nmpcc$ \\
\bottomrule
\end{tabular}
\end{table}

\paragraph{Step 1: expansion in the swing.}
With $z=(\Delta\omega,P_m,E'_q,E_{fd},u,w)$ and $z_a=z_0+\sum_{n\ge1}a^nz_n(t)$, Proposition~\ref{prop:order} gives $M\dot z_n=J_{\rm eq}z_n+R_n(t)$ at order $n$. Here $J_{\rm eq}=\partial F/\partial z$ at $z_0$, $R_1=b\,s(t)$ with $b=\partial F/\partial\ell=(0,0,0,0,-1,0)^\top$, and $R_n$ ($n\ge2$) collects the nonlinear terms $E'_qw$, $u^2$, $w^2$, $E'_qu$, $|V_t|$. Each harmonic $k$ needs one linear solve $(jk\Omega M-J_{\rm eq})\hat z_{n,k}=\hat R_{n,k}$, with the same coefficient matrix at all orders. The term $R_n$ is the $a^n$ coefficient of $F(z_0+\sum_{j<n}a^jz_j,\ \bar P+a\,s)$. A fast Fourier transform (FFT) extracts it from the values of $F$ at 32 equidistant points on the circle $|a|=0.3$ in the complex plane. The square roots in $F$ and in the constraint functions ($|V_t|$, $|V_2|$, tie current) take the principal branch, which equals the positive real root at $a=0$.

The time grid has 64 points per period for the sinusoidal template and 256 for the measured one. The frequency loop is strictly linear in the swing. Because the first equation of \eqref{eq:net} holds for every $a$ and its right side is linear in $a$, all coefficients of $E'_qw/X$ of order two and higher vanish. This term is the electrical power in \eqref{eq:swing}, and the governor equation has no nonlinear term. Hence $\Delta\omega_n$ and $P_{m,n}$ ($n\ge2$) satisfy unforced linear equations, whose periodic solution is zero.

Table~\ref{tab:order1} lists the first-order swing of each variable (amplitude per pu swing, phase relative to the load). The mechanical power swing is close to the load swing ($\Npmratio\%$ of its amplitude) but lags it, and the amplitude of their difference is $\Nimbalpct\%$ of the load swing amplitude. The rotor absorbs this difference through its inertia and damping, which is seen as the frequency swing.

\begin{table}[H]
\centering\small
\caption{First-order swing (Case 1)}\label{tab:order1}
\begin{tabular}{@{}lrrl@{}}
\toprule
Variable & Amplitude & Phase (deg) & Remark \\
\midrule
$\Delta\omega_1$ & $\Noaa$ & $\Nopa$ & load up, frequency down \\
$P_{m,1}$ & $\Noab$ & $\Nopb$ & amplitude $\Npmratio\%$ of the load swing \\
$E'_{q,1}$ & $\Noac$ & $\Nopc$ & small flux change \\
$E_{fd,1}$ & $\Noad$ & $\Nopd$ & load up, excitation up \\
$u_1$ & $\Noae$ & $\Nope$ & load up, real part of the voltage down \\
$w_1$ & $\Noaf$ & $\Nopf$ & in phase with the load \\
\bottomrule
\end{tabular}
\end{table}

At second order the cycle mean of $E_{fd}$ rises by $0.0764\,a^2$, although the load mean is unchanged. Because the left side of \eqref{eq:exc} has zero cycle mean, $\avg{E_{fd}}=K_A\big(V_{\rm ref}-\avg{|V_t|}\big)$. Hence the $a^2$ coefficient of $\avg{E_{fd}}$ is $-K_A$ times that of $\avg{|V_t|}$, so the mean terminal voltage magnitude falls as $a^2$. This shift comes from the zero-frequency component of $R_2$ (cycle mean of the second-order equation of Proposition~\ref{prop:order}). Its quadratic terms stem from the nonlinearity of $|V_t|$ in $(E'_q,I_d,I_q)$ and from $u^2$, $w^2$, $E'_qu$, $E'_qw$ in \eqref{eq:net}. At bus 2, the cycle mean of the real part of the voltage changes by $-0.0150\,a^2$. At third and fourth order the largest amplitudes decrease order by order: $\Nmxcd$ and $\Nmxdd$ for $E_{fd}$, $\Nmxce$ and $\Nmxde$ for $u$.

\paragraph{Step 2: margins as polynomials.}
Substituting the expansion into $h_c$ gives $\varphi(t,a)=h_c(z_a(t),\ell_a(t))-h_c(z_0,\bar P)=\sum_{n\ge1}a^n\varphi_n(t)$ and $g_c(a)=m_c-\sum_nc_{c,n}a^n$. For a mean-value constraint, $c_n=\avg{\varphi_n}$. For an instantaneous constraint, Theorem~\ref{thm:margin} gives $c_1=\varphi_1(t^\ast)$ and $c_2=\varphi_2(t^\ast)$, where the instant of least margin $t^\ast$ is the maximizer of $\varphi_1$. The coefficients $c_3$, $c_4$ include the drift of the instant of least margin with the swing. Let $\chi(t,a)=\varphi_1(t)+a\varphi_2(t)+a^2\varphi_3(t)+\cdots$. The solution $t^\ast(a)$ of $\partial\chi/\partial t(t,a)=0$ near $t^\ast$ is the analytic continuation of the instant of least margin in $a$ (proof of Theorem~\ref{thm:margin}). The $c_n$ are the Taylor coefficients of $\psi(a)=\varphi(t^\ast(a),a)$, and for small $a>0$, $\psi(a)=\max_t\varphi(t,a)$ (Step 4 of that proof). They are computed in two steps. Newton's method finds the complex $t^\ast(a)$, starting from $t^\ast$, at 32 equidistant points on $|a|=0.05$. An FFT over these points gives the coefficients, which agree with the formulas of Theorem~\ref{thm:margin}. The voltage-fluctuation constraint C10 splits into the excursion above the cycle mean and the excursion below it. Each is treated as an instantaneous quantity, and the one with the smaller margin is kept.

Table~\ref{tab:coef} lists the coefficients. C1, C2, and C7 have only first-order terms: frequency and mechanical power are strictly linear in the swing (Step 1), and the load power is itself linear in the swing. All C9 coefficients vanish. By the first equation of \eqref{eq:net} the cycle mean of the electrical power is $\bar P+P_L=P_{\rm ref}$. The cycle means of \eqref{eq:swing} and of the governor equation then give $\avg{P_m}=P_{\rm ref}+D\avg{\Delta\omega}$ and $\avg{P_m}=P_{\rm ref}-K\avg{\Delta\omega}$. Since $D+K>0$, $\avg{\Delta\omega}=0$ and $\avg{P_m}=P_{\rm ref}$ for every swing. C8 has no first-order term, the case of Theorem~\ref{thm:margin}(2). With a positive second-order coefficient, its margin decreases with the swing. C8 also has no third-order term. The sinusoidal template satisfies $s(t+T/2)=-s(t)$, so replacing $a$ by $-a$ equals a half-period time shift. Since cycle means do not change under a time shift, mean-value margins are even in $a$ and their odd-order coefficients vanish. The voltage-loop constraints (C3, C4, C5, C6, C10) have terms at every order, because the voltage loop is nonlinear.

\begin{table}[H]
\centering\small
\caption{Polynomial coefficients of the 15 margins (Case 1)}\label{tab:coef}
\begin{tabular}{@{}llrrrrr@{}}
\toprule
No. & Constraint & $m_c$ & $c_{c,1}$ & $c_{c,2}$ & $c_{c,3}$ & $c_{c,4}$ \\
\midrule
C1$\pm$ & frequency & $\Nmfhi$ & $\Ncafhi$ & 0 & 0 & 0 \\
C2$+$ & $P_m$ upper & $\Nmphi$ & $\Ncaphi$ & 0 & 0 & 0 \\
C2$-$ & $P_m$ lower & $\Nmplo$ & $\Ncaplo$ & 0 & 0 & 0 \\
C3$+$ & $E_{fd}$ upper & $\Nmehi$ & $\Ncaehi$ & $\Ncbehi$ & $\Nccehi$ & $\Ncdehi$ \\
C3$-$ & $E_{fd}$ lower & $\Nmelo$ & $\Ncaelo$ & $\Ncbelo$ & $\Nccelo$ & $\Ncdelo$ \\
C4$+$ & $|V_t|$ upper & $\Nmthi$ & $\Ncathi$ & $\Ncbthi$ & $\Nccthi$ & $\Ncdthi$ \\
C4$-$ & $|V_t|$ lower & $\Nmtlo$ & $\Ncatlo$ & $\Ncbtlo$ & $\Ncctlo$ & $\Ncdtlo$ \\
C5$+$ & $|V_2|$ upper & $\Nmvhi$ & $\Ncavhi$ & $\Ncbvhi$ & $\Nccvhi$ & $\Ncdvhi$ \\
C5$-$ & $|V_2|$ lower & $\Nmvlo$ & $\Ncavlo$ & $\Ncbvlo$ & $\Nccvlo$ & $\Ncdvlo$ \\
C6 & tie current peak & $\Nmcur$ & $\Ncacur$ & $\Ncbcur$ & $\Ncccur$ & $\Ncdcur$ \\
C7 & load power $\ge0$ & $\Nmnn$ & $\Ncann$ & 0 & 0 & 0 \\
C8 & tie thermal & $\Nmth$ & 0 & $\Ncbth$ & 0 & $\Ncdth$ \\
C9 & unit mean output & $\Nmpav$ & 0 & 0 & 0 & 0 \\
C10 & $|V_2|$ fluctuation & $\Nmpcc$ & $\Ncapcc$ & $\Ncbpcc$ & $\Nccpcc$ & $\Ncdpcc$ \\
\bottomrule
\end{tabular}
\end{table}

\paragraph{Step 3: margin-series predictions.}
The $N$th-order margin-series prediction $A_c^{(N)}$ (Definition~\ref{def:trunc}) is the first positive sign change of $m_c-\sum_{n\le N}c_{c,n}a^n$: $A_c^{(1)}=m_c/c_{c,1}$, $A_c^{(2)}=2m_c/\big(c_{c,1}+\sqrt{c_{c,1}^2+4c_{c,2}m_c}\big)$. The second form holds for $c_{c,1}^2+4c_{c,2}m_c>0$, and $A_c^{(2)}=\infty$ otherwise.

The peak tie current C6 binds (Table~\ref{tab:bounds}). Its fourth-order margin-series prediction $A^{(4)}=\NAdcur$~pu (\NbindMW~MW) agrees with the reference \Nexcur~pu. The next constraints are C1 (\NexMWfhi~MW) and C7 (\NexMWnn~MW). For C1, C2, and C7, whose margins are linear in the swing, every truncation order gives the exact boundary $A_c$. The voltage-loop constraints C3$+$, C5$-$, and C10, in contrast, have large first-order errors, and their fourth-order relative errors are still $\Nrelehi\%$, $\Nrelvlo\%$, and $\Nrelpcc\%$. Step 4 estimates the ratio $\hat\kappa$ of boundary to radius of convergence for C6 and C10. The $\hat\kappa$ of C10, between $\Nopccqd$ and $\Nopccqh$, exceeds that of C6, consistent with its larger error.

\begin{table}[H]
\centering\small
\caption{Truncated and numerical reference boundaries (Case 1, pu). ``$>2.0$'' means no sign change (truncated columns) or no violation (reference columns) for $a\le2.0$. C3$-$, C4$\pm$, C5$+$, and C9 are not violated for $a\le2.0$ and are omitted.}\label{tab:bounds}
\begin{tabular}{@{}lrrrrrr@{}}
\toprule
Constraint & $A^{(1)}$ & $A^{(2)}$ & $A^{(3)}$ & $A^{(4)}$ & Reference & Reference (MW) \\
\midrule
C1$\pm$ & $\NAafhi$ & $\NAbfhi$ & $\NAcfhi$ & $\NAdfhi$ & $\Nexfhi$ & $\NexMWfhi$ \\
C2$+$ & $\NAaphi$ & $\NAbphi$ & $\NAcphi$ & $\NAdphi$ & $\Nexphi$ & $\NexMWphi$ \\
C2$-$ & $\NAaplo$ & $\NAbplo$ & $\NAcplo$ & $\NAdplo$ & $\Nexplo$ & $\NexMWplo$ \\
C3$+$ & $\NAaehi$ & $\NAbehi$ & $\NAcehi$ & $\NAdehi$ & $\Nexehi$ & $\NexMWehi$ \\
C5$-$ & $\NAavlo$ & $\NAbvlo$ & $\NAcvlo$ & $\NAdvlo$ & $\Nexvlo$ & $\NexMWvlo$ \\
C6 & $\NAacur$ & $\NAbcur$ & $\NAccur$ & $\NAdcur$ & $\Nexcur$ & $\NexMWcur$ \\
C7 & $\NAann$ & $\NAbnn$ & $\NAcnn$ & $\NAdnn$ & $\Nexnn$ & $\NexMWnn$ \\
C8 & $\NAath$ & $\NAbth$ & $\NActh$ & $\NAdth$ & $\Nexth$ & $\NexMWth$ \\
C10 & $\NAapcc$ & $\NAbpcc$ & $\NAcpcc$ & $\NAdpcc$ & $\Nexpcc$ & $\NexMWpcc$ \\
\bottomrule
\end{tabular}
\end{table}

\paragraph{Step 4: truncation error.}
The reference boundary comes from shooting. We integrate over one period by the fourth-order Runge-Kutta method and solve $P(\xi)-\xi=0$ by Newton's method with the Jacobian $\Phi-I$. The swing is increased in steps, and each change of sign of a margin is located by Brent's method. The truncation error is compared with the estimate \eqref{eq:heur}. To choose the order, the expansion is computed to order 4, $\hat\kappa$ is estimated from $c_2$, $c_4$, and $\Delta A_4$ from $c_3$, $c_4$. The lower bound follows Proposition~\ref{prop:lower}, and the direct check follows Proposition~\ref{prop:point}.

The algebraic variables have a closed form. Given $E'_q$ and the load, \eqref{eq:net} gives $w$ and the high-voltage root gives $u$, which leaves four ordinary differential equations (ODEs). We use 2000 steps per period, steps of 0.05 in $a$ from 0 up to 2.0, and a root tolerance of $10^{-11}$. Over all swings the Floquet multipliers have modulus at most $\Nmaxfloq$. The fourth-order C6 boundary differs from the reference by $\Nerrfourcur$. Table~\ref{tab:ord} measures the errors of all orders against this reference.

At orders 4 to 8 the estimate is within a factor of 2 of the actual error in all 10 comparisons. The C6 boundary is close to $a=0$, and the second-order error is already $\Nocurerrb$. The C10 boundary is far from $a=0$. Its $\hat\kappa$ rises from $\Nopccqd$ to $\Nopccqh$, and each further order reduces the error to about one half.

For C6 the bound of Proposition~\ref{prop:trunc}~(3) is about 400 times the actual error. Periodic orbits computed at complex swings of modulus 1.0~pu give $\bar M\approx\AuxBdM$~pu. The bound on the margin error at order four is then $\AuxBdAbs$~pu at the boundary. Divided by 0.51, the rate at which the margin falls there, it amounts to \AuxBdPct\% of the boundary swing, against an actual error of \AuxBdErr\%. Because $\bar M$ was read at sampled points, this value of the bound is an estimate.

\begin{table}[H]
\centering\small
\caption{Truncation error: actual value, estimate, and estimated ratio $\hat\kappa$ (Case 1)}\label{tab:ord}
\begin{tabular}{@{}r|rrr|rrr@{}}
\toprule
 & \multicolumn{3}{c|}{C6 tie current peak} & \multicolumn{3}{c}{C10 $|V_2|$ fluctuation} \\
$N$ & actual & estimate $\Delta A_N$ & $\hat\kappa$ & actual & estimate $\Delta A_N$ & $\hat\kappa$ \\
\midrule
1 & $\Nocurerra$ & -- & -- & $\Nopccerra$ & -- & -- \\
2 & $\Nocurerrb$ & -- & -- & $\Nopccerrb$ & -- & -- \\
3 & $\Nocurerrc$ & -- & -- & $\Nopccerrc$ & -- & -- \\
4 & $\Nocurerrd$ & $\Nocurpredd$ & $\Nocurqd$ & $\Nopccerrd$ & $\Nopccpredd$ & $\Nopccqd$ \\
5 & $\Nocurerre$ & $\Nocurprede$ & $\Nocurqe$ & $\Nopccerre$ & $\Nopccprede$ & $\Nopccqe$ \\
6 & $\Nocurerrf$ & $\Nocurpredf$ & $\Nocurqf$ & $\Nopccerrf$ & $\Nopccpredf$ & $\Nopccqf$ \\
7 & $\Nocurerrg$ & $\Nocurpredg$ & $\Nocurqg$ & $\Nopccerrg$ & $\Nopccpredg$ & $\Nopccqg$ \\
8 & $\Nocurerrh$ & $\Nocurpredh$ & $\Nocurqh$ & $\Nopccerrh$ & $\Nopccpredh$ & $\Nopccqh$ \\
\bottomrule
\end{tabular}
\end{table}

With $B_c$ estimated on a grid of swings, the formula of Proposition~\ref{prop:lower} gives the lower bound $\underline A=\NAlowMW\MW$, set by C6. We take $A_{\rm cont}=0.6$, the largest swing that C7 allows, so that Proposition~\ref{prop:lower} requires a continuous stable family on $[0,0.6]$. At the points of the continuation above (step 0.05) the periodic orbit exists, the power flow is solvable, and the state is stable. The gain is $k_c=c_{c,1}$, and $B_c$ is the larger of $c_{c,2}$ and $\max\{0,\sup_a(m_c-k_ca-g_c(a))/a^2\}$, with the supremum over the grid $a=0.01,0.02,\dots,0.60$. For C6, $B_{C6}=0.0225$. The bound does not exceed the reference of $\NexMWcur\MW$. In this example $B_c$ is taken from orbits computed on a grid of swings, and the bound illustrates Proposition~\ref{prop:lower}.

For the direct check, the periodic orbit is computed at $a=0.20$ and at $a=0.21$, and Proposition~\ref{prop:point} is applied. At $a=0.20$ all 15 margins are positive (C6: $+0.0019$) and the largest Floquet modulus is $\Npafl$. Along the periodic solution the discriminant of the second equation of \eqref{eq:net} is positive and at least $\Npadisc$. Hence $g_y$ is nonsingular, and the numerical periodic solution satisfies (ii) to (iv) of Definition~\ref{def:adm}. At $a=0.21$ the C6 margin is $-0.0032$, a violation. On the grid $a=0.01,\dots,0.60$ all 15 directly computed margins are nonincreasing in $a$. By Proposition~\ref{prop:point}, if monotonicity and the family conditions also hold between the grid nodes and both solutions belong to the family, the admission boundary lies in $[0.20,0.21]$. This interval contains the reference 0.2038.

Voltage regulation raises the binding boundary. Fixing $E'_q$ at 1.05 (no flux dynamics and no excitation regulation) lowers the C6 boundary from $\NexMWcur\MW$ to $\NfzMWcur\MW$. With regulation, the same power is delivered at a higher connection-point voltage and so with a lower current. Voltage regulation also raises the C5$-$ and C10 boundaries by $\Nincvlo\%$ and $\Nincpcc\%$. These boundaries (Table~\ref{tab:bounds}) are, however, far above the C7 boundary of 0.6~pu and do not change the binding constraint.

\subsection{Case 2: measured template}

Replacing $s(t)$ by the iteration-aligned measured template ($\Nmkmax$ harmonics, $\bar T=\NTbar\s$) moves the binding constraint from the voltage loop to the frequency loop. Step 0 is unchanged, because the equilibrium depends only on the mean power. Step 1 solves $(jk\Omega M-J_{\rm eq})\hat z_{1,k}=\hat R_{1,k}$ once per harmonic.

The upper frequency limit (C1$+$) binds at $\NmbindMW\MW$. The boundary of the peak tie current (C6), which binds in Case~1, rises to 261.6~MW (Table~\ref{tab:meas}). The C6 boundary is roughly inversely proportional to the template maximum $s_+$, which is 0.5 for the sinusoid and $\Nmsmax$ for the measured template. The product of the boundary and this maximum is 0.102~pu for both templates. C7 is set by the lowest load, $a\le\bar P/s_-$. Because the measured template has $-s_-=\Nmsmin$, larger in magnitude than the sinusoidal 0.5, the C7 boundary falls to 0.491~pu. For C8 the mean square of the template matters. The value \Nmsq\ of the measured template exceeds the sinusoidal 0.125, and the C8 boundary falls. The mean square of the template does not determine this boundary alone, however, because the mean squared tie current also depends on the voltage at the connection point.

C1$\pm$ are linear constraints, and their first-order gains are the positive and negative peaks of the frequency swing $\Delta\omega_1(t)$. The sinusoidal template satisfies $s(t+T/2)=-s(t)$. Because the frequency loop is linear and the first-order periodic solution is unique (Proposition~\ref{prop:order}), $\Delta\omega_1$ satisfies the same relation and its two peaks are equal. Hence C1$+$ and C1$-$ have the same boundary in Case 1 (Table~\ref{tab:bounds}). The measured template lacks this symmetry, and its downward excursion $s_-$ exceeds the upward one $s_+$ (Section~\ref{sec:aidc}). In Case 2 the C1$+$ boundary of 0.188~pu is below the C1$-$ boundary of 0.245~pu. C1$+$ limits the frequency rise when the load drops: the electrical power drops with the load at once, the mechanical power follows later through the governor, and the rotor accelerates.

Case 2 changes both the waveform and the period (10.6~s to $\NTbar\s$). With the iteration-aligned waveform fixed, the change of period alone moves the C1$+$ boundary by only 0.14\%. As in Case 1, the largest Floquet modulus over all swings is at most $\Nmmaxfloq$. The fourth-order boundary of C6, which no longer binds, differs from the reference by $\Nmerrfourcur$.

Truncation has large errors on several voltage-loop constraints. For C3$+$ the fourth-order margin-series prediction is 1.84 against the reference 1.75, and for C5$-$ it is 1.72 against 1.70. For C4$+$ and C10 the references are 1.96 and 1.98, and the truncated margins of orders 2 to 4 have no zero up to 2.0. All these predictions exceed the reference and are on the unsafe side, but they lie far above the binding C1$+$ boundary and do not change the binding constraint.

\begin{table}[H]
\centering\small
\caption{Truncated and numerical reference boundaries of Case 2 (pu, ``$>2.0$'' as in Table~\ref{tab:bounds}). C3$-$, C4$-$, C5$+$, and C9 are not violated for $a\le2.0$ and are omitted.}\label{tab:meas}
\begin{tabular}{@{}lrrrrr@{}}
\toprule
Constraint & $A^{(1)}$ & $A^{(2)}$ & $A^{(3)}$ & $A^{(4)}$ & Reference \\
\midrule
C1$+$ frequency upper & $\NmAafhi$ & $\NmAbfhi$ & $\NmAcfhi$ & $\NmAdfhi$ & $\Nmexfhi$ \\
C1$-$ frequency lower & $\NmAaflo$ & $\NmAbflo$ & $\NmAcflo$ & $\NmAdflo$ & $\Nmexflo$ \\
C2$+$ $P_m$ upper & $\NmAaphi$ & $\NmAbphi$ & $\NmAcphi$ & $\NmAdphi$ & $\Nmexphi$ \\
C2$-$ $P_m$ lower & $\NmAaplo$ & $\NmAbplo$ & $\NmAcplo$ & $\NmAdplo$ & $\Nmexplo$ \\
C3$+$ $E_{fd}$ upper & $\NmAaehi$ & $\NmAbehi$ & $\NmAcehi$ & $\NmAdehi$ & $\Nmexehi$ \\
C4$+$ $|V_t|$ upper & $\NmAathi$ & $\NmAbthi$ & $\NmActhi$ & $\NmAdthi$ & $\Nmexthi$ \\
C5$-$ $|V_2|$ lower & $\NmAavlo$ & $\NmAbvlo$ & $\NmAcvlo$ & $\NmAdvlo$ & $\Nmexvlo$ \\
C6 tie current peak & $\NmAacur$ & $\NmAbcur$ & $\NmAccur$ & $\NmAdcur$ & $\Nmexcur$ \\
C7 load power $\ge0$ & $\NmAann$ & $\NmAbnn$ & $\NmAcnn$ & $\NmAdnn$ & $\Nmexnn$ \\
C8 tie thermal & $\NmAath$ & $\NmAbth$ & $\NmActh$ & $\NmAdth$ & $\Nmexth$ \\
C10 $|V_2|$ fluctuation & $\NmAapcc$ & $\NmAbpcc$ & $\NmAcpcc$ & $\NmAdpcc$ & $\Nmexpcc$ \\
\bottomrule
\end{tabular}
\end{table}

\subsection{Case 3: hydro unit}\label{sec:case3}

Replacing the first-order governor by the hydro unit of \eqref{eq:hydro} ($\zeta=0.20$, $T_R=\HTR\s$) changes only the frequency loop, in agreement with the loop decoupling of Section~\ref{sec:twobus}. This replacement lowers the frequency boundary far below those of Cases 1 and 2. The dynamic variables become $(\Delta\omega,x_1,x_2,x_3,E'_q,E_{fd})$ and the algebraic variables stay $u,w$.

In Step 0 the electrical part of the equilibrium equals that of Case 1, the governor states are zero, and the 15 static margins are those of Table~\ref{tab:m0}. The eigenvalues of the reduced Jacobian are the voltage-loop pair of Case 1 and the roots of the hydro frequency-loop characteristic polynomial. The latter are $\Hoscre\pm j\Hoscim$ ($\Hoschz\Hz$, damping ratio $\Hoscz$), $\Hslowre$ (decay time $\Hslowtau\s$), and a fast real root. All real parts are negative, so (a) to (c) of Proposition~\ref{prop:branch} hold. In Step 1 the frequency-loop coefficients of orders 2 to 4 vanish to rounding error for both templates, as the exact linearity of this loop requires. The voltage-loop coefficients are those of Case 1 (sinusoidal) and Case 2 (measured), and the same holds for the coefficients of the voltage-loop margins in Steps 2 and 3. The frequency and mechanical-power margins have only first-order terms.

Step 4 repeats the reference boundary, the lower bound, and the direct check with six-state shooting (Table~\ref{tab:case3}). C1 binds at $\HbindMW\MW$ (sinusoidal) and $\HmbindMW\MW$ (measured), far below $\NbindMW\MW$ of Case 1 and $\NmbindMW\MW$ of Case 2. The voltage-loop boundaries equal those of Cases 1 and 2. For both templates, shooting and the frequency response of Section~\ref{sec:damping} lead to the same C1 boundary. Section~\ref{sec:damping} therefore computes the frequency constraints of single-unit lossless systems, the two-bus island of Section~\ref{sec:dinst} and the gas-unit island of Section~\ref{sec:gas}, from the frequency response alone. The two-machine system of Section~\ref{sec:band} uses the model linearized at the equilibrium (Appendix~\ref{app:twom}), whereas in the exact nonlinear model of a multi-machine system the frequency has higher-order terms (Section~\ref{sec:i39phys}).

Since C1 is linear, $B_{C1}=0$ is exact, and C1 sets the lower bound at its own boundary $A_c$. The other $B_c$ and $A_{\rm cont}$ come from a grid of swings, as in Case 1. The largest Floquet modulus over all swings ($\Hmaxfloq$ sinusoidal, $\Hmmaxfloq$ measured) equals $e^{\lambda T}$ of the slow non-oscillatory mode. In each cycle this mode thus keeps about one half of its deviation from the orbit. For the direct check, the periodic orbit is computed at $\Hpaa$ and $\Hpba$ for the sinusoid and at $\Hmpaa$ and $\Hmpba$ for the measured template. All margins are positive at the first point of each pair, and C1 is violated at the second. On a grid of step 0.001 all margins are nonincreasing in the swing, and the bracket contains the reference boundary.

\begin{table}[H]
\centering\small
\caption{Numerical reference boundaries and checks of Case 3 (hydro unit, $\zeta=0.20$, pu)}\label{tab:case3}
\begin{tabularx}{\textwidth}{@{}R{50mm}R{40mm}L@{}}
\toprule
Quantity & Sinusoidal, $T=10.6\s$ & Measured, $T=\NTbar\s$ \\
\midrule
C1$+$ reference boundary (shooting) & $\Hexfhi$ & $\Hmexfhi$ \\
C1$-$ reference boundary (shooting) & $\Hexflo$ & $\Hmexflo$ \\
C1 from the frequency response (Section~\ref{sec:damping}) & $\Hfrfhi$ & $\Hmfrfhi$ ($+$), $\Hmfrflo$ ($-$) \\
Binding constraint and boundary & C1$\pm$, $\HbindMW\MW$ & \Hmbind, $\HmbindMW\MW$ \\
Next constraint and boundary & \Hsecond, $\HsecondMW\MW$ & \Hmsecond, $\HmsecondMW\MW$ \\
Floquet multiplier modulus (maximum over all swings) & $\Hmaxfloq$ & $\Hmmaxfloq$ \\
Conservative lower bound & $\HAlow$ & $\HmAlow$ \\
Direct check: safe point, violating point & $\Hpaa$, $\Hpba$ & $\Hmpaa$, $\Hmpba$ \\
Binding margin at the two points & $\Hpabind$, $\Hpbbind$ & $\Hmpabind$, $\Hmpbbind$ \\
\bottomrule
\end{tabularx}
\end{table}

\subsection{Comparison of the three cases}

Mean power, network, and static margins (Table~\ref{tab:m0}) are the same in the three cases, whereas the coefficients of the margin polynomials differ. The margin of the frequency constraint is linear in the swing, so only its first-order gain differs. The binding constraint changes from Case~1 to Case~2 and stays the same from Case~2 to Case~3 (Table~\ref{tab:three}).

\begin{table}[H]
\centering\small
\caption{The three cases ($\bar P=300\MW$)}\label{tab:three}
\begin{tabularx}{\textwidth}{@{}R{26mm}R{34mm}R{30mm}R{30mm}L@{}}
\toprule
Case & Load template and period & Prime mover & Binding constraint & Admission boundary (MW) \\
\midrule
1 & sinusoidal, 10.6~s & first-order governor & C6 tie current (nonlinear) & $\NbindMW$ \\
2 & measured, $\NTbar\s$ & first-order governor & C1$+$ frequency upper limit (linear) & $\NmbindMW$ \\
3 & measured, $\NTbar\s$ & hydro, $\zeta=0.20$ & \Hmbind{} frequency upper limit (linear) & $\HmbindMW$ \\
\bottomrule
\end{tabularx}
\end{table}

Waveform and period change from Case 1 to Case 2. The boundary of the upper frequency limit C1$+$ then falls from \NexMWfhi~MW to \NmbindMW~MW, and this limit becomes binding. The boundary of the tie current limit C6 rises from \NexMWcur~MW to \HmexMWcur~MW, because the positive peak $s_+$ of the template is smaller. The change of waveform and period thus acts in both the frequency loop and the voltage loop (Table~\ref{tab:cons}). From Case 2 to Case 3 only the prime mover changes. C1$+$ still binds, and its boundary falls from $\NmbindMW\MW$ to $\HmbindMW\MW$. Under the sinusoidal template the same change of prime mover lowers the C1 boundary from $\NexMWfhi\MW$ to $\HbindMW\MW$. Let $G_\omega(j\Omega)$ be the frequency response from the load to the speed deviation at angular frequency $\Omega$ (Section~\ref{sec:dinst}). In the linear frequency loop, a sinusoidal load $\tfrac12a\sin\Omega t$ produces a sinusoidal speed deviation of the same frequency with amplitude $\tfrac12a|G_\omega(j\Omega)|$. Under the sinusoidal template the first-order gain of C1 is therefore $\tfrac12|G_\omega(j\Omega)|$ (Proposition~\ref{prop:fbound}, with equality for one harmonic). At $T=10.6\s$, $|G_\omega(j\Omega)|$ is $\DGsixb$ (first-order governor), $\DGsixp$ (hydro, $\zeta=0.20$), and $\DGinertsix$ (no governor). With an unchanged static margin, the ratio of the two C1 boundaries under the sinusoidal template is the inverse of the ratio of the response magnitudes $0.064$ and $0.708$.

\section{General theory: family of periodic orbits, margin series, boundary prediction, and conservative inner region}\label{sec:theory}

The results of this section hold for every grid model that satisfies Assumptions~\ref{asm:phasor} to~\ref{asm:reactive} (Table~\ref{tab:asm}) and the hypotheses stated in each result. Notation follows Section~\ref{sec:model}: $M\dot z=F(z,\ell)$, $z=(x,y)$, $x\in\mathbb R^{n_x}$, $y\in\mathbb R^{n_y}$, load $\ell=\bar P+a\,s(t)$. Eliminating the algebraic variables gives $\dot x=\tilde F(x,\bar P+a\,s(t))$. The reduced Jacobian $J=f_x-f_yg_y^{-1}g_x$ is evaluated at the equilibrium.

\subsection{Family of periodic orbits}\label{sec:family}

\paragraph{Multiplier criterion.} The periodic orbit is locally exponentially stable if all eigenvalues of the monodromy matrix $\Phi$ (Definition~\ref{def:per}) have modulus less than 1. It is unstable if one of them has modulus greater than 1 (Section~10.4 of~\cite{teschl2012}). Definition~\ref{def:adm}(iii) requires the first of these two conditions.

\begin{prop}[Periodic orbit near a stable equilibrium]\label{prop:branch}
Suppose that the following four conditions hold. (a) $f,g$ are analytic in $(x,y,\ell)$ near the equilibrium $(x_0,y_0)$. (b) $g_y(x_0,y_0)$ is nonsingular. (c) All eigenvalues of the reduced Jacobian $J$ have negative real part. (d) $s(t)$ is continuous with period $T$. Then there is $a_{\rm loc}>0$ such that for $0\le a<a_{\rm loc}$:
\begin{enumerate}[label=(\arabic*)]
\item near the equilibrium there is a unique $T$-periodic solution $z_a(t)$, and for $a=0$ it is the equilibrium.
\item $z_a$ is analytic in $a$.
\item all Floquet multipliers of $z_a$ have modulus less than 1.
\item $g_y$ is nonsingular along $z_a(t)$ for all $t$.
\end{enumerate}
Here $a_{\rm loc}$ is the swing radius of local existence and is unrelated to the full-rate swing $a_0$ of the facility.
\end{prop}
By Proposition~\ref{prop:branch}, every swing in $[0,a_{\rm loc})$ meets (i) to (iii) of Definition~\ref{def:adm}. Physically, the conditions say that the equilibrium is stable, that no limiter is at a switching threshold, and that the equilibrium is not a voltage collapse point. At zero swing the Jacobian $e^{JT}-I$ of the fixed-point equation $P(\xi;a)=\xi$ is invertible by (c), so the analytic implicit function theorem gives (1) and (2). Conclusions (3) and (4) follow from continuity in $a$. The complete proof is in Appendix~\ref{app:proofs}.

The orbit is unique only among the periodic solutions near the equilibrium. Condition (a) corresponds to Assumptions~\ref{asm:smooth} and~\ref{asm:limiter}, (b) to~\ref{asm:smooth}, (c) to~\ref{asm:stable}, and (d) to~\ref{asm:template}.

\begin{prop}[Order-by-order linear equations]\label{prop:order}
Under the conditions of Proposition~\ref{prop:branch} and Assumption~\ref{asm:template}, substitute $z_a=z_0+\sum_{n\ge1}a^nz_n(t)$ into the equation and compare the coefficients of $a^n$. This gives
\[
M\dot z_n=J_{\rm eq}z_n+R_n(t),\qquad n=1,2,\dots,
\]
where $J_{\rm eq}=\partial F/\partial z$ at the equilibrium, $R_1=b\,s(t)$, $b=\partial F/\partial\ell$, and $R_n$ for $n\ge2$ contains only $z_1,\dots,z_{n-1}$ and $s$. Writing $z_n$ and $R_n$ by harmonics as $\sum_k(\cdot)_ke^{jk\Omega t}$, each harmonic satisfies $(jk\Omega M-J_{\rm eq})\hat z_{n,k}=\hat R_{n,k}$. The matrix does not depend on the order $n$, and it is invertible for every integer $k$.
\end{prop}
Proposition~\ref{prop:order} turns the nonlinear periodic problem into linear equations with one coefficient matrix per harmonic, because the coefficient of $a^n$ contains $z_n$ only through the linear term. Solved in turn, these equations provide the terms $z_1,z_2,\dots$ on which both boundary predictions of Definition~\ref{def:trunc} rest. The first order $z_1$ is the small-signal response of the grid to the load waveform. Each higher order is the response of the same linear system to products of the lower orders. These products contain sum and difference frequencies, and order $n$ reaches $n$ times the highest load harmonic. Components above 5~Hz that arise in this way are kept in the computation, although the phasor model does not describe the physical response there. The same structure, one linear operator for all orders, underlies the asymptotic numerical method~\cite{cochelin1994,cochelin2009}. Here it is used once, at the equilibrium, with the swing as the expansion parameter.
\begin{proof}
Expand $F$ in a Taylor series at the equilibrium. In the coefficient of $a^n$, the only term that contains $z_n$ is the linear term $J_{\rm eq}z_n$, and the remaining terms are products of lower-order quantities. For invertibility, eliminate the algebraic block of $jk\Omega M-J_{\rm eq}$, which gives $\det(jk\Omega M-J_{\rm eq})=\pm\det g_y\cdot\det(jk\Omega I-J)$. By (b), the first factor is nonzero. By (c), $J$ has no eigenvalue on the imaginary axis, so $jk\Omega$ is not an eigenvalue of $J$ and the second factor is nonzero.
\end{proof}

In the two-bus example each harmonic solves a linear system in 6 unknowns (Section~\ref{sec:example}, Step 1). For the IEEE 39-bus instances the forcing term $R_n$ is formed exactly, by evaluating the model in truncated power-series arithmetic (Section~\ref{sec:i39cost}).

\subsection{Margin series}

\begin{thm}[Margin series]\label{thm:margin}
Let the conditions of Proposition~\ref{prop:branch} hold, let $h_c(z,\ell)$ be analytic, and let the template $s(t)$ have zero mean and finitely many harmonics (Assumption~\ref{asm:template}). Expand $\varphi(t,a)=h_c(z_a(t),\ell_a(t))-h_c(z_0,\bar P)=\sum_{n\ge1}a^n\varphi_n(t)$. Each $\varphi_n(t)$ is then analytic in $t$, and all time derivatives used below exist. Let $\chi(t,a)=\varphi(t,a)/a$, extended by $\varphi_1(t)$ at $a=0$. It is the change of the constrained quantity per unit swing at the instant $t$.
\begin{enumerate}[label=(\arabic*)]
\item Instantaneous constraint: $g_c(a)=m_c-k_ca+O(a^2)$ with $k_c=\max_t\varphi_1(t)\ge0$. If the maximum is attained at a single time $t^\ast$ and $\varphi_1''(t^\ast)<0$ (nondegenerate), then $c_{c,2}=\varphi_2(t^\ast)$,
\[
c_{c,3}=\varphi_3-\frac{(\varphi_2')^2}{2\varphi_1''},\qquad
c_{c,4}=\varphi_4+\varphi_3'\tau_1+\tfrac12\varphi_2''\tau_1^2+\tfrac16\varphi_1'''\tau_1^3,\qquad \tau_1=-\frac{\varphi_2'}{\varphi_1''},
\]
where every quantity is taken at $t^\ast$.
\item Mean-value constraint: $g_c(a)=m_c-\avg{\varphi_2}a^2+O(a^3)$, with no term of first order.
\item Trajectory-functional constraint $\max_t|\psi(t,a)|$, where $\psi$ is $T$-periodic in $t$ and jointly analytic in $(t,a)$ near $[0,T]\times\{0\}$, with $\psi(t,0)=0$ and with a first-order coefficient of zero cycle mean. An example is a voltage minus its cycle mean. The constrained quantity equals the larger of $\max_t\psi$ and $\max_t(-\psi)$. Each of the two is expanded as in (1), provided that its own instant of least margin is single and nondegenerate. For small $a>0$ the larger one is the branch with the larger first-order gain. If the two gains are equal, as for a sinusoidal template, it is the branch whose first differing coefficient is larger. If the two series agree at every order, the two maxima are equal near zero swing, and either series gives the constrained quantity. At a larger swing the other branch may become the larger one, and the first such swing is a further switching swing.
\item Range. Let $\rho_c$ be the radius of convergence of the series of $g_c$. Continue the family of Proposition~\ref{prop:branch} analytically from zero swing. Each existing member continues locally as long as $g_y$ is nonsingular along it and 1 is not one of its Floquet multipliers. Let $a_{\rm ex}$ be the supremum of the swings reached. Suppose that $f$, $g$, and $h_c$ are analytic near the orbits of this family. Let $a_{\rm lim}$ be the infimum of the swings at which a limiter or a valve leaves the mode that it has at the equilibrium ($a_{\rm lim}=\infty$ if there is none). For an instantaneous constraint, consider the swings $a>0$ for which $\chi(\cdot,a)$ attains its maximum over one period at more than one time or at a time with $\chi_{tt}=0$. Their infimum is $a_{\rm sw}$, with $a_{\rm sw}=\infty$ if there is none. If the hypothesis of (1) holds, the series of $g_c$ sums to $g_c$ for $0\le a<\min(\rho_c,a_{\rm lim},a_{\rm sw},a_{\rm ex})$. A mean-value constraint satisfies the same statement without $a_{\rm sw}$. For the constraint of (3), let $\psi$ be jointly analytic near $[0,T]\times\{a\}$ for every $a<a_{\rm ex}$. The same then holds for the series of the branch selected in (3), or of either branch if the two series agree at every order. Here $a_{\rm sw}$ is the smaller of two swings. The first is the switching swing of this branch, defined as for an instantaneous constraint. The second is the infimum of the swings at which the other branch is the larger one.
\end{enumerate}
\end{thm}
An instantaneous margin with $k_c>0$ decreases in proportion to the swing at first. A mean-value margin can change only from the second order on, because $\varphi_1$ has zero mean. When $\avg{\varphi_2}>0$, a mean-value constraint reaches its limit near $a=\sqrt{m_c/\avg{\varphi_2}}$. When $\avg{\varphi_2}<0$, the nonlinearity first enlarges this margin, and when $\avg{\varphi_2}=0$, the change depends on the higher orders. Halving the static margin lowers this swing by the factor $\sqrt2$, but it halves the swing $m_c/k_c$ of an instantaneous constraint. The movement of the instant of least margin $t^\ast$ enters the margin only from the third order, because the time derivative of the constrained quantity vanishes at the peak. A shift of the instant by $\tau_1a$ changes the first-order term by $\tfrac12\varphi_1''\tau_1^2a^3$ and the second-order term by $\varphi_2'\tau_1a^3$, both of third order. With $\tau_1=-\varphi_2'/\varphi_1''$ their sum is the term $-(\varphi_2')^2/(2\varphi_1'')$, which is nonnegative. Following the peak can therefore only reduce the margin. Up to second order, the boundary needs only $\varphi_1$ and $\varphi_2$ at the first-order peak instant.
\begin{proof}
Steps 2 to 5 treat the peak of an instantaneous constraint.

\emph{Step 1: first-order term.} Because the template has zero mean, the zero-frequency component of the first-order equation (Proposition~\ref{prop:order}) has zero right-hand side and $z_1$ has zero mean. With partial derivatives at the equilibrium, $\varphi_1=(\partial h_c/\partial z)z_1+(\partial h_c/\partial\ell)\,s$, the second term being the explicit load dependence of the constraint. Both terms have zero mean, and so has $\varphi_1$. Hence $k_c=\max_t\varphi_1\ge0$, and the margin of a mean-value constraint has no first-order term, which is (2).

\emph{Step 2: the peak as an optimization in $a$.} From the expansion of $\varphi$,
\[
\chi(t,a)=\varphi_1(t)+a\varphi_2(t)+a^2\varphi_3(t)+\cdots,\qquad\text{and we put}\quad \chi_{\max}(a)=\max_t\chi(t,a).
\]
For $a>0$, $\max_t\varphi(t,a)=a\,\chi_{\max}(a)$. For $a<0$ the maximizer of $\varphi$ generally lies near the minimizer of $\varphi_1$, not near $t^\ast$. The margin $g_c$ is therefore in general not analytic at $a=0$. The series in (1) describes the side $a\ge0$. It is the Taylor series of $m_c-a\,\chi(t^\ast(a),a)$, which is analytic near $a=0$ and equals $g_c$ on $a\ge0$ for small swing (Steps 3 and 4).

\emph{Step 3: locally, the maximizer moves analytically.} Uniqueness and nondegeneracy of the instant of least margin give $\chi_t(t^\ast,0)=\varphi_1'(t^\ast)=0$ and $\chi_{tt}(t^\ast,0)=\varphi_1''(t^\ast)<0$. By the analytic implicit function theorem, for small $a$ the equation $\chi_t(t,a)=0$ has a unique solution $t^\ast(a)$ in a neighborhood $U$ of $t^\ast$, analytic in $a$ with $t^\ast(0)=t^\ast$. Shrinking $U$ and the range of $a$ makes $\chi_{tt}<0$ on $U$. Then $\chi(\cdot,a)$ is strictly concave on $U$, and $t^\ast(a)$ is its unique maximizer there.

\emph{Step 4: globally, for small swing the maximizer stays in $U$.} One period with $U$ removed is compact. Because $\varphi_1$ is continuous and reaches its maximum over the period only at $t^\ast$, some $\delta>0$ gives $\varphi_1(t)\le k_c-\delta$ for $t\notin U$. By Step 2 of the proof of Proposition~\ref{prop:branch} (Appendix~\ref{app:proofs}), the periodic solution is analytic in $a$ on one common neighborhood for all $t\in[0,T]$, and $h_c$ is analytic. $\varphi$ is jointly continuous in $(t,a)$, since solutions of ordinary differential equations are continuous in $(t,\xi,a)$ (regularity of $\chi$, Appendix~\ref{app:proofs}). By the Cauchy estimate, $|\varphi_n(t)|\le\bar M/r^n$ for all $t$ and $n$, where $\bar M$ bounds $|\varphi|$ on a circle $|a|=r$. The series of $\varphi$ therefore converges uniformly in $t$, and $\chi$ is continuous on $[0,T]\times[0,a_1]$ for some $a_1>0$. Uniform continuity on this compact set gives $\chi(t,a)\to\varphi_1(t)$ uniformly in $t$ as $a\to0$. For $a$ so small that $|\chi(t,a)-\varphi_1(t)|<\delta/2$ for all $t$, we get $\chi(t,a)<k_c-\delta/2$ for $t\notin U$ and $\chi(t^\ast,a)>k_c-\delta/2$, so the global maximizer lies in $U$. By Step 3 it is $t^\ast(a)$, and $\chi_{\max}(a)=\chi(t^\ast(a),a)$. The Cauchy estimate above also gives $|\varphi(t,a)-a\varphi_1(t)|\le Ca^2$ for all $t$ and small $a$, with a constant $C$. Hence $g_c(a)=m_c-k_ca+O(a^2)$ also when $\varphi_1$ attains its maximum at several times.

\emph{Step 5: envelope theorem.} Since $\chi_t(t^\ast(a),a)=0$, $\chi_{\max}'(a)=\chi_a(t^\ast(a),a)$: the movement of the maximizer does not enter the first derivative. At $a=0$, $\chi_{\max}'(0)=\varphi_2(t^\ast)$, i.e. $c_{c,2}=\varphi_2(t^\ast)$. Differentiating $\chi_t(t^\ast(a),a)=0$ gives $t^{\ast\prime}(0)=\tau_1=-\varphi_2'/\varphi_1''$, which enters the $a^2$ term of $\chi_{\max}$. Expanding $\chi(t^\ast(a),a)$ to order $a^2$, the term with $\tau_2$ is multiplied by $\varphi_1'(t^\ast)=0$, so
\[
c_{c,3}=\varphi_3+\varphi_2'\tau_1+\tfrac12\varphi_1''\tau_1^2=\varphi_3-\frac{(\varphi_2')^2}{2\varphi_1''}.
\]
In general, an $O(a^k)$ error in the maximizer changes $\chi$ only by $O(a^{2k})$, because $\chi_t=0$ there, so $\tau_k$ first appears in $c_{c,2k+1}$. Since $\tau_2$ first appears in $c_{c,5}$, the coefficient $c_{c,4}$ needs only $\tau_1$ (derivation in Appendix~\ref{app:proofs}).

\emph{Step 6: range (4).} Let $a^\ast=\min(a_{\rm lim},a_{\rm sw},a_{\rm ex})$. Take any $\tilde a\in(0,a^\ast)$. At $\tilde a$ the family is analytic in $a$. This follows from Step 3 of the proof of Proposition~\ref{prop:branch}, applied at $\tilde a$, because $f$ and $g$ are analytic near the orbit and $1$ is not a Floquet multiplier there. Hence $\chi=\varphi/a$ is jointly analytic in $(t,a)$ near $[0,T]\times\{\tilde a\}$. The maximizer $t^\ast(\tilde a)$ of $\chi(\cdot,\tilde a)$ is unique and nondegenerate because $\tilde a<a_{\rm sw}$. Steps 3 and 4 with $\tilde a$ in place of $0$ then give an analytic maximizer $t^\ast(a)$ and $\chi_{\max}(a)=\chi(t^\ast(a),a)$ on a neighborhood of $\tilde a$. Hence $\chi_{\max}$, and with it $g_c(a)=m_c-a\,\chi_{\max}(a)$, is real analytic on $(0,a^\ast)$. The sum $S(a)$ of the series is analytic on $|a|<\rho_c$. On $(0,\min(\rho_c,a^\ast))$ both $g_c$ and $S$ are real analytic, and by Steps 3 and 4 they agree on $(0,\varepsilon)$ for some $\varepsilon>0$. An open interval is connected, so the identity theorem for real-analytic functions gives $g_c=S$ on all of $(0,\min(\rho_c,a^\ast))$. At $a=0$ both equal $m_c$. For a mean-value constraint, $g_c(a)=-\avg{h_c(z_a,\ell_a)}$ is analytic wherever the family is, with no maximization, and the same argument applies without $a_{\rm sw}$. For the constraint of (3), the argument applies to the branch selected in (3), with $\psi$ or $-\psi$ in place of $\varphi$. Below the first swing at which the other branch is the larger one, the constrained quantity equals the peak of the selected branch. This is (4).

\emph{Trajectory-functional constraint.} $\max_t|\psi|=\max\{\max_t\psi,\ \max_t(-\psi)\}$. Steps 2 to 5 use only that $\varphi(t,a)$ is jointly analytic in $(t,a)$ with $\varphi(t,0)=0$. They therefore apply to $\psi$ and $-\psi$, and each of the two peaks is expanded as in (1). Both first-order gains are nonnegative, because the first-order coefficient of $\psi$ has zero cycle mean. By Steps 3 and 4, each of the two peaks equals, for small $a\ge0$, a function that is analytic near $a=0$. If the two series agree at every order, these two functions are equal, and so are the two peaks near zero swing. Otherwise their difference has a first nonzero coefficient, whose sign is that of the difference for small $a>0$. This is (3).
\end{proof}

\paragraph{Switching of the instant of least margin.}\label{sec:switching} Beyond the swing $a_{\rm sw}$ of item (4) the series in (1) need not describe $g_c$. The range can end in a switch, in which the constrained quantity at another instant grows to the value at the original instant of least margin. Under a nearly two-level load several peaks of the response can have almost equal height. Because the second-order term differs from peak to peak, a growing swing can move the least margin from one of them to another. Below the boundary the least margin switches to another peak on \SxSwitchN\ of the \SxN\ IEEE 39-bus instances (Section~\ref{sec:i39acc}). The pointwise prediction $A^{(N)}_{c,\rm glob}$ of Definition~\ref{def:trunc} needs no unique instant of least margin and can be used beyond $a_{\rm sw}$, with the error bound of Proposition~\ref{prop:trunc}~(3). It is the prediction used for the IEEE 39-bus instances, whereas Sections~\ref{sec:example} and~\ref{sec:dinst} use the margin-series prediction.

The range can also end in a degeneration, in which $\chi_{tt}$ vanishes at the instant of least margin. The maximizer can split into two times that move apart. An example is $\chi(t,a)=k-u^2+(a-a_{\rm d})u$ with $u=1-\cos t$ and $a_{\rm d}>0$. For $a<a_{\rm d}$ the maximum $k$ sits at $t=0$, and for $a_{\rm d}<a<a_{\rm d}+4$ it is $k+(a-a_{\rm d})^2/4$ at two times that leave $t=0$. The series $\chi_{\max}=k$ holds exactly up to $a_{\rm d}=a_{\rm sw}$ and fails beyond it, with no complex singularity involved.

\paragraph{Sign of the series beyond a switch.} After a switch the series tracked from small swing overestimates the margin, as long as the stationary instant that it follows continues analytically along the real axis. Let $t^\ast(a)$ continue analytically along the real axis on $[0,a_1)$ as a real stationary instant of $\chi(\cdot,a)$, with $a_1\le\min(a_{\rm lim},a_{\rm ex})$. Then $\chi(t^\ast(a),a)$ is real analytic on $(0,a_1)$, and for small $a$ it equals $\chi_{\max}(a)$ of the proof of Theorem~\ref{thm:margin}. By the identity theorem the series sums to
\[
S(a)=m_c-a\,\chi(t^\ast(a),a),\qquad 0\le a<\min(\rho_c,a_1).
\]
The margin is $g_c(a)=m_c-a\max_t\chi(t,a)$, so $S(a)\ge g_c(a)$ on this range, with equality up to $a_{\rm sw}$. If $S$ has its first zero in this range and changes sign there, the margin-series predictions $A_c^{(N)}$ converge to this zero as $N$ grows. The zero is at or above the boundary $A_c$ of this constraint. A truncation of finite order can still lie on either side of $A_c$.

As an illustration, let the constrained quantity be $h=y+4y^2$ of a static quantity $y=a\,\varsigma(t)$, with template maximum $0.45$, template minimum $-0.55$, and $m_c=9.24$. At small swing the instant of least margin is the instant at which the template is largest, and the branch series is $S(a)=9.24-0.45a-0.81a^2$. At $a_{\rm sw}=2.5$ the constrained quantity at the template minimum overtakes the value at the template maximum. Beyond it the margin is $9.24+0.55a-1.21a^2$, which vanishes at $A_c=3$. The sum $S$ vanishes at $3.11$, above $A_c$.

\paragraph{Disappearance of the peak that the series follows.} A peak of the constrained quantity need not persist as the swing grows. It can flatten until it meets an adjacent minimum at a swing $a_{\rm mg}$, and beyond $a_{\rm mg}$ neither exists. The series of Theorem~\ref{thm:margin} describes the value at this peak as a function of the swing, and this function ends at $a_{\rm mg}$. The formula for $S(a)$ above therefore holds with $a_1=a_{\rm mg}$.

\begin{prop}[Disappearance of a peak]\label{prop:fold}
Under the hypothesis of Theorem~\ref{thm:margin}~(1), let $f$, $g$, and $h_c$ be analytic near the orbits of the family, as in item (4) of that theorem. Continue $t^\ast(a)$ along the real axis on $[0,a_{\rm mg})$ as a stationary instant of $\chi(\cdot,a)$ with $\chi_{tt}<0$, where $a_{\rm mg}<\min(a_{\rm lim},a_{\rm ex})$. Let $t^\ast(a)$ tend to an instant $t_1$ as $a\to a_{\rm mg}$, with $\chi_{tt}=0$, $\chi_{ta}\ne0$, and $\chi_{ttt}\ne0$ at $(t_1,a_{\rm mg})$. Then:
\begin{enumerate}[label=(\arabic*)]
\item $(t^\ast(a)-t_1)^2=2(\chi_{ta}/\chi_{ttt})(a_{\rm mg}-a)$ to leading order as $a\to a_{\rm mg}$, and the instant of the peak moves at an unbounded rate. For $a$ slightly above $a_{\rm mg}$, $\chi(\cdot,a)$ has no stationary instant near $t_1$.
\item The value $\chi(t^\ast(a),a)$ at the peak contains a nonzero term proportional to $(a_{\rm mg}-a)^{3/2}$, and the radius of convergence of the margin series satisfies $\rho_c\le a_{\rm mg}$.
\item At every fixed instant $t$, $\varphi(t,\cdot)$ is real analytic on $[0,\min(a_{\rm lim},a_{\rm ex}))$, and $a_{\rm mg}$ is an interior point of this interval.
\item $a_{\rm sw}<a_{\rm mg}$. The instant of least margin leaves this peak before the peak disappears.
\end{enumerate}
\end{prop}
\begin{proof}
$\chi$ is analytic near $(t_1,a_{\rm mg})$, because the family is analytic there and $h_c$ is analytic. (1) By continuity $\chi_t(t_1,a_{\rm mg})=0$. Near $(t_1,a_{\rm mg})$, with the derivatives taken at this point, $\chi_t(t,a)=\chi_{ta}(a-a_{\rm mg})+\tfrac12\chi_{ttt}(t-t_1)^2$ up to terms of higher order. Stationary instants exist for $a<a_{\rm mg}$, so $\chi_{ta}/\chi_{ttt}>0$. For $a>a_{\rm mg}$ the two terms then have the same sign, and no stationary instant lies near $t_1$. For $a<a_{\rm mg}$ put $a=a_{\rm mg}-\beta^2$ and $t=t_1+\beta v$ with $\beta>0$. Then $\chi_t=\beta^2\big(-\chi_{ta}+\tfrac12\chi_{ttt}v^2+O(\beta)\big)$. At $\beta=0$ the bracket has two simple roots $\pm v_0$ with $v_0^2=2\chi_{ta}/\chi_{ttt}$. By the implicit function theorem each continues as an analytic function $v(\beta)$. One of them is the peak and the other the adjacent minimum. (2) Let $w(a)=\chi(t^\ast(a),a)$. Because $\chi_t=0$ along the peak, $w'(a)=\chi_a(t^\ast(a),a)=\chi_a+\chi_{ta}\beta v(0)+O(\beta^2)$. Integration in $a$, with $da=-2\beta\,d\beta$, gives $w=w(a_{\rm mg})-\chi_a\beta^2-\tfrac23\chi_{ta}v(0)\beta^3+O(\beta^4)$ with $v(0)\ne0$, and $\beta^3=(a_{\rm mg}-a)^{3/2}$. If $\rho_c$ exceeded $a_{\rm mg}$, the sum of the series would be analytic at $a_{\rm mg}$. By the identity theorem it equals $m_c-a\,w(a)$ on $[0,a_{\rm mg})$, which has the term of order $3/2$, a contradiction. (3) The family is real analytic in $a$ on this interval and $h_c$ is analytic near its orbits. The expansion at a fixed instant does not involve $t^\ast(a)$. (4) At $a_{\rm mg}$ the point $t_1$ is an inflection point of $\chi(\cdot,a_{\rm mg})$ and not a maximum, so $\chi(t,a_{\rm mg})>\chi(t_1,a_{\rm mg})$ at some $t$ near $t_1$. By continuity $\max_t\chi(t,a)>\chi(t^\ast(a),a)$ for $a$ slightly below $a_{\rm mg}$. For small $a$ the two are equal (Theorem~\ref{thm:margin}). Let $\bar a<a_{\rm mg}$ be the supremum of the swings up to which they remain equal. At $\bar a$ they are still equal by continuity. There is a sequence $a_i\downarrow\bar a$ whose maximizers $\tau_i$ satisfy $\chi(\tau_i,a_i)>\chi(t^\ast(a_i),a_i)$. A limit point $\bar\tau$ of the $\tau_i$ is a maximizer of $\chi(\cdot,\bar a)$. Near $t^\ast(\bar a)$ the peak is the only maximizer for swings close to $\bar a$, because $\chi_{tt}<0$ there. Hence $\bar\tau\ne t^\ast(\bar a)$, the maximum at $\bar a$ is attained at two times, and $a_{\rm sw}\le\bar a$.
\end{proof}
A merger with $\chi_{ta}\ne0$ and $\chi_{ttt}\ne0$ is called nondegenerate here. Each of the two conditions fails only by coincidence or by a symmetry of the response. By items (2) and (4) the margin series cannot be continued analytically past $a_{\rm mg}$ along the real axis, and shortly before $a_{\rm mg}$ another instant already determines the margin. The pointwise prediction uses only expansions at fixed instants, and neither a switch nor the disappearance of a peak limits it. The expansion converges at least for swings below the modulus of the nearest complex swing at which the orbit or the constraint function is not analytic.

In the two-bus example the two predictions are compared wherever both are at most 2.0~pu. Relative to the margin-series prediction, the largest difference is $\Nfpdiff$\% in Case~1 and $\Nmfpdiff$\% in Case~2. The largest difference in Case~2 occurs for \Nmfpkey{} at order $\Nmfpord$. There the numerical reference boundary is 1.75~pu, the pointwise prediction 1.77~pu, and the margin-series prediction 1.84~pu.

\begin{cor}[Margin divided by gain]\label{cor:mk}
Assume the conditions of Proposition~\ref{prop:branch}, a template with zero mean and finitely many harmonics (Assumption~\ref{asm:template}), and finitely many constraints as in Definition~\ref{def:margin} with analytic $h_c$. (1) If the static margins of all constraints satisfy $m_c>0$, there is $\varepsilon>0$ such that every swing in $[0,\varepsilon]$ is admissible. (2) The first-order boundary is $A^{(1)}=\min_cm_c/k_c$, where the minimum runs only over constraints with $k_c>0$, and mean-value constraints, which have $k_c=0$, are excluded. (3) If an instantaneous constraint has $m_c=0$ and $k_c>0$, the swing it admits is zero. (4) Keep the operating point, the period, and the template fixed and vary only the limit of an instantaneous constraint $c$. Then $m_c$ varies while the response stays the same. For $k_c>0$ this gives $A_c=m_c/k_c+O(m_c^2)$ as $m_c\to0^+$.
\end{cor}
To first order, the boundary of a constraint is its static margin divided by the margin lost per unit swing. The smallest of these ratios over the constraints is the denominator of the load swing ratio of Definition~\ref{def:ratio}. It is always set by an instantaneous or a trajectory-functional constraint.
\begin{proof}
(1) All $m_c>0$ and each $g_c$ is continuous to the right of $a=0$, so all $g_c(a)>0$ for small $a$. Proposition~\ref{prop:branch} gives (i) to (iii) of Definition~\ref{def:adm}. (2) By Theorem~\ref{thm:margin}, $g_c(a)\approx m_c-k_ca$ for small $a$. By Theorem~\ref{thm:margin}(2), a mean-value constraint has $k_c=0$. Its first-order truncated margin $m_c$ does not change with the swing and does not enter the minimum. A trajectory-functional constraint splits by Theorem~\ref{thm:margin}(3) into two quantities expanded as in (1), and enters the minimum when its first-order gain is positive. (3) With $m_c=0$ and $k_c>0$, $g_c(a)=-k_ca+O(a^2)$, which is negative for small $a>0$. (4) Since a change of the limit leaves the orbit unchanged, $g_c(a)-m_c=-k_ca+O(a^2)$ with a remainder independent of $m_c$: there are $\tilde a,C>0$ with $|g_c(a)-m_c+k_ca|\le Ca^2$ on $[0,\tilde a]$. Let $\delta=2Cm_c/k_c^2$ and $m_c$ small. For $a\le(1-\delta)m_c/k_c$, $g_c(a)\ge m_c\delta-Cm_c^2/k_c^2=Cm_c^2/k_c^2>0$. At $a=(1+\delta)m_c/k_c$, $g_c(a)\le-m_c\delta+C(1+\delta)^2m_c^2/k_c^2<0$ once $(1+\delta)^2<2$. Hence $A_c$ lies within $\delta m_c/k_c=O(m_c^2)$ of $m_c/k_c$.
\end{proof}
By item (4), the true boundary approaches $A^{(1)}$ as the margin shrinks at a fixed operating point, with a difference of second order in the margin.

\subsection{Truncation error and direct check}

\begin{prop}[Truncation error and radius of convergence]\label{prop:trunc}
Consider a margin $g(a)=m-\sum_{n\ge1}c_na^n$ whose series has radius of convergence $\rho$.
\begin{enumerate}[label=(\arabic*)]
\item \textbf{Bound.} Let the margin equal its series on $[0,\rho')$, with $\rho'$ below $\rho$ and below the range of Theorem~\ref{thm:margin}~(4). Let $\bar M$ bound $|\sum_nc_na^n|$ for complex $a$ with $|a|=\rho'$. Truncation at order $N$ then leaves a remainder $R_N(a)$ with $|R_N(a)|\le\bar M\,(a/\rho')^{N+1}/(1-a/\rho')$ for $0\le a<\rho'$.
\item \textbf{Singularities.} $\rho_c$ is the Taylor radius of convergence of the locally analytic margin branch. If the first-order peak is unique and nondegenerate, Theorem~\ref{thm:margin} gives the locally analytic stationary-point branch $t^\ast(a)$. Suppose this branch is single-valued and holomorphic in $|a|<r$, with its graph $(t^\ast(a),a)$ in the joint domain of holomorphy of the constrained quantity $\chi(t,a)$. Then the margin of this branch is holomorphic in that disk, so $\rho_c\ge r$. The analyticity radius at fixed real time is not sufficient to verify this condition. Using the branch on the real axis also requires checking the limiter state, whether the maximizer over the cycle switches, and whether the family exists ($a<a_{\rm ex}$).
\item \textbf{Bound for the pointwise prediction.} For an instantaneous constraint $c$, assume that at every $t\in[0,T]$ the function $\varphi(t,\cdot)$ of Theorem~\ref{thm:margin} has a holomorphic extension to a neighborhood of the closed disk $|a|\le r$. Assume also that on the real interval $[0,r)$ this extension coincides with the change of the constrained quantity along the family. If $\bar M$ is an upper bound of $|\varphi(t,\alpha)|$ for all $t\in[0,T]$ and all complex $\alpha$ with $|\alpha|=r$, then for $0\le a<r$, with or without a switch of the instant of least margin,
\[
\big|g_c(a)-g^{(N)}_{c,\rm glob}(a)\big|\le E_N(a):=\bar M\frac{(a/r)^{N+1}}{1-a/r},\qquad g^{(N)}_{c,\rm glob}(a)=m_c-\max_t\sum_{n\le N}a^n\varphi_n(t).
\]
Here $g^{(N)}_{c,\rm glob}$ is called the pointwise margin of order $N$.
\end{enumerate}
\end{prop}
Items (1) and (3) follow from the Cauchy estimate on the circle and the geometric series over $n>N$. At a boundary $A<\rho'$, each further order multiplies bound (1) by $A/\rho'$. This factor approaches $\kappa=A/\rho$ as the radius $\rho'$ of the circle approaches $\rho$ (for constraint $c$ this is $\kappa_c$ of Section~\ref{sec:def}). The bound falls quickly with the order for small $\kappa$ and slowly for $\kappa$ near 1. For $\kappa\ge1$ it does not reach the boundary, whereas bound (3) does not involve $\rho$. The size of both bounds also depends on $\bar M$.

The proofs of (1) and (2) are in Appendix~\ref{app:proofs}, and the proof of (3) is given below, after the estimate \eqref{eq:heur}. The bounds (1) and (3) require a proved $\bar M$ on the circle. A maximum over sampled points is not such a bound, because the function can be larger between the samples. The radius $\rho_c$ can differ from the radius of convergence of the periodic orbit as a series in the swing. A singularity of the family may cancel in the constrained quantity, and the constraint function itself may limit the analytic range of the margin (Appendix~\ref{app:proofs}).

\paragraph{Heuristic estimate of the truncation error.} The following estimate needs no proved bound on the circle, because it uses only the computed coefficients. Let $A<\rho$ be the boundary of the margin $g$, and suppose that the ratio $|c_{n+2}/c_n|$ has already reached $1/\rho^2$ at the computed orders. Coefficients two orders apart are used because a conjugate pair of singularities near the imaginary axis makes them alternate in sign, with a modulus ratio near $1/\rho^2$. Then $\hat\kappa^2$ in \eqref{eq:heur} estimates $\kappa^2$, and the error of the boundary truncated at order $N$ is approximately
\begin{equation}\label{eq:heur}
\Delta A_N\approx\frac{\big(|c_{N-1}|A^{N-1}+|c_N|A^N\big)\hat\kappa^2}{(1-\hat\kappa^2)\,|g_N'(A)|},\qquad
\hat\kappa^2=A^2\Big|\frac{c_N}{c_{N-2}}\Big|.
\end{equation}
The numerator extrapolates the last two computed terms by the factor $\hat\kappa^2$ every two orders. Division by the slope $|g_N'(A)|$ of the truncated margin at $A$, which must be nonzero, converts this margin error into a swing error. In the computation, $A$ is taken as $A^{(N)}$ and $N\ge4$. Every two further orders multiply the error by about $\kappa^2$, and each further digit of accuracy needs about $\ln10/\ln(1/\kappa)$ orders. Step~4 of Algorithm~1 checks the predicted boundary by direct computation (Proposition~\ref{prop:point}).

The margin equals its series for $a<\min(\rho_c,a_{\rm lim},a_{\rm sw},a_{\rm ex})$ (Theorem~\ref{thm:margin}~(4)). The three swings $a_{\rm lim}$, $a_{\rm sw}$, and $a_{\rm ex}$ are checked separately, because $\rho_c$ and $\kappa$ depend only on the singularities of the margin series. For example, the margin of nonnegative load power is linear in the swing, so its $\rho_c$ is infinite, whereas $a_{\rm ex}$ can be finite.

Loss of stability need not appear in $\rho_c$, since analytic continuation of the family needs only $g_y$ nonsingular and $\Phi(a)-I$ invertible along it (Appendix~\ref{app:proofs}). A Floquet multiplier crossing $-1$, or a complex pair crossing the unit circle, leaves $\Phi(a)-I$ invertible, and the series shows no singularity there. A multiplier crossing $+1$ makes $\Phi(a)-I$ singular. A fold of the same family there limits the continuation, but the singularity alone does not establish a fold. Condition (iii) of Definition~\ref{def:adm} is therefore checked separately along the family.

\paragraph{Proof of the bound for the pointwise prediction.}
By the hypothesis of item (3) of Proposition~\ref{prop:trunc}, $\varphi(t,\cdot)$ is holomorphic near the same closed disk $|a|\le r$ for every real $t\in[0,T]$. The Cauchy estimate of item (1) at each real $t$, summed over $n>N$, gives
\[
 \sup_{t\in[0,T]}\left|\varphi(t,a)-\sum_{n=1}^{N}a^n\varphi_n(t)\right|\le E_N(a),\qquad 0\le a<r.
\]
The difference of two maxima does not exceed the supremum of the difference, so $|g_c(a)-g^{(N)}_{c,\rm glob}(a)|\le E_N(a)$. This bound allows the instant of least margin to switch. It also holds for a mean-value constraint, because the average of the remainder over the cycle does not exceed its supremum. For $a<r$ its right side tends to zero as $N$ grows. Under the hypothesis of item (3) the pointwise margin therefore converges to the true margin also after a switch. If the maximum is computed on a time grid, the error between grid points must be added.

Where the margin crosses zero with a nonzero slope, the error of the boundary is bounded linearly by that of the margin. Corollary~\ref{cor:berr} uses the slope of the pointwise margin, which the expansion itself provides.

\begin{cor}[Error of the predicted boundary]\label{cor:berr}
Let the hypotheses of Proposition~\ref{prop:trunc}~(3) hold and let $\hat A=A^{(N)}_{c,\rm glob}$. Take $\delta>0$ with $\hat A-\delta\ge0$ and $\hat A+\delta<r$, put $\varepsilon=E_N(\hat A+\delta)$ and let $\varepsilon\le\mu\delta$ for some $\mu>0$. Suppose that $g^{(N)}_{c,\rm glob}\ge\varepsilon$ on $[0,\hat A-\delta]$ and that $g^{(N)}_{c,\rm glob}(a)-g^{(N)}_{c,\rm glob}(b)>\mu(b-a)$ for $\hat A-\delta\le a<b\le\hat A+\delta$. Then $\hat A-\delta\le A_c<\hat A+\delta$.
\end{cor}
\begin{proof}
Since $E_N$ increases with $a$, the margin error is at most $\varepsilon$ on $[0,\hat A+\delta]$. The true margin is therefore nonnegative up to $\hat A-\delta$. The pointwise margin is zero at $\hat A$ and falls faster than at the rate $\mu$. At $\hat A+\delta$ it is below $-\mu\delta\le-\varepsilon$, so the true margin is negative there.
\end{proof}
A margin error $\varepsilon$ becomes an error of about $\varepsilon/\mu$ in the boundary, and the error of the boundary has the order of the truncation. At a fixed operating point and period, a new limit value changes $m_c$ only, and $r$, $\bar M$, and the $\varphi_n$ do not change. For $k_c>0$ and $m_c\to0$ the predicted boundary is of order $m_c$, the rate $\mu$ can be taken near $k_c$, and $\delta$ can be taken of order $E_N(\hat A)/k_c$. The relative error of the boundary is then of order $m_c^N$.

\begin{prop}[Direct check at one swing and between two swings]\label{prop:point}
Let $f$ and $g$ be continuously differentiable near the orbits considered, with every limiter in its mode of Assumption~\ref{asm:limiter}. Solve directly for the periodic solution $z_{a^\ast}$ at a given swing $a^\ast$. If it exists, $g_y$ is nonsingular along it, all Floquet multipliers have modulus less than 1, and all margins are nonnegative, then this orbit satisfies (ii) to (iv) of Definition~\ref{def:adm}. Let $a_1<a_2$, and let three further premises hold. First, a family of periodic orbits varies continuously from the equilibrium on $[0,a_2]$, with $g_y$ nonsingular along each member and each member stable. Second, the solutions at $a_1$ and $a_2$ are members of this family. Third, each margin is nonincreasing in $a$ on $[0,a_1]$. If the solution at $a_1$ meets the conditions stated above for $z_{a^\ast}$ and the solution at $a_2$ violates a limit, the admission boundary lies between $a_1$ and $a_2$. The upper bound on the admission boundary needs weaker premises. Let the solutions computed on $[0,a_2]$ be $T$-periodic, start at the equilibrium, and vary continuously in $a$, uniformly in $t$, in both the dynamic and the algebraic variables. If the solution at $a_2$ strictly violates a limit, then $A_{\max}\le a_2$.
\end{prop}
Because the margins are nonincreasing, the limits met at $a_1$ are also met at every smaller swing, and every swing up to $a_1$ is admissible. The violation at $a_2$ shows that the boundary is at most $a_2$. At a limiter threshold the margin of that limiter is zero, and the model with switching is not smooth. There (iii) of Definition~\ref{def:adm} and the uniqueness of the family refer to the model with the limiter mode fixed. Sections~\ref{sec:example} and~\ref{sec:ieee39} apply the proposition to the predicted boundaries.
\begin{proof}
The claim on a single swing $a^\ast$ follows from the definition item by item. For the bracket, we first show that the family is unique. Because a stable member has no Floquet multiplier at 1, the Jacobian $\Phi-I$ of $P(\xi;a)-\xi$ in $\xi$ is invertible, with $\Phi$ the monodromy matrix. The implicit function theorem then continues each member uniquely to nearby swings. Let two continuous stable families start from the equilibrium at zero swing. The set of swings in $[0,a_2]$ where they agree is closed by continuity and open by the implicit function theorem, and it contains $0$. Connectedness of $[0,a_2]$ makes it the whole interval, and the admission boundary refers to one family. Each margin is nonincreasing on $[0,a_1]$ and nonnegative at $a_1$, and hence nonnegative on $[0,a_1]$. Every swing up to $a_1$ is therefore admissible. The member at $a_2$ violates a limit, so no swing from $a_2$ on is admissible, and the boundary lies between $a_1$ and $a_2$. For the upper bound, let an admissible family reach a swing $A\ge a_2$. Along it $g_y$ is nonsingular and 1 is not a Floquet multiplier. The implicit function theorem then makes the branch through each member locally unique. Near a swing where the two families agree, the computed solution lies in the tube where $g_y$ is nonsingular. The reason is that it is continuous in both kinds of variables, uniformly in $t$. The set of swings in $[0,a_2]$ where the two families agree is therefore open. It is closed by continuity and contains 0, so the two families agree up to $a_2$. The admissible member at $a_2$ would then violate a limit, a contradiction. Hence every admissible swing is below $a_2$.
\end{proof}

\paragraph{Remark: numerical and true solutions.} A numerical periodic solution is an approximation, and the Newton--Kantorovich criterion can confirm a true solution near it. Let $\bar\xi$ be the initial value of the numerical periodic solution, $G(\xi,a^\ast)=P(\xi;a^\ast)-\xi$, $G_\xi=\partial G/\partial\xi$, and $\Lambda$ an approximate inverse of $G_\xi(\bar\xi,a^\ast)$. Let $Y$ bound the norm of the Newton correction $\Lambda G(\bar\xi,a^\ast)$ and let $Z$ bound $\|I-\Lambda G_\xi(\bar\xi,a^\ast)\|$. Let $Z_2$ be a Lipschitz constant of $\Lambda G_\xi$ in $\xi$ on the ball of radius $r$ centered at $\bar\xi$. If some $r$ satisfies $Y-(1-Z)r+\tfrac12Z_2r^2\le0$ and $Z+Z_2r<1$, the ball contains a unique true solution. Each margin is then reduced by $r$ times its Lipschitz constant in $\xi$ before the constraints are checked. Section~\ref{sec:i39one} evaluates a criterion of this type at one operating point, for the Fourier coefficients of the orbit instead of its initial value. It uses floating-point arithmetic, and some of its constants come from samples.

Proposition~\ref{prop:point} also requires $g_y$ nonsingular along the true orbit and Floquet multipliers of modulus less than 1. Both follow from the numerical orbit by perturbation bounds. Let $\widetilde g_y$ be the algebraic Jacobian along the numerical orbit. If $\sup_t\|\widetilde g_y(t)^{-1}\|\|g_y(t)-\widetilde g_y(t)\|<1$ in a tube around this orbit that contains the true one, then $g_y$ is invertible along the true orbit by the Neumann series. If $\|\widetilde\Phi\|_*+e_\Phi<1$ for an approximate monodromy matrix $\widetilde\Phi$ with $\|\Phi-\widetilde\Phi\|_*\le e_\Phi$ in the same induced norm, every Floquet multiplier has modulus below 1.

\subsection{Conservative inner region}

The conservative inner region is obtained by subtracting an error bound from the approximate margin (Proposition~\ref{prop:cons}).

\begin{prop}[Conservative lower bound]\label{prop:lower}
Suppose that on $[0,A_{\rm cont}]$ a family of periodic orbits varying continuously from the equilibrium exists, $g_y$ is nonsingular along it, and each periodic solution is locally exponentially stable. Suppose also that each constraint satisfies $g_c(a)\ge m_c-k_ca-B_ca^2$ for all $a\in[0,A_{\rm cont}]$, with $m_c>0$, $k_c\ge0$, $B_c\ge0$. Let $R_c=2m_c/\big(k_c+\sqrt{k_c^2+4B_cm_c}\big)$, with $R_c=+\infty$ when $k_c=B_c=0$. Then every swing in $[0,\min\{A_{\rm cont},\min_cR_c\}]$ is admissible.
\end{prop}
The quadratic lower bound of each margin stays nonnegative up to its positive root $R_c$. Hence, once the remainder is proved not to exceed $B_ca^2$, a guaranteed bound follows without the exact solution.
\begin{proof}
Here $R_c$ is the positive root of $m_c-k_ca-B_ca^2=0$, written in a form whose computation involves no cancellation. For $0\le a\le R_c$, $g_c(a)\ge0$. Together with the hypotheses on $[0,A_{\rm cont}]$, all four items of Definition~\ref{def:adm} hold.
\end{proof}

\begin{prop}[General form of the conservative inner region]\label{prop:cons}
Suppose that on $[0,A_{\rm cont}]$ the same family of periodic orbits from zero swing is continuous, that $g_y$ is nonsingular along each of its members, and that each member is locally exponentially stable. Suppose also that each true margin is continuous. For each constraint, let an approximate margin $\widehat g_c(a)$ and an error bound $\varepsilon_c(a)\ge0$ be given with $g_c(a)\ge\widehat g_c(a)-\varepsilon_c(a)$, with $\varepsilon_c=\infty$ where no bound is available. Let $\widehat A_c=\sup\{a\in[0,A_{\rm cont}]:\ \widehat g_c-\varepsilon_c\ge0\ \text{on}\ [0,a]\}$. If the set in braces is nonempty for each constraint, then every swing in $[0,\min_c\widehat A_c]$ is admissible.
\end{prop}
A guaranteed range needs only an approximate margin and an amount that covers its error, and no high-order expansion. The smaller $\varepsilon_c$, the closer the region comes to the admission boundary. Proposition~\ref{prop:lower} is the special case $\widehat g_c=m_c-k_ca$, $\varepsilon_c=B_ca^2$.
\begin{proof}
For $0\le a<\min_c\widehat A_c$, the supremum gives an interval from zero that contains $a$ and on which $\widehat g_c-\varepsilon_c\ge0$, so each true margin is nonnegative. By continuity of the true margins, the endpoint is also nonnegative. If the smallest supremum is zero, nonemptiness of each of these sets still guarantees that the point zero satisfies the constraints. The remaining conditions are given by the hypotheses.
\end{proof}

\paragraph{Evidence behind an inner region.}\label{sec:guarantee} An inner region is guaranteed within the model if its margin is exact or its error bound is proved, including the error between the grid points of a supremum. A bound read from periodic orbits on a grid of swings is a numerical check instead. In this paper the inner region is computed for the constraints whose margin is linear in the swing. For such a constraint the boundary $m_c/k_c$ is exact (C1, C2, and C7 of the two-bus example). The conservative thresholds of Section~\ref{sec:damping} are proved bounds that include the error between grid points (Proposition~\ref{prop:consth}).

\subsection{Algorithm}
Section~\ref{sec:example} carries out Steps 0 to 3 on the two-bus example, with margin-series predictions in Step 3. Its Step 4 instead compares the truncations with a reference boundary computed by shooting.

\smallskip\noindent\textbf{Algorithm 1} (prediction and check of the admission boundary). Input: operating condition, mean power $\bar P$, period $T$, template, constraints, and order $N$.
\begin{enumerate}[label=Step~\arabic*:,start=0,leftmargin=3.2em]
\item Equilibrium. Solve the power flow at $\bar P$, compute the static margins $m_c$, and verify the premises of Proposition~\ref{prop:branch}. If a static margin is negative, no swing is admissible. With a zero static margin, the orbits are followed directly from zero swing.
\item Orders. For $n=1,\dots,N$ solve the order equations of Proposition~\ref{prop:order} for every retained harmonic.
\item Expansions. For every constraint evaluate the terms $\varphi_n(t)$ on the time grid. For a mean-value constraint take their cycle means, and split a trajectory-functional constraint on $\max_t|\psi|$ into the two on $\psi$ and $-\psi$. If the margin series is wanted, locate the instant of least margin and compute $c_{c,1}$ to $c_{c,4}$ (Theorem~\ref{thm:margin}).
\item Prediction. At each instant of the time grid the truncated margin $m_c-\sum_{n\le N}a^n\varphi_n(t)$ is a polynomial in the swing, and its roots give the smallest swing at which it turns negative. The smallest of these swings over the cycle, refined between the grid points by trigonometric interpolation of the coefficients, approximates the pointwise prediction of constraint $c$ (Definition~\ref{def:trunc}). The smallest value over the constraints is the predicted boundary. If no truncated margin turns negative, the prediction is infinite. The orbits are then followed directly from zero swing. The margin-series prediction can be used instead when the instant of least margin does not switch below the boundary.
\item Check. Compute two periodic orbits directly, at 0.995 and 1.005 times the prediction, with their Floquet multipliers and the margins of all constraints. The check is passed if the lower orbit is stable and meets every limit, and the upper orbit violates at least one. The boundary is then between the two swings under the premises of Proposition~\ref{prop:point}. The proposition requires a continuous family of stable orbits from zero swing, with $g_y$ nonsingular, that contains both orbits. It also requires margins that do not increase up to the lower swing. Two orbits alone do not establish these premises. If the check is not passed, or if one of the two orbits is not found, follow the orbits from zero swing. The boundary is then the supremum of the swings up to which these orbits satisfy (i) to (iv) of Definition~\ref{def:adm}.
\end{enumerate}
In Steps 1 to 3 the only equations of the grid model that are solved are linear, with matrices formed at the equilibrium. Step 3 adds roots of polynomials in one variable, and Step 4 needs two nonlinear periodic-orbit computations. When only a limit changes and the operating condition does not, the terms $\varphi_n$ are kept. Step 3 is repeated with the new static margin, and Step 4 at the new prediction. To save time, the constraints can be ranked by their first-order boundaries (mean-value constraints with $\avg{\varphi_2}>0$ by $\sqrt{m_c/\avg{\varphi_2}}$) and only the lowest few carried to higher order. Step~4 evaluates all of them in any case.

\section{Fourth-order prediction on a multi-machine system: the IEEE 39-bus restoration case}\label{sec:ieee39}

The boundary prediction of Section~\ref{sec:theory} is now applied to an IEEE 39-bus restoration sequence with the facility at bus 29. Its \SxN\ instances differ in restoration stage, mean power, dispatch rule, period, and load waveform. On \SbWithinN\ of the \SbN\ instances that reach an operating limit, the fourth-order prediction is within 0.5\% of direct periodic-orbit computation.

\subsection{Processes added by a multi-machine system}\label{sec:i39phys}

A multi-machine system lacks the special structure of the two-bus island (Section~\ref{sec:twobus}), in which the power of the single unit equals the total load. Four features distinguish its response from that of the two-bus island.
\begin{enumerate}
\item \textbf{Angle differences enter the network equations.} Each unit's electromagnetic power depends on internal voltages and angle differences and no longer equals the total load. The frequency and voltage loops are therefore coupled through the network, and the frequency acquires terms of second and higher order in the swing. Because the exact linearity of the frequency loop in Section~\ref{sec:example} is lost, frequency constraints are expanded order by order as well (Section~\ref{sec:theory}).
\item \textbf{Inter-machine swings.} All units share the facility swing, but at periods of a few seconds or less their electromagnetic powers do not follow the static sharing ratio. The units then swing relative to one another on top of the common frequency change.
\item \textbf{Dynamic voltage swings.} At the load frequency, flux linkages and excitation follow the load only partly. Inter-machine swings also change bus voltages at periods of a few seconds or less. A static power flow, in which the units are ideal voltage sources, contains neither effect (Section~\ref{sec:i39volt}).
\item \textbf{Slow modes.} Several electromechanical and control modes decay at different rates, and the slowest of them determines how many cycles the approach to the periodic orbit takes (Section~\ref{sec:qbridge}).
\end{enumerate}

\subsection{The case and its model}\label{sec:i39model}

The case takes stages S5 to S9 of an IEEE 39-bus restoration sequence, with the facility at bus 29 and two dispatch rules. The stage numbers are those of the full sequence, whose smaller first stages are not used. The stages serve as examples of weak grids, because few units and lines are in service during restoration. Stage S5 has 7 energized buses and 3 units, and in the base instance it carries a facility of 808~MW. Under the rated rule the units share a change of the mean facility power in proportion to rated capacity. The uniform rule makes the largest branch loading as small as possible. Swings are given in multiples of the swing unit $A_{\rm ref}=0.266\,\bar P$, the swing that the measured job would have at the mean power $\bar P$ of the instance. The factor 0.266 is the peak-to-peak range of the folded record divided by its mean (Appendix~\ref{app:i39sup}). The constraints cover bus voltages, unit frequencies, the voltage fluctuation at the connection point, line flows, limiter thresholds, and a nonnegative facility power. The stages, the rules, and the constraints are listed in Appendix~\ref{app:i39sup}.
\begin{itemize}
\item \textbf{Model.} The units are sixth-order GENROU machines, whose magnetic saturation coefficients are zero in the data. They have IEEEX1 excitation with output limits and saturation, TGOV1N governors with valve limits, and IEEEST PSSs. The network is a quasi-steady-state phasor network. The device equations are those of ANDES~\cite{cui2021andes}, whose IEEE 39-bus case also supplies the branch impedances and the unit data, except for the lower valve limits. The upper valve limits of these data are \AuxValveLo\% to \AuxValveHi\% of rated capacity, and Appendix~\ref{app:i39sup} gives them together with the source of the branch ratings. With every upper valve limit above 105\% of rated capacity reduced to 105\%, the valve of unit 38 binds on \VuN\ of the \SbN\ instances that reach an operating limit. Their directly computed boundaries are \VuDropLo\% to \VuDropHi\% lower, and the fourth-order prediction is within \VuErrMax\% of them. The boundaries of the other \VuRest\ instances do not change. Angles are measured from the rotor of one unit, as in Section~\ref{sec:def}. Under the rated rule, the model keeps the polynomial segment of the saturation curve that contains the operating point. Under the uniform rule, it uses a smoothed form of the saturation term instead (Section~\ref{sec:i39sat}). S5 has $n_x=40$ dynamic and $n_y=147$ algebraic variables.
\item \textbf{Load template.} The training record of Section~\ref{sec:aidc} is folded here at the fixed period $T_0=10.509$~s and averaged in 105 phase bins. This period is within 2~ms of the mean iteration length, and the folding hardly flattens the waveform. The template keeps \CurveHarmBase\ harmonics, which reach the 5~Hz range of the model, with $s_+=0.396$ and $s_-=0.604$ (coefficients in Table~\ref{tab:foldtpl}). The harmonics above 2.5~Hz are small, and without them the prediction changes by at most \NyqMax\% on L01 to L17 (Appendix~\ref{app:i39sup}). The two-bus examples use the iteration-aligned template of Section~\ref{sec:aidc} instead, with period $\bar T=\NTbar$~s and \Nmkmax\ harmonics. With this template scaled in time to $T_0$ in place of the folded one, the first-order boundary rises by \TplDiffMin\% to \TplDiffMax\%. This range holds on the \TplDiffN\ instances L01 to L17 of Table~\ref{tab:i39all}, with unit peak-to-peak value and the same swing unit for both templates. On each of these instances the same constraint sets the first-order boundary with either template. If the power readings are running averages over about one second (Section~\ref{sec:aidc}), the record itself understates the faster components of the load. Templates corrected for such averaging change the first-order boundary at the period $T_0$ by $-\AuxSensBLo\%$ to $+\AuxSensBHi\%$ (Appendix~\ref{app:i39sup}).
\end{itemize}

\subsection{One operating point: S5, rated rule, 808 MW}\label{sec:i39one}

The computation of Section~\ref{sec:example} is repeated at this operating point, with $A_{\rm ref}=214.9$~MW. (1) Equilibrium: the units generate 356.1, 290.5, and 798.0~MW with 23.6~MW of losses. Bus 2 at 1.0303~pu has the static margin $m=0.0197$~pu to the upper limit 1.05~pu. (2) At first order, the bus 2 voltage gain is $k=0.0209$~pu per swing unit, which gives $A^{(1)}=m/k=0.943$, or \UnFirstMW~MW. (3) The second-order margin-series prediction is $A^{(2)}=0.9646$, and the fourth-order pointwise prediction is $A^{(4)}_{\rm glob}=0.9668$. (4) The orbit computed directly at $0.95\,A_{\rm ref}$ meets every limit, with a bus 2 margin of $+0.00035$~pu. A Newton--Kantorovich estimate in floating-point arithmetic gives $5\times10^{-7}$ for the distance of a true solution from this orbit. The distance is the larger of two weighted sums of the magnitudes of the Fourier coefficients of the difference, one over the dynamic and one over the algebraic variables. Some constants of this estimate come from samples (remark after Proposition~\ref{prop:point}). The orbit at $0.98\,A_{\rm ref}$ violates the limit, with a margin of $-0.00025$~pu. (5) Continuation with step 0.05 followed by bisection gives the numerical reference boundary $A_{\rm num}=0.9674$, or \UnRefMW~MW, which $A^{(4)}_{\rm glob}$ misses by 0.062\%. Each margin changes sign at most once along the continuation path. Table~\ref{tab:i39line} (Appendix~\ref{app:i39sup}) lists the margin against the swing.

\subsection{Accuracy of the prediction}\label{sec:i39acc}

\paragraph{Instances.} Order four was chosen on \SxFixN\ instances and then applied unchanged to \SxNewN\ further instances. The first \SxFixN\ instances (L01 to L17, T2, T5, and T20 in Table~\ref{tab:i39all}) differ in stage, mean power, dispatch rule, and voltage setpoint, and four periods occur at 808~MW. The \SxNewN\ others form three sets.
\begin{itemize}
\item New periods (\SxPN\ instances): the conditions L01 to L13 and L16, each at one random period. The periods are drawn log-uniformly from 1 to 20~s and are at least 5\% away from 2, 5, 10.509, and 20~s. The measured template is scaled in time as in Section~\ref{sec:i39curve}.
\item New waveforms (\SxSinN\ and \SxPulseN\ instances): the same 14 conditions at $T_0$ with a sinusoid and with a two-level pulse that is high for 70\% of the cycle. Both keep the harmonics up to 5~Hz and have unit peak-to-peak value.
\item New operating points (\SxCN\ instances, O1 to O6), with the measured template at $T_0$. O1 and O2 are S5 at 500 and 700~MW under the rated rule, and O3 and O4 are S5 at these powers under the uniform rule. O5 and O6 are S6 and S7 at 300~MW under the uniform rule.
\end{itemize}
The number in the label of a P, H, or R instance is that of its condition. P06, H06, and R06, for example, are the condition L06 at a new period, with the sinusoid (one harmonic), and with the two-level (rectangular) pulse.
The prediction covers all instantaneous and voltage-fluctuation constraints of the model, with the peak loading of each line taken at one end. Between \CnMin\ and \CnMax\ of them occur per instance, not counting the limit on the facility power, whose margin is linear in the swing. The limits on cycle means are also evaluated on the directly computed orbits. The line peaks at the other end are evaluated on the orbit at the reference boundary (Appendix~\ref{app:i39sup}).

\paragraph{Reference.} Periodic orbits are continued from zero swing in steps of $0.05A_{\rm ref}$, and a root search on the smallest margin gives the reference boundary. Harmonic balance is used for \SxRefHBN\ instances, with \HbN\ time points per period and states band-limited to \HbKe\ harmonics. The series uses the same time grid and the same harmonics at every order. With \KeHigh\ state harmonics in place of \HbKe, the fourth-order prediction changes by less than $\KhMax$ relative on all \KhN\ instances, and the binding limit does not change. The other \SxRefShN\ instances are computed by Newton shooting with the trapezoidal rule. The time steps are close to $T_0/1024$, $T_0/2048$, and $T_0/4096$ (10.3, 5.1, and 2.6~ms), each adjusted so that the period holds a whole number of steps. For these instances the boundary is the Richardson value of the two finest steps, which differs from the finest value by at most $\RiMax$ relative. Two instances were computed both ways, and their references agree within a relative difference of $10^{-9}$. In these tests the discretization errors are far below the errors reported below, which are therefore attributed to the truncation in the swing.

\paragraph{Result.} On all \SxFixN\ instances from which the order was chosen, the fourth-order pointwise prediction $A^{(4)}_{\rm glob}$ is within 0.5\% of the reference (Table~\ref{tab:i39groups}). Of the \AcNewLim\ later instances that reach an operating limit, \AcNewWithin\ are within 0.5\% as well. The median absolute error is \SbErrMed\% over all \SbN\ instances that reach a limit and \AcNewMed\% over these \AcNewLim. Both errors above 0.5\% occur with the two-level pulse at the period $T_0$: the prediction lies \SxErrMax\% above the reference on R08 and \SxErrSecond\% below it on R10. The instant of least margin switches on neither instance. On both, however, the exciter voltage of unit 37 lies within \AuxKneeDist~pu of its saturation knee at the equilibrium and crosses the knee on the orbit at the boundary. When the smoothed saturation of each exciter is replaced by one polynomial, that of its segment at the equilibrium, the errors become $\AuxKneeA\%$ and $\AuxKneeB\%$. Hence the knee causes the two larger errors (Section~\ref{sec:i39sat}).

The first-order boundary errs by up to \SbOrdOneMax\%, with a median of \SbOrdOneMed\%, and the sign of its error follows the type of the binding limit. Where an upper voltage limit binds (\OaUpN\ instances), the first-order boundary is always below the reference, by \OaUpMed\% in the median. Where a lower voltage limit binds (\OaLowN\ instances), it is above the reference on \OaLowAbove, by up to \SbOrdOneAboveMax\%. On these instances a limit taken from the linear response alone would therefore be too large. The largest shortfall is on P11 and the largest excess on H10. Table~\ref{tab:i39orders} gives the errors of the first \SxFixN\ instances by order, and Tables~\ref{tab:i39all} and~\ref{tab:i39new} list all instances with their binding limits.

The second-order terms account for the sign of the error. At the instant of the first-order peak, $\varphi_2$ lowers the binding voltage on all \OaUpN\ instances with an upper limit and on \OaLowTwo\ of the \OaLowN\ with a lower limit. To second order, the boundary of an upper limit then lies above its first-order value, and that of a lower limit below it. On \UnSignAgree\ of the \SxBindVoltN\ voltage-limited instances the first-order error has the sign that $\varphi_2$ at this instant implies. The two exceptions are P03 and R13. A lower limit binds on P03, although an upper limit has the lowest first-order boundary. The least margin of R13 switches to another peak below the boundary, and the error is only $+0.16\%$.

One part of $\varphi_2$ comes from the network alone. On the two-bus island, the high-voltage root $u$ of \eqref{eq:net} is concave in the load power at a given $E'_q$. Since $|V_2|^2=E'_qu-Q_LX$, the voltage magnitude is concave as well. With a constant internal voltage the bus voltage would thus be below its linear approximation at high and at low load. In the full model, however, the internal voltages and the rotor angles move with the load, and the AVRs and PSSs respond to this motion. Their contribution to $\varphi_2$ depends on the phase of this motion, so the sign has to be computed. The cycle mean of the voltage falls on all \SxBindVoltN\ instances. This fall supplies about a quarter of the second-order change in the median, and the part that oscillates within the cycle supplies the rest.

One instance, O1, is reported separately, because an exciter voltage reaches the knee of its saturation curve before any operating limit is reached. The polynomial segment that represents the saturation under the rated rule ends at this knee (Section~\ref{sec:i39sat}), and so does the computation. The swing at which the knee is reached is predicted within \ObErr\%, and the admission boundary of O1 is at least this large. The accuracy figures leave O1 out.

\begin{table}[H]
\centering\small
\caption{Error of the fourth-order pointwise prediction against the reference boundary by set of instances. Check passed: the check of Section~\ref{sec:i39check} finds every limit met at 0.995 times the prediction and a limit violated at 1.005 times. $^\dagger$: without O1, which reaches the end of its saturation segment before any operating limit.}\label{tab:i39groups}
\begin{tabular}{@{}lrrrrr@{}}
\toprule
Set&Instances&Median abs. error (\%)&Largest error (\%)&Within 0.5\%&Check passed\\
\midrule
First 20 instances&20&0.019&0.470&20&20\\
New period&14&0.060&0.271&14&14\\
Sinusoid&14&0.044&0.373&14&14\\
Two-level pulse&14&0.079&1.355&12&12\\
New operating point$^\dagger$&5&0.008&0.015&5&5\\
Total&67&0.033&1.355&65&65\\
\bottomrule
\end{tabular}
\end{table}

At the reference boundary a bus voltage limit binds on \SxBindVoltN\ of the \SbN\ instances. A governor valve limit or command binds on \SxBindGovN, and the limit on the voltage fluctuation at the connection point on \SxBindSwingN. The binding constraint is never a mean-value constraint. On all \SbN\ instances the pointwise prediction identifies the same binding constraint as the reference.

\paragraph{Instances with a switch.} Because the coefficients of Theorem~\ref{thm:margin} follow the peak that is highest at small swing, the margin series can err where the least margin switches to another peak below the boundary. Such a switch occurs on \SxSwitchPulseN\ of the \SxPulseN\ instances with the two-level pulse. With the measured template it occurs on \SxSwitchMeasN\ of the \AcMeasLim\ instances that reach an operating limit, and with the sinusoid on none. The nine instances are listed in Table~\ref{tab:i39switch}. On them the margin-series prediction $A^{(4)}$ of Definition~\ref{def:trunc}, which follows the original peak, errs by up to \NnSerMax\%, whereas the pointwise prediction \eqref{eq:glob} errs by up to \NineErrMax\%. A switch does not need a large swing: on five of the nine instances the boundary swing is only 15\% to 35\% of the mean power.

\begin{figure}[!htbp]
\centering
\includegraphics{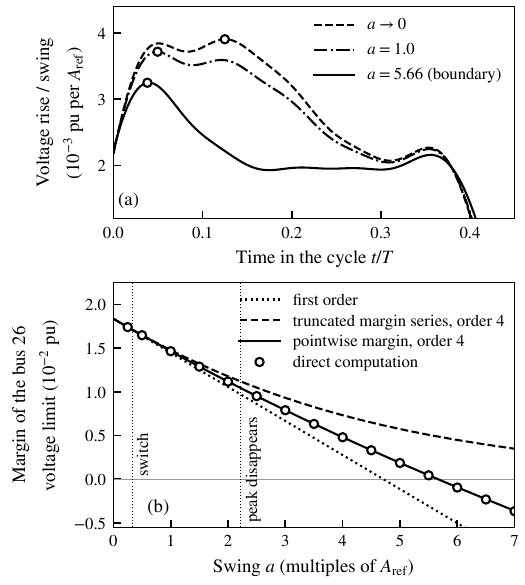}
\caption{At a swing of $\SwAsw\,A_{\rm ref}$ the least margin of the bus 26 voltage limit switches from the peak at $t/T=\SwPeakLate$ to the peak at \SwPeakEarly. The peak at $t/T=\SwPeakLate$ then disappears at $\SwFold\,A_{\rm ref}$: it is present at swing 1.0 and absent at the boundary in (a). The fourth-order pointwise margin stays within $\SwGlobDiff\times10^{-5}$~pu of all \SwDirectN\ direct computations, whereas the truncated margin series stays positive over the range shown. S5 at \SwPbarMW~MW, uniform rule, measured template, period \SwT~s, swings in multiples of $A_{\rm ref}$. (a) Rise of the bus 26 voltage divided by the swing: first-order response (dashed) and directly computed periodic orbits at swing 1.0 (dash-dotted) and at the boundary (solid). Circles: instant of least margin. (b) Margin of the upper voltage limit against the swing: first order (dotted), margin series truncated at fourth order (dashed), fourth-order pointwise margin (solid), and direct computation (circles). Vertical lines: the switch and the disappearance of the later peak.}\label{fig:switch}
\end{figure}

\paragraph{One instance with a switch.} Figure~\ref{fig:switch} follows one of the nine instances through the switch and compares the predictions. It is the only one of them in which the original peak also disappears below the boundary. The instance is stage S5 at \SwPbarMW~MW under the uniform rule, with the measured template at a period of \SwT~s. The upper voltage limit of bus 26 binds. Panel (a) plots the rise of this voltage above its zero-swing value, divided by the swing, over the part of the cycle that holds its largest peaks. In the first-order response the two highest peaks occur at $t/T=\SwPeakEarly$ and \SwPeakLate. They differ in height by \SwPeakDiff\%, and the later one is the higher. As the swing grows, the rise per unit swing decreases at both peaks, but faster at the later one, because the second-order term $\varphi_2$ is \SwSecondRatio\ times as large there. This term is larger mainly because of the rotor angle between units 38 and 30. The first-order deviation of this angle is \AuxAngLate~degrees per $A_{\rm ref}$ at the later peak and \AuxAngEarly~degrees at the earlier one, and the network voltage falls with the square of this deviation. Between the two peaks $\varphi_2$ differs by $-\RaDiff\times10^{-3}$~pu per $A_{\rm ref}^2$ (later minus earlier). When only the rotor angles are displaced by their first-order deviations, the network equations give $-\RaAngle\times10^{-3}$ of this difference, or \RaShare\%. The rest is due to the other first-order deviations and to the second-order motion of the states. At a swing of $\SwAsw\,A_{\rm ref}$ the instant of least margin switches to the earlier peak. The reference boundary is far above this swing, at $\SwAnum\,A_{\rm ref}$, where the instant is at $t/T=\SwBndInstant$ and the load power moves between about \SwLoadLo\% and \SwLoadHi\% of its mean. Since the load power reaches zero at a swing of $\SwZeroPow\,A_{\rm ref}$, panel (b) serves beyond this swing only to compare the predictions.

The margin series fails here because it keeps following the later peak after the switch and because this peak then disappears. After the switch the voltage at the later peak is below the cycle maximum. In panel (a) the later peak is still present at swing 1.0 (dash-dotted) but absent at the boundary (solid). The direct computations place its merger with an adjacent minimum at $\SwFold\,A_{\rm ref}$. Let $\chi$ be the rise of the voltage divided by the swing, in pu per $A_{\rm ref}$, and $\theta=t/T$. At the merger $\chi_\theta$ and $\chi_{\theta\theta}$ vanish, but $\chi_{\theta a}=\MgTa$ and $\chi_{\theta\theta\theta}=\MgTtt$ do not and have the same sign. Hence these computed derivatives meet the nondegeneracy conditions of Proposition~\ref{prop:fold}. Item (1) of the proposition, applied to both roots of its proof, gives $8\chi_{\theta a}/\chi_{\theta\theta\theta}=\MgSlope$ for the squared distance of the two stationary instants per unit of $a_{\rm mg}-a$. On the orbits computed at swings 2\% to 0.25\% below the merger, this ratio is \MgSlopeLo\ to \MgSlopeHi. The series that follows this peak therefore converges at most up to $\SwFold\,A_{\rm ref}$, which is $\SwFoldShare$ of the boundary swing. Beyond this swing its fourth-order truncation follows no peak of the voltage. Panel (b) plots the margin of the limit against the swing. The first-order margin reaches zero at $\SwAone\,A_{\rm ref}$, which is \SwErrOne\% below the reference. After the switch, the fourth-order truncation of the margin series (dashed) lies above the directly computed margin (circles) and stays positive up to $\SwSingleOwn\,A_{\rm ref}$, about twice the reference boundary. The margin-series prediction $A^{(4)}$ of the instance is thus set by another constraint, the nonnegative facility power, at $\NnZeroPow\,A_{\rm ref}$, which is \NnSerMax\% above the reference. The lower valve limit of unit 30 follows at $\SwAsingle\,A_{\rm ref}$.

The pointwise margin, in contrast, switches to the earlier peak at $\SwAsw\,A_{\rm ref}$. It is evaluated beyond the merger, because the boundary is about 2.5 times the swing at which the later peak disappears. At the boundary the first six terms of the expansion at the instant of least margin are $\SwTermOne$, $\SwTermTwo$, $\SwTermThree$, $\SwTermFour$, $\SwTermFive$, and $\SwTermSix$ (in $10^{-3}$~pu). Each is at most one third of the preceding one in magnitude, and the last two are the first terms that the fourth-order prediction omits. From order eight on the terms grow again because of the smoothed saturation (Section~\ref{sec:i39sat}), whereas they keep falling with one polynomial per exciter. The pointwise margin stays within $\SwGlobDiff\times10^{-5}$~pu of the \SwDirectN\ direct periodic-orbit computations of the figure, and the predicted boundary is \SwErrGlob\% above the reference.

\begin{table}[H]
\centering\footnotesize
\caption{The \SxSwitchN\ instances in which the least margin switches to another peak of the response below the boundary. $a_{\rm sw}$: swing of the switch on directly computed orbits. Errors relative to $A_{\rm num}$: first-order boundary $A^{(1)}$, margin-series prediction $A^{(4)}$, and pointwise prediction $A^{(4)}_{\rm glob}$. Labels as in Tables~\ref{tab:i39all} and~\ref{tab:i39new}.}\label{tab:i39switch}
\setlength{\tabcolsep}{4pt}
\begin{tabular}{@{}lrllrrrrr@{}}
\toprule
&&&&&&\multicolumn{3}{c}{Error (\%)}\\
\cmidrule(l){7-9}
Instance&$T$ (s)&Waveform&Limit&$A_{\rm num}/A_{\rm ref}$&$a_{\rm sw}/A_{\rm num}$ (\%)&$A^{(1)}$&$A^{(4)}$&$A^{(4)}_{\rm glob}$\\
\midrule
T20&20.000&measured&V2 upper&0.8897&96&$-9.38$&$+0.38$&$-0.047$\\
P06&2.684&measured&V26 upper&5.6571&6&$-16.75$&$+11.42$&$+0.085$\\
P11&1.334&measured&V26 upper&3.4057&88&$-18.60$&$+3.04$&$+0.025$\\
O4&10.509&measured&V26 upper&1.1865&63&$-5.91$&$+0.26$&$-0.008$\\
O5&10.509&measured&V29 upper&2.9518&85&$-4.84$&$+0.03$&$-0.010$\\
R16&10.509&pulse&V36 upper&2.3127&78&$-9.43$&$+0.92$&$+0.030$\\
R09&10.509&pulse&V2 upper&0.5792&27&$-10.80$&$-0.09$&$-0.261$\\
R13&10.509&pulse&V23 lower&1.3099&60&$+0.16$&$+0.33$&$-0.001$\\
R07&10.509&pulse&V2 upper&1.0293&35&$-14.37$&$+4.02$&$-0.180$\\
\bottomrule
\end{tabular}
\end{table}

\begin{table}[H]
\centering\small
\caption{Error of each margin-series prediction $A^{(n)}$ (minimum over the constraints) relative to the reference, on the first \SxFixN\ instances. The first-order boundary of the constraint that binds at the reference errs by at most \IeOrdOneBind\% (median \IeOrdOneBindMed\%). In L09, L14, and T5 the constraint that binds at first order is not the one that binds at the reference.}\label{tab:i39orders}
\begin{tabular}{@{}lrrrrr@{}}
\toprule
&1st order&2nd order&3rd order&4th order&4th order, pointwise\\
\midrule
Maximum (\%)&16.89&8.25&1.41&0.63&0.47\\
Median (\%)&6.040&1.006&0.189&0.035&0.019\\
\bottomrule
\end{tabular}
\end{table}

\begin{table}[H]
\centering\footnotesize
\caption{The first \SxFixN\ instances: truncated boundaries and reference $A_{\rm num}$ in multiples of $A_{\rm ref}$, and error of $A^{(4)}_{\rm glob}$ in \% of $A_{\rm num}$, positive above it. $A^{(2)}$ and $A^{(3)}$: margin-series predictions. $^\ast$: the instant of least margin switches below the boundary.}\label{tab:i39all}
\setlength{\tabcolsep}{4pt}
\begin{tabularx}{\textwidth}{@{}lL R{34mm}rrrrr@{}}
\toprule
Label&Instance&Binding constraint&$A^{(2)}$&$A^{(3)}$&$A^{(4)}_{\rm glob}$&$A_{\rm num}$&Error\\
\midrule
L01&S5 300 MW rated&unit 37 valve lower limit&0.2860&0.2860&0.2860&0.2860&0.000\\
L02&S5 808 MW rated&bus 2 upper limit&0.9646&0.9692&0.9668&0.9674&$-0.062$\\
L03&S5 950 MW rated&bus 2 upper limit&0.8414&0.7827&0.7967&0.7939&$+0.358$\\
L04&S5 1020 MW rated&bus 26 lower limit&0.4223&0.4185&0.4177&0.4177&$+0.019$\\
L05&S5 250 MW rated, unit 37 at base load&unit 37 command&1.6089&1.6089&1.6089&1.6089&0.000\\
L06&S5 300 MW uniform&bus 26 upper limit&1.9300&1.9231&1.9236&1.9235&$+0.002$\\
L07&S5 808 MW uniform&bus 29 upper limit&1.1189&1.0726&1.0843&1.0822&$+0.193$\\
L08&S5 950 MW uniform&bus 26 lower limit&0.4325&0.4298&0.4307&0.4286&$+0.470$\\
L09&S5 950 MW uniform, unit 38 at base load&connection-point voltage fluctuation&0.6587&0.6392&0.6423&0.6422&$+0.015$\\
L10&S5 1020 MW uniform, unit 38 at base load&bus 26 lower limit&0.3968&0.3915&0.3892&0.3890&$+0.064$\\
L11&S5 400 MW uniform&bus 26 upper limit&1.5737&1.5681&1.5684&1.5683&$+0.002$\\
L12&S6 400 MW uniform&bus 29 upper limit&2.2268&2.1731&2.1859&2.1852&$+0.030$\\
L13&S7 400 MW uniform&bus 23 lower limit&1.0700&1.0680&1.0676&1.0676&$+0.001$\\
L14&S8 400 MW uniform&bus 21 lower limit&2.6387&2.6166&2.6072&2.6077&$-0.020$\\
L15&S9 400 MW uniform&bus 19 upper limit&0.2822&0.2822&0.2822&0.2822&0.000\\
L16&S7 400 MW uniform, unit 36 at 1.02 pu&bus 16 lower limit&1.8724&1.8632&1.8607&1.8605&$+0.009$\\
L17&S9 400 MW uniform, units 33 and 34 at 0.98 pu&bus 20 lower limit&1.1440&1.1417&1.1415&1.1415&$+0.001$\\
T2&S5 808 MW rated, $T=2$ s&bus 2 upper limit&1.6572&1.5489&1.5595&1.5614&$-0.122$\\
T5&S5 808 MW rated, $T=5$ s&bus 29 upper limit&1.8958&1.7312&1.7587&1.7513&$+0.420$\\
T20$^\ast$&S5 808 MW rated, $T=20$ s&bus 2 upper limit&0.9117&0.8885&0.8893&0.8897&$-0.047$\\
\bottomrule
\end{tabularx}
\end{table}

\begin{table}[!htbp]
\centering\footnotesize
\caption{The \SxNewN\ other instances. P: new period. H: sinusoid at $T_0$. R: two-level pulse at $T_0$, high for 70\% of the cycle. O: new operating point. The number after P, H, or R is that of the condition. Boundaries in multiples of $A_{\rm ref}$. Reference by harmonic balance (HB) or by Newton shooting with step refinement (S). Error of $A^{(4)}_{\rm glob}$ in \% of the reference, positive above it. $^\ast$: the instant of least margin switches below the boundary. V2 upper: upper voltage limit of bus 2. Valve 37: valve limit of unit 37. Command 37: limit of the governor command of unit 37. Check: outcome of the check of Section~\ref{sec:i39check}, yes if the lower orbit meets every limit and the upper orbit violates one. For O1, yes means that the upper orbit reaches the end of the saturation segment.}\label{tab:i39new}
\setlength{\tabcolsep}{3pt}
\begin{tabular}{@{}llllrrlrl@{}}
\toprule
Instance & Waveform & Binding constraint & $T$ (s) & $A^{(4)}_{\rm glob}$ & Reference & & Error & Check \\
\midrule
O1&measured&exciter 30 knee&10.509&1.1088&1.1087&S&$+0.005$&yes\\
O2&measured&V2 upper&10.509&1.0866&1.0868&S&$-0.015$&yes\\
O3&measured&V26 upper&10.509&1.3713&1.3714&HB&$-0.002$&yes\\
O4$^\ast$&measured&V26 upper&10.509&1.1864&1.1865&S&$-0.008$&yes\\
O5$^\ast$&measured&V29 upper&10.509&2.9515&2.9518&S&$-0.010$&yes\\
O6&measured&V23 lower&10.509&1.6425&1.6424&S&$+0.002$&yes\\
P01&measured&valve 37 lower&13.737&0.2770&0.2770&S&$+0.000$&yes\\
P02&measured&V2 upper&1.348&1.3501&1.3487&S&$+0.102$&yes\\
P03&measured&V26 lower&2.801&0.8350&0.8343&S&$+0.081$&yes\\
P04&measured&V26 lower&14.190&0.4088&0.4086&S&$+0.033$&yes\\
P05&measured&command 37&1.441&3.1740&3.1739&S&$+0.001$&yes\\
P06$^\ast$&measured&V26 upper&2.684&5.6620&5.6571&S&$+0.085$&yes\\
P07&measured&V26 upper&2.613&1.5540&1.5498&S&$+0.271$&yes\\
P08&measured&V26 lower&7.019&0.4586&0.4577&S&$+0.203$&yes\\
P09&measured&V26 lower&1.468&0.8584&0.8573&S&$+0.125$&yes\\
P10&measured&V26 lower&2.546&0.5338&0.5340&S&$-0.040$&yes\\
P11$^\ast$&measured&V26 upper&1.334&3.4065&3.4057&S&$+0.025$&yes\\
P12&measured&V29 upper&3.320&3.6560&3.6525&S&$+0.095$&yes\\
P13&measured&V24 lower&1.168&1.9848&1.9846&S&$+0.013$&yes\\
P16&measured&V16 lower&3.333&3.4741&3.4727&S&$+0.039$&yes\\
R01&pulse&valve 37 lower&10.509&0.2736&0.2736&S&$+0.000$&yes\\
R02&pulse&V2 upper&10.509&0.8665&0.8675&S&$-0.118$&yes\\
R03&pulse&V2 upper&10.509&0.6816&0.6800&S&$+0.238$&yes\\
R04&pulse&V26 lower&10.509&0.4567&0.4570&S&$-0.066$&yes\\
R05&pulse&command 37&10.509&1.8689&1.8689&S&$+0.000$&yes\\
R06&pulse&V26 upper&10.509&1.7338&1.7338&S&$+0.004$&yes\\
R07$^\ast$&pulse&V2 upper&10.509&1.0275&1.0293&S&$-0.180$&yes\\
R08&pulse&V26 lower&10.509&0.4840&0.4775&S&$+1.355$&no\\
R09$^\ast$&pulse&V2 upper&10.509&0.5776&0.5792&S&$-0.261$&yes\\
R10&pulse&V26 lower&10.509&0.4820&0.4871&S&$-1.051$&no\\
R11&pulse&V26 upper&10.509&1.4091&1.4090&S&$+0.006$&yes\\
R12&pulse&V2 upper&10.509&2.0899&2.0918&S&$-0.092$&yes\\
R13$^\ast$&pulse&V23 lower&10.509&1.3099&1.3099&S&$-0.001$&yes\\
R16$^\ast$&pulse&V36 upper&10.509&2.3134&2.3127&S&$+0.030$&yes\\
H01&sinusoid&valve 37 lower&10.509&0.3831&0.3831&S&$+0.000$&yes\\
H02&sinusoid&V2 upper&10.509&1.0270&1.0269&HB&$+0.009$&yes\\
H03&sinusoid&V26 lower&10.509&0.7555&0.7545&S&$+0.134$&yes\\
H04&sinusoid&V26 lower&10.509&0.4491&0.4489&S&$+0.052$&yes\\
H05&sinusoid&command 37&10.509&1.6337&1.6337&S&$+0.000$&yes\\
H06&sinusoid&V26 upper&10.509&2.0551&2.0549&S&$+0.005$&yes\\
H07&sinusoid&V2 upper&10.509&1.1958&1.1947&HB&$+0.091$&yes\\
H08&sinusoid&V26 lower&10.509&0.4689&0.4684&S&$+0.121$&yes\\
H09&sinusoid&V26 lower&10.509&0.6335&0.6312&HB&$+0.373$&yes\\
H10&sinusoid&V26 lower&10.509&0.3512&0.3507&S&$+0.155$&yes\\
H11&sinusoid&V26 upper&10.509&1.6602&1.6601&HB&$+0.007$&yes\\
H12&sinusoid&V27 lower&10.509&2.0221&2.0210&S&$+0.056$&yes\\
H13&sinusoid&V23 lower&10.509&1.0694&1.0693&S&$+0.006$&yes\\
H16&sinusoid&V16 lower&10.509&1.7832&1.7825&S&$+0.036$&yes\\
\bottomrule
\end{tabular}
\end{table}

\subsection{Check by two direct computations, and stability}\label{sec:i39check}

Step~4 of Algorithm~1 computes the periodic orbits at $0.995$ and $1.005$ times the prediction directly. Each is a Newton shooting computation with the trapezoidal rule at a time step close to $T_0/\HbN$ (10.3~ms), started from the truncated expansion of the orbit at its swing. Every operating limit of the model is evaluated on both orbits. These limits are the instantaneous constraints, the voltage fluctuation at the connection point, the thermal limits of the lines, and the limits on the mean output of the units. Proposition~\ref{prop:point} also requires a continuous stable family from zero swing. The reference continuation computes orbits from zero swing in steps of $0.05A_{\rm ref}$, and all of them are stable. Every limit is also met at 0.25, 0.5, and 0.75 times the reference boundary (Appendix~\ref{app:i39sup}). The Floquet multipliers of each orbit are obtained in the same computation, as the eigenvalues of its monodromy matrix.
\begin{itemize}
\item The check is passed on \SbChkBrN\ of the \SbN\ instances that reach an operating limit, and the reference boundary lies between the two swings on each of them. The upper orbit of O1 leaves the saturation segment and the lower one does not.
\item The check is not passed on the other two instances, those with errors above 0.5\%. Both orbits violate a limit on R08, and neither does on R10. For these two instances the boundary is taken from the continuation from zero swing, which also gave the reference of Table~\ref{tab:i39new} (Section~\ref{sec:i39acc}).
\item No Floquet multiplier exceeds \SxPathFloqMax\ in modulus, either on the check orbits or along the reference continuations. The largest modulus belongs to the shortest period, \SxChkFloqT~s, because the same decay rate corresponds to a larger modulus at a shorter period. The computed orbits are thus stable up to the reported boundary swing on all \SxN\ instances.
\item The mean-value limits do not bind. The second-order boundary of every thermal limit is at least \AmMeanMin\ times the reference boundary, and that of every limit on a mean unit output at least \AmUnitMin\ times. Appendix~\ref{app:i39sup} gives the margins of these limits and the values of $\det g_y$ along the orbits.
\end{itemize}

ANDES time-domain simulation reproduces the numerical periodic solutions on five cases, two with the rated and three with the uniform rule (Table~\ref{tab:i39andes}, Appendix~\ref{app:i39sup}). The simulation starts from the equilibrium, and its last cycle differs from the numerical periodic solution by at most $5\times10^{-4}$ relative. Table~\ref{tab:i39floq} lists the Floquet multipliers at four points at the measured period. At each point the largest modulus is close to $e^{\lambda T}$ of the slowest mode at the equilibrium, 0.1131 at 808~MW, and by \eqref{eq:q} it grows as the period shortens.

\begin{table}[H]
\centering\small
\caption{Floquet multipliers of the numerical periodic solutions of S5 under the rated rule at the measured period}\label{tab:i39floq}
\begin{tabular}{@{}lrr@{}}
\toprule
Point&Modulus of the largest multiplier&$e^{\lambda T}$ at the equilibrium\\
\midrule
808 MW, $0.5\,A_{\rm ref}$&0.1128&0.1131\\
808 MW, $1.0\,A_{\rm ref}$ (boundary 0.9674)&0.1118&0.1131\\
950 MW, $0.78\,A_{\rm ref}$ (boundary 0.7939)&0.1028&0.1041\\
1020 MW, $0.35\,A_{\rm ref}$ (boundary 0.4177)&0.0965&0.0968\\
\bottomrule
\end{tabular}
\end{table}

\subsection{Exciter saturation and the radius of convergence}\label{sec:i39sat}

The nearest singularity in the complex swing determines the radius of convergence, both of the margin series (Proposition~\ref{prop:trunc}~(2)) and of the pointwise expansion. In this model the exciter saturation can bring such a singularity close to the real axis. The saturation term of the standard exciter model is $B\max(v_p-v_{\rm k},0)^2$, with exciter voltage $v_p$, knee $v_{\rm k}$, and saturation coefficient $B$. It is not analytic at the knee, a consequence of the quadratic fit to the magnetization curve. The model represents the term in two forms. Under the rated rule an operating limit is reached before any exciter voltage comes to its knee, except on O1. Therefore, the model keeps the polynomial segment on which each exciter operates. This segment has no singularity and is valid until an exciter voltage reaches its knee. Under the uniform rule, in contrast, a knee is crossed below the boundary on \KnCrossN\ of the \SmN\ instances. For this rule the model uses the smoothed form $B\,\sigma(v_p-v_{\rm k})^2$ with $\sigma(x)=\ln(1+e^{\gamma x})/\gamma$ and $\gamma=\SatKappa$. The smoothed form is analytic for real voltages, as Assumption~\ref{asm:smooth} requires, but it has complex singularities at $v_p=v_{\rm k}\pm j\pi/\gamma$, which lie \SatKneeDist~pu from the knee. When an exciter voltage swings toward its knee, a complex swing close to the real axis can bring this voltage to such a singularity. The radius of convergence is then reduced, although the real orbit stays smooth. If this radius falls below the boundary swing, the terms of the series are unbounded at this swing.

Both errors above 0.5\% (R08 and R10) occur with the smoothed form. On the \SbSegN\ instances that reach an operating limit with the polynomial segment, the fourth-order error is at most \SbSegErrMax\%. We computed the series to order ten on \OrdN\ instances, of which \OrdSmN\ use the smoothed form. At the boundary swing, the series terms of \StGrow\ of these \StAll\ first decrease and then more than double by order ten. With the polynomial segment in place of the smoothed form, such growth occurs on none of the \StAll. The largest error of the prediction on the \OrdSmN\ falls to \OrdMaxFour\% at order four and lies between \OrdMaxLow\% and \OrdMaxHigh\% at orders five to ten. For the other \OrdPolyN, which use the polynomial segment, it falls with every order, from \OrdPolyFour\% at order four to \OrdPolyTen\% at order ten. Both patterns also appear among the \SxFixN\ instances from which the order was chosen (12 with the smoothed form, eight with the segment). The order was therefore kept at four on all instances, although the median absolute error over the \OrdN\ falls further, from \OrdMedFour\% at order four to \OrdMedTen\% at order ten.

\paragraph{Smoothing parameter.} All \SmN\ instances that use the smoothed form were recomputed with $\gamma=50$, 200, and 400 and with the original piecewise term (Table~\ref{tab:i39smooth}). The boundary itself hardly depends on $\gamma$. With $\gamma=\SatKappa$ it differs by at most \SmDirInf\% from the boundary with the original term, and with $\gamma=50$ by at most \SmDirA\% from that with $\gamma=\SatKappa$. The prediction is more sensitive, because the singularities at $v_{\rm k}\pm j\pi/\gamma$ move toward the real axis as $\gamma$ grows. The prediction is within 0.5\% on \SmWithinA\ of the \SmN\ instances with $\gamma=50$ and on \SmWithinD\ with $\gamma=400$. Its largest error is \SmErrA\% with $\gamma=50$ and \SmErrD\% with $\gamma=400$, both on R10. The value $\gamma=\SatKappa$ is a compromise between this error and the distance to the original term. The two direct computations of Step~4 need only continuously differentiable equations (Proposition~\ref{prop:point}) and can therefore use the original term.

\begin{table}[H]
\centering\small
\caption{Influence of the smoothing parameter $\gamma$ of the exciter saturation on the \SmN\ instances with the smoothed form. Change of the boundary: directly computed boundary (Newton shooting) relative to that at $\gamma=100$. Error of the prediction: fourth-order pointwise prediction relative to the direct boundary of the same model. Medians are of absolute values.}\label{tab:i39smooth}
\begin{tabular}{@{}lrrrrrr@{}}
\toprule
&&\multicolumn{2}{c}{Change of the boundary (\%)}&\multicolumn{3}{c}{Error of the prediction}\\
\cmidrule(lr){3-4}\cmidrule(l){5-7}
Saturation term&$\pi/\gamma$ (pu)&Median&Largest&Median (\%)&Largest (\%)&Within 0.5\%\\
\midrule
$\gamma=50$&0.063&$0.0025$&$-0.044$&0.04&$-0.6$&42 of 43\\
$\gamma=100$&0.031&--&--&0.04&$+1.4$&41 of 43\\
$\gamma=200$&0.016&$0.0004$&$+0.006$&0.05&$-3.3$&40 of 43\\
$\gamma=400$&0.008&$0.0004$&$+0.007$&0.04&$-11.2$&38 of 43\\
original&0&$0.0004$&$+0.007$&--&--&--\\
\bottomrule
\end{tabular}
\end{table}

\subsection{Voltage swing: static sensitivity versus dynamic model}\label{sec:i39volt}

A static power flow holds the terminal voltages of the units constant and shares a change of the load among them according to the governor droops. On the three buses of Table~\ref{tab:i39volt} it underestimates the voltage swing by a factor of \SgLo\ to \SgHi\ at the measured period. The dynamic gain comes from the first-order equation $(jk\Omega M-J_{\rm eq})\hat z_{1,k}=b\hat s_k$ (Section~\ref{sec:theory}).

\begin{table}[H]
\centering\small
\caption{S5, rated rule, 808~MW: peak voltage rise (pu) at a swing of $1.0\,A_{\rm ref}$, to first order}\label{tab:i39volt}
\begin{tabular}{@{}lrrr@{}}
\toprule
Bus&Static power flow&Full dynamic model&Ratio\\
\midrule
2&0.0017&0.0209&13\\
29&0.0061&0.0409&7\\
26&0.0104&0.0351&3\\
\bottomrule
\end{tabular}
\end{table}
The dynamic gain is larger because the terminal voltages of the units move, whereas the static power flow holds them constant. With the internal voltage $E'$ behind the transient reactance held fixed, the gain at bus 2 is already \SgFlux, nine times the static value. The response of the flux linkages and the excitation raises it to \SgFull. Section~\ref{sec:fdim} separates the direct path from the path through the PSSs.

\subsection{Computation time}\label{sec:i39cost}

After the power flow, the series needs only linear solves at the equilibrium, with one factorization per harmonic. Every model variable is carried as a truncated power series in the swing with coefficients on the time grid, on which the forcing term of each order is formed. A direct method, in contrast, solves one nonlinear periodic-orbit problem at every trial swing. The direct method compared here is Newton shooting on a guided path. It computes the first-order boundary and solves the orbits at 0.5 and 1 times this value. It then steps on until a margin turns negative and narrows the interval of the boundary until its width is at most 0.5\%. For comparison, the two checks of Step~4 span an interval of 1\%. In a comparison of four direct methods on the first \TqN\ instances, Newton shooting on a guided path was the fastest on \TmFastShoot. Each run is one process with single-threaded linear algebra, and the time of model building is excluded. In these timed runs the prediction expands the three constraints with the smallest first-order boundaries, and on L04, L08, and L10 also the peak limit of line 25--26. The fourth-order prediction from all constraints (Section~\ref{sec:i39acc}) is the same on every instance. With all constraints expanded (last two columns of Table~\ref{tab:i39time}), the series and its two checks are faster than the direct method on \TfFasterN\ of the \TqN\ instances. Over all \TqN, the ratio of the direct time to the time of the series and its checks has a median of \TfMed\ (\TfMin\ to \TfMax).

With three or four constraints expanded, the series takes a median of \TqTS~s, and its two check computations take \TqTC~s (Table~\ref{tab:i39time}). Newton shooting takes a median of \TqTD~s for the boundary. In these runs the series with its two checks is faster on all \TqN\ instances, by a median factor of \TqMed\ and by \TqMin\ to \TqMax\ over the instances. The series alone is faster than the direct method by a median factor of \TqSeriesFactor. Evaluating every limit on the two check orbits, as Step~4 requires, adds at most \CkEvalMax~s per instance to the times of the table.

\begin{table}[H]
\centering\small
\caption{Computation time in seconds on the first \TqN\ instances. Series: fourth-order prediction with three or four constraints expanded. Checks: the two Newton shooting computations of Step~4. Direct: boundary by Newton shooting on a guided path. Ratio: direct time over the sum of the first two. Series (all) and Ratio (all): the same with all constraints of the prediction expanded. All times are from one run, with one process at a time.}\label{tab:i39time}
\begin{tabular}{@{}lrrrrrr@{}}
\toprule
Instance & Series & Checks & Direct & Ratio & Series (all) & Ratio (all) \\
\midrule
L01&1.51&4.08&8.76&1.57&6.27&0.85\\
L02&1.23&4.37&15.93&2.84&6.26&1.50\\
L03&1.25&4.44&17.18&3.02&5.71&1.69\\
L04&2.19&4.39&15.81&2.40&6.62&1.44\\
L05&1.21&4.52&11.76&2.05&6.19&1.10\\
L06&1.16&4.46&15.63&2.78&6.05&1.49\\
L07&1.19&6.69&18.97&2.41&6.21&1.47\\
L08&2.63&6.67&16.30&1.75&5.51&1.34\\
L09&1.21&7.13&18.17&2.18&4.99&1.50\\
L10&2.85&7.11&18.13&1.82&5.25&1.47\\
L11&1.22&4.46&15.89&2.80&5.98&1.52\\
L12&1.53&7.19&16.97&1.94&7.57&1.15\\
L13&2.01&8.62&24.21&2.28&14.45&1.05\\
L14&3.49&22.02&41.49&1.63&20.28&0.98\\
L15&8.12&27.36&72.49&2.04&45.71&0.99\\
L16&2.00&9.24&29.13&2.59&15.00&1.20\\
L17&7.09&24.75&76.25&2.39&37.30&1.23\\
T2&1.24&0.98&4.62&2.08&6.68&0.60\\
T5&1.44&3.63&11.09&2.19&5.72&1.19\\
T20&1.39&9.47&24.33&2.24&7.07&1.47\\
\bottomrule
\end{tabular}
\end{table}

A change of limits shifts each margin by a constant along the whole family (Definition~\ref{def:margin}), so the series repeats only the root search on the stored coefficients. For five changes of all limits on L02 and L06 this took at most \LimTS~s per instance. A direct search by harmonic balance, which kept its earlier orbits, needed \LimSolvesMin\ to \LimSolvesMax\ new periodic-orbit computations per instance. The boundaries found by the series and by the direct search agree within \LimAgree\%.

\subsection{Amplitude-frequency limit curve}\label{sec:i39curve}

\begin{figure}[H]
\centering
\includegraphics[width=0.55\textwidth]{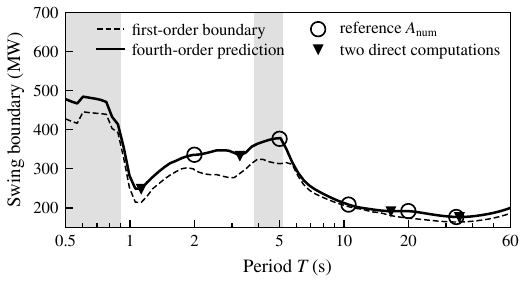}
\caption{The predicted boundary of S5 at \CurvePbarMW~MW under the rated rule is lowest near 34~s, with \CurveAminMW~MW. Solid line: fourth-order pointwise prediction $A^{(4)}_{\rm glob}$ in MW peak-to-peak. Thin dashed: first-order boundary $A^{(1)}$. Circles: numerical reference boundaries $A_{\rm num}$. Triangles: four periods at which the check of Section~\ref{sec:i39check} is passed. Gray bands: sampled periods at which the bus 29 voltage upper limit binds. Elsewhere the bus 2 voltage upper limit binds.}\label{fig:curve}
\end{figure}

Figure~\ref{fig:curve} plots the boundary of one operating condition against the period: S5 at \CurvePbarMW~MW under the rated rule, the condition of L02, with $A_{\rm ref}=\CurveArefMW$~MW. The \CurveN\ periods are 60 points equally spaced in $\log T$ from \CurveTmin\ to 20~s, 18 further ones up to \CurveTmax~s, and the periods 2, 5, and 10.509~s of Table~\ref{tab:i39all}. At each period the template is the measured template of Section~\ref{sec:i39model} scaled in time, with its harmonics up to 5~Hz, and renormalized to a peak-to-peak value of 1. The curve is thus a parameter study with the measured waveform as template. At periods of \StTtop~s and above the template keeps \CurveHarmBase\ harmonics, and below fewer, down to \CurveHarmMin\ at \CurveTmin~s. Below \StTtop~s the template gains one harmonic at each period that is a multiple of 0.2~s, and the curve has a step there. With growing period the prediction steps by $+\StUp\%$ at 0.6~s and by $-\StDown\%$ at 0.8~s, whereas every step from 1 to 5~s is below 1\%. The prediction covers all \CvConsN\ instantaneous and voltage-fluctuation constraints of this condition.

Over the \CurveN\ sampled periods the predicted boundary is lowest at \CurveAminT~s, with \CurveAminMW~MW. From \CurveTenLo\ to \CurveTenHi~s the prediction stays within 10\% of its minimum, whose location is known only to the spacing of the samples. In the linear response this minimum comes from the PSSs and the load waveform (Section~\ref{sec:fdim}). A local minimum of \CurveDipMW~MW at \CurveDipT~s is close to the notch that the electromechanical mode at 0.957~Hz causes in the first-order boundary. At sampled periods from \CurveTmin\ to \CurveBindLowHi~s and from \CurveBindMidLo\ to \CurveBindMidHi~s the upper voltage limit of bus 29 binds, and that of bus 2 at all others. The first-order boundary is below the prediction at every sampled period.

At the measured period the boundary is \CurveBaseMW~MW, which is 18\% above the minimum. A job with the recorded ratio of swing to mean power would swing by \CurveArefMW~MW here, more than the rated rule admits. Under the uniform rule and with the average cycle as recorded, however, the boundary is \UnUniformMW~MW (L07), and the same job is admissible. Computed directly with the corrected templates of Appendix~\ref{app:i39sup}, for averaging windows of 0.77 to 1.01~s, this boundary is \CwLo\ to $\CwHi\,A_{\rm ref}$ (\CwLoMW\ to \CwHiMW~MW of recorded swing). With the first correction the job is admissible at a window of \CwWinA~s and inadmissible at 0.90~s, the next window computed. With the second it is admissible at \CwWinB~s and inadmissible at 1.01~s. Under the rated rule the boundary of L02 is \CwRLo\ to $\CwRHi\,A_{\rm ref}$ with these corrections, and the job remains inadmissible. The record covers only the CPUs and GPUs. Other loads of the facility that do not swing with the iterations add to its mean power only. If they exceed \CwShare\% of the mean facility power, the swing of the job as recorded is below the boundary of L02. Whether the job is admissible also depends on the load model. Under the rated rule with the other loads at constant impedance instead of constant power, the first-order boundary at the measured period rises by \AuxLoadZ\% to $\AuxLoadZref\,A_{\rm ref}$. With constant-current active and constant-impedance reactive power it rises by \AuxLoadI\% to $\AuxLoadIref\,A_{\rm ref}$. To first order the job is admissible in both cases, so constant power is the conservative choice here.

At the four periods of Table~\ref{tab:i39all} the curve deviates from the reference boundary by up to \CurveErrMax\%, and at \CurveTref~s, the period of the lowest first-order boundary, by less than 0.05\%. The orbits up to the boundary at \CurveTref~s are stable. At this period and at four further ones, \ConfCurveTa, \ConfCurveTb, \ConfCurveTc, and \CurveAminT~s, the check of Step~4 is passed. The first of the four is the local minimum of the curve near 1.1~s, and the last is its lowest point.

A limit $P_{\rm st}\le1$ on the short-term flicker severity~\cite{ieee1453} is not part of the curve and would be stricter than the curve at periods below about \AuxFlkCross~s. The severity $P_{\rm st}$ of the standard flickermeter was computed at the connection point from the first-order voltage response, to which it is proportional. It reaches 1 at a swing of \AuxFlkTwo~MW for a period of 2~s and of \AuxFlkMeas~MW for 10.5~s, against first-order boundaries of \AuxFlkTwoB\ and \AuxFlkMeasB~MW. Tap changers and excitation limiters with delays of tens of seconds are not modeled and could act at the longest periods of the curve.

\subsection{Reactive power that swings with the active power}\label{sec:i39Q}

Voltage limits bind on \SxBindVoltN\ of the \SbN\ instances, and a voltage responds to the reactive power of the facility as well as to its active power. Therefore, all instances were recomputed with $Q=\bar Q+\nu(\ell-\bar P)$ of \eqref{eq:Qnu} for $\nu=0.2$ and $\nu=-0.2$. The mean reactive power $\bar Q$ of the facility is zero as before, and the static margins are the same for the three values of $\nu$. For $\nu>0$ the reactive demand peaks together with the active power, as it does at a constant lagging power factor, whereas for $\nu<0$ it is lowest when the active power peaks. The prediction covers the same constraints as before. For each $\nu$ the reference is the swing at which the smallest margin of the directly computed orbit vanishes, found by Newton shooting from a bracket around the fourth-order prediction.

Table~\ref{tab:i39Q} lists the changes by the type of the binding limit. With $\nu=0.2$ the boundary falls on \RqDownN\ of the \SbN\ instances. The median change is $-\RqDownMed\%$ and the largest $-\RqDownMax\%$. With $\nu=-0.2$ it rises on \RqUpN\ instances, by up to \RqUpMax\%, and falls by at most \RqLossMax\% on the other \RqUpRest. On P06 at $\nu=-0.2$ the facility power reaches zero at \NnCapMW~MW, before a grid limit is violated at \NnFreeMW~MW. The boundary is then the smaller value, a rise of \NnCap\%. The rise at $\nu=-0.2$ varies with the waveform, the next limit to bind, and the relative size and phase angle of the voltage responses to the two swings. Size and angle are compared here at the fundamental. On the \SxBindVoltN\ voltage-limited instances the response to a reactive swing is \PhRatioLo\ to \PhRatioHi\ times that to an active swing of equal size.

On the \PhShortN\ voltage-limited instances with periods between 1.1 and 3.4~s the two voltage responses are nearly in phase, with a phase angle below 15 degrees. With $\nu=-0.2$ the reactive swing is opposite to the active swing, so the two responses cancel in part. The boundary then rises by \NnCap\% to \RqUpMax\%.

At the measured period of 10.5~s the controls shift the two responses apart in phase. The AVRs correct part of the voltage change, and the PSSs add a voltage change of their own. Since their only input is the electrical power of the units, the PSSs act almost only on the response to the active swing. The linearized models of eight voltage-limited instances with the measured template (L02, L04, L07, L08, L12, L13, L14, and O2) separate the two effects. With the full model the phase angle between the two responses is \PhFullLo\ to \PhFullHi\ degrees. It is at most \PhStabHi\ degrees with the PSS outputs held constant and \PhHeldLo\ to \PhHeldHi\ degrees with the field voltages held constant. At bus 29, where the facility is connected, the AVRs bring the two responses closer together, and only the PSSs shift them apart (L07 and L12). Holding the PSS outputs constant changes the response to the reactive swing by at most \PhStabQ\% in amplitude. In contrast, it lowers the response to the active swing to between \PhStabPLo\% and \PhStabPHi\% of its full value.

On \PhFarN\ instances with a period of 10.5~s, at buses away from the facility, the phase angle between the two responses is \PhFarLo\ to \PhFarHi\ degrees. Neither sign of $\nu$ can then cancel much of the voltage swing, and $\nu=-0.2$ changes the boundary by only $-\PhFarDown\%$ to $+\PhFarUp\%$. The angle is \PhMidLo\ to \PhMidHi\ degrees on the other \PhMidN\ voltage-limited instances, and the boundary changes by $-\PhMidDown\%$ to $+\PhMidUp\%$. At the same angle the rise depends on the waveform. On L08, at \PhWaveAngle\ degrees, it is \PhWaveSin\% with the sinusoid, \PhWaveMeas\% with the measured template, and \PhWavePulse\% with the pulse. In the last two, the largest harmonics above the fundamental have periods of 2 to 5~s, where the angle is at most 26 degrees. On L07, L12, and O5 the change stays below 4\%, because bus 2 binds at $\nu=-0.2$ in place of bus 29. 

At 35~s, longer than the period of any instance, the reactive swing has little effect in the eight linearized models, except at bus 29. The phase angle between the two responses is then at most \PhLongMax\ degrees. At buses 2, 21, 23, and 26 of these models, however, a reactive swing moves the voltage at most one third as much as an active swing of equal size. With $\nu=-0.2$ it cancels at most 7\% of the fundamental there, and about 3\% at bus 2, which binds at the lowest point of the limit curve. At bus 29 the two swings move the voltage by about the same amount, and nearly one fifth of the fundamental cancels.

Where a valve or governor command limit binds, the reactive swing leaves the active power balance almost unchanged, and the boundary changes by less than 2\%. In \RqBindN\ of the \RqRuns\ cases another limit binds than at $\nu=0$.

On all \SbN\ instances the lowest of the three boundaries occurs at $\nu=0.2$ or $\nu=-0.2$. This agrees with the convexity of Section~\ref{sec:aidc}, which holds exactly for the first-order boundary: over an interval of $\nu$ the lowest value occurs at one of the ends. An assessment that covers a range of $\nu$ can therefore start with its two ends.

The fourth-order prediction is within 0.5\% of direct computation on \RqWithin\ of the \RqRuns\ cases, with a median absolute error of \RqErrMed\%. The largest error, \RqErrMax\%, occurs at $\nu=-0.2$ on R08, the instance that also has the largest error at $\nu=0$. Five of the six errors above 0.5\% occur with the smoothed form of the exciter saturation (Section~\ref{sec:i39sat}). The orbits of all \RkN\ cases were also followed from zero swing to the reference boundary, in steps of $0.05A_{\rm ref}$. On the orbits of these paths no instantaneous or voltage-fluctuation limit is violated below the boundary, and every orbit is stable, with Floquet multipliers of modulus at most \RkFloqMax. The thermal limits and the limits on the mean unit outputs are met at 0.25, 0.5, and 0.75 times the boundary. On P06 at $\nu=-0.2$ the path continues to the grid limit at \NnFreeMW~MW, and the three swings are 0.25, 0.5, and 0.75 times that swing. The two orbits of Step~4 were started from the orbit at the reference boundary. On P06 at $\nu=-0.2$ they are placed around the swing of zero facility power. The check is passed on the \RkPass\ cases with errors of at most 0.5\% and not on the other six, where both orbits violate a limit.

\begin{table}[H]
\centering\small
\caption{Change of the directly computed admission boundary when the reactive power of the facility swings with its active power, $Q=\bar Q+\nu(\ell-\bar P)$, by the type of the limit that binds at $\nu=0$. Changes in \% of the boundary at $\nu=0$.}\label{tab:i39Q}
\begin{tabular}{@{}lrrrrr@{}}
\toprule
&&\multicolumn{2}{c}{$\nu=0.2$}&\multicolumn{2}{c}{$\nu=-0.2$}\\
\cmidrule(lr){3-4}\cmidrule(l){5-6}
Binding limit at $\nu=0$&Instances&Median&Range&Median&Range\\
\midrule
Lower voltage limit&27&$-7.9$&$-25.3$ to $+0.2$&$+5.2$&$-2.6$ to $+40.4$\\
Upper voltage limit&31&$-14.4$&$-43.6$ to $+2.6$&$+0.7$&$-5.5$ to $+70.1$\\
Valve or governor command&8&$+0.3$&$+0.2$ to $+1.8$&$-0.3$&$-1.8$ to $-0.2$\\
Voltage fluctuation&1&$-18.3$&--&$+2.6$&--\\
\bottomrule
\end{tabular}
\end{table}

\section{Frequency-response structure: resonance, damping, and prime movers}\label{sec:damping}

\subsection{Physical processes considered in this section}

Each eigenvalue $\lambda_i=-\sigma_i+j\omega_i$ of the reduced Jacobian is a mode with decay rate $\sigma_i$, frequency $\omega_i$ ($0$ if non-oscillatory), and damping ratio $\zeta_i=\sigma_i/|\lambda_i|$. Oscillatory eigenvalues form conjugate pairs. Formulas are per eigenvalue: the inequality \eqref{eq:resn} isolates the pole with $\omega_i>0$ and leaves its conjugate among the remaining terms, and so does Proposition~\ref{prop:notch}. Tables list one row per pair.

On the two-bus island the frequency response $|G_c(jk\Omega)|$ (Definition~\ref{def:fr}) is large where a load harmonic lies close to a lightly damped mode. It is also large where the prime mover follows the load with a lag. The reheat turbine of Section~\ref{sec:dinst} is an example of the second case. Its frequency loop has no lightly damped mode, but its $|G_\omega(j\Omega)|$ exceeds the value for the first-order governor. On the IEEE 39-bus case the PSSs have a large gain at the load frequency, with the same effect (Section~\ref{sec:fdim}).

\subsection{Frequency-domain and modal form of the first-order margin}\label{sec:fr}

The first-order equation $M\dot z_1=J_{\rm eq}z_1+b\,s(t)$ (Proposition~\ref{prop:order}) gives $(jk\Omega M-J_{\rm eq})\hat z_{1,k}=b\,\hat s_k$ per harmonic.

\begin{defn}[Harmonic amplitudes and frequency response]\label{def:fr}
Write the template as $s(t)=\sum_{k\ge1}2\Re\big(\hat s_ke^{jk\Omega t}\big)$. The amplitude of harmonic $k$ is $s_k=2|\hat s_k|$. Write constraint $c$ as $h_c(z,\ell)\le0$. The frequency response from the load to the constrained quantity is
\[
G_c(j\omega)=\nabla_zh_c\,\big(j\omega M-J_{\rm eq}\big)^{-1}b+\frac{\partial h_c}{\partial\ell},
\]
with $\nabla_zh_c$ and $\partial h_c/\partial\ell$ evaluated at $(z_0,\bar P)$. It is the transfer function of the first-order equation from the load to the linearized constrained quantity $\nabla_zh_c\cdot z_1+(\partial h_c/\partial\ell)\,s$, evaluated on the imaginary axis. Let the eigenvalues of the reduced Jacobian $J$ be semisimple ($J$ diagonalizable). Then the partial-fraction form is
\[
G_c(s)=\sum_i\frac{r_{ci}}{s-\lambda_i}+d_c .
\]
Here $s$ is the Laplace variable, $r_{ci}$ is the residue of mode $i$ in constraint $c$, and $d_c$ is the direct term.
\end{defn}
The amplitudes $s_k$ describe the load, and $\lambda_i$, $r_{ci}$, and $d_c$ the grid. The direct term $d_c$ reaches the constraint through the algebraic equations and $\partial h_c/\partial\ell$ without dynamics. It is zero for a constraint on dynamic variables alone. The first-order response is $\varphi_1(t)=\sum_k2\Re\big(\hat s_kG_c(jk\Omega)e^{jk\Omega t}\big)$.

With Jordan blocks, terms $(s-\lambda_i)^{-p}$ with $p\ge2$ appear, and the single-pole propositions below do not apply directly. Proposition~\ref{prop:fbound} still applies.

\begin{prop}[Upper bound on the first-order gain]\label{prop:fbound}
For an instantaneous constraint $c$, the first-order gain satisfies
\[
k_c\le\sum_{k\ge1}s_k\,\big|G_c(jk\Omega)\big| ,
\]
with equality when the template has a single harmonic. Hence, if $a\sum_ks_k|G_c(jk\Omega)|\le m_c$, swing $a$ is admissible to first order for constraint $c$, that is, $m_c-k_ca\ge0$.
\end{prop}
\begin{proof}
By Theorem~\ref{thm:margin}, $k_c=\max_t\varphi_1(t)$. Each term $2\Re\big(\hat s_kG_c(jk\Omega)e^{jk\Omega t}\big)$ has maximum $s_k|G_c(jk\Omega)|$, and the maximum of a sum does not exceed the sum of the maxima. The maxima need not occur at the same time, and equality fails in general. With a single term it holds.
\end{proof}
Proposition~\ref{prop:fbound} bounds the first-order margin-series prediction of Definition~\ref{def:trunc} from below by $m_c/\sum_ks_k|G_c(jk\Omega)|$. The gain is the peak of the superposed waveform and depends on the phases of the harmonics. The sum of magnitudes ignores the phases and is therefore never smaller.

\paragraph{Comparison with a limit per harmonic and with the sum of magnitudes.}\label{sec:compare} Three limits can be formed from the same linear response. The first-order boundary $m_c/k_c$ uses the peak of the combined response. A limit on each harmonic by itself, as in~\cite{chaudhary2026}, admits the swing $\min_km_c/\big(s_k|G_c(jk\Omega)|\big)$. The sum of the magnitudes, as in Proposition~\ref{prop:fbound} and in~\cite{ko2026}, admits $m_c/\sum_ks_k|G_c(jk\Omega)|$, which exceeds neither of the other two. With a single harmonic the three coincide. With several harmonics they differ in general, because the harmonics of the response partly add up and partly cancel at its peak. We computed the three values for the frequency limits of the IEEE 39-bus instances of Section~\ref{sec:ieee39} that reach an operating limit. On the \CrMeasN\ instances with the measured template the limit per harmonic is above the first-order boundary, by \CrMeasHarmMed\% in the median and by up to \CrMeasHarmMax\%. The limit from the sum is \CrMeasSumMed\% below it in the median. With the two-level pulse the two medians are \CrPulseHarmMed\% above and \CrPulseSumMed\% below. A limit per harmonic can therefore admit a swing whose combined response violates the frequency limit.

\paragraph{Resonance term and single-pole approximation.} For any mode $i$, let $G_c^{(\neg i)}=G_c-r_{ci}/(s-\lambda_i)$ be the frequency response without the term of this mode. Since $|j\omega-\lambda_i|^2=\sigma_i^2+(\omega-\omega_i)^2$, the triangle inequality gives
\begin{equation}\label{eq:resn}
\Big|\,|G_c(j\omega)|-\frac{|r_{ci}|}{\sqrt{\sigma_i^2+(\omega-\omega_i)^2}}\,\Big|\le\big|G_c^{(\neg i)}(j\omega)\big| .
\end{equation}
The second term inside the absolute value on the left is the magnitude of the contribution $r_{ci}/(j\omega-\lambda_i)$ of mode $i$. It is largest at $\omega=\omega_i$, where it equals $|r_{ci}|/\sigma_i$. The resonant response is thus inversely proportional to the decay rate. The right side bounds the error of keeping this term alone. It contains the remaining poles and the direct term, and for an oscillatory mode also the conjugate pole $\bar\lambda_i$, a separate term of the partial-fraction sum. If $\sigma_i$ is small, $\omega$ is close to $\omega_i$, and the right side is small against $|r_{ci}|/\sigma_i$, then $|G_c(j\omega)|\approx|r_{ci}|/\sqrt{\sigma_i^2+(\omega-\omega_i)^2}$. We call this the single-pole approximation, and the model with this one term the dominant-pole model. In the bound of Proposition~\ref{prop:fbound}, this is the term that grows at resonance.

\begin{prop}[Resonance admission criteria]\label{prop:crit}
Let the template be the same at all periods. For an instantaneous constraint $c$ with $m_c>0$, mode $i$ with $\omega_i\ge0$ and $r_{ci}\ne0$, and harmonic $k$ with $s_k\ne0$, let $R=a\,s_k|r_{ci}|/m_c$. Under the single-pole approximation:
\begin{enumerate}[label=(\arabic*)]
\item \textbf{Resonance periods:} for $\omega_i>0$, $T\approx2\pi k/\omega_i$, $k=1,2,\dots$.
\item \textbf{Swing threshold:} if $a\le a_{\rm th}=m_c\sigma_i/(s_k|r_{ci}|)$, this mode does not make constraint $c$ violate its limit through harmonic $k$ at any period.
\item \textbf{Band of inadmissible periods:} if $a>a_{\rm th}$, the condition for a violation is $|k\Omega-\omega_i|<W$, $W=\sqrt{R^2-\sigma_i^2}$. For $W<\omega_i$ the band is $2\pi k/(\omega_i+W)<T<2\pi k/(\omega_i-W)$. For a non-oscillatory mode ($\omega_i=0$) it consists of all periods $T>2\pi k/W$.
\end{enumerate}
\end{prop}
\begin{proof}
Component $k$ alone violates the constraint when $a\,s_k|G_c(jk\Omega)|>m_c$. Under the single-pole approximation this is $\sqrt{\sigma_i^2+(k\Omega-\omega_i)^2}<R$. For $R\le\sigma_i$ no $k\Omega$ satisfies it, which gives (2). For $R>\sigma_i$ it gives $\omega_i-W<k\Omega<\omega_i+W$. For $W<\omega_i$ and for $\omega_i=0$, intersecting with $k\Omega>0$ and converting to periods gives (3).
\end{proof}
To first order, Proposition~\ref{prop:crit} describes the admission region of Definition~\ref{def:adm} near a resonance period, where it is indented toward small swings. With residue and margin fixed, the threshold is proportional to the decay rate. The band widens as the swing grows or the decay rate falls. A tuning change usually also changes residue and mode frequency, both of which must then be recomputed.

The approximation drops $G_c^{(\neg i)}$, whose terms may add in phase with the kept pole. The threshold may therefore be too high and is not conservative. For an oscillatory mode the approximation also requires $W<\omega_i$. Otherwise the interval of (3) reaches down to zero frequency, where the conjugate pole contributes a term of the same size as the kept one, because $|\lambda_i|=|\bar\lambda_i|$. Proposition~\ref{prop:consth} gives the conservative form. ``Any period'' and ``violation'' refer to a fixed period with the grid on its periodic orbit.

\begin{prop}[Required damping]\label{prop:req}
Let the template be the same at all periods, and consider every fixed period $T$, each with the grid on the periodic orbit of that period. Let constraint $c$ be instantaneous with $m_c>0$, and let $\omega_i\ge0$, $r_{ci}\ne0$, and $s_k\ne0$. Under the single-pole approximation, mode $i$ causes no violation through harmonic $k$ at any such period if and only if
\[
\sigma_i\ge\frac{a\,s_k\,|r_{ci}|}{m_c},\qquad\text{i.e.}\qquad\zeta_i\ge\frac{a\,s_k\,|r_{ci}|}{m_c\,|\lambda_i|}.
\]
At one given period away from resonance the condition is not necessary, and Proposition~\ref{prop:crit}~(3) applies instead.
\end{prop}
\begin{proof}
Sufficiency rearranges Proposition~\ref{prop:crit}~(2). If the condition fails, $a>a_{\rm th}$ and $W>0$. For an oscillatory mode the period $T=2\pi k/\omega_i$ then meets the violation condition of Proposition~\ref{prop:crit}~(3). For a real pole ($\omega_i=0$) every period $T>2\pi k/W$ does. The condition is thus also necessary. For a real pole the supremum $|r_{ci}|/\sigma_i$ of the mode term is approached as the load frequency tends to zero and is not attained at any finite period. Finally use $\sigma_i=\zeta_i|\lambda_i|$.
\end{proof}
The required decay rate is proportional to the swing, because $|r_{ci}|/\sigma_i$ must stay below $m_c/(as_k)$. The stability of this mode needs only $\sigma_i>0$. Hence a stable grid with light damping can still fail to admit a load. Since the condition concerns one mode and one harmonic, it does not establish admissibility by itself. The sum in Proposition~\ref{prop:fbound} covers all modes and harmonics and is a sufficient check. Over a period range, Proposition~\ref{prop:consth} allows a conservative judgment. If the template changes with the period, the amplitude $s_k$ depends on the period as well. The threshold for all periods is then the smallest value of $m_c\,|jk\Omega-\lambda_i|/(s_k|r_{ci}|)$ over the periods.

Because $\zeta_i\le1$, the second form has no solution for a given $|\lambda_i|$ when its right side exceeds 1. At this $|\lambda_i|$ no damping of the mode admits the swing at every period, and $|\lambda_i|$, the static margin, or the residue has to change.

\begin{prop}[Two-sided bounds without the single-pole approximation]\label{prop:req2}
Let the template have the single harmonic $k$ with $s_k\ne0$, the same at all periods. Let constraint $c$ be instantaneous with $m_c>0$, and let $\omega_i>0$ and $r_{ci}\ne0$. Let $G_c^{(\neg i)}=G_c-r_{ci}/(s-\lambda_i)$ collect the other poles, the conjugate pole, and the direct term, and let $E_i=\sup_{\omega>0}|G_c^{(\neg i)}(j\omega)|$.
\begin{enumerate}[label=(\arabic*)]
\item If $a\,s_kE_i<m_c$ and $\sigma_i\ge a\,s_k|r_{ci}|/(m_c-a\,s_kE_i)$, every period is admissible to first order for constraint $c$.
\item If the period $T=2\pi k/\omega_i$ is admissible to first order for constraint $c$, then $\sigma_i\ge a\,s_k|r_{ci}|/\big(m_c+a\,s_k|G_c^{(\neg i)}(j\omega_i)|\big)$.
\item (Band of the full response.) For a swing $a>0$ and $\omega>0$ let $p(\omega)=|r_{ci}|/\sqrt{\sigma_i^2+(\omega-\omega_i)^2}$ and $\eta=m_c/(a\,s_k)$. Then $\{\omega:p(\omega)>\eta+E_i\}\subseteq\{\omega:|G_c(j\omega)|>\eta\}\subseteq\{\omega:p(\omega)>\eta-E_i\}$. With $R=a\,s_k|r_{ci}|/m_c$ and $\varepsilon=a\,s_kE_i/m_c<1$, let $W_{\rm in}=\sqrt{\max\{R^2/(1+\varepsilon)^2-\sigma_i^2,0\}}$ and $W_{\rm out}=\sqrt{\max\{R^2/(1-\varepsilon)^2-\sigma_i^2,0\}}$. The inner set is $|\omega-\omega_i|<W_{\rm in}$ and the outer set is $|\omega-\omega_i|<W_{\rm out}$. Hence constraint $c$ is violated to first order whenever $|k\Omega-\omega_i|<W_{\rm in}$, and it holds to first order whenever $|k\Omega-\omega_i|\ge W_{\rm out}$. When $R>\sigma_i$, $W_{\rm in}\le W\le W_{\rm out}$ with $W$ of Proposition~\ref{prop:crit}.
\end{enumerate}
With $R$ and $\varepsilon<1$ of item (3), the rate $R/(1-\varepsilon)$ is enough to admit the swing to first order at every period. First-order admission at the resonant period requires a rate of at least $R/(1+\varepsilon)$.
\end{prop}
\begin{proof}
For one harmonic, $k_c=s_k|G_c(jk\Omega)|$ (Proposition~\ref{prop:fbound}), and first-order admissibility is $a\,s_k|G_c(jk\Omega)|\le m_c$. (1) Since $|j\omega-\lambda_i|\ge\sigma_i$, $|G_c(j\omega)|\le|r_{ci}|/|j\omega-\lambda_i|+|G_c^{(\neg i)}(j\omega)|\le|r_{ci}|/\sigma_i+E_i$ for every $\omega>0$, and the condition makes $a\,s_k(|r_{ci}|/\sigma_i+E_i)\le m_c$. (2) At $\omega=\omega_i$, $|G_c(j\omega_i)|\ge|r_{ci}|/\sigma_i-|G_c^{(\neg i)}(j\omega_i)|$, so admissibility gives $a\,s_k(|r_{ci}|/\sigma_i-|G_c^{(\neg i)}(j\omega_i)|)\le m_c$, which rearranges to the bound. The statement after the list follows because the necessary rate of (2) is at least $R/(1+\varepsilon)$, since $|G_c^{(\neg i)}(j\omega_i)|\le E_i$, and the sufficient rate of (1) equals $R/(1-\varepsilon)$. (3) $|r_{ci}/(j\omega-\lambda_i)|=p(\omega)$, and the triangle inequality gives $p(\omega)-E_i\le|G_c(j\omega)|\le p(\omega)+E_i$. Hence $p>\eta+E_i$ implies $|G_c|>\eta$, and $|G_c|>\eta$ implies $p>\eta-E_i$. Since $|r_{ci}|/(\eta\pm E_i)=R/(1\pm\varepsilon)$, the condition $p>\eta\pm E_i$ is $\sigma_i^2+(\omega-\omega_i)^2<R^2/(1\pm\varepsilon)^2$, which gives the two half-widths.
\end{proof}
Proposition~\ref{prop:req2} removes the approximation from Proposition~\ref{prop:req}. The sufficient and the necessary rate differ only through the omitted terms. For a decay rate between the two, admission has to be checked with the full gain. For a fixed residue both rates grow in proportion to the swing, apart from a relative deviation of order $\varepsilon$. Item (3) encloses the inadmissible band of the full first-order gain. To first order, every period whose $\omega=k\Omega$ falls in the inner set violates constraint $c$, and no period beyond the outer set does. For $\eta\le E_i$ the outer set is the whole frequency axis and excludes no period. If the analysis is restricted to a band of frequencies, $E_i$ may be replaced by a bound on $G_c^{(\neg i)}$ over that band. Item (3) then applies to the periods of that band. The explicit band of Proposition~\ref{prop:crit} is the band of the dominant-pole model.

\begin{prop}[Conservative threshold]\label{prop:consth}
Fix a closed bounded interval of positive periods and a template that is the same at all of them, with finitely many harmonics. Let constraint $c$ be instantaneous with $m_c>0$, and let $G_c$ have the partial-fraction form of Definition~\ref{def:fr}. At each period of the interval, let the grid be on the periodic orbit of that period, and let the margin be linear in the swing, $g_c(a)=m_c-a\,k_c$. Put
\[
U_c(\omega)=\sum_i\frac{|r_{ci}|}{|j\omega-\lambda_i|}+|d_c|,\qquad S(\Omega)=\sum_ks_k\,U_c(k\Omega),\qquad\Omega=\frac{2\pi}{T}.
\]
Then $|G_c(j\omega)|\le U_c(\omega)$ for all real $\omega$, and constraint $c$ is not violated at any period of the interval if
\[
a\le a_{\rm cons}=\frac{m_c}{\max_TS(2\pi/T)} .
\]
If $S$ vanishes on the interval, there is no such limit on the swing. Between two values $\Omega_a<\Omega_b$ of the load frequency, $S(\Omega)\le\max\big(S(\Omega_a),S(\Omega_b)\big)+\tfrac12(\Omega_b-\Omega_a)\sum_kk\,s_kL_k$ with $L_k=\sum_i|r_{ci}|/\mathrm{dist}(\lambda_i,[jk\Omega_a,jk\Omega_b])^2$.
\end{prop}
\begin{proof}
The first inequality is the triangle inequality applied term by term to the partial fractions. By Proposition~\ref{prop:fbound}, $k_c\le\sum_ks_k|G_c(jk\Omega)|\le S(\Omega)$. The sum $S$ is continuous in the period and attains its maximum on the closed bounded interval. Because the margin is linear in the swing, $a\le a_{\rm cons}$ gives $g_c(a)\ge m_c-a\,S(\Omega)\ge0$. For the bound between grid points, $\big|\tfrac{d}{d\omega}|j\omega-\lambda|^{-1}\big|\le|j\omega-\lambda|^{-2}$. Harmonic $k$ moves over the interval $[k\Omega_a,k\Omega_b]$, so $S$ changes at most at the rate $\sum_kk\,s_kL_k$ per unit of $\Omega$. Every point of $[\Omega_a,\Omega_b]$ lies within $\tfrac12(\Omega_b-\Omega_a)$ of one end.
\end{proof}
The conservative threshold is a proved bound, because $U_c$ adds all poles and the direct term by magnitude and is never below $|G_c|$. Proposition~\ref{prop:cons} can therefore be applied with it. The terms of the sum show which modes contribute most to this bound. Moreover, $\lambda_i$, $r_{ci}$, and $d_c$ come from a small-signal analysis at small cost. Where the template changes with the period (Assumption~\ref{asm:template}), the amplitudes $s_k$ in the maximum are those of each period. The bound between grid points then holds only on an interval of load frequencies over which the template does not change.

Propositions~\ref{prop:fbound} to~\ref{prop:req} are first-order results. Where a margin is linear in the swing, as for frequency and mechanical power on the two-bus island, the first order is exact. The sufficient condition of Proposition~\ref{prop:fbound} then guarantees the constraint itself. It needs no lightly damped mode and also covers the reheat turbine of Section~\ref{sec:dinst}. Propositions~\ref{prop:crit} and~\ref{prop:req} need such a mode and keep the error of the single-pole approximation (Table~\ref{tab:xthr}). For other constraints at larger swings, and for frequency in a multi-machine system (Section~\ref{sec:i39phys}), the higher orders of Section~\ref{sec:theory} are needed. They add sum and difference frequencies that may lie near a mode.

\subsection{Structure of the boundary along the frequency axis}\label{sec:fdim}

As a function of the load frequency $f=1/T$, the first-order boundary tends to a plateau at each end under the conditions of Proposition~\ref{prop:plateau}. It has a notch near a lightly damped mode whose contribution dominates the gain (Proposition~\ref{prop:notch}).

\begin{defn}[First-order boundary surface and worst-case frequency]\label{def:fdim}
For given $(\bar P,f)$, the first-order boundary is $A^{(1)}(\bar P,f)=\min_cm_c(\bar P)/k_c(\bar P,f)$, with $A_c^{(1)}=m_c/k_c$. For a frequency set $\mathcal F$, the worst-case frequency is $f^\ast_{\mathcal F}(\bar P)=\arg\min_{f\in\mathcal F}A^{(1)}(\bar P,f)$, and $\min_{f\in\mathcal F}A^{(1)}(\bar P,f)$ is the first-order boundary of the admission region over the period interval (Definition~\ref{def:adm}).
\end{defn}
In the surface of Definition~\ref{def:fdim} the period enters through the gain alone. The static margin $m_c=-h_c(z_0,\bar P)$ is evaluated at the equilibrium and depends on the mean power and the dispatch, not on the frequency. With the template and its set of harmonics fixed, the gain $k_c=\max_t\sum_k2\Re\big(\hat s_kG_c(jk2\pi f)e^{jk2\pi ft}\big)$ depends on the frequency only through $G_c(jk2\pi f)$, and on the mean power through the linearization at the equilibrium. If the retained set of harmonics changes with the period, this holds on each interval where the set is fixed. A change of period therefore does not move the operating point and changes only the margin consumed per unit swing.

\begin{prop}[Plateaus at both ends]\label{prop:plateau}
Let constraint $c$ be instantaneous with $m_c>0$, and let the template be the same at all periods, with finitely many harmonics $k=1,\dots,k_{\max}$. Put $A_c^{(1)}=\infty$ where $k_c=0$. Let $s_+=\max s$ and $s_-=-\min s$. Take $s_\pm=s_+$ if $G_c(0)>0$ and $s_\pm=s_-$ if $G_c(0)<0$, and in (2) choose by the sign of $d_c$ in the same way.
\begin{enumerate}[label=(\arabic*)]
\item As $f\to0$, $A_c^{(1)}\to m_c/\big(s_\pm|G_c(0)|\big)$ when $G_c(0)\ne0$, called the quasi-static plateau. When $G_c(0)=0$, $A_c^{(1)}\to\infty$.
\item As $f\to\infty$, a constraint with $d_c\ne0$ has $A_c^{(1)}\to m_c/\big(s_\pm|d_c|\big)$, called the network plateau. A constraint with $d_c=0$ has $A_c^{(1)}\to\infty$.
\end{enumerate}
Both plateaus depend on the template shape only through $s_+$ and $s_-$.
\end{prop}
\begin{proof}
Write $\varphi_1$ as a function of the phase $\theta=t/T\in[0,1)$: $\varphi_1=\sum_{k\le k_{\max}}2\Re\big(\hat s_kG_c(jk2\pi f)e^{j2\pi k\theta}\big)$. As $f\to0$, $G_c(jk2\pi f)\to G_c(0)$ uniformly for $k\le k_{\max}$, so $\varphi_1\to G_c(0)s$ uniformly in $\theta$. Here $\sum_{k\le k_{\max}}2\Re\big(\hat s_ke^{j2\pi k\theta}\big)=s(\theta)$, because the template has zero mean. The maximum over $\theta$ is continuous under uniform convergence, so $k_c\to G_c(0)s_+$ for $G_c(0)>0$ and $k_c\to|G_c(0)|s_-$ for $G_c(0)<0$. With $m_c>0$ this gives the limit of $A_c^{(1)}=m_c/k_c$ in (1). For $G_c(0)=0$, $\varphi_1\to0$ uniformly, so $k_c\to0$ and $A_c^{(1)}\to\infty$.

For (2), note that $G_c(s)-d_c$ is a strictly proper rational function of $s$, because $d_c$ is the direct term of $G_c$. It therefore tends to zero as $|s|\to\infty$. Since $k\ge1$ for every harmonic, $|jk2\pi f|\ge2\pi f$. Hence $G_c(jk2\pi f)\to d_c$ as $f\to\infty$, uniformly for $1\le k\le k_{\max}$, and $\varphi_1\to d_cs$ uniformly in $\theta$. The maximum over $\theta$ tends to $d_cs_+$ for $d_c>0$ and to $|d_c|s_-$ for $d_c<0$, which gives the network plateau. For $d_c=0$, likewise, $\varphi_1\to0$ uniformly, $k_c\to0$, and $A_c^{(1)}\to\infty$. In both limits the template enters only through $s_+$ and $s_-$.
\end{proof}
At low frequency all dynamics are quasi-static and the gain is the static sensitivity times the template peak. At high frequency only the direct term remains, and a constraint that involves only dynamic variables, for example frequency, is no longer affected.

Real jobs are band-limited in hertz, which means that $k_{\max}$ grows with the period. Then (1) need not hold: a constraint with small $|G_c(0)|$ but a response at higher frequencies that is not small does not reach the quasi-static plateau. Statement (2) is a limit of the model as $f\to\infty$. The model itself applies only to load harmonics below about 5~Hz (Assumption~\ref{asm:phasor}). Between the plateaus the boundary need not be monotone and may have valleys and notches below both ends.

\begin{prop}[Notch near a resonance]\label{prop:notch}
Let constraint $c$ be instantaneous with $m_c>0$, and let the template be the same at all periods, with finitely many harmonics. Consider a pole $\lambda_i=-\sigma_i+j2\pi f_i$ with $\sigma_i>0$ and $f_i>0$, and a harmonic $k$ with $s_k|r_{ci}|>0$. Put $f_0=f_i/k$, $h=\sigma_i/(2\pi k)$, and $K=s_k|r_{ci}|/\sigma_i$, and let $f_0>h$. The magnitude of the contribution of this pole through harmonic $k$ is
\[
p(f)=\frac{K}{\sqrt{1+\big((f-f_0)/h\big)^2}} .
\]
It peaks at $f_0$ with the value $K$ and equals $K/\sqrt2$ at $f_0\pm h$. Suppose that $|k_c(f)-p(f)|\le b$ for all $f$ in $I=[f_0-h,f_0+h]$, with $b<\tfrac12\big(1-1/\sqrt2\big)K$. Then $k_c$ has a local maximum and $A_c^{(1)}=m_c/k_c$ a local minimum in the interior of $I$. The first-order boundary $A^{(1)}$ has a local minimum at the same frequency if constraint $c$ attains the minimum of Definition~\ref{def:fdim} in a neighborhood of it.
\end{prop}
\begin{proof}
The term of this pole in $s_k|G_c(j2\pi kf)|$ has the magnitude $s_k|r_{ci}|/\sqrt{\sigma_i^2+(2\pi kf-2\pi f_i)^2}$, which is $p(f)$. Because $f_0>h$, the interval $I$ contains only positive frequencies. For a fixed template with finitely many harmonics, $k_c$ is continuous in $f$. At $f_0$ it is at least $K-b$, and at both ends of $I$ it is at most $K/\sqrt2+b$, which is smaller than $K-b$ by the bound on $b$. The maximum of $k_c$ over $I$ is therefore attained in the interior and is a local maximum, where $k_c\ge K-b>0$. There $m_c/k_c$ has a local minimum. Where constraint $c$ attains the minimum over the constraints in a neighborhood, $A^{(1)}=A_c^{(1)}$ there.
\end{proof}
The bound on $b$ is about $0.146K$. The remaining poles (the conjugate pole among them), the direct term, and the other harmonics together may thus change the gain by up to 14.6\% of the resonant peak on $I$ without removing the notch. The minimum need not lie exactly at $f_0$. Between the plateaus a notch is deeper for a larger residue, and deeper and narrower for a smaller decay rate. The resonant term scales with $|r_{ci}|/\sigma_i$, and its half-width in the angular frequency $k\Omega$ is $\sigma_i$.

\paragraph{Worst-case frequency and frequency sensitivity.} For a given template, the worst-case frequency follows to first order from the static margins and the transfer functions, without periodic solutions. By Definition~\ref{def:fdim} it is $f^\ast_{\mathcal F}=\arg\max_{f\in\mathcal F}\max_ck_c(\bar P,f)/m_c(\bar P)$. The maximum is attained when every $m_c(\bar P)$ is positive, $\mathcal F$ is compact, and each $k_c(\bar P,\cdot)$ is continuous and positive on $\mathcal F$. Without these conditions the minimum of Definition~\ref{def:fdim} is replaced by an infimum. For the sensitivity, let $A_c^{(1)}(f)$ be the first-order boundary at fixed frequency $f$, with the grid on the periodic orbit of that frequency. Differentiating $A_c^{(1)}=m_c/k_c$ at fixed $m_c$ gives $\partial A_c^{(1)}/\partial f=-A_c^{(1)}\,(\partial k_c/\partial f)/k_c$ wherever $k_c$ is differentiable. At an interior bottom of a notch $A_c^{(1)}$ has a local minimum in $f$, so $k_c$ has a local maximum and $\partial k_c/\partial f=0$ there. Near a lightly damped mode $k_c$ can change rapidly with $f$ on the flanks of a notch. For a range of job frequencies, the first-order boundary shows approximately where the smallest boundary lies, and Algorithm~1 then predicts and checks the limit there.

On stage S5 at 808~MW under the rated rule, the notch at 0.90 to 0.95~Hz corresponds to an electromechanical mode at 0.957~Hz, $\zeta=0.153$. The bottom of the notch is 0.48 times the neighboring maximum at higher frequency. The directly computed boundary is higher at 2 and 5~s than at the measured period of 10.5~s, and lower at 20~s (Table~\ref{tab:i39all}). 

The first-order boundary under the rated rule was computed at 16 mean powers from 104 to 1020~MW and at 121 periods from 0.2 to 300~s. The measured job frequency of 0.095~Hz is the worst case at only one of the 13 computed mean powers with positive static margins. From 287 to 409~MW the boundary is lowest at 15.7~s, because of the lower valve limit of unit 37. An upper voltage limit determines the minimum from 531 to 898~MW, at periods of 21.4 to 37.1~s. Only at 959 and 1020~MW does the minimum move to the 0.9~Hz notch of the electromechanical mode, where the lower voltage limit of bus 26 binds. At 470~MW, the remaining mean power, the lowest boundary occurs at the measured frequency. This boundary is the swing at which the exciter voltage of unit 30 reaches its saturation knee, where the polynomial segment of the curve ends (Section~\ref{sec:i39sat}).

\paragraph{Cause of the valley.} The minimum near 34~s is analyzed on the linearized model of S5 at 808~MW. At its lowest point (0.0298~Hz, 33.5~s) the first-order boundary is 0.759~$A_{\rm ref}$, set by the upper voltage limit of bus 2. Each PSS is an IEEEST block with the electrical power of its unit as the only input. This signal passes a lag of 0.75~s and a washout with time constants of 1 and 4.2~s, whose corner frequency is 0.038~Hz. Together the lag and the washout form a band-pass filter, whose gain is largest at 0.090~Hz and still 72\% of this maximum at the fundamental of a 33.5~s period. Through this filter the slow swing of the unit power moves the voltage reference. Table~\ref{tab:valley} compares the first-order boundary of the full model with two others. In one the PSS outputs are held constant, and in the other the load is a sinusoid of equal peak-to-peak swing.

\begin{table}[H]
\centering\small
\caption{First-order boundary of S5 at 808~MW under the rated rule over the period, in units of $A_{\rm ref}$ (minimum over all operating limits, $A_{\rm ref}=214.9$~MW)}\label{tab:valley}
\begin{tabular}{@{}lrrrrrrrr@{}}
\toprule
Period (s) & 5 & 8 & 10.509 & 16.6 & 25 & 33.5 & 45 & 60 \\
\midrule
Full model, measured template & 1.456 & 1.052 & 0.943 & 0.836 & 0.781 & 0.759 & 0.785 & 0.864 \\
PSS outputs held & 0.874 & 0.825 & 0.939 & 1.144 & 1.395 & 1.716 & 2.142 & 2.556 \\
Full model, sinusoid & 1.720 & 1.159 & 0.950 & 0.962 & 1.194 & 1.452 & 1.812 & 2.292 \\
\bottomrule
\end{tabular}
\end{table}

With the PSS outputs held, the valley disappears. The boundary then rises with the period above 10~s, and its lowest value from 0.5 to 60~s is 0.804~$A_{\rm ref}$ at 6.9~s. At this period the full model gives 1.14~$A_{\rm ref}$ (\VyFullMinMW~MW). The PSSs raise the boundary at periods of 5 to 10.5~s and lower it at longer periods. The two curves cross at about 10.6~s, although the PSSs act there as well. At this period the PSSs double the gain $|G|$ from the load to the bus 2 voltage at the fundamental, from 0.021 to 0.042~pu for a load component of amplitude $A_{\rm ref}$. They also change the shape of the voltage deviation, and its peak happens to stay the same. The gain $|G|$ is not the first-order gain 0.0209 of Section~\ref{sec:i39one}, which is the peak response to the whole template.

The bus 2 voltage deviation is the sum of a direct part, with the PSS outputs held, and a part that passes through these outputs. At 33.5~s the two fundamentals are nearly in phase (14 degrees) and add, and 67\% of the peak comes through the PSSs. From 5 to 8~s the PSSs shift the fundamental of the sum by \VyShiftFive\ to \VyShiftEight\ degrees (\VyShiftDeg\ degrees at 6.9~s). Its maximum moves away from that of the harmonics, and the peak of the voltage deviation falls to between \VyPeakFive\ and \VyPeakEight\ of its value with the outputs held. At 5~s the two parts also cancel in part, because their fundamentals are 139 degrees apart. The PSSs therefore raise the boundary at these periods.

Table~\ref{tab:valleyvar} gives the lowest boundary with one property changed at a time. Both the PSS gain and the washout constants change the depth of the valley and move its lowest point between 11 and 45~s. When the inertia, the AVR gain, or the governors change, the lowest point remains at 32 to 34~s. An electromechanical mode, in contrast, would shift with the inertia, because its period grows roughly with the square root of the inertia constant. In this case the PSSs add no damping to the electromechanical mode at 0.957~Hz: its damping ratio is 0.153 with them and 0.156 with their outputs held. The depth of the valley changes by up to 7\% with the AVR gain. A lower gain deepens it, because the AVRs then correct less of the direct part, whereas the fundamental of the part through the PSSs stays the same. All variants are stable at the equilibrium, except that holding the governor outputs leaves a zero eigenvalue, because no unit then restores the frequency.

\begin{table}[H]
\centering\small
\caption{Lowest first-order boundary of S5 at 808~MW under the rated rule for one changed property at a time, in units of $A_{\rm ref}=214.9$~MW. Periods from 5 to 60~s in steps of 0.5~s. The local minimum near 1.1~s is not included. It is 0.98 in the base case. With the governor outputs held, only the bus 2 limit is evaluated. The template without its third harmonic is rescaled to a peak-to-peak value of 1.}\label{tab:valleyvar}
\begin{tabular}{@{}lrrr@{}}
\toprule
Variant & lowest boundary & at period (s) & at 33.5~s \\
\midrule
Base case & 0.759 & 33.5 & 0.759 \\
PSS gain $\times0.5$ & 0.986 & 17.0 & 1.101 \\
PSS gain $\times1.5$ & 0.561 & 36.5 & 0.564 \\
Both washout constants $\times2$ & 0.711 & 44.5 & 0.740 \\
Both washout constants $\times0.25$ & 0.814 & 11.0 & 1.023 \\
\midrule
Inertia $\times0.5$ & 0.761 & 33.5 & 0.761 \\
Inertia $\times2$ & 0.756 & 32.0 & 0.757 \\
Inertia $\times4$ & 0.747 & 34.0 & 0.747 \\
AVR gain $\times0.5$ & 0.707 & 34.0 & 0.708 \\
AVR gain $\times2$ & 0.785 & 33.5 & 0.785 \\
AVR gain $\times4$ & 0.798 & 33.5 & 0.798 \\
Governor outputs held (bus 2 limit) & 0.746 & 34.0 & 0.746 \\
\midrule
Template without its third harmonic & 0.913 & 13.0 & 1.171 \\
Sinusoid & 0.910 & 13.0 & 1.452 \\
Measured template reversed in time & \TvLow & \TvLowT & \TvOneFlip \\
\bottomrule
\end{tabular}
\end{table}

The measured template deepens the valley and moves it to longer periods. The response of the bus 2 voltage to a sinusoid is largest at 0.078~Hz and stays within 5\% of its peak from 0.062 to 0.096~Hz. This peak also disappears when the PSS outputs are held. No lightly damped mode causes it, because the excitation and field-flux modes near it are well damped in both cases. At a period of 33.5~s the third harmonic of the template is at 0.090~Hz. It contributes 25\% of the peak of the voltage deviation, and the fundamental contributes 54\%. Without the third harmonic the lowest boundary is at 13~s, close to that of a sinusoid (13~s), with the fundamental near 0.078~Hz.

The phases of the load harmonics matter as well. Reversing the measured template in time keeps the amplitude of every harmonic and reverses the sign of every phase. The first-order boundary at 33.5~s then rises from \TvOneMeas\ to \TvOneFlip~$A_{\rm ref}$, and the lowest first-order boundary is \TvLow~$A_{\rm ref}$ at \TvLowT~s (Table~\ref{tab:valleyvar}). The reference boundary at 33.5~s rises as well, from \TvDirMeas~$A_{\rm ref}$ (\TvDirMeasMW~MW) to \TvDirFlip~$A_{\rm ref}$ (\TvDirFlipMW~MW), or by \TvRise\%. The upper voltage limit of bus 2 binds in both cases. At 5~s, in contrast, the reversal changes the reference boundary by $\TvChgFive\%$. From 5 to 60~s the first-order boundary of the reversed template is \TvRatioLo\ to \TvRatioHi\ times that of the measured one.

The gain and the washout constants of the PSSs and the load waveform thus set the position and the depth of the valley. The PSS data are those of the standard IEEE 39-bus model of ANDES, with the same setting and the electrical power as the only input on every unit. Electrical power is one of the common inputs of a PSS~\cite{larsen1981}. The first-order boundary also scales with the static margin of bus 2, which is 0.020~pu at a voltage of 1.030~pu. Near and above its washout corner frequency, a PSS with this input passes the slow power swing of a periodic load into the voltage reference. The low-frequency gain of such a PSS therefore belongs in the assessment of a periodic load. For a PSS with another input, such as speed or accelerating power, the limit curve has to be computed anew.

\paragraph{The binding constraint changes with load frequency.} To first order, the constraint with the smallest $m_c/k_c(f)$ binds (Definition~\ref{def:fdim}). On an interval of load frequencies over which the template does not change, the binding constraint changes only where two curves $k_c(f)/m_c$ cross. For a given template these curves follow from the static margins and the transfer functions. At each end of the frequency axis the constraint with the lowest plateau of Proposition~\ref{prop:plateau} binds. Near a resonance the full ratios $k_c(f)/m_c$ have to be compared. In the model with one pole and one harmonic, the constraint with the largest $s_k|r_{ci}|/m_c$ binds.

\subsection{Example: seven prime movers and tunings on the two-bus island}\label{sec:dinst}

The prime mover of the two-bus island is now varied, with the rest of the case unchanged. Because the frequency loop of this island is exactly linear in the swing (Section~\ref{sec:example}), the frequency response gives the boundaries of C1 (frequency deviation) and C2 (mechanical power) exactly. The voltage-loop constraints are those of Section~\ref{sec:example}.

\paragraph{Frequency loop.} Let $G_{gt}$ be the transfer function of governor plus prime mover, so that $\Delta P_m=-G_{gt}(s)\Delta\omega$. With $2H\Delta\dot\omega=\Delta P_m-\Delta P-D\Delta\omega$, C1 and C2 have the responses
\[
G_\omega(s)=-\frac{1}{2Hs+D+G_{gt}(s)},\qquad G_P(s)=\frac{G_{gt}(s)}{2Hs+D+G_{gt}(s)} .
\]
Statically $G_\omega(0)=-1/(D+K)$ with $D+K=\DDK$, and $K=16$ for all types. The governor and prime-mover models are as follows.
\begin{itemize}
\item The first-order governor has $G_{gt}=K/(1+T_gs)$ with $T_g=0.5$~s.
\item The hydro unit follows the model~\eqref{eq:hydro}. The base tuning is $R_T=[2.3-0.15(T_w-1)]T_w/(2H)$ and $T_R=[5-0.5(T_w-1)]T_w$. In three further tunings $R_T=\DRTp$, and $T_R$ is set for $\zeta=0.20$, 0.10, and 0.05 of the least damped mode. The loop is unstable below some $T_R$.
\item The non-reheat turbine has $G_{gt}=K/\big((1+T_Gs)(1+T_{CH}s)\big)$ with $T_G=\DTGs$~s and $T_{CH}=\DTCH$~s.
\item The reheat turbine has $G_{gt}=K(1+F_{HP}T_{RH}s)/\big((1+T_Gs)(1+T_{CH}s)(1+T_{RH}s)\big)$ with $T_{RH}=\DTRHnull$~s and $F_{HP}=\DFnull$.
\end{itemize}
The tunings are chosen to vary damping and response.

\begin{table}[H]
\centering\small
\caption{Frequency-loop modes for the seven prime movers and tunings. $f$, $\zeta$, $\sigma$, $|r_\omega|$: dominant oscillatory mode ($|r_\omega|$ is the residue magnitude of $G_\omega$ at that pole, one row per conjugate pair). Slowest decay time and $q_1$: slowest mode, $T=\NTbar$~s.}\label{tab:xset}
\setlength{\tabcolsep}{4pt}
\begin{tabular}{@{}lrrrrrrrr@{}}
\toprule
Prime mover and tuning & $R_T$ & $T_R$ (s) & $f$ (Hz) & $\zeta$ & $\sigma$ (1/s) & $|r_\omega|$ & Slowest decay (s) & $q_1$ \\
\midrule
Hydro, recommended & $\DRTk$ & $\DTRk$ & $\Dfk$ & $\Dzk$ & $\Dsigk$ & $\Drwk$ & $\Ddeck$ & $\Dmuk$ \\
Hydro, $\zeta=0.20$ & $\DRTp$ & $\DTRp$ & $\Dfp$ & $\Dzp$ & $\Dsigp$ & $\Drwp$ & $\Ddecp$ & $\Dmup$ \\
Hydro, $\zeta=0.10$ & $\DRTq$ & $\DTRq$ & $\Dfq$ & $\Dzq$ & $\Dsigq$ & $\Drwq$ & $\Ddecq$ & $\Dmuq$ \\
Hydro, $\zeta=0.05$ & $\DRTr$ & $\DTRr$ & $\Dfr$ & $\Dzr$ & $\Dsigr$ & $\Drwr$ & $\Ddecr$ & $\Dmur$ \\
First-order governor & -- & -- & $\Dfb$ & $\Dzb$ & $\Dsigb$ & $\Drwb$ & $\Ddecb$ & $\Dmub$ \\
Non-reheat steam & -- & -- & $\Dfn$ & $\Dzn$ & $\Dsign$ & $\Drwn$ & $\Ddecn$ & $\Dmun$ \\
Reheat steam & -- & -- & $\Dfs$ & $\Dzs$ & $\Dsigs$ & $\Drws$ & $\Ddecs$ & $\Dmus$ \\
\bottomrule
\end{tabular}
\end{table}

\paragraph{Check.} For the first-order governor and the hydro unit, the frequency response and the shooting method of Section~\ref{sec:example} agree on the frequency-constraint boundaries with both templates (Tables~\ref{tab:bounds} and~\ref{tab:case3}). At $\zeta=0.05$ and resonance ($T=\DTchk$~s), time-domain integration over 200 cycles and the frequency response agree on the amplitude of the speed deviation to five digits.

\begin{figure}[H]
\centering
\includegraphics{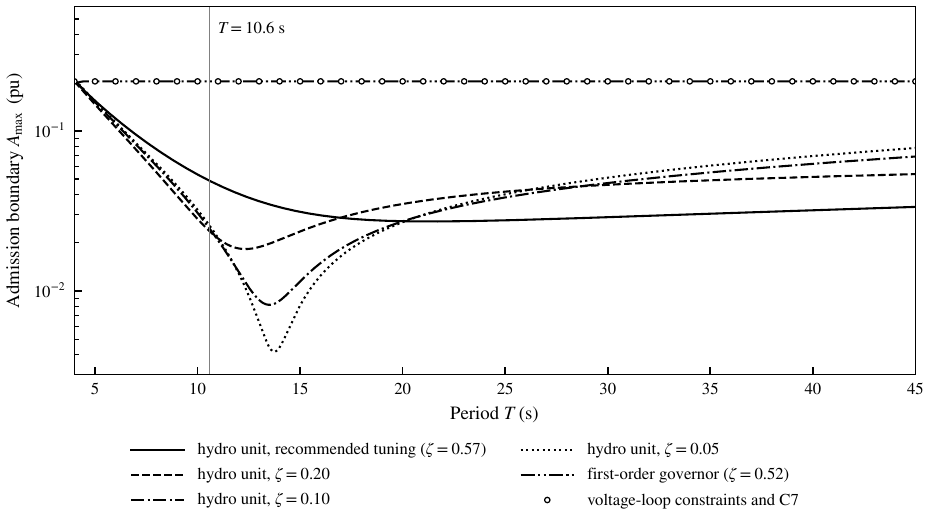}
\caption{With the hydro unit the admission boundary $A_{\max}(T)$ has a valley, which is deeper the weaker the damping. Sinusoidal template (logarithmic axis, 1~pu = 1000~MW). Circles: smaller of the voltage-loop boundaries (fourth-order margin-series prediction, interpolated) and the C7 boundary, independent of the prime mover. Vertical line: $T=10.6$~s.}\label{fig:xsine}
\end{figure}

\begin{figure}[H]
\centering
\includegraphics{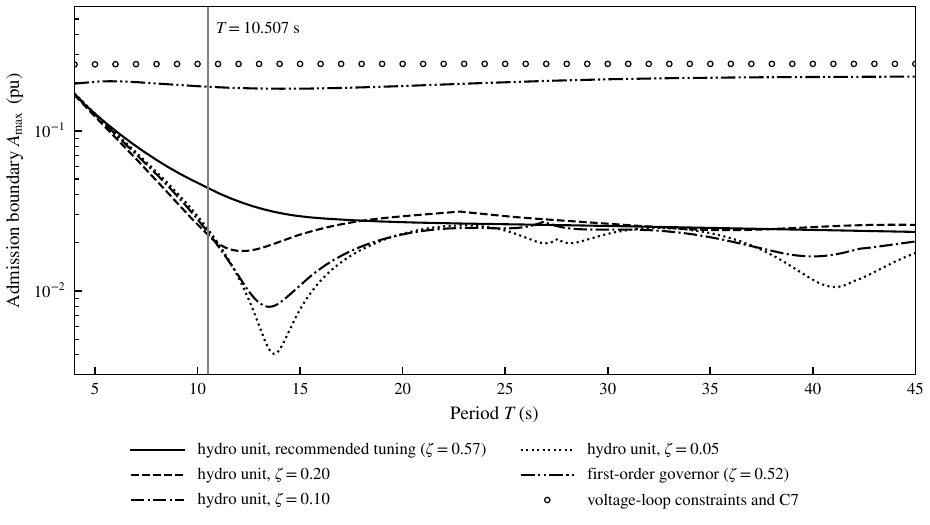}
\caption{With the measured template the third harmonic adds a second valley to the admission boundary $A_{\max}(T)$, near 41~s at $\zeta=0.05$. Lines and circles as in Figure~\ref{fig:xsine}. Vertical line: $T=\NTbar$~s. Results for $T<5.2$~s with fixed harmonics are a model extrapolation.}\label{fig:xmeas}
\end{figure}

\paragraph{Boundary against period.} The period is swept from 4 to 45~s. The voltage-loop boundaries are fourth-order margin-series predictions at $T=4,5,\dots,45$~s, interpolated in between. The admission boundary $A_{\max}(T)$ is the minimum of the constraint boundaries over all constraints (Figures~\ref{fig:xsine} and~\ref{fig:xmeas}, Table~\ref{tab:xamax}). Because the measured template keeps $\Nmkmax$ harmonics over the whole sweep, its highest harmonic exceeds 5~Hz below about 5.2~s and leaves the range of Assumption~\ref{asm:phasor}. The measured period $\NTbar$~s and the measured-template minima in Table~\ref{tab:xamax} lie above 5.2~s, inside that range.


\begin{table}[H]
\centering\small
\caption{Admission boundaries (MW) and binding constraints. ``Min.'': minimum over 4--45~s and its position. Cells with binding constraint C6 are interpolated fourth-order margin-series predictions. C1 is exact from the frequency response.}\label{tab:xamax}
\setlength{\tabcolsep}{4pt}
\begin{tabular}{@{}lrlrrlr@{}}
\toprule
 & \multicolumn{3}{c}{Sinusoidal} & \multicolumn{3}{c}{Measured} \\
\cmidrule(lr){2-4}\cmidrule(lr){5-7}
Prime mover and tuning & $T=10.6$~s & Constr. & Min. (position) & $T=\NTbar$~s & Constr. & Min. (position) \\
\midrule
Hydro, recommended & $\DAtenMWks$ & \Dbindks & $\DAminMWks$ ($\DTminks$~s) & $\DAtenMWkm$ & \Dbindkm & $\DAminMWkm$ ($\DTminkm$~s) \\
Hydro, $\zeta=0.20$ & $\DAtenMWps$ & \Dbindps & $\DAminMWps$ ($\DTminps$~s) & $\DAtenMWpm$ & \Dbindpm & $\DAminMWpm$ ($\DTminpm$~s) \\
Hydro, $\zeta=0.10$ & $\DAtenMWqs$ & \Dbindqs & $\DAminMWqs$ ($\DTminqs$~s) & $\DAtenMWqm$ & \Dbindqm & $\DAminMWqm$ ($\DTminqm$~s) \\
Hydro, $\zeta=0.05$ & $\DAtenMWrs$ & \Dbindrs & $\DAminMWrs$ ($\DTminrs$~s) & $\DAtenMWrm$ & \Dbindrm & $\DAminMWrm$ ($\DTminrm$~s) \\
First-order governor & $\DAtenMWbs$ & \Dbindbs & $\DAminMWbs$ ($\DTminbs$~s) & $\DAtenMWbm$ & \Dbindbm & $\DAminMWbm$ ($\DTminbm$~s) \\
Non-reheat steam & $\DAtenMWns$ & \Dbindns & $\DAminMWns$ ($\DTminns$~s) & $\DAtenMWnm$ & \Dbindnm & $\DAminMWnm$ ($\DTminnm$~s) \\
Reheat steam & $\DAtenMWss$ & \Dbindss & $\DAminMWss$ ($\DTminss$~s) & $\DAtenMWsm$ & \Dbindsm & $\DAminMWsm$ ($\DTminsm$~s) \\
\bottomrule
\end{tabular}
\end{table}

The lowest voltage-loop boundary hardly varies with the period, because the voltage loop decays in about 0.1~s and is quasi-static at all periods from 4 to 45~s. With the sinusoidal template it is $\Dvminsine$ to $\Dvmaxsine$~pu and always that of the tie current C6. At $T=10.6$~s, C6 binds for the first-order governor and the non-reheat turbine, and the frequency constraint binds below about $\DTcross$~s. The first-order governor mode ($\Dfb$~Hz, $\zeta=\Dzb$) lies outside the small-decay-rate regime of the single-pole approximation.

With the hydro unit, C1 binds at periods above 4.1~s. With weaker damping the valley is deeper and narrower, and for $\zeta=0.05$ its bottom is at \DTminrs~s, close to the mode period $1/f=\DTresr$~s. At $T=10.6$~s the hydro governor enlarges the frequency deviation instead of reducing it. At this period $|G_\omega(j\Omega)|$ is $\DGsixhylo$ to $\DGsixhyhi$ for the four hydro tunings, against $\DGinertsix$ without a governor. It is $\DGsixb$ for the first-order governor and $\DGsixs$ for the reheat turbine. The load frequency of 0.094~Hz is above the hydro mode frequencies ($\Dfk$ to $\Dfp$~Hz), away from every valley bottom.

The recommended tuning has the best damping, but its valley is at a longer period, $\DTminks$~s (sinusoidal). With the measured template its boundary keeps falling up to the end of the sweep at 45~s.

\paragraph{Load swing ratio.} The facility has $a_0=\VazeroMW\MW$ and $\bar T=\NTbar\s$. Its storage has the power limit $P_{\rm s}=\VPs\MW$ (Section~\ref{sec:aidc}), which gives $a_{\rm full}=\VagfullMW\MW$. With the measured template and $\zeta=0.20$, 0.10, and 0.05, the C1 boundary is $\VAdetMW$, $\VAdetMWTq$, and $\VAdetMWTr\MW$. All three tunings have $\varrho_0>1$ and $\varrho_{\rm full}>1$ (Definition~\ref{def:ratio}), which means that the rate must be reduced. At the recommended tuning, in contrast, the boundary is $\DAtenMWkm\MW$, between $a_{\rm full}$ and $a_0$, so the storage at its power limit suffices ($\varrho_{\rm full}<1$).

\paragraph{Thresholds, bands, and required damping.} The following results are for the sinusoidal template ($s_1=0.5$), constraint C1, and $k=1$. The conservative threshold (Proposition~\ref{prop:consth}) covers every fixed period from 4 to 45~s. It is computed on a grid of step $\DTGstep$~s, includes the error between grid points, and is rounded down.
\begin{table}[H]
\centering\small
\caption{Single-mode threshold (Proposition~\ref{prop:crit}~(2)), conservative threshold (Proposition~\ref{prop:consth}), and exact value (MW). Exact value: minimum of the C1 boundary of the full linear response near resonance, on a period grid of 0.02~s, at the period in ``Position.''}\label{tab:xthr}
\setlength{\tabcolsep}{4pt}
\begin{tabular}{@{}lrrrrrr@{}}
\toprule
Tuning & $\sigma$ (1/s) & Single-mode $a_{\rm th}$ & Exact & Position (s) & Conservative $a_{\rm cons}$ & Conservative/exact \\
\midrule
Hydro, recommended & $\Dsigk$ & $\DathMWk$ & $\DaexgMWk$ & $\DTexk$ & $\DaconsMWk$ & $\Daconsratk$\% \\
Hydro, $\zeta=0.20$ & $\Dsigp$ & $\DathMWp$ & $\DaexgMWp$ & $\DTexp$ & $\DaconsMWp$ & $\Daconsratp$\% \\
Hydro, $\zeta=0.10$ & $\Dsigq$ & $\DathMWq$ & $\DaexgMWq$ & $\DTexq$ & $\DaconsMWq$ & $\Daconsratq$\% \\
Hydro, $\zeta=0.05$ & $\Dsigr$ & $\DathMWr$ & $\DaexgMWr$ & $\DTexr$ & $\DaconsMWr$ & $\Daconsratr$\% \\
\bottomrule
\end{tabular}
\end{table}
The single-mode threshold exceeds the exact value for all tunings. The excess is at most 1.0\% at $\zeta=0.10$ and 0.05. It is 6\% to 8\% at $\zeta=0.20$ and the recommended tuning, where the peak is flat and the other poles, including the conjugate pole, contribute (the right side of \eqref{eq:resn}). With similar residues ($\Drwq$, $\Drwr$), $\sigma$ falling from $\Dsigq$ to $\Dsigr$ lowers the threshold from $\DathMWq$ to $\DathMWr$~MW, about in proportion. The conservative threshold is below the exact value for all tunings, lowered by at most $\Daconsgap\%$ by the error between grid points ($\zeta=0.05$). It is $\Daconsratk\%$ of the exact value for the recommended tuning and $\Daconsratq\%$ to $\Daconsratr\%$ for the other three.

\begin{figure}[H]
\centering
\includegraphics{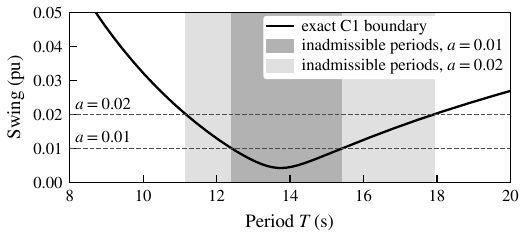}
\caption{At $\zeta=0.05$ the bands of inadmissible periods from the criterion match the periods at which the exact C1 boundary (solid line) lies below the swing (horizontal dashed line). Sinusoidal template.}\label{fig:xband}
\end{figure}

\begin{table}[H]
\centering\small
\caption{Bands of inadmissible periods (s, ``--'' means none) and required damping ratio (Proposition~\ref{prop:req}, \%). Exact: roots in the period of the exact C1 boundary equal to the swing. Criterion: Proposition~\ref{prop:crit}~(3).}\label{tab:xband}
\setlength{\tabcolsep}{4pt}
\begin{tabular}{@{}lllllrrr@{}}
\toprule
 & \multicolumn{2}{c}{$a=0.01$ (10~MW)} & \multicolumn{2}{c}{$a=0.02$ (20~MW)} & & \multicolumn{2}{c}{Required $\zeta$ (\%)} \\
\cmidrule(lr){2-3}\cmidrule(lr){4-5}\cmidrule(lr){7-8}
Tuning & Exact & Criterion & Exact & Criterion & Actual $\zeta$ (\%) & $a=0.01$ & $a=0.02$ \\
\midrule
Hydro, recommended & -- & -- & -- & -- & $\Dzpk$ & $\Dzrkf$ & $\Dzrkh$ \\
Hydro, $\zeta=0.20$ & -- & -- & $\Hxlph$--$\Hxhph$ & $\Dbflph$--$\Dbfhph$ & $\Dzpp$ & $\Dzrpf$ & $\Dzrph$ \\
Hydro, $\zeta=0.10$ & $\Hxlqf$--$\Hxhqf$ & $\Dbflqf$--$\Dbfhqf$ & $\Hxlqh$--$\Hxhqh$ & $\Dbflqh$--$\Dbfhqh$ & $\Dzpq$ & $\Dzrqf$ & $\Dzrqh$ \\
Hydro, $\zeta=0.05$ & $\Hxlrf$--$\Hxhrf$ & $\Dbflrf$--$\Dbfhrf$ & $\Hxlrh$--$\Hxhrh$ & $\Dbflrh$--$\Dbfhrh$ & $\Dzpr$ & $\Dzrrf$ & $\Dzrrh$ \\
\bottomrule
\end{tabular}
\end{table}
For $\zeta\le0.10$ the criterion's band edges in Table~\ref{tab:xband} are within 0.2~s of the exact ones. At $\zeta=0.20$, the swing $a=0.02$ (20~MW) is only slightly above the threshold \DathMWp~MW, which makes the band from the criterion too narrow. Every band occurs where the actual damping is below the required damping. The period $T=10.6$~s is outside every band, about 5\% from the nearest edge $\Hxlqh$~s ($\zeta=0.10$, $a=0.02$). Figure~\ref{fig:xband} compares the bands with the exact boundary for $\zeta=0.05$.

\paragraph{Measured template.} For $\zeta=0.05$, Proposition~\ref{prop:crit} is applied to the first three harmonics, with resonance periods $k/f$. In the table below, ``exact local minimum'' is the minimum of the exact C1 boundary near the resonance period. ``Full sufficient bound'' is $m_c/\sum_ks_k|G_c(jk\Omega)|$ (Proposition~\ref{prop:fbound}) at the period of this minimum.
\begin{center}\footnotesize
\begin{tabular}{@{}lrrrrr@{}}
\toprule
$k$ & $s_k$ & $k/f$ (s) & Single-harmonic threshold & Exact local minimum (position) & Full sufficient bound \\
\midrule
1 & $\Dska$ & $\DmTresa$ & $\Dmtha$ & $\Dmexa$ ($\DmexTa$~s) & $\Dmbnda$ \\
2 & $\Dskb$ & $\DmTresb$ & $\Dmthb$ & $\Dmexb$ ($\DmexTb$~s) & $\Dmbndb$ \\
3 & $\Dskc$ & $\DmTresc$ & $\Dmthc$ & $\Dmexc$ ($\DmexTc$~s) & $\Dmbndc$ \\
\bottomrule
\end{tabular}
\end{center}
Component 3 ($\Dskc$) produces a marked valley near $T\approx41$~s, and component 2 ($\Dskb$) a shallow one near $T\approx27$~s. At those periods the single-harmonic threshold exceeds the exact value because off-resonance harmonics still contribute. The full bound of Proposition~\ref{prop:fbound} (last column) is then needed, and it never exceeds the exact value.

\paragraph{Steam turbines.} The reheat loop ($\zeta=\Dzs$) has no lightly damped mode, but its prime mover follows the load only in part. At $T=10.6$~s its normalized gain $|G_{gt}(j\Omega)|/K$ is \Dgtsixs\ and its phase lag $\Dgphsixs^\circ$, whereas the first-order governor and the non-reheat turbine have gains of \Dgtsixb\ and \Dgtsixn\ and a lag of $\Dgphsixb^\circ$. The reheater causes the difference through the factor $(1+j\Omega F_{HP}T_{RH})/(1+j\Omega T_{RH})$, of magnitude $\Drhpart$ at this period. The frequency deviation is therefore $\DGrs$ times the static value and only $\Dgovred\%$ below the value without a governor. The reheat C1 boundary, $\DAoneMWss$~MW (sinusoidal) and $\DAoneMWsm$~MW (measured), binds below the voltage-loop boundaries. Over $T_{RH}=5$ to 10~s and $F_{HP}=0.25$ to 0.35, this boundary is $\DrAslo$ to $\DrAshi$~MW (sinusoidal) and $\DrAmlo$ to $\DrAmhi$~MW (measured), with $\zeta\ge\Drzlo$.

\begin{figure}[H]
\centering
\includegraphics{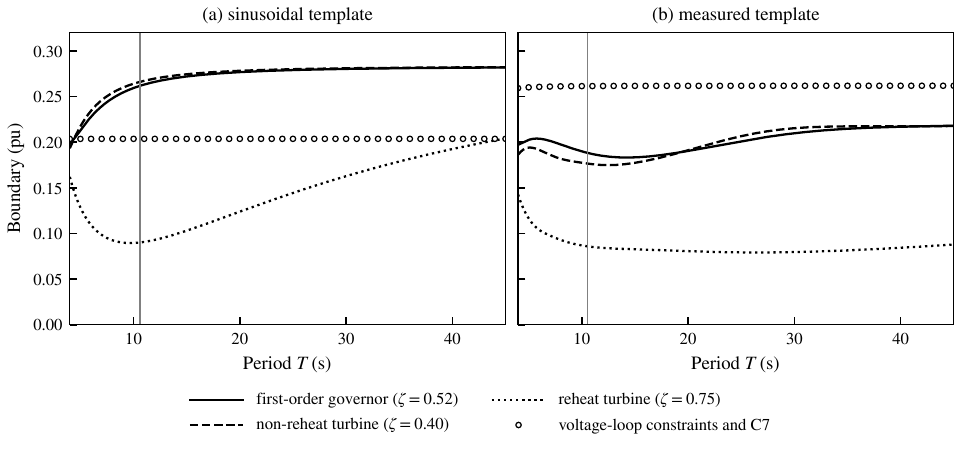}
\caption{The reheat turbine has the lowest frequency-loop boundary (smaller of C1 and C2) of the three prime movers at every period. Circles: smaller of the voltage-loop boundaries and the C7 boundary. Vertical lines: $T=10.6$~s in (a) and $T=\NTbar$~s in (b).}\label{fig:xsteam}
\end{figure}

The first-order governor model is optimistic: its frequency boundary is higher than that of the reheat turbine, and at periods above 4.2~s also higher than that of the hydro unit. At $T=10.6$~s with the sinusoidal template, the C1 boundary is $\DAoneMWbs$~MW with the first-order governor, $\DAoneMWss$~MW (about one third) with the reheat turbine, and $\DAoneMWps$ to $\DAoneMWks$~MW with the hydro unit. With the non-reheat turbine it is almost the same as with the first-order governor (Figure~\ref{fig:xsteam}).

\subsection{Example: the gas-unit data center island}\label{sec:gas}

In the self-supplied gas-unit island of Section~\ref{sec:scene}, onsite gas units supply the facility without a grid connection. The best documented off-grid designs use gas turbines or gas engines~\cite{cleanview2026,semianalysis2025}. Plant size, governor structure, and typical parameters come from public sources. One equivalent unit without storage is assumed.

\paragraph{System.} As on the two-bus island, a single equivalent unit supplies the facility bus through a short lossless line, so its electrical power equals the load. The facility is the only load, with mean power $\QPfacMW\MW$ at full rate and swing $a_0=\Qppmean\times\QPfacMW=\QazeroMW\MW$. The ratio $\Qppmean$ is that of the measured job, under the premises of Section~\ref{sec:aidc}. Plant sizes follow~\cite{semianalysis2025}: nine 30~MW aeroderivative gas turbines ($\QSgtMW\MW$) or 26 gas engines of 11~MW ($\QSenMW\MW$). In the source, seven of the turbines or 23 of the engines run in normal operation. Here all installed units are taken to be online. The frequency deviation may not exceed $\QmoneHz$~Hz (C1), and the mechanical power must stay between 30\% and 100\% of rating (C2). The facility is a power-electronic load, with $D=0$. For the gas engines the frequency loop is $G_\omega(s)=-1/(2Hs+D+G_{gt}(s))$ as in Section~\ref{sec:dinst}. The governor of the gas turbines also feeds back the electrical power, and their loop is given with the governor model below. Under this linear model (single unit, lossless network, governors as below) the loop is linear in the swing, and the first-order C1 boundary is the exact one. It is the admission boundary only while no limiter threshold is reached. For the gas turbines the valve rate limit is reached first at the worst-case periods (paragraph on the valve rate limit below).

\paragraph{Prime movers.} The gas turbine uses the GGOV1 model~\cite{pestr1}. The speed deviation and the electrical power, measured through $1/(1+T_{pe}s)$, form the error with droop $R$. The error passes through a proportional-integral controller, the actuator $1/(1+T_{act}s)$, and the turbine $K_{turb}/(1+T_bs)$. With $C(s)=(K_p+K_i/s)K_{turb}/\big((1+T_{act}s)(1+T_bs)\big)$ the mechanical power is $\Delta P_m=-C(s)\big(\Delta\omega+R\,\Delta P/(1+T_{pe}s)\big)$, and the loop becomes
\[
G_\omega(s)=-\frac{1+R\,C(s)/(1+T_{pe}s)}{2Hs+D+C(s)} .
\] Parameters follow the GovCT1 class of the Common Grid Model Exchange Standard (CGMES)~\cite{cgmes}: $R=0.04$ (electrical-power feedback), $T_{pe}=1$~s, $K_p=10$, $K_i=2$, $T_{act}=0.5$~s, $K_{turb}=1.5$, and $T_b=0.1$~s after~\cite{pestr1}. With $T_b=0.5$~s the loop is unstable at $H=1$ and 2~s. The gas engine uses the DEGOV model with isochronous control. It has the control box $(1+T_3s)/(1+T_1s+T_1T_2s^2)$, the actuator $K_{\rm a}(1+T_4s)/\big(s(1+T_5s)(1+T_6s)\big)$, and the combustion delay $T_D$ as a first-order Pad\'e approximation. Typical values~\cite{sommerville2021} are $T_1=0.2$, $T_2=0.1$, $T_3=0.5$, $T_4=1$, $T_5=0.1$, $T_6=0.2$, $T_D=0.01$~s, and $K_{\rm a}=1.2$, 1.6, and 2.4 for three performance levels. The sources give no measured inertia constant $H$ for either unit type, so $H$ is swept. For the gas turbine, $H$ is 1, 2, and 3~s. For the gas engine, $H$ is 1~s after~\cite{sommerville2021}, with 2~s for comparison.

\begin{table}[H]
\centering\small
\caption{Self-supplied gas-unit island: dominant mode, C1 boundary $A_{\min}$ at the worst-case period $T_{\rm wc}$, load swing ratio, periods with $\varrho_0>1$, and $q$ at $T_{\rm wc}$. $A_{\min}$ is peak-to-peak for the sinusoidal template, from the frequency response. Periods with $\varrho_0>1$ are not directly connectable (sweep to 45~s). For gas turbines $q$ is given for the dominant and the slowest mode.}\label{tab:gas}
\setlength{\tabcolsep}{3.5pt}
\begin{tabular}{@{}lrrrrrrrr@{}}
\toprule
Unit & $H$ (s) & $f$ (Hz) & $\zeta$ (\%) & $T_{\rm wc}$ (s) & $A_{\min}$ (MW) & $\varrho_0$ & Periods with $\varrho_0>1$ (s) & $q$ \\
\midrule
Gas turbine & $\QHga$ & $\Qfga$ & $\Qzga$ & $\QTwgas$ & $\QAmingas$ & $\Qratgas$ & $\QTlogas$--$\QThigas$ & $\Qqga$/$\Qqmaxga$ \\
Gas turbine & $\QHgt$ & $\Qfgt$ & $\Qzgt$ & $\QTwgts$ & $\QAmingts$ & $\Qratgts$ & $\QTlogts$--$\QThigts$ & $\Qqgt$/$\Qqmaxgt$ \\
Gas turbine & $\QHgb$ & $\Qfgb$ & $\Qzgb$ & $\QTwgbs$ & $\QAmingbs$ & $\Qratgbs$ & $\QTlogbs$--\GrHic & $\Qqgb$/$\Qqmaxgb$ \\
Gas engine, $K_{\rm a}=1.2$ & $\QHea$ & $\Qfea$ & $\Qzea$ & $\QTweas$ & $\QAmineas$ & $\Qrateas$ & $\QTloeas$--$\QThieas$ & $\Qqea$ \\
Gas engine, $K_{\rm a}=1.6$ & $\QHen$ & $\Qfen$ & $\Qzen$ & $\QTwens$ & $\QAminens$ & $\Qratens$ & $\QTloens$--$\QThiens$ & $\Qqen$ \\
Gas engine, $K_{\rm a}=2.4$ & $\QHeb$ & $\Qfeb$ & $\Qzeb$ & $\QTwebs$ & $\QAminebs$ & $\Qratebs$ & $\QTloebs$--\GrHie & $\Qqeb$ \\
Gas engine, $K_{\rm a}=1.6$ & $\QHec$ & $\Qfec$ & $\Qzec$ & $\QTwecs$ & $\QAminecs$ & $\Qratecs$ & $\QTloecs$--$\QThiecs$ & $\Qqec$ \\
\bottomrule
\end{tabular}
\end{table}

\begin{figure}[H]
\centering
\includegraphics[width=0.62\textwidth]{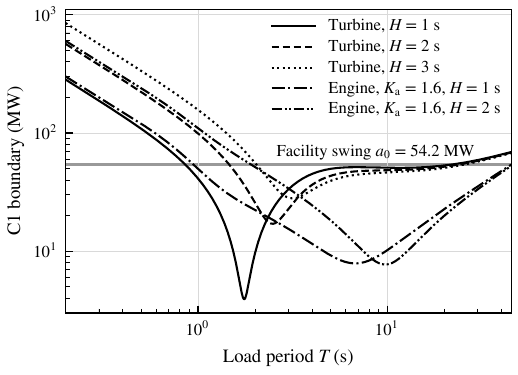}
\caption{On the self-supplied gas-unit island the steady-state C1 boundary is below the facility swing $a_0$ (gray line) over a range of periods, where the load swing ratio exceeds 1. Sinusoidal template, peak-to-peak, logarithmic scale.}\label{fig:gas}
\end{figure}

Figure~\ref{fig:gas} plots the C1 boundary against the load period. At the worst-case period the full-rate facility violates C1 in sustained operation for every unit of Table~\ref{tab:gas} ($\varrho_0>1$). Its swing is $\Qratgbs$ to $\Qratgas$ times the minimum C1 boundary for gas turbines and $\Qratebs$ to $\Qrateas$ times for gas engines. The governor modes lie in the 0.1 to 1~Hz range of measured iteration-level swings (Section~\ref{sec:scene}). A training load can therefore excite them although the island has no hydro unit and no water hammer. The mode of the gas turbine is formed by governor and rotor inertia, and as $H$ falls its frequency rises and its damping ratio falls. Table~\ref{tab:gas} also lists the periods at which the full-rate facility cannot be connected directly. For the gas turbines the valve rate limit moves the lower ends of these period ranges to \GrLoa, \GrLob, and \GrLoc~s for $H=1$, 2, and 3~s.

\paragraph{Droop signal.} The results above use the electrical power as the droop signal. Because it equals the load on this island, its feedback is outside the loop, and the poles are those of isochronous control. With droop on the valve stroke or on the governor output instead, the minimum C1 boundary is \GdLo\ to \GdHi~MW for $H=1$ to 3~s. With isochronous control it is \GdIsoLo\ to \GdIsoHi~MW. All these values are below the full-rate swing of \QazeroMW~MW. At the measured period the C1 boundary is \GdMeasLo\ to \GdMeasHi~MW with these droop signals and \GdIsoMeasLo\ to \GdIsoMeasHi~MW with isochronous control. Only the latter exceeds the full-rate swing.

\paragraph{Measured template.} The minimum C1 boundary is 2\% to 3\% lower than with the sinusoid on the gas turbines and 6\% to 18\% lower on the gas engines. The harmonics above 5~Hz are removed at each period without renormalization, and all swings are quoted for the full template. For the gas turbine at $H=2$~s the minimum C1 boundary is $\QAmingtm\MW$, with a load swing ratio of $\Qratgtm$. It occurs at 2.46~s, where the retained harmonics have 0.97 of the full peak-to-peak value. Under the frequency limit alone, the inadmissible periods extend from $\QTlogtm$~s to the end of the sweep at 45~s, against $\QTlogts$ to $\QThigts$~s with the sinusoid. The range is wider with the measured template, because the low harmonics of a long-period load add to its fundamental at one instant of the cycle. At a period of 45~s the harmonics 2 to 6 supply about \GtLowShare\% of the frequency peak. The harmonics near the governor mode lower the boundary by only about \GtNearPct\%. With the valve rate limit the minimum boundary is \GtRateMin~MW, and the inadmissible periods start at \GtRateLo~s.

\paragraph{Required reduction.} For every unit of Table~\ref{tab:gas} the C1 boundary is below the C2 boundary at every period of the sweep, and C2 never sets the boundary. The minimum C2 boundary is $\QCtwominga$, $\QCtwomingt$, and $\QCtwomingb\MW$ for the gas turbines with $H=1$, 2, and 3~s, and $\QCtwominec$ to $\QCtwomineb\MW$ for the gas engines. At the worst-case period (sinusoidal template) the swing has to be reduced by \GrSmc\ to \GrSma~MW for the gas turbines, where the valve rate limit sets the boundary. For the gas engines the reduction is $\Qbreqebs$ to $\Qbreqeas\MW$.

\paragraph{Decay and load acceptance.} On the gas turbines a deviation from the orbit persists over several cycles. On these units a smaller $H$ increases the per-cycle decay factor $q$, because the governor mode decays more slowly and the worst-case period becomes shorter (Table~\ref{tab:gas}). Load acceptance lies outside the linear model, because the step-load capability of a gas engine falls with its base load~\cite{sommerville2021}. The minimum power of the measured template is about $\QBL\%$ of the gas-engine rating of $\QSenMW\MW$. Near this base load the cited curve allows a load step of about \QLA\% of rating (\QLAMW~MW). The facility swing is \Qsteppct\% of rating and stays below this load step, so C1 sets the admissible swing of the gas-engine island.

\paragraph{Valve rate limit.} The governor models above are linear, but in the gas turbines the valve also has a rate limit. The GovCT1 class lists 0.10~pu/s as the typical limit on the valve opening and closing rate~\cite{cgmes}. The valve rate is proportional to the swing in the linear model, and for a given swing it falls at long periods. At periods below those in the first row of the following table, the rate limit is reached before the frequency limit, and at longer periods the frequency limit is reached first. The worst-case periods of Table~\ref{tab:gas}, at which the C1 boundary is lowest, are shorter than those in the first row. At this boundary the valve rate exceeds 0.10~pu/s (second row). Because Assumption~\ref{asm:limiter} lists the rate limit among the constraints, the swings in the third row are the admission boundaries at these periods.
\begin{center}\small
\begin{tabular}{@{}lrrr@{}}
\toprule
Gas turbine, sinusoidal template & $H=1$~s & $H=2$~s & $H=3$~s \\
\midrule
Period below which the rate limit is reached first (s) & \GrXa & \GrXb & \GrXc \\
Valve rate at the C1 boundary of Table~\ref{tab:gas} (pu/s) & 0.145 & 0.125 & 0.106 \\
Swing at which the rate reaches 0.10~pu/s at the worst-case period (MW) & \GrOnseta & \GrOnsetb & \GrOnsetc \\
Full-rate swing divided by this swing & \GrFulla & \GrFullb & \GrFullc \\
Smallest swing that reaches 0.5~Hz, rate clipped (MW) & 4.06 & 15.2 & 27.4 \\
Smallest swing that reaches 0.5~Hz, linear model (MW) & 3.94 & 17.1 & 28.0 \\
\bottomrule
\end{tabular}
\end{center}
The boundary set by the valve rate has its own minimum at a slightly shorter period. For $H=3$~s it is at 3.03 instead of 3.15~s and 0.25~MW lower. The C1 boundaries of Table~\ref{tab:gas} are the swings at which the frequency limit is reached if the rate is not limited.

The same model was also simulated in the time domain, with the actuator rate clipped at $\pm0.10$~pu/s and the sinusoidal template, starting from the equilibrium. Without the clipping, the simulation reproduces the linear boundaries. With it, the smallest swing that reaches the 0.5~Hz limit changes by $+3\%$, $-11\%$, and $-2\%$ (last two rows of the table above). For $H=2$~s the linear value is on the unsafe side, but with either value the full-rate swing of \QazeroMW~MW violates a limit. At the full-rate swing and $H=1$~s the simulated response does not settle on a periodic orbit. The grids of swing and period resolve the simulated values to about 2\%.

\subsection{Example: the two-machine system in the electromechanical band}\label{sec:band}

Unlike the two-bus island, the two-machine system of Appendix~\ref{app:twom} has an inter-machine mode. Studied at iteration periods of 0.2 to 10.6~s, it shows how a lightly damped mode between two machines affects the boundary. The constrained quantities come from the model linearized at the equilibrium, which makes $A^{(1)}$ in Table~\ref{tab:band2} a first-order boundary.

\paragraph{System.} G1 (first-order governor) connects to bus~2 through internal reactance $\EXGone$ and a double-circuit tie line ($\EXc$ and protection setting $\ESc$ per circuit). G2 (reheat turbine) and the facility are at bus~2. In normal operation $X_1=\EXoneN$ and the limit is the sum of both circuits. With one circuit out (N$-$1), $X_1=\EXoneF$ and the limit is one circuit's rating. With the dispatch unchanged, G2 carries half the bus~2 load. The facility has the mean power $\EPbarMW\MW$ and the unsmoothed full-rate swing $a_0=\EazeroMW\MW$, with a sinusoidal template of peak-to-peak value 1. A relative damping between the units (damper windings) corresponds to an inter-machine damping ratio of 5\% or 10\% in normal operation. Constraints apply to both frequencies, the bus~2 voltage, the tie-line apparent power, and the G2 valve. The tie-line apparent power has only an upper limit. It is checked instant by instant against the protection setting of the circuits in service ($\ESc$~pu after the outage, 1000~MVA base). The other constraints take the smaller of their two one-sided margins, which is conservative for voltage and valve. With the relative damping set for 5\% in normal operation, the inter-machine mode is at \EfimNa~Hz in normal operation and at \EfimFa~Hz with $\zeta=\EzimFa\%$ after the outage. The tie-line static margin is $\EmSNa$~MVA normally and $\EmSFa$~MVA after the outage.

\begin{table}[H]
\centering\small
\caption{Two-machine system: binding constraint, first-order boundary $A^{(1)}$ (MW), load swing ratio $\varrho_0=a_0/A^{(1)}$, inter-machine $q$, and ratio of onset peak to periodic-orbit peak. Linearized model, sinusoidal template, inter-machine damping ratio 5\% in normal operation. The binding constraint and the ratio refer to the grid limits alone.}\label{tab:band2}
\setlength{\tabcolsep}{3.5pt}
\begin{tabular}{@{}rlrrlrrrr@{}}
\toprule
 & \multicolumn{3}{c}{Normal operation} & \multicolumn{5}{c}{One tie-line circuit out (N$-$1)} \\
\cmidrule(lr){2-4}\cmidrule(lr){5-9}
$T$ (s) & Binding & $A^{(1)}$ & $\varrho_0$ & Binding & $A^{(1)}$ & $\varrho_0$ & $q$ (inter-machine) & Onset/steady peak \\
\midrule
$\ETa$ & \EbindNaa & $\EAdNaa$ & $\EratNaa$ & \EbindFaa & $\EAdFaa$ & $\EratFaa$ & $\EqimFaa$ & $\EonFaa$ \\
$\ETb$ & \EbindNab & $\EAdNab$ & $\EratNab$ & \EbindFab & $\EAdFab$ & $\EratFab$ & $\EqimFab$ & $\EonFab$ \\
$\ETc$ & \EbindNac & $\EAdNac$ & $\EratNac$ & \EbindFac & $\EAdFac$ & $\EratFac$ & $\EqimFac$ & $\EonFac$ \\
$\ETd$ & \EbindNad & $\EAdNad$ & $\EratNad$ & \EbindFad & $\EAdFad$ & $\EratFad$ & $\EqimFad$ & $\EonFad$ \\
$\ETe$ & \EbindNae & $\EAdNae$ & $\EratNae$ & \EbindFae & $\EAdFae$ & $\EratFae$ & $\EqimFae$ & $\EonFae$ \\
$\ETf$ & \EbindNaf & $\EAdNaf$ & $\EratNaf$ & \EbindFaf & $\EAdFaf$ & $\EratFaf$ & $\EqimFaf$ & $\EonFaf$ \\
$\ETg$ & \EbindNag & $\EAdNag$ & $\EratNag$ & \EbindFag & $\EAdFag$ & $\EratFag$ & $\EqimFag$ & $\EonFag$ \\
$\ETh$ & \EbindNah & $\EAdNah$ & $\EratNah$ & \EbindFah & $\EAdFah$ & $\EratFah$ & $0.001$ & $\EonFah$ \\
\bottomrule
\end{tabular}
\end{table}

\begin{figure}[!htbp]
\centering
\includegraphics[width=0.65\textwidth]{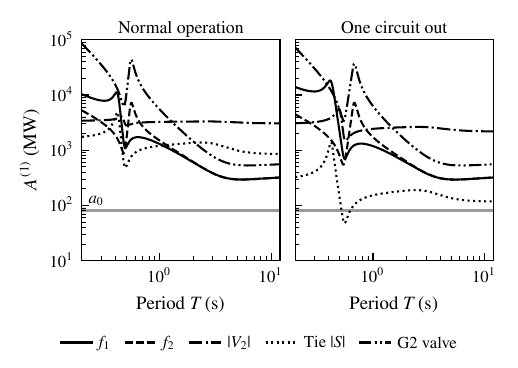}
\caption{After the outage of one tie-line circuit (right) the tie-line limit has the lowest first-order boundary of the two-machine system at every period. Left: normal operation. Linearized model, sinusoidal template, logarithmic scale. Horizontal line: unsmoothed full-rate facility swing $a_0$. The curves are the first-order boundaries of the five grid limits. $f_1$ and $f_2$: frequencies of G1 and G2. $|V_2|$: bus 2 voltage. Tie $|S|$: apparent power of the tie line.}\label{fig:band2}
\end{figure}

Figure~\ref{fig:band2} plots the first-order boundary of each constraint against the period. After the outage the tie-line margin falls to $\EmSFa$~MVA and the tie-line power binds at every period. The first-order boundary is lowest, $\EAdrFa\MW$, at the worst-case frequency $\EfrFa$~Hz (period $T_r=\ETrFa\s$ on the sweep grid), near the mode frequency $\EfimFa$~Hz. At this frequency the full-rate swing exceeds the boundary by the factor $\EratrFa$ and violates the limit in sustained operation. In a nonlinear integration of the full-rate swing at this period, the tie-line power peaks at 334~MVA, above the protection setting of 300~MVA. Its deviation from the equilibrium flow is 1.71 times the margin.

In normal operation the load swing ratio is at most $\EratNag$ at the tabulated periods. At five of them the grid boundary exceeds 600~MW, twice the mean power, which is the largest swing of a sinusoidal load that does not feed power back. At the eight tabulated periods the binding grid limit is the tie-line power up to 1~s, the G1 frequency at 2~s, and the G2 frequency from 5~s.

Raising the inter-machine damping ratio to about $\EzimFb\%$ lowers the load swing ratio to $\EratrFb$ at the new worst-case frequency of $\EfrFb$~Hz. The direction of this change agrees with Proposition~\ref{prop:req}. The single-pole approximation (Proposition~\ref{prop:crit}, residue, frequency, and margin fixed) predicts a ratio of about 0.86, whereas the computed $\EratrFb$ is larger. Appendix~\ref{app:twom} lists the peaks that occur while the swing starts from rest.

\subsection{Approach to the periodic orbit: the per-cycle decay factor}\label{sec:qbridge}

In the first cycles after connection the grid state is not yet on the orbit. Each modal component of the deviation decays by a fixed factor per cycle, the $q_i$ of \eqref{eq:q}.

Consider the first-order equation $M\dot z_1=J_{\rm eq}z_1+b\,s(t)$, and let the reduced Jacobian $J$ be diagonalizable with modal coordinates $\eta_i$ for the eigenvalues $\lambda_i$. After the algebraic variables are eliminated, the equation decouples into $\dot\eta_i=\lambda_i\eta_i+\beta_is(t)$. Let $\eta_i^{\rm ss}(t)$ be the component of the periodic orbit in mode $i$. The deviation $e_i=\eta_i-\eta_i^{\rm ss}$ satisfies $\dot e_i=\lambda_ie_i$, so $e_i\big((n+1)T\big)=e^{\lambda_iT}e_i(nT)$. Since $\eta_i^{\rm ss}$ has period $T$ and $q_i=|e^{\lambda_iT}|$, every initial value gives
\begin{equation}\label{eq:qdecay}
\big|\eta_i\big((n+1)T\big)-\eta_i^{\rm ss}(0)\big|=q_i\,\big|\eta_i(nT)-\eta_i^{\rm ss}(0)\big|,\qquad n=0,1,2,\dots
\end{equation}
Hence $q_i$, the Floquet multiplier modulus of Definition~\ref{def:per}, is the fraction of the deviation in mode $i$ that survives one cycle.

In the original coordinates the modal deviations superpose through the eigenvectors, and the norms differ by a constant set by the eigenvectors. Equation \eqref{eq:qdecay} holds for the linearized model. For the nonlinear model the approach to the orbit is a premise (Section~\ref{sec:def}).

\paragraph{Mode that sets the approach.} The factor $q_i$ depends only on the decay rate and the period. Resonance is set by $\sigma_i$ and $\omega_i$ of a lightly damped oscillatory mode, and the approach by the mode with the largest $q_i$, which may be another one. Let $q_1=\max_iq_i$ over all modes. After $n$ cycles the deviation of every mode is at most $q_1^n$ times its initial value. For a start from the equilibrium, the initial deviation of mode $i$ is $-\eta_i^{\rm ss}(0)$. This initial deviation is proportional to the input coefficient of the mode. It also depends on the distance of the load harmonics from the mode and on the phase of the load at the start. The effect on constraint $c$ is proportional to the output coefficient. The product of the two coefficients is the residue $r_{ci}$ of the partial-fraction form of $G_c$ (Section~\ref{sec:fr}). A slow mode with a small residue therefore contributes little to constraint $c$ during the approach, unless a load harmonic is close to it.

On the hydro island the approach takes several cycles, because the deviation is multiplied by $\Dmuk$ to $\Dmur$ per cycle at $T=\NTbar$~s (last column of Table~\ref{tab:xset}). For the first-order governor and the two steam turbines the factor is at most $\Dmus$, and a deviation is negligible after one cycle. For S5 of the IEEE 39-bus case at 808~MW under the rated rule, $q_1\approx0.11$ at the measured period (Section~\ref{sec:i39check}). The slowest mode of the hydro tuning with $\zeta=0.20$ is a non-oscillatory mode with decay time $\Hslowtau$~s (Section~\ref{sec:case3}), not the oscillatory mode at $\Hoschz$~Hz. In the per-unit transfer function from swing to frequency its residue is $\SlowResidue$, which makes the mode visible in the frequency constraint C1.

A shorter iteration period needs more cycles for the same decay, although the decay time in seconds is unchanged. In the two-machine system (Section~\ref{sec:band}) after the outage, the slowest mode keeps 0.96, 0.70, and 0.15 of a deviation per cycle at periods of 0.2, 2, and 10.6~s.

\section{Conclusions}

A grid that supplies a periodic training load in sustained operation moves on a forced periodic orbit. This paper has extended the security region to this orbit and has determined which swings the grid admits at each load period.

The orbit is analytic in the swing, but the margin of an operating limit need not be analytic. Under a nearly two-level load, the response peak that sets the margin at small swing can merge with a neighboring minimum and disappear. In a nondegenerate merger its height has a singular term of order three halves, and the margin series converges at most up to the swing of the merger. If the first-order response has a unique and nondegenerate peak, the first four coefficients of this series are explicit. The pointwise prediction expands the constrained quantity at fixed instants, where this singular term does not occur. It can therefore be used below and above the swing at which the peak disappears. Its margin error and the error of the boundary are bounded under the hypotheses of Proposition~\ref{prop:trunc}~(3) and Corollary~\ref{cor:berr}. To first order, both expansions give the same boundary. It is the smallest ratio of static margin to peak linear response per unit swing among the limits that apply at every instant.

Among the \SbN\ IEEE 39-bus instances with a binding operating limit, the fourth-order prediction errs by at most 0.5\% on \SbWithinN. The check by two directly computed orbits (Step~4 of Algorithm~1) is passed on these \SbWithinN\ and not on the other two. The first-order boundary errs by up to \SbOrdOneMax\% and is on the unsafe side on \SbOrdOneAboveN\ instances, mostly where a lower voltage limit binds. Bus voltage limits bind on \SxBindVoltN\ of the \SbN\ instances. If the reactive power of the facility swings in phase with the active power, with one fifth of its amplitude, the median change of the boundary is $-\RqDownMed\%$. In opposite phase the boundary rises on \RqUpN\ of the \SbN\ instances, by up to \RqUpMax\%. Of the \RqRuns\ cases with a reactive swing, the prediction errs by at most 0.5\% on \RqWithin. The check is passed on these \RkPass\ and not on the other six.

A swing limit without the period is incomplete, because the first-order boundary is low wherever the responses of the grid to the load harmonics add to a high peak. In the single-pole model with fixed residue and static margin, the smallest decay rate that admits a swing at every period is proportional to the swing. With the frequency response of~\cite{chaudhary2026}, the first-order boundary of a frequency limit under a sinusoidal load equals the capacity derived there. However, the boundary need not be lowest at the period of a mode. On the limit curve of Section~\ref{sec:i39curve} the boundary is lowest near 34~s. In the linear response the slow swing and its third harmonic reach the voltage reference there through the PSSs, whose only input is the electrical power of their units. At the sampled periods from \CurveTenLo\ to \CurveTenHi~s the predicted boundary is within 10\% of its lowest value. At the measured period of 10.5~s it is 18\% above this value. The position of the minimum depends on the PSS data and on the phases of the load harmonics. With the measured template reversed in time, the first-order boundary from 5 to 60~s is lowest at \TvLowT~s.

For practice, the admission boundary is an amplitude limit that depends on the load frequency. One peak-to-peak cap for a band of periods must not exceed the smallest boundary over the band, $A_{\rm lo}$. If $A_{\rm hi}$ is the largest boundary there, a cap equal to $A_{\rm lo}$ is below the boundary at any single period by at most the fraction $1-A_{\rm lo}/A_{\rm hi}$. The results hold for one facility at a fixed period, on a phasor model with analytic equations and at one fixed operating condition. Several facilities with different periods in general make the forcing quasi-periodic. The region for that case remains to be worked out.

\section*{Acknowledgment}
The authors formulated the problem, directed the research, and verified the results. They acknowledge the assistance of the generative AI system Claude (Anthropic) in programming and computation, in checking derivations and numerical results, and in drafting and editing the manuscript. The authors take full responsibility for the content.

\appendix
\section{Proofs}\label{app:proofs}

Most results are proved where they are stated. Appendix~\ref{app:pf-branch} gives the complete proof of Proposition~\ref{prop:branch}. Appendix~\ref{app:pf-margin} proves the regularity used in Theorem~\ref{thm:margin}~(1) and derives the third and the fourth coefficient. Appendix~\ref{app:pf-trunc} proves Proposition~\ref{prop:trunc}~(1) and~(2).
\subsection{Proof of Proposition~\ref{prop:branch}}\label{app:pf-branch}

Notation is as in Section~\ref{sec:theory}: dynamic equation $\dot x=f(x,y,\ell)$, algebraic equation $0=g(x,y,\ell)$, equilibrium $(x_0,y_0)$, load $\ell=\bar P+a\,s(t)$. Conditions (a) to (d) are those of the proposition. They require $f$ and $g$ analytic near the equilibrium, $g_y(x_0,y_0)$ nonsingular, all eigenvalues of the reduced Jacobian $J$ with negative real part, and $s$ continuous with period $T$.

\begin{proof}
\par\smallskip\noindent\textbf{Step 1: reduction to an ODE.} By condition~(b) and the analytic implicit function theorem, there exist a neighborhood $\mathcal U$ of the equilibrium and an analytic function $\phi$ with $g(x,\phi(x,\ell),\ell)=0$ in $\mathcal U$. After $\mathcal U$ is shrunk if necessary, $g_y$ is nonsingular on it by continuity and condition (b). Substitution into the dynamic equation gives $\dot x=\tilde F(x,\ell)$, where $\tilde F(x,\ell)=f(x,\phi(x,\ell),\ell)$. The function $\tilde F$ is analytic near $(x_0,\bar P)$. Differentiating $g(x,\phi,\ell)=0$ gives $\phi_x=-g_y^{-1}g_x$. Hence at $(x_0,\bar P)$, $\partial\tilde F/\partial x=f_x-f_yg_y^{-1}g_x=J$.

\par\smallskip\noindent\textbf{Step 2: the period map is analytic.} Let $x(t;\xi,a)$ denote the solution of $\dot x=\tilde F(x,\bar P+a\,s(t))$ with $x(0)=\xi$. By condition~(d), $s$ is continuous with period $T$. The right side of the equation is therefore analytic in $(x,a)$ and continuous in $t$. By the analytic dependence of solutions on initial values and parameters (Poincar\'e's theorem), $x(t;\xi,a)$ exists for $t\in[0,T]$ in a neighborhood of $(x_0,0)$. It is analytic in $(\xi,a)$ there. Hence the period map $P(\xi;a)=x(T;\xi,a)$ is analytic in this neighborhood.

\par\smallskip\noindent\textbf{Step 3: fixed point.} Let $G(\xi,a)=P(\xi;a)-\xi$. At $a=0$, $x_0$ is an equilibrium, so $G(x_0,0)=0$. At $(x_0,0)$, $\partial P/\partial\xi$ equals the solution matrix of the variational equation $\dot\delta=J\delta$ at $t=T$, that is, $e^{JT}$. Hence $\partial G/\partial\xi=e^{JT}-I$. By condition~(c), the eigenvalues $e^{\lambda_iT}$ of $e^{JT}$ all have modulus less than~1. None of them equals~1. The eigenvalues $e^{\lambda_iT}-1$ of $e^{JT}-I$ are therefore nonzero, and $e^{JT}-I$ is invertible. By the analytic implicit function theorem, there exist $a_{\rm loc}>0$ and a neighborhood $\mathcal V$ of $x_0$ such that for $|a|<a_{\rm loc}$ the equation $G(\xi,a)=0$ has a unique solution $\xi^\ast(a)$ in $\mathcal V$. The function $\xi^\ast(a)$ is analytic in $a$, and $\xi^\ast(0)=x_0$.

\par\smallskip\noindent\textbf{Step 4: periodic solution.} The trajectory that starts at the fixed point is $T$-periodic and analytic in $a$ and stays in $\mathcal U$, which gives conclusions (1), (2), and~(4). Define
\[
z_a(t)=\Big(x\big(t;\xi^\ast(a),a\big),\ \phi\big(x(t;\xi^\ast(a),a),\ \bar P+a\,s(t)\big)\Big).
\]
The right side of the equation has period $T$ in $t$, so $x(t+T;\xi^\ast,a)$ and $x(t;\xi^\ast,a)$ satisfy the same equation. Both equal $\xi^\ast$ at $t=0$, because $x(T;\xi^\ast,a)=P(\xi^\ast;a)=\xi^\ast$. By uniqueness of solutions the two coincide. Hence $z_a(t+T)=z_a(t)$. As a composition of analytic functions, $z_a$ is analytic in $a$. At $a=0$, $z_a$ equals the equilibrium. Uniqueness in (1) means that the $T$-periodic solution with initial value in $\mathcal V$ is the only one. The solution $x(t;\xi,a)$ is continuous in $(t,\xi,a)$ and equals $x_0$ for all $t$ at $(\xi,a)=(x_0,0)$. Since $s$ is bounded, the load $\ell_a(t)=\bar P+a\,s(t)$ stays near $\bar P$ for small $a$. Hence, after $a_{\rm loc}$ is reduced if necessary, the orbit stays in $\mathcal U$ for $t\in[0,T]$ and $g_y$ is nonsingular along $z_a$. This gives conclusion~(4).

\par\smallskip\noindent\textbf{Step 5: stability.} The Floquet multipliers of $z_a$ are the eigenvalues of the monodromy matrix $\Phi(a)=\partial P/\partial\xi\,\big(\xi^\ast(a);a\big)$ (Definition~\ref{def:per}). $\Phi(a)$ is continuous in $a$, and $\Phi(0)=e^{JT}$. The eigenvalues of a matrix depend continuously on the matrix. At $a=0$ the spectral radius is less than~1. Hence, after $a_{\rm loc}$ is reduced if necessary, the spectral radius remains less than~1 for $|a|<a_{\rm loc}$. This is conclusion~(3), and by the multiplier criterion (Section~\ref{sec:family}) $z_a$ is locally exponentially stable.
\end{proof}

\subsection{Regularity of \texorpdfstring{$\chi$}{chi} in Theorem~\ref{thm:margin}(1) and derivation of \texorpdfstring{$c_{c,3}$ and $c_{c,4}$}{c(c,3) and c(c,4)}}\label{app:pf-margin}

The coefficients $c_{c,n}$ of the margin series are the Taylor coefficients of the peak function $\chi_{\max}(a)=\max_t\chi(t,a)$ defined below. The proof of Theorem~\ref{thm:margin} (Steps~2 to~5) gives them up to $c_{c,3}$. This appendix adds the regularity of $\chi$ used in Step~4 of that proof and derives $c_{c,4}$.

\begin{proof}[Derivation]
\par\smallskip\noindent\textbf{Margin and $\chi_{\max}(a)$.} For an instantaneous constraint, $c_{c,n}$ is the coefficient of $a^{n-1}$ in $\chi_{\max}(a)$. Notation is as in Theorem~\ref{thm:margin}: $\varphi(t,a)=h_c(z_a(t),\ell_a(t))-h_c(z_0,\bar P)=\sum_{n\ge1}a^n\varphi_n(t)$. Define
\[
\chi(t,a)=\varphi_1(t)+a\varphi_2(t)+a^2\varphi_3(t)+a^3\varphi_4(t)+\cdots,\qquad \chi_{\max}(a)=\max_t\chi(t,a).
\]
For $a>0$, $\varphi(t,a)=a\,\chi(t,a)$, so $\max_t\varphi(t,a)=a\,\chi_{\max}(a)$. By Definition~\ref{def:margin}, the margin of an instantaneous constraint is
\[
g_c(a)=-\max_th_c\big(z_a(t),\ell_a(t)\big)=-h_c(z_0,\bar P)-\max_t\varphi(t,a)=m_c-a\,\chi_{\max}(a).
\]
Comparison with $g_c(a)=m_c-\sum_{n\ge1}c_{c,n}a^n$ gives $\chi_{\max}(a)=\sum_{n\ge1}c_{c,n}a^{n-1}$.

\par\smallskip\noindent\textbf{Regularity of $\chi$.} The function $\chi$ and its first two time derivatives are continuous on $[0,T]\times[0,\bar a]$ for some $\bar a>0$. When the template is a sum of finitely many harmonics, the right side of the equation is analytic in $(x,t,a)$. By the analytic dependence theorem, the solution $x(t;\xi,a)$ is locally jointly analytic. Uniqueness of solutions patches these neighborhoods together along one period. Composition with the analytic $\xi^\ast(a)$ shows that the periodic solution $z_a(t)$ is jointly analytic in $(t,a)$~\cite[Theorem~4.2]{teschl2012}. Since $\varphi(t,0)=0$, the quotient $\chi=\varphi/a$ is analytic in $(t,a)$ in a neighborhood of $[0,T]\times\{0\}$. By compactness there exists $\bar a>0$ such that $\chi$, $\chi_t$, and $\chi_{tt}$ are continuous on $[0,T]\times[0,\bar a]$.

\par\smallskip\noindent\textbf{Maximum point.} By Steps~3 and~4 of the proof of Theorem~\ref{thm:margin}, there exists $a_2>0$ with the following property. For $0\le a<a_2$ the maximum of $\chi(\cdot,a)$ over the whole period is attained only at the analytic instant $t^\ast(a)=t^\ast+\tau_1a+\tau_2a^2+O(a^3)$. Hence $\chi_{\max}(a)=\chi\big(t^\ast(a),a\big)$ for $0\le a<a_2$.

\par\smallskip\noindent\textbf{Expansion in powers of $a$.} Collecting powers of $a$ in $\chi(t^\ast(a),a)$ gives $c_{c,1}$ to $c_{c,4}$, and $\tau_2$ drops out of $c_{c,4}$. Write $\delta=t^\ast(a)-t^\ast=\tau_1a+\tau_2a^2+O(a^3)$. Expanding each $\varphi_n(t^\ast+\delta)$ at $t^\ast$ gives (all quantities below are evaluated at $t^\ast$)
\[
\chi_{\max}(a)=\sum_{n\ge1}a^{n-1}\Big(\varphi_n+\varphi_n'\delta+\tfrac12\varphi_n''\delta^2+\tfrac16\varphi_n'''\delta^3+\cdots\Big).
\]
The first-order condition gives $\tau_1$: $\chi_t(t^\ast+\delta,a)=\varphi_1''\delta+a\varphi_2'+O(a^2)=0$, so $\tau_1=-\varphi_2'/\varphi_1''$. Collecting terms by powers of $a$ and using $\varphi_1'=0$ gives the following.
\begin{itemize}
\item $a^0$: $\varphi_1$, that is, $c_{c,1}=k_c$.
\item $a^1$: $\varphi_2+\varphi_1'\tau_1=\varphi_2$, that is, $c_{c,2}=\varphi_2(t^\ast)$.
\item $a^2$: $\varphi_3+\varphi_2'\tau_1+\varphi_1'\tau_2+\tfrac12\varphi_1''\tau_1^2=\varphi_3-\dfrac{(\varphi_2')^2}{\varphi_1''}+\dfrac{(\varphi_2')^2}{2\varphi_1''}=\varphi_3-\dfrac{(\varphi_2')^2}{2\varphi_1''}$, that is, $c_{c,3}$.
\item $a^3$: $\varphi_4+\varphi_3'\tau_1+\varphi_2'\tau_2+\tfrac12\varphi_2''\tau_1^2+\varphi_1'\tau_3+\varphi_1''\tau_1\tau_2+\tfrac16\varphi_1'''\tau_1^3$. Here $\varphi_1'\tau_3=0$. The two terms that contain $\tau_2$ sum to $(\varphi_2'+\varphi_1''\tau_1)\tau_2=0$. Hence
\[
c_{c,4}=\varphi_4+\varphi_3'\tau_1+\tfrac12\varphi_2''\tau_1^2+\tfrac16\varphi_1'''\tau_1^3 .\qedhere
\]
\end{itemize}
\end{proof}

\subsection{Proof of Proposition~\ref{prop:trunc}(1) and~(2)}\label{app:pf-trunc}

Part (1) is a Cauchy estimate summed over the tail of the series. Part (2) identifies the singularities that can limit the radius of convergence $\rho_c$ of the local margin branch. A fold of the family of periodic orbits need not limit $\rho_c$, and a singularity of the constraint function alone can limit it.

\begin{proof}[Proof of (1): remainder bound]
Write $p(a)=\sum_nc_na^n$. Since $\rho'$ is below the radius of convergence $\rho$, $p$ is analytic on the closed disk $|a|\le\rho'$. By hypothesis, $|p|\le\bar M$ on the circle $|a|=\rho'$. The Cauchy estimate gives $|c_n|\le\bar M/\rho'^n$. Hence for $0\le a<\rho'$,
\[
|R_N(a)|=\Big|\sum_{n>N}c_na^n\Big|\le\bar M\sum_{n>N}\Big(\frac a{\rho'}\Big)^n=\bar M\,\frac{(a/\rho')^{N+1}}{1-a/\rho'} .
\]
This is (1).
\end{proof}

\begin{proof}[Proof of (2): radius of convergence and singularities]
The radius of convergence of a power series equals the distance from the expansion point to the nearest singularity of its sum. This follows from the Cauchy-Hadamard theorem and analytic continuation. Below, $\rho_z$ denotes the radius of convergence in $a$ of the family of periodic orbits $z_a$. Likewise $\rho_{t^\ast}$ is the radius of convergence in $a$ of the stationary-point branch $t^\ast(a)$ of Proposition~\ref{prop:trunc}(2). $\rho_h$ is the radius in $a$ set by the singularities of the constraint function $h_c$ itself along the family of periodic orbits.

\par\smallskip\noindent\textbf{Fold-point limit $\rho_z$.} The radius $\rho_z$ does not exceed the distance to a fold point of the family of periodic orbits. At a fold point (including the voltage collapse point), the family cannot be continued along the real axis to a larger swing. There the implicit function theorem used in the proof of Proposition~\ref{prop:branch} no longer applies. Either $g_y$ is singular along the periodic solution (Step~1), or $\partial G/\partial\xi$ is singular (Step~3). The family of periodic orbits is not analytic at the fold point, for the following reason. If it were analytic there, its power series at that point would give values on both sides of the point. By the identity theorem for analytic functions, these values satisfy the equation on both sides. The family could then be continued past the fold point, which contradicts the definition of a fold point. Hence $\rho_z$ does not exceed the distance to the fold point. This conclusion uses only the failure of analytic continuation at the fold.

\par\smallskip\noindent\textbf{Local margin branch.} The margin along the stationary-point branch $t^\ast(a)$ is holomorphic on a disk under two conditions. The branch is single-valued and holomorphic there, and its graph stays inside the joint domain of holomorphy of $\chi$. When the instant of least margin is unique and nondegenerate, Appendix~\ref{app:pf-margin} gives locally $g_c(a)=m_c-a\,\chi(t^\ast(a),a)$. Suppose $t^\ast$ has been continued as a single-valued holomorphic function to a disk. If its graph lies in the joint domain of holomorphy of $\chi$, the composite is holomorphic on that disk.

\par\smallskip\noindent\textbf{Relation between the radii.} If the graph of $t^\ast$ stays in the domain of holomorphy of $\chi$, then $\rho_c\ge\min(\rho_z,\rho_{t^\ast},\rho_h)$. The radius can be larger, because a singularity of the family can cancel in the constrained quantity. The margin of nonnegative load power, for example, does not contain the grid state. It is linear in the swing, and its $\rho_c$ is infinite, whatever the family of periodic orbits. The radius can also be set by $\rho_h$ alone, if $h_c$ is singular at a complex state that the orbit takes for a swing inside the circle of radius $\rho_z$.

\par\smallskip\noindent\textbf{Range where the margin series applies.} Besides $\rho_c$, three further swings, $a_{\rm lim}$, $a_{\rm sw}$, and $a_{\rm ex}$, limit the range where the margin series applies. When a limiter or a valve leaves the mode that it has at the equilibrium, the model itself changes. The series describes the model in that mode and represents the real system only for $a<a_{\rm lim}$. At $a_{\rm sw}$ the instant of least margin either switches or degenerates. In a switch, the peak of the constrained quantity is the maximum of two analytic functions, and the margin is the minimum of two analytic functions. In a degeneration, the instant of least margin can split into two instants (example after Theorem~\ref{thm:margin}). In both cases the margin need not be analytic at $a_{\rm sw}$. Below all four swings, Theorem~\ref{thm:margin}(4) proves that the series is the margin. Beyond $a_{\rm ex}$ the margin of Definition~\ref{def:margin} is undefined, even where the series continues analytically. The linear margin of nonnegative load power is an example. These three limits, together with $\rho_c$ above, give the range $a<\min(\rho_c,a_{\rm lim},a_{\rm sw},a_{\rm ex})$ stated after Proposition~\ref{prop:trunc}.
\end{proof}

\section{Extraction of the measured template and the systematic error of fixed-segment superposition}\label{app:template}

All measured-template results use the iteration-aligned template, except those for the IEEE 39-bus system. For the gas-unit island, the harmonics above 5~Hz are dropped at each period (Assumption~\ref{asm:phasor}). A sinusoid is used for the two-machine system (Section~\ref{sec:band}). For the iteration-aligned template, the start of each iteration is found from the upward zero crossings of the mean-removed power, and each iteration is resampled at 256 points.

\paragraph{Data.} Section~\ref{sec:aidc} describes the record and its limits. The public catalog~\cite{vercellino2026} holds records at 0.1~s and 0.2~s, and this paper uses the 0.2~s record of one 16-node job over 12 minutes. The folder \nolinkurl{paper-archive} of the repository~\cite{grip2026} holds the cleaned file \nolinkurl{llama2_70b_lora_16n_slurm10742842_train12min.csv.gz}, whose column \texttt{total\_kW} is used.

\paragraph{Step 1: locate each iteration.} Iteration starts are upward zero crossings of the mean-removed power, found with a threshold and hysteresis.
\begin{enumerate}
\item Let $w_i$ be the power at sample $i$ and $x_i$ its deviation from the record mean.
\item An iteration starts where $x$ crosses from negative to positive. A crossing counts only after $x$ exceeds half of the upper quartile of $x$. We then return to the nearest preceding pair $x_{j-1}\le0<x_j$ and interpolate the crossing time linearly, which lets a start fall between samples.
\item Hysteresis: after a confirmed crossing, $x$ must fall below half of the lower quartile of $x$ before the next start is sought. This keeps noise near zero from splitting one iteration.
\end{enumerate}

\paragraph{Example.} The record gives $\Nups$ starts, i.e. $\NKit$ complete iterations, with mean length $\bar T=\NTbar$~s, shortest $\NTmn$~s, and longest $\NTmx$~s.

\paragraph{Step 2: align by iteration.} Each iteration is rescaled to unit length before averaging. It is sampled at 256 equally spaced points over its own length by linear interpolation, and its own mean is removed. The iterations are averaged point by point, and the average is divided by its peak-to-peak value. This average is written as a Fourier series in the normalized time $\theta$ and truncated. After truncation the peak-to-peak value differs from 1 by less than 0.04\%. The results of this paper for the measured template refer to an average cycle and not to single iterations. The peak-to-peak power of the single iterations, relative to the record mean, has a median of 0.267. It is at most 0.281 on 60 of the 68 iterations and between 0.346 and 0.460 on the other eight, mostly because of short spikes. After a running mean over 1~s, all but one are at most 0.305.

Rescaling each iteration to unit length places its start and its end at the same normalized times in every iteration. The rescaling aligns the boundary between the compute and communication segments across iterations only if that boundary sits at the same normalized time in every iteration (the proportional-scaling condition). When the length variation is concentrated in one segment (for example communication waiting), proportional resampling misaligns the structure inside the segments.

\paragraph{Example.} The series is $\varsigma(\theta)=\sum_{k=1}^{\Nmkmax}2\Re\big(\hat s_ke^{j2\pi k\theta}\big)$, with maximum $s_+=\Nmsmax$ and minimum $-s_-=\Nmsmin$. The first six amplitudes are $\Nmska$, $\Nmskb$, $\Nmskc$, $\Nmskd$, $\Nmske$, and $\Nmskf$. Component $\Nmkmax$ has frequency $\Nmfmax$~Hz (with $\bar T$), the last below the Nyquist frequency of the 0.2~s sampling (half of the sampling frequency). The residual of each resampled iteration is measured against the mean shape $u$. The mean-removed iteration $j$, written $\xi_j$, is fitted by $b_ju$ with $b_j=\langle\xi_j,u\rangle/\langle u,u\rangle$, and the residual is the standard deviation of $\xi_j-b_ju$ divided by that of $u$. This residual has median $\Dresmed$\% and maximum $\Dresmax$\% at the longest iteration ($\DresTmax$~s).

Table~\ref{tab:tplcoef} lists the complex coefficients of all $\Nmkmax$ harmonics. With them and the first-order formulas of Section~\ref{sec:fr}, the first-order periodic orbit and the gains $k_c$ can be recomputed without the raw data.

\begin{table}[H]
\centering\small
\caption{Complex Fourier coefficients $\hat s_k$ of the iteration-aligned measured template ($\varsigma(\theta)=\sum_{k\ge1}2\Re(\hat s_ke^{j2\pi k\theta})$, peak-to-peak value 1, frequencies computed with $\bar T=\NTbar$~s)}\label{tab:tplcoef}
\begin{tabular}{@{}rr>{$}r<{$}>{$}r<{$}r>{$}r<{$}@{}}
\toprule
$k$ & Frequency (Hz) & \multicolumn{1}{r}{$\Re\hat s_k$} & \multicolumn{1}{r}{$\Im\hat s_k$} & Amplitude $2|\hat s_k|$ & \multicolumn{1}{r@{}}{Phase $\arg\hat s_k$ ($^\circ$)} \\
\midrule
1 & 0.095 & -0.02712 & -0.25703 & 0.5169 & -96.0 \\
2 & 0.190 & +0.03314 & -0.00161 & 0.0664 & -2.8 \\
3 & 0.286 & -0.03005 & -0.07139 & 0.1549 & -112.8 \\
4 & 0.381 & +0.03212 & -0.00966 & 0.0671 & -16.7 \\
5 & 0.476 & -0.02313 & -0.02031 & 0.0616 & -138.7 \\
6 & 0.571 & +0.01967 & -0.01807 & 0.0534 & -42.6 \\
7 & 0.666 & -0.00911 & -0.00008 & 0.0182 & -179.5 \\
8 & 0.761 & +0.00399 & -0.01277 & 0.0268 & -72.6 \\
9 & 0.857 & -0.00002 & +0.00096 & 0.0019 & +91.1 \\
10 & 0.952 & -0.00086 & -0.00159 & 0.0036 & -118.4 \\
11 & 1.047 & -0.00055 & -0.00060 & 0.0016 & -132.5 \\
12 & 1.142 & +0.00284 & +0.00159 & 0.0065 & +29.2 \\
13 & 1.237 & -0.00323 & +0.00163 & 0.0072 & +153.2 \\
14 & 1.332 & +0.00307 & -0.00120 & 0.0066 & -21.3 \\
15 & 1.428 & -0.00159 & +0.00403 & 0.0087 & +111.6 \\
16 & 1.523 & -0.00025 & -0.00204 & 0.0041 & -97.0 \\
17 & 1.618 & +0.00099 & +0.00289 & 0.0061 & +71.1 \\
18 & 1.713 & -0.00142 & -0.00032 & 0.0029 & -167.4 \\
19 & 1.808 & +0.00091 & +0.00052 & 0.0021 & +30.0 \\
20 & 1.903 & -0.00037 & +0.00036 & 0.0010 & +136.1 \\
21 & 1.999 & -0.00003 & -0.00001 & 0.0001 & -167.2 \\
22 & 2.094 & +0.00003 & -0.00041 & 0.0008 & -85.6 \\
23 & 2.189 & +0.00001 & +0.00035 & 0.0007 & +88.2 \\
24 & 2.284 & -0.00039 & -0.00055 & 0.0014 & -125.0 \\
25 & 2.379 & +0.00041 & +0.00011 & 0.0009 & +15.0 \\
26 & 2.475 & -0.00046 & -0.00008 & 0.0009 & -170.5 \\
\bottomrule
\end{tabular}
\end{table}

\paragraph{Step 3: systematic error of fixed-segment superposition.} Fixed-segment superposition with one segment per iteration gives the correct mean waveform only when the iteration length is constant and is an integer multiple of the sampling interval. Alignment by iteration needs neither condition, but it needs the proportional-scaling condition of Step~2.

\paragraph{Example.} Cutting the record at the autocorrelation lag flattens the waveform and changes the binding constraint.
\begin{enumerate}
\item Over lags from 20 to 199 samples (excluding the neighborhood of zero lag), the autocorrelation peaks at $\Nlagn$ samples, i.e. $\Nlag$~s. Since a lag is an integer multiple of the sampling interval, this is the period rounded to the sampling grid.
\item The mean iteration length $\NTbar$~s is shorter than $\Nlag$~s by $\Ndlag$~s. With $\Nnseg$ segments of $\Nlag$~s, each later segment's iteration starts about $\Ndlag$~s earlier relative to the segment start. In the last segment the accumulated advance is about $\Ndrift$~s, more than half a period.
\item The peaks and troughs of the segments then fall at different positions, partly cancel, and flatten the average. Fixed-segment superposition gives $s_+=\Nfosmax$ and $-s_-=\Nfosmin$, against $\Nmsmax$ and $\Nmsmin$ after alignment by iteration. The third amplitude is $\Nfoskc$ and $\Nmskc$, respectively.
\item With the lag \Nlag\ s as template period, fixed-segment superposition makes C6 binding, with boundary \NfobindMW~MW. After alignment by iteration, C1$+$ is binding, with boundary $\NmbindMW\MW$, and the C1$+$ boundary falls from 0.289 to 0.188~pu. The two boundaries are close in MW but belong to different constraints, and the two computations differ in both template and period.
\end{enumerate}

\section{The two-machine system}\label{app:twom}

All quantities of the two-machine system of Section~\ref{sec:band} are in per unit (pu) on a 1000~MVA base. The system frequency is 60~Hz. The folder \nolinkurl{paper-archive} of the repository~\cite{grip2026} holds the same parameters and equations.

\paragraph{Structure.} The system has two synchronous units connected at bus 2, with unit G1 behind a double-circuit tie line. G1 has internal voltage $E_1=1.05$ and is connected to bus 2 through its internal reactance $X_{G1}=\EXGone$ and the tie line. Each circuit of the tie line has reactance $X_c=\EXc$ and protection setting $S_c=\ESc$. Here $X_1$ is the total reactance between the internal voltage of G1 and bus 2. In normal operation $X_1=X_{G1}+X_c/2=\EXoneN$ and the tie-line limit is $2S_c$. With one circuit out, $X_1=X_{G1}+X_c=\EXoneF$ and the limit is $S_c$. The double-circuit structure and the rating of the tie line are chosen for this example. Unit G2 has internal voltage $E_2=1.03$ and is connected to bus 2 through $X_2=0.30$. Bus 2 supplies the facility $\ell(t)$ and a constant-power load $0.20+j0.05$ (active plus reactive power, pu). The mean power of the facility is $\EPbarMW\MW$. G2 carries half of the bus 2 load and G1 carries the rest.

\paragraph{Equations.} The model has six states, with the rotor of G1 as the angle reference. The state is $x=(\omega_1,P_{m1},\delta_{21},\omega_2,P_{v2},x_{\rm RH})$. Here $\omega_1$ and $\omega_2$ are the speeds of the two units (pu), and $P_{m1}$ is the mechanical power of G1. Further, $\delta_{21}$ is the rotor angle of G2 relative to G1, $P_{v2}$ is the valve power of G2, $x_{\rm RH}$ is the reheater state, and $\omega_0$ is the rated angular frequency. The equations are
\[
\begin{aligned}
2H_1\dot\omega_1&=P_{m1}-P_{e1}-D_1(\omega_1-1)+D_s(\omega_2-\omega_1),\qquad T_{g1}\dot P_{m1}=P_{\rm ref1}-K_1(\omega_1-1)-P_{m1},\\
2H_2\dot\omega_2&=P_{m2}-P_{e2}-D_2(\omega_2-1)-D_s(\omega_2-\omega_1),\qquad \dot\delta_{21}=\omega_0(\omega_2-\omega_1),\\
T_{g2}\dot P_{v2}&=P_{\rm ref2}-K_2(\omega_2-1)-P_{v2},\qquad T_{\rm RH}\dot x_{\rm RH}=P_{v2}-x_{\rm RH},
\end{aligned}
\]
with $P_{m2}=0.3P_{v2}+0.7x_{\rm RH}$ the mechanical power of G2. Here $H_1$ and $H_2$ are the inertia constants, $D_1$ and $D_2$ the damping coefficients, $T_{g1}$ and $T_{g2}$ the governor time constants, and $T_{\rm RH}$ the reheater time constant. Each governor has a setpoint, $P_{\rm ref1}$ or $P_{\rm ref2}$, and a gain, $K_1$ or $K_2$. For G1, $H_1=4$~s, $D_1=1$, $K_1=16$, and $T_{g1}=0.5$~s. For G2, $H_2=3$~s, $D_2=1$, $K_2=7$, $T_{g2}=0.3$~s, and $T_{\rm RH}=7$~s. The bus 2 voltage follows in closed form from the Thevenin equivalents of the two units (internal voltage behind $X_1$ and $X_2$) together with the algebraic equation of~\eqref{eq:dae}. Network currents determine the electrical powers $P_{e1}$ and $P_{e2}$ of the two units. A relative damping $D_s$ between the units represents the damper windings. With $D_s=\EDsa$ or $\EDsb$ the inter-machine mode has a damping ratio of 5\% or 10\% in normal operation, and the same $D_s$ is used with one circuit out.

\paragraph{Constraints.} Five limits are checked.
\begin{itemize}
\item The frequency deviation of G1 does not exceed 0.5~Hz.
\item The frequency deviation of G2 does not exceed 0.5~Hz.
\item The bus 2 voltage stays between 0.95 and 1.05~pu.
\item The apparent power of the tie line at the bus 2 end does not exceed the limit.
\item The G2 valve stays between 150 and 350~MW.
\end{itemize}
Each constraint except the tie line is checked on both sides by signed deviation. The tie line has only an upper limit, and a deviation below the equilibrium flow does not count as a violation. For the voltage and the valve, the smaller of the two one-sided margins is taken, which is conservative. The frequency constraints are symmetric. The facility power must also stay nonnegative, which limits the swing of a sinusoidal load to twice the mean power.

\paragraph{Input channels and computation.} The swing channel takes $\ell$ as input. The model is linearized at the equilibrium by central differences. On the linearized model the periodic orbit is the steady-state response at the load harmonics (Section~\ref{sec:fr}). The response at the start of the swing adds the free response from the equilibrium, which decays as in \eqref{eq:qdecay}.

\paragraph{Start of the swing.} A start from rest adds almost nothing to the periodic-orbit peak at the worst-case period of Section~\ref{sec:band}. The cycle-$n$ peak is the largest absolute value of the constrained quantity in cycle $n$, counted from zero. The onset peak is the largest of these values over the whole simulation. At $T_r$ the cycle-0 peak is $\EonzeroFa$ times the periodic-orbit peak, and the peak is within 1\% of it after about $\EnsetFa$ cycles. The largest ratio of a cycle peak to the periodic-orbit peak is $\EsupkFa$ (cycle $\EsupknFa$). With a load swing ratio of $\EratrFa$ the full-rate swing violates the limit in sustained operation. At about $\EzimFb\%$ damping the largest ratio of the peaks is $\EsupkFb$. The largest onset peak over static margin, over all constraints at full rate, is then $\EsuresFb$, and no limit is violated.

Off resonance the onset peak can exceed the periodic-orbit peak, by a factor of up to $\EonFab$ in Table~\ref{tab:band2}. In the linearized model at full rate, peak over static margin equals $\varrho_0$ times onset peak over periodic-orbit peak. After the outage this product is at most $\EratFad\times\EonFad$ (at $T=\ETd$~s) at the tabulated periods, which is below 1. The tie-line power after the outage therefore stays within its limit during the onset at every tabulated period. The other constraints, each checked against its own side, stay within their limits as well. Over all five constraints, the largest onset peak over margin is $\EsuallN$ (\EsuallCN, $T=\EsuallTN$~s) normally and $\EsuallF$ (\EsuallCF, $T=\EsuallTF$~s, normal damping $\EsuallzF\%$) after the outage. The simulation covers at least 6 cycles and 8 slowest time constants, with 256 samples per cycle. Between the tabulated periods, however, the onset can exceed a limit that the periodic orbit meets. At $T=\OnT$~s after the outage, the periodic-orbit peak of the tie-line power in the nonlinear model is \OnPeriodic~MVA at the full-rate swing, below the limit of \OnLimit~MVA. A start from rest reaches \OnPeak~MVA in cycle~\OnCycle\ and exceeds the limit for \OnMsA\ and \OnMsB~ms in two successive cycles.

\section{Supplementary material for the IEEE 39-bus case}\label{app:i39sup}

For the case of Section~\ref{sec:ieee39}, the branch impedances and the unit data come from the IEEE 39-bus case of ANDES~\cite{cui2021andes}. Only the lower valve limits differ: they are zero at unit 30 and 28\% to 30\% of rated capacity at the other units. At unit 37, whose lower valve limit binds on four instances, it is 169.2~MW. Rated capacity is the maximum active power of a unit in these data. The upper valve limits of the case are 1.05~pu on the machine base, and 1.01~pu at unit 30. These are \AuxValveLo\% of rated capacity at unit 30 and \AuxValveSec\% to \AuxValveHi\% at the other units. If every upper limit above 105\% of rated capacity is reduced to 105\%, unit 38 reaches its valve limit first on \VuN\ of the \SbN\ instances (Section~\ref{sec:i39model}). With the limits of the case, a voltage limit binds on all \VuN. Along the continuation from zero swing, all orbits of these instances are stable, and the check of Step~4 is passed on each of them. In these data the leakage reactance exceeds the subtransient reactance at nine of the ten units, and these values were used unchanged. With the leakage reactance set equal to the subtransient reactance, the boundary of L02 is \XlDrop\% lower. The branch ratings are those of the IEEE 39-bus case of MATPOWER~\cite{zimmerman2011}. The case files and all output files are in the folder \nolinkurl{paper-archive} of the repository~\cite{grip2026}.

\paragraph{Restoration stages.} The case uses stages S5 to S9 of a restoration sequence, with 7, 9, 14, 17, and 21 energized buses and 3, 3, 4, 5, and 7 units. Table~\ref{tab:i39stages} lists the buses, units, and loads. The facility is connected to bus 29 in addition to the load listed there. The listed load of bus 29, 250~MW and 23.7~Mvar, is the load of 283.5~MW and 26.9~Mvar of the MATPOWER case scaled to 250~MW. The ANDES case has 126.9~Mvar at this bus. All other loads of the table have the same values in both cases. The loads of the table draw constant power. The mean reactive power of the facility is zero in all computations.

\begin{table}[H]
\centering\small
\caption{Restoration stages of the IEEE 39-bus case. Each stage contains the one before it, with all branches of the standard system between energized buses. The totals include all stages up to the one listed and leave out the facility.}\label{tab:i39stages}
\begin{tabular}{@{}llllr@{}}
\toprule
Stage&Buses added&Units added&Loads added: bus (MW, Mvar)&Total (MW, Mvar)\\
\midrule
S5&2, 25, 26, 29, 30, 37, 38&30, 37, 38&25 (224, 47.2), 26 (139, 17), 29 (250, 23.7)&613, 88\\
S6&27, 28&none&27 (281, 75.5), 28 (206, 27.6)&1100, 191\\
S7&16, 17, 23, 24, 36&36&16 (329, 32.3), 23 (247.5, 84.6)&1677, 308\\
S8&21, 22, 35&35&21 (274, 115), 24 (308.6, $-92.2$)&2259, 331\\
S9&19, 20, 33, 34&33, 34&20 (680, 103)&2939, 434\\
\bottomrule
\end{tabular}
\end{table}

\paragraph{Dispatch rules.} Both rules hold terminal voltages at 1.0~pu, except on L16, the instances derived from it, and L17 (Table~\ref{tab:i39all}). The rated rule is used on S5 only and starts from the unit outputs at 808~MW (Section~\ref{sec:i39one}). The governor setpoints of the units that are not at a limit share a change of the mean facility power in proportion to rated capacity. The rated capacities are 1040, 564, and 865~MW at units 30, 37, and 38. Unit 30 also takes the change of the losses. A unit that reaches a limit takes no further share. On L04 and the three instances derived from it, this is unit 38, whose setpoint stays at rated capacity while its governor still moves the valve. The setpoint is the mechanical power, so the mean output at the terminals is lower by the stator losses. On L04 and H04 this mean output is \UmMean~MW, below the limit of 865~MW. Unit 37 is at base load on L05 and the three instances derived from it, and its valve stays at the lower limit. The uniform rule is used on all stages and minimizes the maximum branch loading. It leaves about 10\% of rated capacity or more between each setpoint and both output limits, and all units regulate frequency. The exception is unit 38, which is at base load at rated capacity on L09, L10, and the instances derived from them.

\paragraph{Constraints.} The bus voltage band is 0.95 to 1.05~pu, and the frequency deviation of each unit is limited to 0.5~Hz. The connection-point voltage stays within 0.05~pu of its cycle mean at every instant (a trajectory-functional constraint, Section~\ref{sec:constraints}). A unit held at its valve limit stays there only while its governor command is beyond this limit. If the command came back inside, the valve would start to move, and the limiter mode of Assumption~\ref{asm:limiter} would change. The command is therefore constrained to stay beyond the valve limit. This command limit binds on L05 and on the three instances derived from it, where the setpoint of unit 37 is 30~MW below its lower valve limit. Under the rated rule the swing is also limited to the range in which every exciter voltage stays on the polynomial segment of its saturation curve (Section~\ref{sec:i39sat}). This limit marks the end of the polynomial segment and is not an operating limit. Where it is reached first, the admission boundary is at least the swing of this event. The RMS apparent power of a line over a cycle is checked at both ends against its long-term rating. Its peak is checked against 1.5 times rating C at the from bus of the branch, the bus listed first in the case data. Rating C is the third rating of each branch in the MATPOWER case, the emergency rating, and equals the long-term rating on 36 of the 46 branches. Both line limits are choices of the case study. The factor 1.5 is taken from one relay loadability criterion of~\cite{nercprc023}, which is stated for the highest seasonal facility rating in amperes. The setting of an actual relay would refer to the current at its location and to its delay. Here the factor is applied to the apparent power, which at a bus voltage of 0.95~pu corresponds to about 5\% more current. Conductor heating acts on the cycle mean, which the long-term rating checks. The mean active output of each unit must not exceed its rated capacity, and its mean reactive output must not exceed the upper reactive limit of the unit data. The limit on the connection-point voltage fluctuation is a choice of the case study. The facility power must not become negative. Upper and lower limits apply to the valve, the excitation output, and the PSS output.

Table~\ref{tab:i39line} lists the directly computed margins of the case of Section~\ref{sec:i39one}.

\begin{table}[H]
\centering\small
\caption{S5, rated rule, 808~MW: margin against swing, with swings in multiples of $A_{\rm ref}$}\label{tab:i39line}
\begin{tabularx}{\textwidth}{@{}R{24mm}R{20mm}R{40mm}L@{}}
\toprule
Swing (times) & Peak-to-peak (MW) & Margin to upper voltage limit (pu, bus) & Result \\
\midrule
0.25 & 54 & 0.0145 (2) & limit met \\
0.50 & 107 & 0.0094 (2) & limit met \\
0.75 & 161 & 0.0043 (2) & limit met \\
0.95 & 204 & 0.00035 (2) & limit met \\
0.98 & 211 & $-0.00025$ (2) & limit violated \\
1.25 & 269 & $-0.0056$ (2) & limit violated \\
1.50 & 322 & $-0.0108$ (29) & limit violated \\
\bottomrule
\end{tabularx}
\end{table}

Table~\ref{tab:i39andes} is the quantity-by-quantity check of Section~\ref{sec:i39check} against ANDES.

\begin{table}[H]
\centering\small
\caption{Check against ANDES time-domain simulation for S5 (template of Section~\ref{sec:i39model}, time step 0.02~s and cycle 7, on P06 0.01~s and cycle 20). The last three cases use the uniform rule and are taken at the boundary of the model with the original piecewise saturation term, computed at the coarser time step. On P06 this swing is \AnPsix\% below the reference boundary of Table~\ref{tab:i39new}.}\label{tab:i39andes}
\begin{tabularx}{\textwidth}{@{}LLrr@{}}
\toprule
Case & Quantity & ANDES & Numerical periodic solution \\
\midrule
808~MW, swing 1.0 times & Maximum voltage at bus 2 (pu) & 1.05065 & 1.05065 \\
 & Peak-to-peak voltage at the connection point (pu) & 0.0706 & 0.07059 \\
 & Maximum frequency deviation (Hz) & 0.18547 & 0.18546 \\
1020~MW, swing 0.42 times & Peak flow on line 25--26 (MVA) & 603.87 & 603.86 \\
 & Minimum voltage at bus 26 (pu) & 0.94982 & 0.94982 \\
L07, 808~MW, swing 1.0822 times & Maximum voltage at bus 29 (pu) & 1.05000 & 1.05000 \\
 & Minimum voltage at bus 26 (pu) & 0.96901 & 0.96901 \\
 & Maximum frequency deviation (Hz) & 0.19919 & 0.19919 \\
L08, 950~MW, swing 0.4286 times & Minimum voltage at bus 26 (pu) & 0.95000 & 0.95000 \\
 & Maximum frequency deviation (Hz) & 0.09793 & 0.09792 \\
P06, 300~MW, period 2.68~s, swing 5.656 times & Maximum voltage at bus 26 (pu) & 1.05002 & 1.05000 \\
 & Maximum frequency deviation (Hz) & 0.29059 & 0.29062 \\
\bottomrule
\end{tabularx}
\end{table}

\paragraph{Prediction from the constraints with the lowest boundaries.} The fourth-order prediction was also computed from only the three constraints with the smallest first-order boundaries, and on \FcFourN\ instances from these three and a fourth one. On all \SxN\ instances each of these predictions agrees with the prediction from all constraints within \AlDiff\ relative.

\paragraph{Every limit on the computed orbits.} All constraints of the model were evaluated on the \CkSolves\ check orbits and on direct orbits at 0.25, 0.5, 0.75, and 1 times the reference boundary of every instance. On these orbits every limit is met below the reference boundary. The peak apparent power of every line was evaluated at both ends on the orbit at the reference boundary. Its margin to 1.5 times rating C is at least \AmPeakMin~MVA, reached on line \AmPeakLine. At the boundary the mean active and reactive power of every unit is below its upper limit. The RMS apparent power of every line, taken at both ends, is below its rating. The smallest thermal margin there is \FcThermMin~MVA, on line \FcThermLine\ with a rating of \FcThermRate~MVA. This line is close to its rating already at zero swing, where its margin is \FcThermZero~MVA. The periodic load takes only 1.3~MVA of it, because the RMS value changes only from the second order on. If the RMS current at nominal voltage replaces the RMS apparent power, the smallest margin is \AmIMin~MVA.

\paragraph{Solvability of the network equations.} Along the directly computed orbit at the boundary, $\det g_y$ divided by its value at the equilibrium stays between \DgMin\ and \DgMax\ on the \SbN\ instances that reach an operating limit. The matrix $g_y$ was evaluated at every eighth time step of these orbits and is nonsingular at each of them. On these samples the operating limits are reached before the algebraic equations lose solvability.

\paragraph{Averaging of the power readings.} The effect of averaged readings was estimated from the linear response on the \AuxSensN\ instances with the measured template and the period $T_0$ that reach an operating limit. The averaging windows run from 0.77 to 1.01~s, the range estimated in~\cite{arshad2026}. In the first correction, the recorded harmonics up to 0.7~Hz are divided by the gain of the running average. In the second, harmonics 1 to 8 are corrected in this way and the higher ones are taken from a fitted two-level wave. The corrected templates are not renormalized, and the boundary is given as a multiple of the recorded swing. The first-order boundary then changes as follows.
\begin{center}\small
\begin{tabular}{@{}lrr@{}}
\toprule
Change of the first-order boundary (\%) & First correction & Second correction \\
\midrule
All \AuxSensN\ instances & $-\AuxSensALo$ to $+\AuxSensAHi$ & $-\AuxSensBLo$ to $+\AuxSensBHi$ \\
S5 at 808~MW, rated rule (L02) & $-1.6$ to $+0.1$ & $-4.9$ to $-2.5$ \\
S5 at 808~MW, uniform rule (L07) & $-11.0$ to $-5.8$ & $-12.3$ to $+0.5$ \\
\bottomrule
\end{tabular}
\end{center}
The first-order boundary falls by more than 15\% only on L03, L04, L08, and L10, which are S5 at 950 and 1020~MW. Their binding voltage responds more strongly near the electromechanical mode at about 0.9~Hz than at the load frequency.

For the two instances at 808~MW the boundary was also computed directly, by periodic orbits with the corrected templates. It is given in multiples of the recorded swing $A_{\rm ref}$.
\begin{center}\small
\begin{tabular}{@{}lrrrr@{}}
\toprule
Boundary ($A_{\rm ref}$) & As recorded & Window 0.77~s & 0.90~s & 1.01~s \\
\midrule
Uniform rule (L07), first correction&1.082&1.024&0.999&0.971\\
Uniform rule (L07), second correction&1.082&1.055&1.050&0.985\\
Rated rule (L02), first correction&0.967&0.964&0.960&0.955\\
Rated rule (L02), second correction&0.967&0.929&0.935&0.926\\
\bottomrule
\end{tabular}
\end{center}

\paragraph{Templates.} For the measured template of Section~\ref{sec:ieee39}, the record, with one sample per 0.2~s, is folded at $T_0=10.509$~s and averaged in 105 phase bins. The range of the bin means is 0.266 of the record mean, which defines the swing unit $A_{\rm ref}$. The bin means are interpolated linearly on 1024 points of the cycle. Harmonics 1 to \CurveHarmBase\ of this signal are kept, and the result is scaled to a peak-to-peak value of 1. Table~\ref{tab:foldtpl} lists the coefficients. The two-level pulse is built on the same 1024 points. The signal is 1 on the first 717 points (70\% of the cycle) and 0 on the others. Its mean is removed, the harmonics up to 5~Hz are kept (\CurveHarmBase\ at $T_0$), and the result is scaled to a peak-to-peak value of 1. The sinusoid is $\tfrac12\sin2\pi\theta$.
\begin{table}[H]
\centering\footnotesize
\caption{Complex Fourier coefficients $\hat s_k$ of the measured template of the IEEE 39-bus instances ($\varsigma(\theta)=\sum_{k\ge1}2\Re(\hat s_ke^{j2\pi k\theta})$, peak-to-peak value 1, frequencies $k/T_0$ with $T_0=10.509$~s)}\label{tab:foldtpl}
\begin{tabular}{@{}rrrr@{\qquad}rrrr@{}}
\toprule
$k$ & Hz & $\Re\hat s_k$ & $\Im\hat s_k$ & $k$ & Hz & $\Re\hat s_k$ & $\Im\hat s_k$ \\
\midrule
1 & 0.095 & $-0.11400$ & $+0.23812$ & 27 & 2.569 & $-0.00015$ & $-0.00007$ \\
2 & 0.190 & $+0.01662$ & $+0.02974$ & 28 & 2.664 & $-0.00008$ & $-0.00001$ \\
3 & 0.285 & $-0.07422$ & $+0.02426$ & 29 & 2.760 & $-0.00006$ & $-0.00002$ \\
4 & 0.381 & $-0.01128$ & $+0.03162$ & 30 & 2.855 & $-0.00002$ & $+0.00005$ \\
5 & 0.476 & $-0.02847$ & $-0.00937$ & 31 & 2.950 & $+0.00001$ & $+0.00002$ \\
6 & 0.571 & $-0.02166$ & $+0.01418$ & 32 & 3.045 & $+0.00001$ & $+0.00002$ \\
7 & 0.666 & $-0.00659$ & $-0.00546$ & 33 & 3.140 & $-0.00001$ & $+0.00002$ \\
8 & 0.761 & $-0.01221$ & $+0.00030$ & 34 & 3.235 & $+0.00009$ & $-0.00008$ \\
9 & 0.856 & $-0.00094$ & $-0.00011$ & 35 & 3.330 & $+0.00006$ & $-0.00003$ \\
10 & 0.952 & $-0.00150$ & $-0.00035$ & 36 & 3.426 & $+0.00009$ & $-0.00005$ \\
11 & 1.047 & $+0.00062$ & $+0.00043$ & 37 & 3.521 & $+0.00000$ & $-0.00018$ \\
12 & 1.142 & $+0.00187$ & $+0.00177$ & 38 & 3.616 & $+0.00012$ & $-0.00009$ \\
13 & 1.237 & $+0.00270$ & $+0.00100$ & 39 & 3.711 & $+0.00004$ & $-0.00010$ \\
14 & 1.332 & $+0.00130$ & $+0.00192$ & 40 & 3.806 & $+0.00002$ & $-0.00010$ \\
15 & 1.427 & $+0.00233$ & $+0.00179$ & 41 & 3.901 & $+0.00010$ & $-0.00006$ \\
16 & 1.523 & $+0.00121$ & $+0.00089$ & 42 & 3.997 & $+0.00004$ & $-0.00001$ \\
17 & 1.618 & $+0.00098$ & $+0.00162$ & 43 & 4.092 & $+0.00007$ & $-0.00003$ \\
18 & 1.713 & $+0.00078$ & $+0.00037$ & 44 & 4.187 & $-0.00007$ & $+0.00015$ \\
19 & 1.808 & $+0.00018$ & $+0.00055$ & 45 & 4.282 & $+0.00009$ & $-0.00015$ \\
20 & 1.903 & $+0.00026$ & $+0.00014$ & 46 & 4.377 & $+0.00012$ & $-0.00002$ \\
21 & 1.998 & $+0.00001$ & $+0.00000$ & 47 & 4.472 & $+0.00018$ & $+0.00036$ \\
22 & 2.093 & $-0.00014$ & $-0.00010$ & 48 & 4.568 & $-0.00006$ & $-0.00012$ \\
23 & 2.189 & $-0.00009$ & $-0.00012$ & 49 & 4.663 & $+0.00036$ & $+0.00018$ \\
24 & 2.284 & $-0.00016$ & $-0.00021$ & 50 & 4.758 & $+0.00077$ & $+0.00032$ \\
25 & 2.379 & $-0.00013$ & $-0.00009$ & 51 & 4.853 & $+0.00012$ & $-0.00059$ \\
26 & 2.474 & $-0.00009$ & $-0.00013$ & 52 & 4.948 & $+0.00022$ & $-0.00043$ \\
\bottomrule
\end{tabular}
\end{table}

\paragraph{Harmonics above 2.5~Hz.} The sampling interval of 0.2~s does not resolve harmonics above 2.5~Hz, but the folded template keeps them. Each is at most 0.17\% of the peak-to-peak value, and their sum is 1.0\%. Without them the fourth-order prediction changes by at most \NyqMax\% on the \NyqN\ instances L01 to L17 (measured template at the measured period). The binding constraint stays the same on each of these instances.

\end{document}